\documentclass[a4paper,10pt]{article}
\usepackage{amsthm,amsfonts,amssymb,euscript}
\usepackage{latexsym, multicol, fancybox}
\usepackage{graphicx}
\usepackage{color}
\usepackage{amsmath, amsthm, amssymb,bm}
\usepackage{epstopdf}
\usepackage{caption}
\usepackage{psfrag}
\usepackage{comment}

\usepackage{mathrsfs}
\usepackage{xcolor}
\usepackage[citebordercolor={green}]{hyperref}
\usepackage{tikz}
\usepackage{bbm}
\usepackage{dsfont}

\numberwithin{equation}{section}

\newtheorem{theorem}{Theorem}[section]
\newtheorem{lemma}[theorem]{Lemma}
\newtheorem{proposition}[theorem]{Proposition}
\newtheorem{corollary}[theorem]{Corollary}
\newtheorem{definition}[theorem]{Definition}
\newtheorem{remark}[theorem]{Remark}

\theoremstyle{remark}
\newtheorem*{remark*}{Remark}

\newcommand{\Red}{\textcolor{red}}

\newcommand{\bea}{\begin{eqnarray}}
    \newcommand{\eea}{\end{eqnarray}}
\newcommand{\beq}{\begin{equation}}
    \newcommand{\eeq}{\end{equation}}
\def\beaa{\begin{eqnarray*}}
    \def\eeaa{\end{eqnarray*}}
\def\ba{\begin{array}}
    \def\ea{\end{array}}

\DeclareFontFamily{U}{mathx}{\hyphenchar\font45}
\DeclareFontShape{U}{mathx}{m}{n}{
    <5> <6> <7> <8> <9> <10>
    <10.95> <12> <14.4> <17.28> <20.74> <24.88>
    mathx10
}{}
\DeclareSymbolFont{mathx}{U}{mathx}{m}{n}
\DeclareFontSubstitution{U}{mathx}{m}{n}
\DeclareMathAccent{\widecheck}{0}{mathx}{"71}

\newcommand{\Romanupper}[1]
{\MakeUppercase{\romannumeral #1}}

\def\a{{\alpha}}
\def\al{{\alpha}}
\def\b{{\beta}}
\def\be{{\beta}}
\def\ga{\gamma}

\def\de{\delta}
\def\De{\Delta}
\def\ep{\epsilon}

\def\la{\lambda}
\def\La{\Lambda}
\def\si{\sigma}
\def\Si{\Sigma}
\def\om{\omega}

\def\Th{\Theta}
\def\Ththree{\Theta_3}

\def\vphi{\varphi}

\def\th{\theta}

\def\nab{\nabla}

\def\pr{{\partial}}
\def\les{\lesssim}
\def\c{\cdot}

\def\AA{{\mathcal A}}
\def\BB{{\mathcal B}}
\def\CC{{\mathcal C}}
\def\MM{{\mathcal M}}
\def\NN{{\mathcal N}}

\def\LL{{\mathcal L}}
\def\II{{\mathcal I}}

\def\FF{{\mathcal F}}
\def\EE{{\mathcal E}}
\def\HH{{\mathcal H}}
\def\GG{{\mathcal G}}
\def\TT{{\mathcal T}}
\def\WW{{\mathcal W}}
\def\VV{{\mathcal V}}
\def\VVt{\widetilde{\VV}}
\def\OO{{\mathcal O}}
\def\SS{{\mathcal S}}
\def\UU{{\mathcal U}}

\def\KK{{\mathcal K}}
\def\Lie{{\mathcal L}}

\def\DD{{\mathcal D}}
\def\PP{{\mathcal P}}
\def\RR{{\mathcal R}}
\def\QQ{{\mathcal Q}}
\def\YY{{\mathcal Y}}
\def\AA{{\mathcal A}}

\def\HH{{\mathcal H}}

\def\Lie{{\mathcal L}}

\def\lap{{\triangle}}

\def\D{{\bf D}}

\def\M{{\bf M}}

\def\X{{\bf X}}
\def\g{{\bf g}}
\def\e{{\bf e}}
\def\k{{\bold k}}

\def\w{{\bf w}}

\def\T{T}
\def\Z{Z}

\def\SSS{{\Bbb S}}

\def\f12{{\frac 1 2}}

\def\Pt{\widetilde{P}}
\def\It{\widetilde{I}}
\def\Jt{\widetilde{J}}

\def\Kt{\widetilde{K}}
\def\KKt{\widetilde{\KK}}
\def\DDt{\widetilde{\DD}}

\def\Bk{{\mathfrac{B}}}

\def\Bk{\mathfrak{B}}

\def\Tfrak{\mathfrak{T}}
\def\Ik{ {\protect{\mathfrak{I}}}}

\def\Jk{{\mathfrak{J}}}
\def\Kk{\mathfrak{K}}

\def\dk{\mathfrak{d}}

\def\Div{{\mbox{ \bf Div} \hspace{- 0.2pt}}}

\def\piX{\, ^{(X)}\pi}

\def\err{{\mbox{Err}}}
\def\ov{\overline}

\def\f12{\frac 1 2}
\def\lab{\label}

\def\bsplit{\begin{split}}

    \def\That{{{ \widehat T}}}
    \def\Rhat{{{\widehat R}}}
    \def\Zhat{{{\widehat Z}}}
    \def\rhat{{\widehat{r}}}

\def\Phat{\widehat{P}}

\newcommand{\echeck}{\widecheck{e}}
\newcommand{\Bcheck}{\widecheck{B}}

    \def\aund{{\underline{a}}}
    \def\bund{{\underline{b}}}
    \def\cund{{\underline{c}}}
    \def\dund{{\underline{d}}}

    \def\SS{\mathcal{S}}
    \def\phit{{\tilde{\phi}}}
    \def\gt{\tilde{\g}}

    \def\RRtp{\GG'}
    
    \def\GGtp{\GG'}

    \def\aund{{\underline{a}}}
    \def\bund{{\underline{b}}}
    \def\cund{{\underline{c}}}

    \def\Sa{S_{\underline{a}}}

    \def\SSa{\SS_{\underline{a}}}

    \def\psia{\psi_{\aund}}
    \def\psib{\psi_{\bund}}

    \def\FFab{\FF^{\aund\bund}}

    \def\RRa {\GG^{\underline{a}}}

    \def\gadot{\dot{\ga}}
    \def\lz{{\bf \ell_z}}

    \def\ntrap{trap\mkern-18 mu\big/\,}

    \def\AAt{\widetilde{\AA}}
    \def\PPt{\widetilde{\PP}}

    \def\ges{\gtrsim}

    \def\Tht{\widetilde{\Th}}

    \def\ntrap{trap\mkern-18 mu\big/\,}

    \def\AAt{\widetilde{\AA}}
    \def\PPt{\widetilde{\PP}}

    \def\ges{\gtrsim}

    \def\BEF{B\hspace{-2.5pt}E \hspace{-2.5pt} F}
    \def\BE{B\hspace{-2.5pt} E}
    \def\EF{E \hspace{-2.5pt} F}
    \def\BF{B\hspace{-2.5pt} F}
    \def\BEFdot{\dot{\BEF}\hspace{-2.5pt}}
    \def\BEFddot{\ddot{\BEF}\hspace{-2.5pt}}
    
    \def\BPEF{B\hspace{-2.5pt} P  \hspace{-2.5pt}      E \hspace{-2.5pt} F}
    \def\BP{B\hspace{-2.5pt} P  \hspace{-2.5pt}\,}  
\def\BPF{B\hspace{-2.5pt} P  \hspace{-2.5pt} F \hspace{-2.5pt}\,}

    \def\LE{L \hspace{-2.5pt} E}

    \def\BEFdeg{\,^{(deg)} \BEF}
    \def\EFdeg{\,^{(deg)} \EF}
    \def\BEdeg{\,^{(deg)} \BE}
    \def\BFdeg{\,^{(deg)} \BF}
    \def\BPdeg{\,^{(deg)} \BP}
    \def\BPFdeg{\,^{(deg)}\BPF}
    \def\BPEFdeg{\,^{(deg)} \BPEF}

    \def\psit{\widetilde{\psi}}

    \def\Mor{\mbox{Mor}}
    
    \def \Bdeg{\,^{(deg)} B}
    
    \def \Edeg{\,^{(deg)} E}
    \def\Fdeg{\,^{(deg)} F}
    \def\ahat{\hat{a}}
    \def\wt{\widetilde}

    \def\grad{\mbox{grad}}
    \def\gradf{\,^{(f)}\grad}
    \def\gradt{\,^{(t)}\grad}
    \def\gradr{\,^{(r)}\grad}
    \def\gradtau{\,^{(\tau)}\grad}
    \def\Tt{\widetilde{T}}
    \def\Rt{\widetilde{R}}
    \def\rt{{\tilde{r}}}

    \def\gt{{\widetilde{\g}}}
    \def\at{{\widetilde{\a}}}
    \def\bt{{\widetilde{\b}}}

    \def\Nt{\widetilde{N}}
    \def \Tplus{{T_{+}}}

    \def\ezero{\,^{(0)} e}

    \def\dkzero{\,^{(0)}\dk}
    \def\Tring{\mathring{T}}

    \def\Jtgood{\, ^{(g)}\hspace{-2.5pt}\Jt}
    \def\Jtbad{\,^{(b)}\hspace{-2.5pt}\Jt}
    \def\Mgood{\,^{(g)}\hspace{-2.5pt}M}
    \def\vgood{\,^{(g)}\hspace{-2pt}v}

    \def\eSS{\,^{(\SSS)} \hspace{-1.8 pt}e}

\def\nabSS{\,^{(\SSS)}\hspace{-1.6 pt}\nab}

\def\lapSS{\,^{(\SSS)}\hspace{-2 pt}\lap}

 \def\ezero{\,^{(0)} e}

\def\dkzero{\,^{(0)}\dk}
\def\Tring{\mathring{T}}

    \def\Bdegg{\,^{(deg)}\overline{B}}

\def\DDtrap{ \DD_{trap}}

\def\piY{\, ^{(Y)}\pi}
\def\pithree{\, ^{(e_3)}\pi}

\def\piring{\mathring{\pi}}

\begin{document}

  \title{ A physical space derivation of Morawetz-energy estimates in Kerr spacetimes  for the full subextremal  case}
        \author{Lili He and Sergiu Klainerman}

        \maketitle

        \begin{abstract}
We derive Morawetz-energy estimates for solutions of the scalar wave equation in the domain of outer communication of Kerr spacetimes throughout the full subextremal range $|a|<m$, using physical space methods designed to be robust under perturbations of the Kerr metric.

The proof rests on several new ideas. The main innovation over \cite{He-K1} is to adapt the Morawetz multipliers separately to bounded and large axial frequencies, without time frequency localization or full separation of variables. For bounded nonzero axial frequencies, we combine a new Carleman estimate with a scaling argument for the Kerr wave operator. For large axial frequencies, we simplify the choice of multipliers in our generalization of the Andersson--Blue method. These multipliers retain control, even in the trapping region, of a linear combination of the $T,Z$ derivatives singled out by our geometric characterization of trapping. Remarkably, this is precisely the combination needed to prove boundedness of the energy.

Control of the horizon flux relies on the purely geometric generalization of Whiting's transformation developed in our companion paper. 

We expect our methods to extend to the Teukolsky equations and to realistic perturbations of Kerr. We are also confident that the estimates obtained here extend to the extremal case $|a|=m$, with a loss of control of the transversal derivative $e_3$ along the event horizon.
\end{abstract}

\newpage

        \tableofcontents


        \section{Introduction}

\subsection{General Motivation}

In the proof of the nonlinear stability of slowly rotating Kerr black holes
\cite{KS-GCM1,KS-GCM2,KS:Kerr,GKS,Shen}, the assumption $|a|/m\ll1$
enters only in \cite{GKS}, principally in the derivation of decay estimates
for the Teukolsky equations satisfied by the extreme curvature components.
As observed in \cite{KS:Kerr}, the main obstacle to removing this restriction
was to derive Morawetz-energy estimates for these equations on perturbations
of Kerr throughout the full subextremal range $|a|<m$.

On exact Kerr, such estimates were already known for the scalar wave
equation \cite{DRS} and the Teukolsky equations
\cite{S-Rita1,S-Rita2,Millet}. Ma and Szeftel \cite{MaS,MaS2} used
microlocal methods to extend these estimates to perturbations of Kerr,
thereby paving the way for Szeftel's proof of nonlinear stability
\cite{Sz1,Sz2}. Hintz \cite{Hintz1} obtained an independent proof under
stronger decay assumptions on the initial data.\footnote{The proof
in \cite{Sz1,Sz2} allows the same decay as in \cite{CK,KS:Kerr}, consistent
with weak peeling, $\alpha,\beta=O(r^{-7/2-\de})$. The assumptions in
\cite{Hintz1} are consistent with strong peeling,
$\alpha=O(r^{-5})$ and $\beta=O(r^{-4})$, with provision for finitely
many more slowly decaying polyhomogeneous terms in the initial data.
See the introduction to \cite{Sz1} for a detailed comparison.} Despite their considerable differences, both approaches rely on
Whiting's deep mode stability theorem \cite{W} as an indispensable black
box. Given the very nature of Whiting's transformation, based on separation
of variables, a purely physical space approach to the problem seemed out
of reach.

The most striking feature of our work is that Whiting's transformation
itself admits a purely geometric formulation \cite{He-K2}. This allows us to treat trapping,
superradiance and the flux through the event horizon within a common
geometric framework. We expect that extending these methods to the
Teukolsky equations on perturbations of Kerr will considerably simplify
the part of the proof of nonlinear stability developed in \cite{MaS,MaS2}.


              \subsection{Main features of our results and methods}
            
                For simplicity of the exposition we limit ourselves in this paper to the case of the standard wave equation $\square_{a, m}\psi=N$ in the subextremal  range  $|a|/ m<  1$.

          To start with, our method of deriving Morawetz
           estimates
            relies on the commutation properties of the relevant geometric wave equations in $\KK(a,m)$ with the second-order symmetry operators $T^2$, $TZ$, $Z^2$, and the Carter operator $\OO$. The method, to which we refer broadly as the Andersson-Blue (AB) invariant operators method, was first introduced in \cite{AB} for solutions of the scalar wave equation $\square_{a,m} \psi=0$, for slowly rotating Kerr $\KK(a,m)$, $|a|/m\ll 1$. It was extended in \cite{GKS} to derive decay estimates for the extreme Teukolsky variables (part II of \cite{GKS}) in perturbations of Kerr as well as to provide control of the top derivatives of the curvature components (part III of \cite{GKS}). The assumption of small rotation $|a|/m\ll 1$ was crucially used in \cite{GKS} both in the derivation of the conditional Morawetz estimates (chapters 6-9) and the derivation of the energy estimates (section 7.3. of \cite{GKS}).

Morawetz-energy estimates in the full subextremal range $|a|<m$ are known:
see \cite{DRS} for the scalar wave equation, and
\cite{S-Rita1}--\cite{S-Rita2}, \cite{Millet} for the Teukolsky equation.
The proof in \cite{DRS}, in particular, relies on three ingredients closely
tied to Carter's mode separation for the wave equation on Kerr
\cite{Carter1}--\cite{Carter2}: the quantitative mode stability theorem of
Shlapentokh-Rothman \cite{Yacov}, based on Whiting's transformation method;
the strict separation between superradiant and trapped frequencies in the
full subextremal range; and the freedom to choose vectorfields adapted to
individual mode solutions.

         In our work we rely instead on the following new ingredients:

        \begin{enumerate}
\item 

\textbf{A geometric characterization of trapping.} While in Schwarzschild all trapped null geodesics are confined to the photon sphere $r=3m$, in Kerr they fill an entire interval of radii. At each such radius, however, their conserved energy and axial angular momentum satisfy a precise linear relation. This observation leads naturally to a first-order differential operator $\Tfrak$, whose symbol vanishes along trapped null geodesics. Our Morawetz estimates retain control of $\Tfrak\psi$ precisely in the region where the usual bulk estimates degenerate. Remarkably, the very same combination of $T$ and $Z$ occurs in the deformation tensor of the timelike vectorfield used to derive our energy estimates.

\item \textbf{The role of axial frequencies.} One of the principal innovations of the present paper is the observation that the difficulties encountered in controlling the lower-order terms in our previous work \cite{He-K1} can be largely overcome by distinguishing between bounded and large axial frequencies. Remarkably, this distinction alone suffices, without any need to localize in time frequencies or to make use of the full separation of variables.

For bounded axial frequencies, the $Z$-conditional Morawetz estimates of Section \ref{sect:section5} leave an error term involving $|Z\psi|^2$, which vanishes in the axially symmetric case, treated by adapting the method of Stogin \cite{St}. For nonzero bounded axial frequencies this error can be treated as a lower order term. Its control requires a new Carleman estimate, inspired by \cite{MST},\footnote{On nontrapping backgrounds, Metcalfe, Sterbenz and Tataru \cite{MST} consider time frequencies bounded above and away from zero in absolute value. On subextremal Kerr we impose the bound $1\leq|\ell|\leq\La$ on the axial frequencies alone.} combined with an argument exploiting the scaling properties of the Kerr wave operator to trade additional time derivatives for improved radial decay. It is this last argument that accounts for the high number of derivatives required in our main theorem.

For large axial frequencies, we rely on the generalization of the Andersson--Blue method developed in our previous work \cite{He-K1}, with a considerably simpler choice of multipliers. The largeness of the axial frequencies now works to our advantage, allowing us, by a simple Poincar\'e inequality, to absorb the lower order terms away from the horizon. Near the horizon, particularly in the almost extremal case, their control requires a more delicate Hardy-type argument.

\item \textbf{The geometric Whiting transformation and control of the horizon flux.} The principal difficulty in controlling the flux through the future event horizon is due to superradiance. To overcome it, we introduce in our companion paper \cite{He-K2} a purely geometric generalization of Whiting's celebrated transformation \cite{W}. We estimate the horizon flux using the radiation fields at both asymptotically flat ends of the transformed spacetime.

The resulting estimate, though valid without any frequency restriction, controls only the horizon flux of $\T^3\psi$. It thus provides no information in the stationary case. To recover the full flux, we establish an estimate of independent interest, combining a localized elliptic estimate in the far region with a Pokhozhaev-type estimate at one lower order. Iterating this estimate three times yields the desired conditional Morawetz-energy estimate for $\psi$, modulo a local energy term involving $\Z\psi$ at the final time.

\item \textbf{The continuity argument.} To eliminate the remaining local energy term, we proceed by continuity in $|a|/m$, starting with the known results for slowly rotating Kerr.\footnote{A similar continuity argument was used in \cite{DRS}, relying, however, on estimates obtained by a full frequency decomposition with respect to both $\T$ and $\Z$. Our argument requires only the decomposition with respect to $\Z$.} The principal difficulty is the loss of derivatives in comparing the wave operators corresponding to two nearby values of $a$. We overcome it by refining our conditional estimate so that, beyond a fixed order, all additional derivatives in the local energy term are axial. For a fixed axial mode these amount simply to multiplication by powers of the corresponding frequency, which overcome the issue of losing derivatives.

\item \textbf{Boundedness of the energy.} For rapid rotation, the stationary Killing vectorfield is spacelike in part of the trapping region. We instead choose a timelike multiplier, whose (deformation tensor contracted with energy momentum tensor) is proportional to $\Tfrak\psi\,\Rhat\psi$. The crucial fact here is that our Morawetz estimates control both derivatives even in the trapping region.
\end{enumerate}


        \subsection{Statement of the Main Theorem}
        
        We rely on the notations and definitions made in the preliminary section \ref{section:preliminaries} to state
        our main result. Most importantly we work with Boyer-Lindquist coordinates $(t,r,\th, \phi)$, see \eqref{eq:coordsBL}, and the principal null frame $(e_3, e_4, e_1, e_2) $ given by \eqref{eq:null-pair-in},
        \eqref{eq:canonicalHorizBasisKerr} and the two Killing vectorfields $T=\pr_t, Z=\pr_\phi$. In addition the Kerr metric has a
        second order symmetry connected to the Carter tensor defined by Lemma \ref{lemma:inversemetricexpressioninKerr}. Thus the rescaled wave operator
         $|q|^2 \square$ commutes not only with the first order operators $\T$ and $\Z$ but also the second order operator $\OO$
         given by Proposition \ref{prop:decompose-square}.

         Our estimates for solutions of \eqref{eq:scalarwave} are stated in
        the domain of outer communication $\DD=\{ r\ge r_+\}$
        where
          $r= r_+= m+\sqrt{m^2-a^2}$ corresponds to the event horizon $\HH$.
         More precisely we restrict to the causal domains $\DD(\tau_1, \tau_2)=\DD\cap\{ \tau_1\le \tau\le \tau_2\}$, see Definition \ref{def:DDtau}, where $\tau$ is a strict time function in $\DD$.

The radii of trapped null geodesics fill precisely the interval $[\rhat_1,\rhat_2]$, whose endpoints are characterized in Lemma~\ref{Lemma:rangeofrfortrappednullgeodesics}. For the purposes of our estimates, we introduce the slightly enlarged trapping region
\[
\DD_{trap}=\big\{\rhat_1-\de_{trap}\le r\le \rhat_2+\de_{trap}\big\},
\]
where $\de_{trap}>0$ is sufficiently small.

 The precise values for $\rhat_1, \rhat_2$, given in Lemma \ref{Lemma:rangeofrfortrappednullgeodesics} appear in \cite{Teo}, see also \cite{BPT} as well as\footnote{The latter two papers show that all trapped null geodesics are orbital. } \cite{Dyatlov} and \cite{CeJa}. For the convenience of the reader, we include a straightforward proof in section \ref{section:geodesics-Kerr} based on the characteristic polynomial
\beq
\lab{eq:charact-polynomial}
\Th(r):=\TT_{-a}^2- 4 a^2 r^2 \De, \qquad \De:=r^2-2mr+a^2,\quad\TT_{-a}:=r\big(r^2-  3mr+2a^2\big).
\eeq
We reserve $\Th$ for this sixth-degree polynomial and denote its cubic factor by
\[
\Ththree(r):=r^{-3}\Th(r)=r^3-6mr^2+9m^2r-4ma^2.
\]
We show in fact, see Proposition~\ref{Prop:r-trapped.region}, that $\Th(r)\le 0$ precisely for $r\in[\rhat_1,\rhat_2]$ in the exterior region.
As it turns out, this plays an important role in our work.

We rely also on the renormalized
        vectorfield $\That=\T+\frac{a}{r^2+a^2}\Z$, which is causal in the entire domain of outer communication (DOC), $r\ge r_+$,
         and $\Rhat=\frac{\De}{r^2+a^2}\pr_r$, regular in DOC.

As mentioned above, we restrict\footnote{Our methods can be extended to higher spin equations. Full subextremal results for such wave equations were derived in \cite{S-Rita1,S-Rita2} based on mode decompositions. See also \cite{Millet} for a simpler proof based on microlocal analysis and spectral theory.}
 our analysis to solutions of the inhomogeneous scalar wave equation
  \beq\lab{eq:scalarwave}
        \square_{a,m}\psi=N
        \eeq
           in the exterior region $\DD$ of $\KK(a,m)$.
            To state our main results below we refer to
        section \ref{section:BEFquantities} where the bulk, energy and flux quantities $B, P,  E, F$, the combined quantities
         $\BPEF$,  $\BPF$, $\BP$,     $\EF$,  as well as the bulk quantity $\NN$ for the inhomogeneous term $N$, are given.
           Higher derivative versions are denoted by $B^s, P^s, E^s, F^s$, etc. Each of these quantities is accompanied by a degenerate version denoted $\Bdeg^s, \Edeg^s$ etc. It is common that one first proves a degenerate version of a particular integral estimate, in which certain terms vanish at the horizon, and then passes to the nondegenerate form by an additional red shift inequality\footnote{Such estimates go back to \cite{DR1}. Since degeneracies in our estimates occur only in the $e_3$ direction at the horizon, we use a partial red shift inequality, which appears first in \cite{MMTT}.}. 

                  Note the precise characterization of the trapping set $[\rhat_1,\rhat_2]$ which appears in the definition of the Morawetz bulk quantities $B, P$,
          \beq
          \lab{eq:BPnormintro}
          \bsplit
B[\psi](\tau_1, \tau_2)&=\int_{\DD(\tau_1, \tau_2) }  r^{-2} m | \Rhat  \psi|^2  +mr^{-4} |\psi|^2+ \int_{\DD_{\ntrap}(\tau_1, \tau_2)} \left(   m r^{-2} |(e_3, e_4) \psi|^2        + r^{-1}  |\nab  \psi|^2\right)\\
P[\psi](\tau_1, \tau_2)&=\int_{\DD_{trap}(\tau_1, \tau_2) }\left|\Tfrak[\psi]\right|^2, \qquad 
\BP[\psi](\tau_1, \tau_2)=B[\psi](\tau_1, \tau_2)+P[\psi](\tau_1, \tau_2)
\end{split}
\eeq
where $\nab$ refers to the horizontal derivative in the span of $e_1, e_2$ and   $\Tfrak$ is the
\emph{trapping frequency operator}\footnote{The symbol of $\Tfrak$
corresponds precisely to the expression $\TT_{\e,\ell_z}$ in Lemma
\ref{lemma:calculationPiDe}, which vanishes along orbital null geodesics.}
\beq
\lab{eq:trapping-frequency-operator}
\Tfrak[\psi]:=\big(\TT T-a(r-m)\Z\big)\psi,\quad \TT=r^3-3mr^2+a^2r+ma^2.
\eeq

        \begin{theorem}[Main Theorem]
            \lab{Thm:MainMorawetz}
            Consider a Kerr spacetime $\KK(a,m)$ with $|a|/m<1 $ and general solutions
            to the scalar wave equation $ \square_{a,m} \psi=N$. Then, there exists a sufficiently large  number $s_0$ (independent of $|a|,m$) such that for any integer $s\ge s_0+8$ and any $\tau_1<\tau_2$, we have
            \beq\lab{eq:Thm-MainMorawetz-BEF}
            \BPEF^s [\psi](\tau_1, \tau_2) \les  E^s[\psi](\tau_1) + \NN^s[\psi, N](\tau_1, \tau_2).
            \eeq
\end{theorem}
\begin{remark*}
Once \eqref{eq:Thm-MainMorawetz-BEF} is proved, one can easily improve the $r$-weight in the bulk term $B$. More specifically, we can prove that for any $0<\de \leq 1$
\[
\int_{\DD_{\ge 10m}(\tau_1,\tau_2)}\Big(\frac{1}{r^{1+\de}}|(e_3, e_4,\nab)\psi|^2+\frac{1}{r^{3+\de}}|\psi|^2\Big)\les  \BE [\psi](\tau_1, \tau_2).
\]
\end{remark*}
\begin{remark*}
We can also prove the $r^p$-weighted version of \eqref{eq:Thm-MainMorawetz-BEF}\footnote{ We note that $r^p$-weighted estimates,  which also  go back to Morawetz,   \cite{Mor1}, \cite{Mor2},      can be  used    to  derive   decay in time  using the procedure, now standard,    introduced in  \cite{Da-Ro3}.}, which were first used in the Schwarzschild context in \cite{DR2}. We refer the reader to chapter 10.3 in \cite{GKS} for a detailed treatment relevant to our work.
\end{remark*}
{\bf Notations.} Unless otherwise specified, the notation $A\les B$ means that $A\leq CB$ for some constant $C>0$ depending only on $|a|,m$. 

                The proof of the Main Theorem \ref{Thm:MainMorawetz} is based on four steps,
                which we state as theorems of independent interest.

                  Theorem \ref{Thm:Morawetz1}, which establishes a Morawetz type estimate conditional on the control of the degenerate energy
                 flux through the horizon and a future spacelike hypersurface, is the core of this paper.

                \begin{theorem}[Morawetz]
                \lab{Thm:Morawetz1}
                 Under the same assumptions as in the Main Theorem with $s\geq s_0$, we have
                    \beq
     \lab{eq:Thm-Morawetz1}
\BPEF^s[\psi](\tau_1, \tau_2)\les \EFdeg[(e_3, e_4,r\nab)^{\leq s}\psi](\tau_1, \tau_2)+ E^s[\psi](\tau_1)+ \NN_\de^s[\psi,N](\tau_1, \tau_2).
\eeq
\end{theorem}
In a typical situation, when $\T$ is both Killing and timelike in $\DD$, the $\EF$ term on the right hand side can be easily controlled by $\T$-energy estimates. This, of course, is not the case of Kerr due to the presence of the ergoregion. The case $|a|/m\ll 1 $ can however be treated, as in \cite{GKS}, by replacing $\T$ with $\That=\T+\frac{a}{r^2+a^2} \Z$, which is timelike in $\DD$ and, though not Killing, has a small deformation tensor proportional to $|a|/m$.

The case of large $|a|/m$ requires a completely different approach. To start with, one can easily check, using the standard $\T$-energy inequality, that the $\Edeg$ part of the $\EFdeg$ norm of the right hand side of \eqref{eq:Thm-Morawetz1} can be replaced by a term of the form $\int_{\Si(\tau_2)\cap\{r\le r_0\}}|\dk^s\Z\psi|^2$ supported on a compact set and $\Fdeg$. One expects that $\int_{\Si(\tau_2)\cap\{r\le r_0\}}|\dk^s\Z\psi|^2$ decays to zero at $\tau_2\to \infty$;   we  turn this intuition into a rigorous proof   by a continuity argument which provides a  global bound for $\BP$.

  It thus remains to control the flux $\Fdeg[\psi]$ through the horizon.
  In \cite{DRS} the authors rely on a quantitative version of Whiting's mode stability result, established in \cite{W}, to control the flux in the restricted case of bounded frequencies. To treat large superradiant frequencies\footnote{For the non-superradiant frequencies, standard $T$-energy estimate gives control of the flux.} they make use of the separation between superradiant and trapping frequencies,  observation  which, to our knowledge,  appears  first in \cite{FKSY}.\footnote{See  Lemma 4.8 of \cite{FKSY}.}

  In our work we   derive   the full flux estimate,  with no  restriction on the frequencies,  conditional  on   controlling  the compact energy plus  an additional   small multiple  of the  $\BPEF_p^s$  term, which can  be later  absorbed. To  achieve such an estimate   we rely in a fundamental way 
  on a novel, physical  space,  extension of Whiting's  transformation, which we introduce in \cite{He-K2}.
   The idea is to transform solutions $\psi$ of   $\square_\g \psi=N$, with $\g$ the Kerr metric, into  solutions $\psit$  verifying $\square_\gt \psit=\Nt$ for a   metric $\gt$, defined on a new  manifold  $\KKt=\KKt(a,m)$.  This manifold has  two  asymptotically flat, stationary,  ends $\KKt=\DDt_{-}\cup \DDt_+$,  and as in \cite{W},  preserves the symmetries of the Kerr metric.\footnote{Moreover,   for a certain  subdomain $\DDt\subset\DDt_-$,  which can be identified as   the exterior  of a black hole region in $\KKt$,  the metric $\gt$ is Lorentzian   and the time  translation $\T  $ is timelike. }  Using the  geometric properties  of the  two  ends  one  can then deduce,  by   classical    asymptotic Fourier  analysis techniques,      the desired  bound  for  the    flux of  $\psi$ at the future event horizon.

\begin{theorem}[Conditional Flux estimate]
\lab{Thm:Flux-estimate}
The following estimate holds true for solutions of $\square_{a,m} \psi =N$, and  for $r_0$ sufficiently large and $\ep_0$ sufficiently small
\beq
\lab{eq:Flux-estimate}
\bsplit
 \Fdeg[ T^3\psi](\tau_0, \tau) & \les
\int_{\tau}^{\tau+1} E^3_{\leq r_0}[\psi](s) ds +\ep_0 \BPEF^3[\psi](\tau_0, \tau) \\
 &  +E^3[\psi](\tau_0)+\NN^3[\psi, N](\tau_0, \tau).
 \end{split}
\eeq
\end{theorem}
 The proof of this result is given in \cite{He-K2}.

Note that the estimate \eqref{eq:Flux-estimate} does not provide any information in the stationary case, i.e. when $\T \psi=0$. To correct for this we need to make use of the following theorem, proved in  section \ref{subsection:Prop.1.6-intro}.
\begin{theorem}
\lab{Prop.1.6-Intro}
The following estimate holds true for solutions of $\square_{a,m} \psi =N$ with $s\geq 2$, $r_0$ sufficiently large and $\ep_0$ sufficiently small 
\beq
\lab{eq:Proof-Prop.1.6-Intro}
\bsplit
\EFdeg^s[\psi](\tau_0, \tau) &\les  \ep_0E^s[\psi](\tau_0,\tau) +C(\ep_0) \int_{\Si(\tau)\cap\{r\leq r_0\}}|\dk^{s} Z\psi|^2  \\
&\quad+ \BF^{s-1}[\T\psi] (\tau_0, \tau)+E^s[\psi](\tau_0)+ \NN^s[\psi,N](\tau_0, \tau).
\end{split}
\eeq
\end{theorem}
{In particular, Theorems~\ref{Thm:Morawetz1} and~\ref{Prop.1.6-Intro} exclude nontrivial stationary solutions of $\square_{a,m}\psi=0$ with finite energy. Indeed, by stationarity, the compact energy term is independent of the final time, while the Morawetz bulk term grows linearly in time unless $\psi$ vanishes identically. We obtain this conclusion by purely physical space methods, combining a localized elliptic estimate with a Pokhozhaev-type estimate.

We rely on Theorems \ref{Thm:Flux-estimate} and  \ref{Prop.1.6-Intro} to deduce the following

\begin{theorem}[Conditional Morawetz-energy]
\lab{Thm:Morawetz2}
                Under the same assumptions as in the Main Theorem with $s\geq s_0+4$, for some fixed $r_0> 2m$, sufficiently large
\beq
\lab{eq:Thm-Morawetz2}
\bsplit
\BPEF^s[\psi](\tau_0,\tau)&\les \int_{\Si(\tau)\cap\{r\le 	 r_0\}}|\dk^s\Z\psi|^2+ \int_{\tau}^{\tau+1}\int_{\Si(s)\cap\{r\le 	 r_0\}}|\dk^s\Z\psi|^2\,ds\\
&+ E^s[\psi](\tau_0) + \NN^s[\psi, N](\tau_0, \tau).
    \end{split}
\eeq
\end{theorem}
Based on the expectation that the first two local energy terms $\LE$ on the right hand side of \eqref{eq:Thm-Morawetz2}, converge to zero as $\tau\to \infty$,  we  derive the following unconditional control of the global $\BPF$ norms.

We now eliminate the two local energy terms on the right-hand side of \eqref{eq:Thm-Morawetz2} to obtain the following global Morawetz estimate.

\begin{theorem}[Global Morawetz]
\lab{Thm:Morawetz3}

Under the same assumptions as in the Main Theorem, we have
\beq
\lab{eq:Thm-Morawetz3}
\BPF^{s}[\psi] (\tau_0, \infty) \les  E^s[\psi](\tau_0)+ \NN^s[\psi,N](\tau_0, \infty).
\eeq
\end{theorem}

The proof of Theorem~\ref{Thm:Morawetz3}, given in Section~\ref{section:Proof of Thm-Morawetz3}, proceeds by continuity in $|a|/m$, starting with the results of \cite{GKS} for slowly rotating Kerr. For each fixed axial mode we establish the time integrability of a suitable local energy. This suffices to ensure that the local energy term in the refined version of \eqref{eq:Thm-Morawetz2} tends to zero along a sequence of final times. The continuity argument and the treatment of the lower-order Morawetz terms are the only places in our proof where a decomposition into $Z$-frequency modes is needed.

To finish the proof of estimate \eqref{eq:Thm-MainMorawetz-BEF} in the Main Theorem we
 still need to control the energy. This is done by the following.
\begin{theorem}[Conditional Energy]
\lab{Thm:Morawetz4}
Under the assumption $|a|/m <1$, $s\ge 0$, we have
\beq\lab{eq:Thm-Morawetz4'}
E^s[\psi](\tau_2)\les  E^s[\psi](\tau_1)+ \BP^s[\psi] (\tau_1, \tau_2) +\NN^s[\psi,N](\tau_1, \tau_2).
\eeq
\end{theorem}
      The proof of the theorem, given in section \ref{section:EnergyEstim}, relies in a fundamental way on the presence of the full bulk norm $\BP$ on the right.

\begin{remark}
The results mentioned above remain true if we work with a time function $\tau$, which is spacelike, asymptotically null, instead of asymptotically flat.
The only modification required in that case is to adapt the definition of the energy norms $E^s[\psi](\tau)$, see section 6.1.5 in \cite{GKS}.
 \end{remark}
 
 The  most  original  parts of our work concern the proofs of  Theorems   \ref{Thm:Morawetz1},  \ref{Thm:Flux-estimate},  \ref{Prop.1.6-Intro} and \ref{Thm:Morawetz4}.
  In particular the crucial  Theorem  \ref{Thm:Flux-estimate} is discussed at length  in the introduction to \cite{He-K2}.    The most technical part of this work is  the proof of  the  Morawetz  estimate  of Theorem \ref{Thm:Morawetz1} which we discuss below.

    \subsection{Main ideas in the proof of Theorem \ref{Thm:Morawetz1}}


 

We divide the proof of Theorem~\ref{Thm:Morawetz1} according to the axial frequency. The $\Z$-conditional Morawetz estimate of Proposition~\ref{Thm:Moraw2} settles the axisymmetric case and provides the starting point for the treatment of bounded nonzero axial frequencies in Proposition~\ref{Thm:Moraw2-boundedL}. For large axial frequencies we rely on the higher-order Morawetz estimate of Proposition~\ref{Thm:Moraw4}, whose proof makes essential use of the nontrapping estimate of Proposition~\ref{Thm:Moraw3}. For simplicity, we omit the contribution of the inhomogeneous term $N$, except in Proposition~\ref{Thm:Moraw2-boundedL}.

\subsubsection{$\Z$--conditional Morawetz estimate}

 \begin{proposition}[$\Z$-conditional Morawetz]
            \lab{Thm:Moraw2}
            The following estimate holds true for solutions of \eqref{eq:scalarwave} in the full subextremal case
            \beq
            \bsplit
            \lab{eq:Thm-Moraw2}
            \Mor[\psi](\tau_1,\tau_2) +\EF[\psi](\tau_1,\tau_2)&\les  \EFdeg[\psi](\tau_1,\tau_2) +   E[\psi](\tau_1)          +\int_{\DD(\tau_1,\tau_2)} \frac{a^2}{mr^4}|\Z\psi|^2
             \end{split}
            \eeq
            where
            \begin{align*}
            \Mor[\psi](\tau_1, \tau_2) &:=  \Bdegg[\psi ](\tau_1, \tau_2)+        \int_{\DD(\tau_1, \tau_2) }
    \frac{\TT^2}{r^6} \left(\frac{m}{r^2} |(e_3, e_4) \psi|^2 + \frac{1}{r}|\nab\psi|^2\right),\\
             \Bdegg[\psi](\tau_1, \tau_2)&:=\int_{\DD(\tau_1, \tau_2) } m r^{-2}  | \Rhat  \psi|^2  +mr^{-4} |\psi|^2.
    \end{align*}
    Here $\TT= r^3- 3mr^2  +a^2 r +m a^2$ and $\nab$ refers to the horizontal derivative in the span of $e_1, e_2$. 
            \end{proposition}
        This, together  with the higher order analogues (obtained by commutations and Lemmas \ref{Lemma:calculuslemma}
 and \ref{lem:higherordercalculuslemma}),  proves the  unconditional Morawetz  \eqref{eq:Thm-MainMorawetz-BEF}  in the  particular case when $\psi$ is axially symmetric,  recovering  the 
             result of Stogin \cite{St}.  

For axisymmetric solutions, the last term in \eqref{eq:Thm-Moraw2} vanishes. Moreover, since $\Z\psi=0$, the $\T$-energy is nonnegative even in the ergoregion, and $\T_+\psi=\T\psi$ along the horizon. The standard $\T$-energy identity thus controls the degenerate boundary terms by the initial energy (see Lemma \ref{lemma:Energy1}). Together with the higher order estimates obtained by commutation and Lemmas \ref{Lemma:calculuslemma} and \ref{lem:higherordercalculuslemma}, this yields the unconditional Morawetz estimate \eqref{eq:Thm-MainMorawetz-BEF}, recovering the result of Stogin~\cite{St}.

 \subsubsection{Morawetz estimates for solutions $\psi$  with  nonzero bounded axial frequencies}
             
              \begin{proposition}
              \lab{Thm:Moraw2-boundedL}
              Let  $\psi $ be  a solution of  $\square_{a,m} \psi=N$ supported on $Z$-modes  $1\leq |\ell|\leq \La$. Then, for  any $\La\ge 1 $ there exist  $s_0(\La)$ (independent of $|a|,m$) such that     \beq
  \Mor^{s_0}[\psi](\tau_1, \tau_2) \les_{\La} \EFdeg^{s_0}[\psi](\tau_1, \tau_2) +E^{s_0}[\psi](\tau_1)+\NN^{s_0}[\psi,N](\tau_1,\tau_2).
  \eeq
\end{proposition}

For bounded nonzero axial frequencies, the last term in \eqref{eq:Thm-Moraw2} is of lower order. By iterating the Pohozaev estimate of Lemma~\ref{le:Pohozaev}, we reduce the problem to controlling $\T^k\psi$ in a bounded region. The freedom to choose $k$ sufficiently large is crucial. It allows us to trade additional time derivatives for the improved radial decay needed to overcome the growth of the Carleman weight at infinity. See Section \ref{sect:CommentsCarleman} for a more detailed discussion.

 \subsubsection{Morawetz estimate for solution with high axial frequencies: $\SS$-Morawetz estimates}
        The following provides Morawetz estimates for solutions with higher $Z$-frequencies. The crucial feature of this step is that
        it relies on  the commutation properties of the second order operators
        $\SS_1=\T^2, \, \SS_2=\T \Z,\,  \SS_3=\Z^2,\,  \SS_4=\OO$. More precisely  if  $\psi$ verifies  $\square_{a,m}\psi =0$  so  do   $\psi_\aund=\SS_\aund\psi$, $\aund=1,2,3,4$. The method was first introduced  in \cite{AB}  for  the scalar wave equation in a slowly rotating Kerr and extended in \cite{GKS} to  tensorial wave equations in perturbations of  Kerr.
 \begin{proposition}[$\SS$-Morawetz]
            \lab{Thm:Moraw4}
           Let  $\psi $ be  a solution of  $\square_{a,m} \psi=0$. There  exists  $\La$ a sufficiently large  universal constant (independent of $|a|,m$) such that if $\psi$ is supported on $Z$-modes $|\ell|\geq \La$, then under the assumption $|a|/m<1$,
                     \beq
            \lab{eq:Thm-Moraw4}
            \sum_{\aund=1}^4 B[\psi_\aund](\tau_1, \tau_2)+\int_{\DD(\tau_1,\tau_2)}r^{-2}\Phat \ \les\sum_{\aund=1}^4\Big(\EFdeg[\psia](\tau_1,\tau_2)+E[\psia](\tau_1)\Big).
            \eeq
            where $\Phat$ is defined as in \eqref{eq:expression2-PS} and \eqref{eq:DefPsi-P}.
                    \end{proposition}  
To obtain the control of top order derivatives outside the trapping set $[\rhat_1,\rhat_2]$(see the definition of the norm $B$ in \ref{eq:BPnormintro}), we rely on the following  non-trapping conditional Morawetz estimate. The  result, which holds true outside the trapping set $[\rhat_1,\rhat_2]$, is conditional
  on controlling $\Rhat\psi$ and $\psi$.
       \begin{proposition}[Non-trapping, conditional, Morawetz]
            \lab{Thm:Moraw3}
            Under the assumption $|a|/m<1$, we have the following conditional result
            \beq\lab{eq:Thm-Moraw3}
            \bsplit
               & \int_{\DD_{\ntrap}(\tau_1, \tau_2)}  \left(\frac{m}{r^2} |\That \psi|^2 + r^{-1}|\nab\psi|^2\right)
               +
                \Bdegg[\psi](\tau_1, \tau_2)\\
                &\quad\les \int_{\DD(\tau_1, \tau_2) } \Big(m^2 r^{-3}  | \Rhat  \psi|^2  +m^2r^{-5} |\psi|^2
\Big)+\EFdeg[\psi](\tau_1,\tau_2)+     \Edeg[\psi](\tau_1).
                \end{split}
            \eeq
        \end{proposition}


\subsubsection{Proof of   Theorem \ref{Thm:Morawetz1}}

 Combining Proposition \ref{Thm:Moraw2} (applied to $(T,\Z)^{\leq1}\psi$) with Proposition \ref{Thm:Moraw4}, together with the norm equivalence lemma \ref{Lemma:calculuslemma}, proves Theorem \ref{Thm:Morawetz1} with $s=2$ for solutions with high axial frequencies, except for the control of the term $P^2[\psi](\tau_1,\tau_2)$. The estimate of $P^2[\psi]$ then follows from \eqref{eq:integral-P-controlled-by-density} in Remark \ref{remark-Psi-andP}. The higher order  analogues follows from commutations with $T,Z$ and Lemma \ref{lem:higherordercalculuslemma}. 
 
 Combining this with higher order version of Proposition \ref{Thm:Moraw2} (for solutions with zero axial frequency) and Proposition \ref{Thm:Moraw2-boundedL} (for solutions with bounded nonzero axial frequencies), we finish the proof of Theorem \ref{Thm:Morawetz1}.
  


    \subsection{Main ideas in the proof of Propositions \ref{Thm:Moraw2}--\ref{Thm:Moraw3}}
    The standard way to prove a Morawetz estimate for solutions of $\square_{a, m}\psi=N$ is to apply the divergence theorem
    in $\DD(\tau_1, \tau_2)$ to an appropriate current $\PP$ obtained, as in \eqref{eq:Gen-current}, based on the energy momentum tensor $\QQ$ of $\square_{a,m}$, a vectorfield $X$
    and scalar $w$. Thus, denoting as in \eqref{definition-EE-gen1} (with $M=0$),
$\EE[\psi][X, w]:= \D^\mu \PP_\mu[X, w] - \left(X(\psi)+\frac 1 2 w \psi\right)\c \square_{a, m} \psi$
one derives an identity of the form, see \eqref{identity:prop.Morawetz1}, 
\beq
\lab{eq:identityPP-intro}
|q|^2\EE[X, w]  =\AA |\pr_r\psi|^2 +P+\VV |\psi|^2, \qquad P= \UU^{\a\b}\D_\a \psi \D_\b \psi.
    \eeq
    The goal then is to choose an appropriate vectorfield $X$, proportional to $\pr_r$ and scalar $ w$ so that, modulo other divergence terms, $\AA, \VV$ are strictly positive and $P $ non-negative.
    The expectation is that $P$ degenerates on the trapping set. Another important consideration is that the boundary terms, generated by the divergence theorem, be, at least in principle, commensurate with
    the energy flux generated by the causal vector-field $\That$. This imposes serious restrictions on the asymptotic behavior of $X$ and $w$ as $r\to \infty$.
    For convenience, we refer to these two properties as necessary to achieve \textit{partial coerciveness}.

    We typically choose $X= -zfh \pr_r$ and $w=-z\pr_r(fh)$ in which case, see section \ref{sect:Morident},
    \beq
\lab{eq:coeeficientsUUAAVV-intro}
\bsplit
\AA&=-z^{1/2}\Delta^{3/2} \partial_r(h \frac{ z^{1/2}  f }{\Delta^{1/2}} ),   \\
\UU^{\a\b}&=   \frac{ 1}{2}  h f \pr_r( \frac z \De\GG^{\a\b}),\\
\VV&=   \frac 1 4\pr_r\Big(\De \pr_r \big(
z \pr_r ( h f )  \big)  \Big)
\end{split}
\eeq
where see Lemma \ref{lemma:inversemetricexpressioninKerr},
\beq
\lab{eq:GG-intro}
\GG^{\a\b}=\GG^{\aund}S_{\aund}^{\a\b}= -(r^2+a^2) ^2\That^\a \That^\b  +\De O^{\a\b}
\eeq
with $
\GG^1=-(r^2+a^2)^2, \quad \GG^2 = -2a(r^2+a^2), \quad \GG^3 =-a^2, \quad \GG^4=\De.
$

It can be shown, even in the far simpler case when $a=0$, or in the case of axially symmetric solutions, that partial coerciveness cannot be achieved, unless one either gives up on the smoothness of $X$
    and $w$, i.e. allow them to blow up at $r=r_+$, or one relies on a modified $\PP=\PP[X, w, M]$, depending on an additional $1$-form $M$, as in \eqref{eq:Gen-current},
     which is used to rebalance the integrals of $I=\AA |\pr_r\psi|^2$ and $ J= \VV |\psi|^2$.
     Indeed choosing $M = v(r,\th) \pr_r$, for some function $v=v(r,\th)$
     the new divergence identity takes the form, see \eqref{expression-Div-M-I},
     \beq\lab{expression-Div-M-I-intro}
          \bsplit
     &|q|^2\EE[X, w, M] \\
     &\quad =\AA |\pr_r\psi|^2 +P+\VV |\psi|^2+\frac 1 4 |q|^2\Big( 2 v(r,\th)\psi\c \nab_r \psi + (\pr_r v+ \frac{2r}{|q|^2} v) |\psi|^2 \Big).
     \end{split}
     \eeq
     One can then look for a function $v$ which achieves the balancing. We refer to this choice of $v$ as
      a \textit{Hardy type} procedure.

     In the general case, even for small $|a|/m$, it is also known (see \cite{A}) that no choice of $f, z, h$ or $v$ can achieve the positivity of $P$. It is for this reason that Proposition \ref{Thm:Moraw2} can only be conditional.

    \subsubsection{Comments on the proof of Proposition \ref{Thm:Moraw2}: the case of  axial symmetry}
    \lab{sec:intro-axisym}
      In the special case when $\psi$ is axially symmetric, or $a=0$, when the trapped set reduces to the surface $\TT=0$, with
      $\TT= r^3 - 3 mr^2 +ra^2 + m a^2$, one can choose\footnote{ Following Stogin, we call $z$ a ``trapped geodesic potential" in view of the fact that $\pr_rz$ vanishes along \textit{some} trapped null geodesic.} $z=\frac{\De}{(r^2+a^2)^2}$ and $ f=\pr_r z=-\frac{2\TT}{ (r^2+a^2)^3}$
    such that $P\ge 0$, vanishing only on the trapped set. Indeed, for that choice of $z$ and $f$
    \beq
 \lab{eq:P-firstMorawetz}
P = \frac 1 2 h f  \left(  -\frac{2\TT}{ (r^2+a^2)^3} O^{\a\b} \D_\a \psi\c\D_\b\psi+ \frac{4ar}{(r^2+a^2)^2} \That\psi \c\Z \psi\right).
 \eeq
and, since $\Z\psi=0$ and $O^{\a\b}\D_\a\psi \D_\b\psi$ is positive definite (see Proposition \ref{prop:decompose-square}\,), one can choose $h$  positive  to derive the  nonnegativity  of $P$.

     That choice, together with an appropriate choice of $h$, also works to ensure the positivity of $\AA$. The difficulty then is to also ensure, for some choice of $v$, the positivity of the quadratic form
    \[
    \AA |\pr_r\psi|^2 + \VV |\psi|^2+\frac 1 4 |q|^2\Big( 2 v(r,\th)\psi\c \nab_r \psi + (\pr_r v+ \frac{2r}{|q|^2} v) |\psi|^2 \Big).
    \]
    This is already nontrivial for $|a|/ m\ll 1$, see chapter 7 in \cite{GKS}, but much harder in the full subextremal case. The main cause of the difficulty is the complicated form of the expression $ \VV= \frac 1 4\pr_r\Big(\De \pr_r \big(
z \pr_r ( h f ) \big) \Big)$ which involves up to 4 derivatives of $z$.

     In his thesis Stogin introduced a different approach based on the idea of ensuring first the non-negativity of $\VV$, by choosing
     $u=h f$ appropriately so that $z\pr_r{u}$ is constant near the event horizon. The choice ensures the positivity of $\AA$ and nonnegativity of $\VV$, at the price that $u$ blows up logarithmically near $r=r_+$. To also control the crucial term $P$, we need to choose $u$ such that it has the same sign as $-\TT$ and this can easily be arranged by choosing an appropriate integration constant.
      Remarkably Stogin's method works for the entire subextremal case and does not require the Hardy procedure\footnote{However a simpler local Hardy estimate is needed to fix the logarithmic divergence of the vectorfield $X$ at the horizon, see Lemma \ref{lem:localHardy}. We note that \cite{MMTT} also works with such vectorfields.}. 
      
      To derive the estimate \eqref{eq:Thm-Moraw2} one needs to modify the choice of $w$ in the definition of the current $\PP$ to allow the presence of $|\That \psi|^2 $ in the above formula for $P$, that is by making an appropriate \textit{Lagrangian modification}\footnote{ Modifications of $\PP$ by a multiple of the Lagrangian does not affect the trapped set. Indeed, in the high frequency approximation null Lagrangians correspond to \textit{null} geodesics. } of the original $\PP$.
One can then apply Cauchy--Schwarz for the integral of the term in $\That \psi\c \Zhat \psi$
and absorb the term in $\That \psi$ to the left.

     \subsubsection{Comments on the proof of Proposition \ref{Thm:Moraw3}}

In our proof of Proposition \ref{Thm:Moraw3} we make a different choice
of the function $z$. Choosing $z=\frac{\De}{r^4}$ and $f=\pr_r z=-2\frac{\TT_{-a}}{ r^6}$, $P$ takes the form
\[
P=\frac12hf\Big( -\frac{2\TT_{-a}}{ r^6}   O^{\a\b}\D_\a\psi\D_\b \psi + \frac{4a}{r^3} \frac{r^2+a^2}{r^2}\That \psi\c \Zhat \psi\Big).
\]
Here $\Zhat=Z+aT$. The proof of the estimate \eqref{eq:Thm-Moraw3}, given in section \ref{section:Largemodified}, requires an appropriate Lagrangian modification of the current $\PP$ to introduce $|\That\psi|^2$ in the formula for $P$. We then complete the square, using the positivity of $\Th$ outside the trapping interval.
\begin{remark}
For $z=\De/r^4$, the trapping polynomial appears directly in the determinant. Indeed, on the equatorial plane $\Zhat=|q|e_2$, and the determinant of the modified quadratic form in $\That\psi$ and $|q|e_2\psi$ is a positive multiple of $\Th(r)=\TT_{-a}^2-4a^2r^2\De$ outside the trapping interval. See Remark \ref{rem:choice-a} for further details.
\end{remark}
     
\subsubsection{Comments on the proof of Proposition \ref{Thm:Moraw2-boundedL}: the case of nonzero bounded axial frequencies}
\lab{sect:CommentsCarleman}
We outline the proof of Proposition~\ref{Thm:Moraw2-boundedL}, omitting the initial energy and source terms in the two schematic estimates below.
\begin{enumerate}
\item Commuting with $T,Z,\OO$, we obtain the higher-order $Z$-conditional Morawetz estimate
\[
\Mor^s[\psi]\les_{\La} \EFdeg^s[\psi]+\int_{\DD_{\leq r_0}(\tau_0,\tau)}|\psi|^2.
\]
\item Iterating the Pokhozhaev estimate of Lemma \ref{le:Pohozaev} gives, for $1\leq k\leq s$,
\[
\Mor^s[\psi]\les_{\La} \EFdeg^s[\psi]+\int_{\DD_{\leq r_1}(\tau_0,\tau)}|T^k\psi|^2.
\]
\item We first apply this reduction to $T_+\psi$, where $T_+=T+\omega_+Z$ is the null generator of the horizon. The horizon terms in the Carleman estimate \eqref{eq:regularCarleman} are then controlled by the degenerate flux. Since the Carleman weight grows like $r^\la$ at infinity, we apply the estimate to $\chi_R T^k T_+\psi$, where $\chi_R$ cuts off in $R\leq r\leq 2R$.
\item To control the cutoff errors, we exploit the scaling properties of the Kerr wave operator. A simple multiplier argument in the rescaled region of $r\geq R$ allows us to trade additional time derivatives for improved radial decay, modulo acceptable boundary energies. Choosing $k$ sufficiently large relative to $\la=\la(\La)$, we can absorb these errors for large $R$. This accounts for the high number of derivatives required in our main theorem.
\end{enumerate}
To obtain the estimate for $\psi$ itself, we use Step~2 once more to reduce the problem to controlling $T^3\psi$ in a bounded region. Since $T=T_+-\omega_+Z$, and all terms involving $T_+\psi$ have already been controlled, it remains to estimate $(\omega_+Z)^3\psi$. This is achieved by a separate multiplier argument.

    \begin{remark}    
  Compared to the Carleman estimate  proved in \cite{MST} for solutions   with nonzero bounded $T$-frequencies, the additional  difficulty in our Carleman estimate for  solutions   with nonzero bounded $Z$-frequencies, is due to the fact that the coefficient of $|Z\psi|^2$ has weaker $r$-weight than that of $|T\psi|^2$ in the Carleman estimate in the far region.
         \end{remark}

    \subsubsection{The case of high axial frequencies}

For large axial frequencies the $Z$-error in \eqref{eq:Thm-Moraw2} can no longer be treated as a lower order term. We return instead to the approach initiated by Andersson and Blue \cite{AB}, exploiting the second order symmetries of the Kerr wave operator.

The geometric motivation is particularly simple. Recall from Section~\ref{section:geodesics-Kerr} that trapped null geodesics are characterized by the conditions
\[
G=\pr_r G=0,
\]
where $G$ is the radial potential of the null geodesic equations. Consequently,
\[
\pr_r\left(\frac{z}{\De}G\right)=0
\]
along every trapped null geodesic, for any smooth radial function $z$. Replacing the quadratic expressions in the constants of motion appearing in this last expression by the corresponding second order symmetry operators $T^2,TZ,Z^2,\OO$, we obtain precisely the quantity
\[
\Psi=\RRtp^\aund[z]\SS_\aund\psi,
\qquad
\RRtp^\aund[z]=\pr_r\left(\frac{z}{\De}\GG^\aund\right).
\]
The relation between $\Psi$ and the trapping frequency operator $\Tfrak$ introduced in \eqref{eq:trapping-frequency-operator} is particularly transparent. Eliminating $\OO\psi$ by means of the wave equation, we obtain the following identity, valid for any choice of $z$.
\[
\boxed{\displaystyle
\Psi=-\frac{2z(r^2+a^2)}{\De^2}\That\Tfrak[\psi]
+z'\Big(|q|^2\square_\g\psi-\pr_r(\De\pr_r\psi)\Big).
}
\]
Thus, modulo the source and radial derivatives already controlled by the Morawetz estimates, $\Psi$ is proportional to $\That\Tfrak[\psi]$. See Remark~\ref{remark-Psi-andP} for the precise relation between the corresponding integral estimates.

The crucial observation is that one can choose a generalized multiplier for $\psia=\SS_\aund\psi$ such that, modulo an acceptable divergence, the principal trapping term becomes
\[
\Phat=\frac{h}{2}\left(|mT\Psi|^2+|Z\Psi|^2+|q|^2|\nab\Psi|^2\right).
\]
See Proposition~\ref{Prop:positivityP} and Remark~\ref{remark-Psi-andP} for its relation to the trapping norm introduced above.

The freedom in choosing $z$ and $h$ is essential. The particularly simple choice
\[
z=\frac{\De}{(r^2-m^2)^2},\qquad h=\frac{(r^2-m^2)^3}{r}
\]
ensures the nonnegativity of the radial term, modulo an acceptable divergence, throughout the full subextremal range.

It remains to control the lower order terms, which have no definite sign. Away from the horizon, the largeness of the axial frequencies now works to our advantage, allowing us to absorb these terms by means of the Poincar\'e inequality (on $Z$-derivatives). Near the horizon, particularly in the almost extremal case, this argument ceases to be uniform and requires a delicate Hardy-type procedure.

Combining these estimates with the nontrapping and partial redshift estimates completes the proof of Proposition~\ref{Thm:Moraw4}.


     \subsection{Acknowledgements}

     Both authors are currently funded by the NSF grant DMS-2453843. S. Klainerman
     was previously funded by the NSF grant DMS-220103. L. He was supported by the Shiing-Shen Chern Foundation for Mathematical Research Fund during her stay at IAS in the 2024-25 academic year. Both authors are grateful for the hospitality of IHES in France
     and Tsinghua University in Beijing. The first author thanks H. Lindblad and M. Tohaneanu for useful discussion on the work \cite{MST}. Finally, we thank S.~Ma for signaling
     to us the much shorter, unrestricted proof of Theorem
     \ref{Thm:Morawetz4}, which we present in section
     \ref{section:EnergyEstim}.
    The previous version of the paper \cite{He-K1}   was  conceived and   written  before  the  AI revolution.  In preparing this version, we used AI for routine editing and corrections. We also used AI interactively in Step~4 of the proof of Proposition~\ref{Thm:low.ax.frequency}, where we worked out how to control the error terms generated by the cutoff.
     

    \section{Preliminaries}\lab{section:preliminaries}


\subsection{Basic facts about the Kerr metric}
\lab{section:Kerr-metric}
The Kerr metric $\g=\g_{a,m}$ in Boyer-Lindquist coordinates
is given by
\beq
\lab{eq:coordsBL}
\g =    -\frac{\left(\Delta-a^2\sin^2\theta\right)}{|q|^2}dt^2-
\frac{ 4 amr }{|q|^2}   \sin^2\theta     dt  d\phi+\frac{|q|^2}{\Delta}dr^2+ |q|^2 d\theta^2+
\frac{ \Si^2}{|q|^2}\sin^2\theta
d\phi^2
\eeq
where $q=r+ i a \cos\th,$
and
\[
\begin{cases}
    \Delta &= r^2-2mr+a^2,\\
    |q|^2 &= r^2+a^2(\cos\theta)^2,\\
    \Sigma^2 &= (r^2+a^2)|q|^2+2mra^2(\sin\theta)^2=(r^2+a^2)^2-a^2(\sin\theta)^2\Delta.
\end{cases}
\]
Note that $\g_{tt} \g_{\phi \phi}- \g_{t\phi}^2 =-\De \sin^2 \th$ and that
the non-vanishing components of the inverse metric are given by
\beq
\lab{eq:inversemetric-Kerr}
\bsplit
\g^{00}&=-\frac{\Si^2}{|q|^2 \De}, \qquad
\g^{0\phi}=-\frac{2 a mr }{|q|^2\De},\qquad
\g^{\phi\phi} =\frac{\De- a^2 \sin^2\th}{|q|^2 \De \sin^2 \th}, \\
\g^{rr}&=\frac{\De}{|q|^2}, \qquad \g^{\th\th}=\frac{1}{|q|^2}.
\end{split}
\eeq
The volume element $d\mu$ of $\g$ is given by
\[
d\mu=|q|^2 \sin\th dt dr d\th d\phi, \qquad \sqrt{|g|} =|q|^2 \sin\th.
\]
The roots of the quadratic polynomial $\De $ are $r_{-}< r_+$ with $r=r_+=m+\sqrt{m^2-a^2}$
denoting the event horizon $\HH$.

The Killing vectorfield $T=\pr_t$ is causal in the region for which $ \frac{\left(\Delta-a^2\sin^2\theta\right)}{|q|^2}\ge 0$
and spacelike in its complement called ergoregion. Following Chapter 3 in \cite{GKS}, we also introduce
the vectorfields
\beq
\lab{define:That-Rhat}
\That=\T+\frac{a}{r^2+a^2} \Z, \qquad \Rhat=\frac{\De}{r^2+a^2}\pr_r.
\eeq
Note that $\Rhat$ is regular at the horizon, as opposed to $\partial_r$. Unlike $\T$, which is spacelike in the ergoregion,
the vectorfield $\That$ is null along the horizon and time-like in the domain of outer communication. Along the horizon we have, with $\om_{+}=\frac{a}{r_+^2+a^2}$,
\beq
\lab{def:T_{om_+}}
\That|_{\HH} = T_+:=T +\om_{+} Z
\eeq

Besides the Killing vectorfields $T=\pr_t$ and $Z=\pr_\phi$ the Kerr metric
also admits a higher order symmetry connected to the Carter tensor. This can be best seen from the form of the inverse metric.

\begin{lemma}
\lab{lemma:inversemetricexpressioninKerr}
The inverse Kerr metric can be written in the form
\beq\lab{inverse-metric}
|q|^2 \g^{\a\b}=\De \pr_r^\a \pr_r^\b +\frac{1}{\De}\GG^{\a\b}
\eeq
with
\beq
\lab{eq:expressionRR-O}
\bsplit
\GG^{\a\b}&= -(r^2+a^2) ^2\pr_t^\a\pr_t^\b- 2a(r^2+a^2) \pr_t^{(\a} \pr_\phi^{\b)}- a^2 \pr_\phi^\a \pr_\phi^\b  +\De O^{\a\b},\\
&= -(r^2+a^2) ^2\That^\a \That^\b  +\De O^{\a\b}
\end{split}
\eeq
where
\beq
\lab{equation:def-O}
O^{\a\b}= \pr_\th^\a \pr_\th^\b +\frac{1}{\sin^2\th} \pr_\phi^\a \pr_\phi^\b +  2 a \pr_t^{(\a} \pr_\phi^{\b)}+ a^2\sin^2 \th \pr_t^\a \pr_t^\b.
\eeq
Thus, also
\beq
\lab{inverse-metric-vfs}
|q|^2 \g^{\a\b}=\frac{(r^2+a^2)^2}{\De} \big( -\That^\a\That^\b +      \Rhat^\a \Rhat^\b\big) + O^{\a\b}.
\eeq
\end{lemma}

\begin{proof}
Follows immediately from \eqref{eq:inversemetric-Kerr} and the definitions of $\That, \Rhat$ and $O$.
\end{proof}

\begin{proposition}
\lab{prop:decompose-square}
The following statements hold true.
\begin{enumerate}
\item
In BL coordinates the scalar wave operator in $\KK(a, m)$ takes the form
\beq
\lab{eq:decompose-square}
|q|^2 \square =\RR+\OO
\eeq
where $\OO, \RR$ are the second order operators
\beq
\lab{eq:RR-OO}
\bsplit
\RR&=
\pr_r\big(\De \pr_r \big) - \frac{1}{\De}\Big((r^2+a^2)^2 \pr_t^2 +2  a(r^2+a^2)  \pr_t\pr_\phi+a^2 \pr_\phi^2\Big),\\
\OO&=  a^2 \sin^2 \th \pr_t^2+ 2 a \pr_t\pr _\phi +\frac{1}{\sin^2\th} \pr_\phi^2 + \frac{1}{\sin\th}  \pr_\th \big(\sin\th \pr_\th \big)\\
&=\frac{1}{\sin \th}\pr_\a(\sin \th O^{\a\b}\pr_\b).
\end{split}
\eeq
\item $\OO$ commutes with $\RR$ and therefore also with $|q|^2 \square$.
\item Denoting by $\D$ the covariant derivative operator in $\KK(a,m)$,
\beq
\lab{eq:OO-tensorial}
\OO\psi= |q|^2 \D_\a\big( |q|^{-2} O^{\a\b} \D_\b \psi\big).
\eeq
\end{enumerate}
\end{proposition}
\begin{proof}
The proof is a straightforward verification. We give details in appendix \ref{appendix:decompose-square}.
\end{proof}

The importance of the decomposition \eqref{inverse-metric} is due to the fact that $\GG^{\a\b}$ can be written in terms of the tensors $\partial_t^\a \partial_t^\b$, $\partial_t^{(\a} \partial_\phi^{\b)}$, $\partial_\phi^\a \partial_\phi^\b$ and $O^{\a\b}$.

\begin{definition}\lab{definition:tensors-S}
We define the following symmetric spacetime 2-tensors
\beq
\lab{def:S_aund}
\bsplit
S_1^{\a\b}:= \T^\a \T^\b,\quad
S_2^{\a\b}:=  \T^{(\a} \Z^{\b)}, \quad
S_3^{\a\b}:= \Z^\a \Z^\b,\quad
S_4^{\a\b}:=O^{\a\b}.
\end{split}
\eeq
We denote the set of the above tensors as $S_\aund$, for $\aund=1,2,3,4$. We also define the associated second order operators,
\beq
\lab{def:SS_aund}
\SS_\aund\psi:=|q|^2 \D_\mu \big(|q|^{-2}  S^{\mu\nu}_\aund \D_\nu\psi\big)
\eeq
Clearly $\big[|q|^2\square_{a,m}, \SS_\aund\big]=0$ and $ [\SS_\aund, \SS_\bund]=0$.
Moreover, for $\aund=1,2,3$, we have $\SS_\aund\psi= S^{\mu\nu}_\aund\pr_\mu \pr_\nu \psi. $
\end{definition}

With the above definition, from \eqref{eq:expressionRR-O} we write
\[
\GG^{\a\b}= -(r^2+a^2) ^2S_1^{\a\b}- 2a(r^2+a^2)S_2^{\a\b}- a^2S_3^{\a\b}  +\De S_4^{\a\b}.
\]
More compactly, using the repetition in $\aund$ to signify summation over $\aund=1,2,3,4$,
\[
\GG^{\a\b} =\GG^\aund  \Sa^{\a\b},
\]
with $\GG^\aund$, $\aund=1,2,3,4$, given by
\beq\lab{components-RR-aund}
\GG^1=-(r^2+a^2)^2, \quad \GG^2 = -2a(r^2+a^2), \quad \GG^3 =-a^2, \quad \GG^4=\De.
\eeq
Thus, in view of \eqref{eq:expressionRR-O}
\beq
\lab{eq:RR-Sa}
\GG^{\a\b}=\GG^\aund  \Sa^{\a\b}= -(r^2+a^2) ^2\That^\a \That^\b  +\De O^{\a\b}.
\eeq
\begin{remark}
Note that $\SS_1, \SS_2, \SS_3$ commute with $|q|^2$.
\end{remark}

\subsection{Ingoing PN frame}
\lab{section:ingoingPNframe}


The ingoing PN frame (with $\D_3 e_3=0$), regular towards the future for all $r>0$, is given by (see section 3.3 in \cite{GKS})
\beq
\lab{eq:null-pair-in}
e_4=\frac{r^2+a^2}{|q|^2} \pr_t +\frac{\De}{|q|^2} \pr_r +\frac{a}{|q|^2} \pr_\phi, \qquad
e_3   =\frac{r^2+a^2}{\De} \pr_t -\pr_r +\frac{a}{\De} \pr_\phi.
\eeq
We complete the PN frame with the following specific choice
of horizontal frames $e_1, e_2$,
\beq
\lab{eq:canonicalHorizBasisKerr}
e_1=\frac{1}{|q|}\pr_\th,\qquad e_2=\frac{a\sin\th}{|q|}\pr_t+\frac{1}{|q|\sin\th}\pr_\phi.
\eeq
We denote by $\nab$ the induced horizontal derivative operator.

Note that the operators $\That,\Rhat$ introduced in \eqref{define:That-Rhat} verify
\beq
\lab{eq:formulasThat-Rhat}
\That =\frac 1 2 \left( \frac{|q|^2}{r^2+a^2} e_4+\frac{\De}{r^2+a^2}  e_3\right), \quad
\Rhat = \frac 1 2 \left( \frac{|q|^2}{r^2+a^2} e_4-\frac{\De}{r^2+a^2}  e_3\right).
\eeq

The Killing vectorfields $\T, \Z$ take the form (see section 4.3 in \cite{GKS})
\beq
\lab{eq:TZ-frame}
\bsplit
\T &:= \frac{1}{2}\left(e_4+\frac{\Delta}{|q|^2}e_3 -2a\Re(\Jk)^be_b\right)\\
\Z &:= \frac 1 2 \left(2(r^2+a^2)\Re(\Jk)^be_b -a(\sin\th)^2 e_4 -\frac{a(\sin\th)^2\De}{ |q|^2} e_3\right)\\
&= (r^2+a^2)\Re(\Jk)^be_b-\frac 1 2  a(\sin\th)^2 \big( e_4+\frac{\De}{|q|^2} e_3\big).
\end{split}
\eeq
where $\Jk$ is the complex $1$ form (see section 3.4.2 in \cite{GKS}) whose horizontal components in $e_1, e_2$ are given by
$\Jk_1=\frac{i\sin\th}{|q|}, \,  \Jk_2=\frac{\sin\th}{|q|}$. Also
\[
Z= -a\sin^2\th T+|q|\sin\th e_2.
\]
and
\beq
\lab{eq:O-frame}
O^{\a\b}= |q|^2 \big( e_1^\a e_1^\b+ e_2^\a e_2^\b\big).
\eeq
As a corollary we derive
\begin{lemma}
The following identity holds true
\beq
\lab{eq:identityZhat}
\Zhat:=Z+aT=a\cos^2\th \T+ |q|\sin\th  e_2.
\eeq
In particular $\Zhat=Z+aT=|q|e_2=re_2$ when $\sin\th=1$
\end{lemma}
\begin{proof}
Straightforward verification.
\end{proof}
\subsection{Regular  time function  $\tau$ and adapted coordinates}

\begin{definition}
Given a function $f$ we define its spacetime gradient $\gradf= \g^{\mu\nu} \pr_\mu f \pr_\nu$.
In particular,
\beq
\lab{eq:gtadt-gradr}
\bsplit
\gradt&=\g^{tt}  T+\g^{t\phi} Z=-\frac{\Si^2}{|q|^2 \De} \big( T+\frac{2amr}{\Si^2} Z\big) \\
\gradr&= g^{34} e_3(r)  e_4+ g^{43} e_4(r)  e_3=\frac 1 2 \big( e_4 -\frac{\De}{|q|^2} e_3\big)
\end{split}
\eeq
\end{definition}

\begin{lemma}
\lab{lemma:TtRtandZ}
The following statements hold true.
\begin{enumerate}
\item
The vectorfields $\big\{\Tt:=-\frac{|q|^2\De}{\Si^2}\gradt, \Rt =-\gradr, e_1, Z\big\}$ form an orthogonal frame in $\DD$ with
\[
\g(\Tt,\Tt)=-\frac{\Delta|q|^2}{\Sigma^2}, \quad   \g(\Rt, \Rt)= \frac{\De}{|q|^2}, \quad \g(\Z, \Z)=\frac{\Si^2 \sin^2\th}{|q|^2}.
\]
\item
Relative to this frame the Lagrangian $\LL[\psi]=\g^{\a\b}\pr_\a\psi\pr_\b\psi$ of a scalar function $\psi$ takes the form
\beq
\lab{eq:Lagr-psi}
\bsplit
\g^{\a\b}\pr_\a\psi\pr_\b\psi&=\frac{1}{\g(\widetilde{T}, \widetilde{T})}|\widetilde{T}\psi|^2+\frac{1}{\g(\widetilde{R}, \widetilde{R})}|\widetilde{R}\psi|^2+|e_1\psi|^2+\frac{1}{\g(Z, Z)}|Z\psi|^2\\
&=-\frac{\Sigma^2}{\Delta|q|^2}|\widetilde{\T}\psi|^2+\frac{|q|^2}{\Delta}|\widetilde{R}\psi|^2+|e_1\psi|^2+\frac{|q|^2}{\Sigma^2\sin^2\th}|Z\psi|^2.
\end{split}
\eeq
\end{enumerate}
\end{lemma}
\begin{proof}
Note that  $\g\big(\, ^{(f_1)} \mbox{grad}, \, ^{(f_1)} \mbox{grad}\big)=\g^{\mu\nu}\pr_\mu f_1\pr_\nu f_1$
and
$ \g(\gradt, \Z)= Z( t) =0.
$
The identity \eqref{eq:Lagr-psi} is an immediate consequence of the orthogonality statement.
\end{proof}
\subsubsection{Time function $\tau$}
\lab{subs:taufunction}


Given the degenerate behavior of the function $t$ near the horizon we introduce the function $\tau$ as follows
\beq
\lab{def:tau}
\tau=t+ f(r), \qquad f'(r)= \big(\frac{r^2+a^2}{\Delta}-\frac{m^2}{r^2} \big) \chi
\eeq
with $\chi\ge 0$ a smooth cutoff function of $r$ defined as follows:
\beq
\lab{def-cutoff}
\chi=\begin{cases}  1, \qquad r \le \rt_0 \\
0, \qquad  r\ge  2\rt_0
\end{cases}
\eeq
for some fixed $\rt_0 \gg r_+$.

\begin{lemma}
\lab{lemma:N_Si}
The function $\tau$ as defined in \eqref{def:tau} and \eqref{def-cutoff} is timelike, coincides with $t$ for $r\ge 2\rt_0$ and verifies the following properties.
\begin{enumerate}
\item The spacetime gradient of $\tau$ given by $\gradtau$ is given by the formula
\beq
\lab{eq:N_Si}
\gradtau=   - \frac{\Si^2}{|q|^2 \De}\Tt -    f'(r) \Rt.
\eeq
\item We have
\beq
\lab{eq:g(N_Si,N_Si)}
\g(\gradtau,\gradtau)=-\frac{\Si^2}{|q|^2 \De}+\frac{\De}{|q|^2} f'(r) f'(r) \sim -1.
\eeq
\item Also\footnote{Here $O_+(1)$ denotes a $O(1)$ positive quantity.}
\beq
\lab{eq:N_Si-frame}
\gradtau=\begin{cases} -\frac 12\big( \frac{m^2}{r^2}  e_4+ O_+(1)  e_3\big)+  \frac{a\sin\th}{|q|} e_2, \quad  r\le \rt_0\\
- O_+(1)\big(e_3+e_4) +O(ar^{-1})\nab,  \quad  r\ge 2\rt_0
\end{cases}.
\eeq

\end{enumerate}

\end{lemma}
\begin{proof}
See appendix \ref{Appendix:Lemma:N_Si}.
\end{proof}


\subsubsection{Adapted coordinates}
\lab{section:adapted-taucoordinates}

We perform the
change of coordinates $(t, r, \th, \phi) \to (\tau, \tilde{r}, \tilde{\th}, \tilde{\phi})$
where
\[
\tau = t+f(r), \quad  \tilde r = r, \quad \tilde \th=\th, \quad \tilde \phi=\phi+g(r),\quad g'(r)=\frac{a}{\Delta}\chi(r).
\]
The inverse metric $\gt$ in the new coordinates is given by $\gt^{\a\b}=\g^{\mu\nu}\frac{\pr \tilde{x}^\a}{\pr x^\mu} \frac{\pr \tilde{x}^\b}{\pr x^\nu}$.
Therefore
\begin{align*}
\gt^{\tau\tau} &=\g^{tt} +\g^{rr}   (f'(r))^2=-\frac{1}{|q|^2}\Big(\frac{(r^2+a^2)^2}{\Delta}-a^2\sin^2\th-\Delta(f'(r))^2\Big)\sim -1 ,\\
 \gt^{\tau \tilde  r}&=\g^{rr} \pr_r \tau \pr_ r r=\g^{rr} f'(r)=\frac{\De}{|q|^2} f'(r)= \frac{\De}{|q|^2}\big(\frac{r^2+a^2}{\De} -\frac{m^2}{r^2} \big)\chi,\\
\gt^{\tau\tilde\phi}&=\g^{t\phi}+\g^{rr}f'(r)g'(r)=-\frac{1}{|q|^2}\Big(\frac{2amr}{\Delta}-\Delta f'(r)g'(r)\Big)=\begin{cases}
\frac{a}{|q|^2}(1-\frac{m^2}{r^2})    ,\quad &r\leq \rt_0\\
-\frac{2amr}{|q|^2\De},\quad &r\geq 2\rt_0
\end{cases} ,\\
\gt^{\tilde\phi\tilde\phi}&=\g^{\phi\phi}+\g^{rr}(g'(r))^2=\frac{1}{|q|^2}\Big(\frac{\Delta-a^2\sin^2\th}{\Delta\sin^2\th}+\Delta(g'(r))^2\Big)=\begin{cases}
\frac{1}{|q|^2\sin^2\th},\quad &r\leq \rt_0\\
\frac{\Delta-a^2\sin^2\th}{|q|^2\Delta\sin^2\th},\quad &r\geq 2\rt_0
\end{cases} ,\\
\gt^{\tilde r\tilde\phi}&=\g^{rr}\pr_r\tilde\phi\pr_r\tilde r=\g^{rr}g'(r)=\frac{\De}{|q|^2}\frac{a}{\De}\chi=\frac{a}{|q|^2}\chi.
\end{align*}
All other components remain unchanged, that is,
\[
\gt^{\tilde r\tilde r}=\g^{rr}, \quad \gt^{\tilde\th\tilde\th}=\g^{\th\th}.
\]
Note also that $\pr_\tau=\pr_t=T, \quad \pr_{\tilde r}= \pr_r - f'(r) \pr_t-g'(r)\pr_\phi, \quad \pr_{\tilde \th}=\pr_\th,\quad \pr_{\phit}=\pr_\phi=Z$.
The wave operator $\square=\square_{a,m}$ takes the form
\beq
\lab{eq:square-tau}
\begin{split}
\square &=\Big( \gt^{\tau\tau}  \pr^2_\tau   + 2 \gt^{\tau\tilde\phi}\pr_\tau\pr_\phi +  \gt^{\tau \tilde r} \pr_\tau \pr_{\tilde r} +  \gt^{ \tilde r\tilde\phi} \pr_\phi \pr_{\tilde r}+\gt^{\tilde\phi\tilde\phi }\pr_\phi^2 \Big)  \psi +\frac{1}{|q|^2 } \pr_{\tilde r}    \big(  |q|^2  \gt^{\tilde r\tau } \pr_\tau  \psi\big)\\
&+ \frac{1}{|q|^2 } \pr_{\tilde r}    \big(  |q|^2  \gt^{\tilde r\tilde\phi } \pr_\phi  \psi\big)+  \frac{1}{|q|^2 } \Big(\pr_{\tilde r}\big(\De \pr_{\tilde r} \psi\big)+ \frac{1}{\sin \th} \pr_\th \big(\sin\th \pr_\th \psi\big)\Big).
\end{split}
\eeq
Using \eqref{eq:square-tau}, we derive the following useful lemma.
\begin{lemma}
\lab{lemma:square-taucoords}
 In the new adapted coordinates the scalar wave operator $\square=\square_{a,m}$ in $\KK(a, m)$ takes the form
\beq
\lab{eq:square-taucoords}
\bsplit
&\square \psi=\frac{1}{|q|^2} \Big(\pr_{\rt}\big(\De \pr_{\rt}  \psi\big) +2 (r^2+a^2)\That\pr_{\rt}\psi+\OO\psi  \Big)
+\err_1[\psi](\T, \Z),\\
&\err_1[\psi](\T, \Z)\les  \Big( \big| (T, r^{-2}\De\pr_{\rt}, r^{-2}Z)(\T, r^{-2} \Z)   \psi \big|
+ r^{-1}\big| (\T, r^{-2} \Z)\psi \big| \Big).
\end{split}
\eeq
Alternatively, we write
\beq
\lab{eq:square-taucoords2}
\bsplit
&\frac{\De}{r^2+a^2}\square \psi=\frac{1}{|q|^2(r^2+a^2)} \Big((r^2+a^2)^2\Rhat^2\psi+\De\OO\psi  \Big)
+\err_2[\psi],\\
&\err_2[\psi]\les  \Big( \big| (T, r^{-2}Z)^2 \psi \big|
+ r^{-1}\big| \Rhat\psi \big| \Big).
\end{split}
\eeq
\end{lemma}
\begin{proof}
The proof of \eqref{eq:square-taucoords} follows from \eqref{eq:square-tau} and the behavior of the metric components $\gt^{\a\b}$. The proof of \eqref{eq:square-taucoords2} follows from \eqref{eq:decompose-square}, \eqref{eq:RR-OO} and \eqref{define:That-Rhat}.
\end{proof}

\subsection{Basic scalar spacetime identity}
\lab{sect:Basicscalarident}

We recall the following general identity\footnote{This holds true for an arbitrary Lorentzian manifold $(\DD, \g)$, see \cite{GKS}.}
\beq
\lab{eq:Gen-identityXwM}
\bsplit
\D^\mu  \PP_\mu[X, w, M] &= \frac 1 2 \QQ  \c\piX 
+\frac 12  w \LL[\psi] -\frac 1 4|\psi|^2   \square_\g  w  + \frac 1 4  \Div(|\psi|^2 M)\\
&+ \left(X( \psi )+\frac 1 2   w \psi\right)\c \square \psi.
\end{split}
\eeq
where $\PP_\mu$ is the generalized current
\beq
\lab{eq:Gen-current}
\PP_\mu[X, w, M]:=\QQ_{\mu\nu} X^\nu +\frac 1 2  w \psi \c \D_\mu \psi -\frac 1 4|\psi|^2   \pr_\mu w +\frac 1 4 |\psi|^2 M_\mu.
\eeq
Here $\QQ$ is the energy-momentum tensor
\[
\QQ_{\mu\nu}= \D_\mu\psi \D_\nu \psi-\frac 12 \g_{\mu\nu} \LL[\psi], \qquad \LL[\psi]=\g^{\a\b}\D_\a\psi \D_\b\psi
,
\]
$ X$ is an arbitrary vectorfield with deformation tensor
\beq\label{eq:definitionofdeformationtensor}
\piX_{\mu\nu}:=\D_\mu X_\nu+\D_\nu X_\mu,
\eeq
$w$ is a scalar function and $M$ is an arbitrary one form.
We denote
\beq \lab{definition-EE-gen1}
\EE[\psi][X, w, M] := \D^\mu  \PP_\mu[X, w, M] -  \left(X(\psi)+\frac 1 2   w \psi\right)\c  \square \psi
\eeq
We write $\EE[\psi][X, w] =\EE[\psi][X, w, 0] $ in the case $M=0$.


\subsection{Main Integral quantities}


\lab{section:BEFquantities}
\subsubsection{Domains of interest }
\begin{definition}
\lab{def:DDtau}
Let $\de_{trap}$ denote a sufficiently small positive number.
We define the following regions in $\KK(a,m)$:
\begin{itemize}
\item $\DD$ is the region in $\KK(a,m)$ for which $r\ge r_+$
with null boundary
\[
\HH=\big\{ r=r_+\big\}.
\]
\item For\footnote{This constant appears
in the estimates of Proposition \ref{Thm:Moraw3}.} $\de_{trap}>0$,  we  denote the trapping region by
\[
\DD_{trap}=\big\{r_+< \rhat_1-\de_{trap}\le r\le \rhat_2+\de_{trap}\big\}.
\]
with $\rhat_1, \rhat_2$ the two roots in $(r_+,\infty)$ of the polynomial
$\Theta(r):=-Q_r(1)=(\TT+a^2(r-m))^2-4a^2r^2\Delta$, equivalently the two
exterior roots of $\Ththree$, as defined in \eqref{eq:PolynTheta}, whose
values were explicitly given in Lemma \ref{Lemma:rangeofrfortrappednullgeodesics}.
\item $\DD_{\ntrap}$ is the complement of the trapped region $\DDtrap$. More precisely,
\[
\DD_{\ntrap}= \big\{ r< \rhat_1-\de_{trap}\big\} \cup \big\{  r> \rhat_2+\de_{trap}\big\}.
\]
\end{itemize}
Given $\tau$ a time function\footnote{Whose level surfaces are strictly spacelike everywhere.} in $\DD$ we define the causal domains
$\DD(\tau_1, \tau_2) =\DD\cap \big\{ \tau_1\le \tau \le \tau_2\big\}$ with boundaries $\pr\DD(\tau_1,\tau_2)=\HH(\tau_1,\tau_2) \cup \Si(\tau_1) \cup \Si(\tau_2)$
where $\Si(\tau_1), \Si(\tau_2)$ are level surfaces of $\tau$.
\end{definition}

\begin{remark}

A specific time function $\tau$ was defined in section \ref{subs:taufunction}.
\end{remark}

\subsubsection{Main degenerate quantities}
We introduce below the main integral quantities used in our estimates.
\begin{definition}[Degenerate quantities]
Define
\beq
\lab{def:Bdegg}
\Bdegg[\psi](\tau_1, \tau_2):=\int_{\DD(\tau_1, \tau_2) }  r^{-2}  | \Rhat  \psi|^2  +r^{-4} |\psi|^2
\eeq
and
\beq
\lab{eq:Bdegnorm}
\bsplit
\Bdeg[\psi](\tau_1, \tau_2)&:=\Bdegg[\psi](\tau_1, \tau_2) + \int_{\DD_{\ntrap}(\tau_1, \tau_2)} \left(  r^{-2} |\That \psi|^2        + r^{-1}  |\nab  \psi|^2\right)\\
\Fdeg[\psi](\tau_1,\tau_2)&:=\int_{\HH(\tau_1,\tau_2)} |e_4\psi|^2  \\
\Edeg[\psi](\tau)&:= \int_{\Si(\tau)} | e_4\psi|^2+\frac{|\De|}{r^2}   |e_3 \psi|^2 + |\nab\psi|^2+r^{-2}|\psi| ^2 .
\end{split}
\eeq
Also
\beq
P[\psi](\tau_1, \tau_2)=\int_{\DD_{trap}(\tau_1, \tau_2) }\left|\Tfrak[\psi]\right|^2, \qquad \Tfrak[\psi]:=\big(\TT T-a(r-m)Z\big)\psi.
\eeq
\end{definition}

\subsubsection{Main non-degenerate quantities}
\lab{section:main-nondeg}

\begin{definition}[Non-degenerate   quantities]\lab{def:nondegeneratequantities}
Define\footnote{Note that $\Rhat$ degenerates at the horizon but the contribution from the non-trapped integral is non-degenerate.}
\beq
\lab{eq:Bnorm}
\bsplit
B[\psi](\tau_1, \tau_2)&:=\int_{\DD(\tau_1, \tau_2) }  r^{-2}  | \Rhat  \psi|^2  +r^{-4} |\psi|^2+ \int_{\DD_{\ntrap}(\tau_1, \tau_2)} \left(  r^{-2} |e_{3, 4}\psi|^2        + r^{-1}  |\nab  \psi|^2\right)\\
F[\psi](\tau_1,\tau_2)&:=\int_{\HH(\tau_1,\tau_2)} |e_4\psi|^2
+|\nab\psi|^2+|\psi|^2\\
E[\psi](\tau)&:= \int_{\Si(\tau)} | e_4\psi|^2+ |e_3 \psi|^2 + |\nab\psi|^2+r^{-2}|\psi|^2.
\end{split}
\eeq
\end{definition}

\subsubsection{Combined quantities}
We define the combined quantities
\beq
\bsplit
\EFdeg[\psi](\tau_1, \tau_2)&=\Fdeg[\psi](\tau_1, \tau_2) + \Edeg[\psi](\tau_1)+\Edeg[\psi](\tau_2)\\
\BEFdeg[\psi](\tau_1, \tau_2)&=  \Bdeg[\psi](\tau_1, \tau_2)+ \EFdeg[\psi](\tau_1, \tau_2)\\
\BPdeg[\psi](\tau_1, \tau_2)&=  \Bdeg[\psi](\tau_1, \tau_2)+ P[\psi](\tau_1, \tau_2), \\
\BPFdeg[\psi](\tau_1, \tau_2)&=\BPdeg[\psi](\tau_1, \tau_2)+  F[\psi](\tau_1, \tau_2),\\
 \BPEFdeg[\psi](\tau_1, \tau_2)&=\BPdeg[\psi](\tau_1, \tau_2)+  \EFdeg[\psi](\tau_1, \tau_2).
\end{split}
\eeq
The corresponding non-degenerate quantities are defined in the same manner.


\subsubsection{Higher order quantities}

\begin{definition}
We define the higher derivative quantities
\beq
Q^s[\psi]=\sum_{k\le s} Q[\dk^k\psi]
\eeq
where, as in \cite{GKS}, $\dk\psi =\big( r(e_4, \nab)\psi, e_3\psi\big)$,
and $Q$ is any of the quantities $B,E,F,P$ and $\Bdeg, \Edeg, \Fdeg$
.  In addition, we
define
\beq
\bsplit
\EF^s[\psi](\tau_1,\tau_2)
&=F^s[\psi](\tau_1,\tau_2)+E^s[\psi](\tau_1)+E^s[\psi](\tau_2),\\
\BEF^s[\psi](\tau_1,\tau_2)
&=B^s[\psi](\tau_1,\tau_2)+\EF^s[\psi](\tau_1,\tau_2),\\
\BP^s[\psi](\tau_1,\tau_2)
&=B^s[\psi](\tau_1,\tau_2)+P^s[\psi](\tau_1,\tau_2),\\
\BPF^s[\psi](\tau_1,\tau_2)&=\BP^s[\psi](\tau_1,\tau_2)+F^s[\psi](\tau_1,\tau_2),\\
\BPEF^s[\psi](\tau_1,\tau_2)
&=\BP^s[\psi](\tau_1,\tau_2)+\EF^s[\psi](\tau_1,\tau_2).
\end{split}
\eeq
The
degenerate versions are defined by replacing $B,E,F$ with
$\Bdeg,\Edeg,\Fdeg$, while retaining the same $P^s$ term. 
\end{definition}


\subsubsection{Restricted quantities}
\lab{section:restrictedQ}
Given any quantity $Q$ as above we denote by $Q_I$ the restriction of the integral defining $Q$ to an
interval $I$ in $r$.

\subsubsection{Quantities  for the inhomogeneous terms}
\lab{section:NN-quantities}
In the case of the inhomogeneous wave equation $\square_{a,m} \psi=N$ we also need the following quantities.
\begin{definition}[Basic $\NN$ quantity] Define
\beq
\lab{eq:NN-quantity}
\bsplit
\NN^s[ N](\tau_1, \tau_2) :=\sum_{k\leq s}\int_{\DD(\tau_1, \tau_2)}|\dk^kN|^2 .
\end{split}
\eeq
and
\beq
\lab{eq:NN-psi-quantity}
\bsplit
\NN^s[\psi,  N](\tau_1, \tau_2) =&\NN^s[N](\tau_1,\tau_2)+\sum_{k\leq s}\left|\int_{\DD{(\tau_1, \tau_2)}} (T, \Rhat, r^{-2}Z, r^{-1})\dk^k\psi \c\dk^kN\right|.
\end{split}
\eeq
\end{definition}

\begin{definition}[Weighted $\NN$ norm]
For $0<\de\leq 1$ and $r_0$ sufficiently large, we define
\beq
\lab{eq:NN-weighted-source}
\NN^s_\de[N](\tau_1,\tau_2)
:=\NN^s[N](\tau_1,\tau_2)
+\sum_{k\leq s}\int_{\DD_{r\geq r_0}(\tau_1,\tau_2)}
r^{\de+1}|\dk^kN|^2.
\eeq
The corresponding quantity including the mixed spacetime error is
\beq
\lab{eq:NN-weighted-psi-source}
\NN^s_\de[\psi,N](\tau_1,\tau_2)
:=\NN^s_\de[N](\tau_1,\tau_2)
+\NN^s[\psi,  N](\tau_1, \tau_2)
.
\eeq
\end{definition}

\subsection{Partial  red shift estimate}
\lab{section:PRS}
We rely on a partial red shift estimate, weaker than the standard such estimates in the literature.\footnote{See for example \cite{DR1} or Proposition 9.4.1 in \cite{GKS}. This partial version of the red shift appears first in \cite{MMTT}.}
\begin{proposition}\lab{prop:partialredshiftestimate}
Let $\psi$ {be} a solution to the equation $\square_{a,m}\psi=N$. Then, for $|a|<m$, there exists a small enough constant $0<\de_{red}\ll1-\frac{|a|}{m}$ such that the following estimate holds true.
\begin{align*}
&\int_{\DD_{< r_+(1+\de_{red})}(\tau_1, \tau_2)} |e_3 \psi|^2 +   \int_{\Si (\tau_2){< r_+(1+\de_{red})} }  |e_3 \psi|^2  +  \int_{\HH(\tau_1,\tau_2)}|\nab \psi|^2\\
     &\les  \int_{\DD_{r_+(1+2\de_{red})}(\tau_1, \tau_2)} \Big( \frac{\De^2}{ r^4} |\pr_r \psi|^2+ |\nab\psi|^2\Big)+E_{r_+(1+2\de_{red})}(\tau_1)+\int_{\DD_{< r_+(1+2\de_{red})}(\tau_1, \tau_2)}|N|^2.
\end{align*}

\end{proposition}
\begin{proof}
The proof is based on the construction of a vectorfield $Y$ proportional to $e_3$ of the form
\[
Y=d(r)e_3=d(r)(-\pr_r+\frac{r^2+a^2}{\De}T+\frac{a}{\De}Z)
\]
 with $d(r)\geq0$ defined as follows
\beq\lab{eq:choicedr}
d(r)=\chi(\frac{r-r_+}{r_+\de_{red}})\Big(1+\frac{r-r_+}{r_+}\Big)
\eeq
where $\chi(s)=1$ for $s\leq 1$ and $\chi(s)=0$ for $s\geq 2$.
The proof is then an immediate consequence of the following lemma.
\end{proof}
\begin{lemma}
\lab{lemma:PRS}
Let $Y$ be defined as above. Then if $\de_{red}$ is sufficiently small, we have
\beq
|q|^2\EE[Y,0,0]\geq\frac18(r-m)d(r)|e_3\psi|^2-\big(|\chi'|\frac{1}{r_+\de_{red}}+d(r)\frac{2a^2}{r^2(r-m)}\big)\big||q|\nab\psi\big|^2-\frac{64\De^2}{r^2(r-m)}d(r)|\pr_r\psi|^2.
\eeq
Also
\beq
\begin{split}
\QQ(Y, N_{\Si})&\gtrsim d(r)(|e_3 \psi|^2+|\nab \psi|^2 ),\\
\QQ(Y, N_{\HH})&=\QQ(e_3, \frac12e_4)=\frac12|\nab\psi|^2.\end{split}
\eeq
where $\QQ$ is the energy momentum tensor of $\square_{a,m}$ and, with the notation of
 section \ref{sect:Basicscalarident}, $\EE[Y,0,0]=\Div\big(\QQ \c Y)- Y(\psi) \square \psi$.
\end{lemma}
\begin{proof}
We delay the proof of the lemma to the appendix \ref{appendix:Lemma-PRS}.
\end{proof}

\subsection{Norm equivalence lemmas}
\lab{section:normEqivLemmas}


In this section we make use of Lemma \ref{lemma:square-taucoords} to establish several norm equivalence lemmas.
\begin{lemma}
\lab{Lemma:calculuslemmadeg}
For the inhomogeneous wave equation $\square_{a,m} \psi=N$, the following estimates hold true.
\beq\lab{eq:seconddegbulkenergy}
\bsplit
&\BEdeg[(r^{-2}\De e_3, re_4, r\nab)^{\leq 2}\psi](\tau_1,\tau_2)\\
&\quad\les\BEdeg[\OO\psi](\tau_1,\tau_2)+\BEdeg[(T, Z)^{\leq 2}\psi](\tau_1,\tau_2)+\Edeg[(r^{-2}\De e_3, re_4, r\nab)^{\leq 2}\psi](\tau_1)\\
&\qquad+\NN[(r^{-2}\De e_3, re_4, r\nab)^{\leq 2}\psi, (r^{-2}\De e_3, re_4, r\nab)^{\leq 2}N](\tau_1,\tau_2).
\end{split}
\eeq
\end{lemma}
\begin{proof}
See appendix \ref{appendix:Lemma-calculuslemmadeg}.
\end{proof}

We then derive the following non-degenerate estimates.
\begin{lemma}
\lab{Lemma:calculuslemma}
For the inhomogeneous wave equation $\square_{a,m} \psi=N$, the following estimate holds true.
\beq
\bsplit
&\BEF^2[\psi](\tau_1,\tau_2)\les  \BEF[\OO\psi](\tau_1,\tau_2)+\BEF[(T, Z)^{\leq 2}\psi](\tau_1,\tau_2)+E^2[\psi](\tau_1)+\NN^2[\psi, N](\tau_1,\tau_2).
\end{split}
\eeq
The same estimate holds true with $B$ replaced by $\Mor$ on both side.
\end{lemma}

\begin{proof}
See appendix \ref{appendix:Lemma-calculuslemma}.
\end{proof}

We also have the following norm equivalence lemma.
\begin{lemma}
\lab{lem:higherordercalculuslemma}
For the inhomogeneous wave equation $\square_{a,m} \psi=N$ and $s\geq 1$, the following estimate holds true.
\beq\lab{eq:normequiv}
\bsplit
\BPEF^{s+1}[\psi](\tau_1,\tau_2)\les  \BPEF^s[(T,Z)^{\leq1}\psi]+E^{s+1}[\psi](\tau_1)+\NN^{s+1}[\psi, N](\tau_1,\tau_2).
\end{split}
\eeq
The same estimate holds true with $B$ replaced by $\Mor$ on both side.
\end{lemma}

\begin{proof}
See appendix \ref{appendix:higherordercalculuslemma}.
\end{proof}


\subsection{Identities for the energy-momentum  tensor $\QQ$}
\lab{section:identities-QQ}

Let $\QQ$ be the energy-momentum tensor for $\square=\square_{a,m}$. We apply the divergence lemma
in $\DD(\tau_1, \tau_2) $ with $N_\HH=-\Rt=\frac 12 e_4$ and $N_\Si=c_{\Si} \Nt=-c_\Si \gradtau $ where
$c_\Si=\frac{1}{e_3(\tau)} $ so that $\g(N_\HH, e_3)=\g(N_\Si, e_3)=-1$. In what follows
$\Tplus=T+\frac{a}{r_+^2+a^2}Z$, see \eqref{def:T_{om_+}}.
\begin{lemma}
    \lab{lemma:Energy1}
    The following statements hold true.
    \begin{itemize}
        \item Along the horizon $r=r_{+}$, the normal $N_{\HH}=-\Rt=\frac 1 2 e_4= \frac{r^2+a^2}{|q|^2}T_+$ and
        \beq
        \lab{eq:Festimates}
        \bsplit
        \QQ(T, N_\HH)&=   \frac{r^2+a^2}{|q|^2}T\psi \c  T_+\psi.
        \\
        \QQ(T_+, N_\HH)&=  \frac{r^2+a^2}{|q|^2}|T_+\psi|^2.
    \end{split}
    \eeq
    \item Along $\Si(\tau)$, for $r\ge r_+$, some small $c_0>0$ and large $C$,
    \beq
\lab{eq:EFestimates1}
\QQ(\T, N_\Si)\ge c_0\Big( | e_4\psi|^2+\frac{|\De|}{r^2} |e_3 \psi|^2 + |\nab\psi|^2\Big) -C\big(\frac{a^2m^2 }{r^6 }  |\Z\psi|^2+\frac{am}{r^3}|Z\psi\c e_3\psi|\big).
\eeq
\end{itemize}
\end{lemma}
\begin{proof}
See appendix \ref{appendix:identities-QQ}.
\end{proof}





\section{Null geodesics in Kerr}\lab{section:geodesics-Kerr}


In this section, we analyze the behavior of the trapped null geodesics in $\KK(a,m)$.
The characterization of the $r$-range of  the  trapped set  given in Proposition \ref{Prop:r-trapped.region}\,
plays an essential role in the proof of Theorem \ref{Thm:Morawetz1}.


\subsection{The constants of motion for geodesics}


Let $\ga(\la)$ be a null geodesic in Kerr. Using the expression for the inverse of the metric given by \eqref{inverse-metric}, along $\ga(\la)$, since $\g(\gadot, \gadot)=0$ we have, with $\gadot_r=\pr_r^\a \gadot_\a$, $\gadot_t=\pr_t^\a \gadot_\a$, $\gadot_\vphi=\pr_\vphi^\a \gadot_\a$
\beq
\lab{eq:identity-null}
0= |q|^2 \g^{\a\b} \gadot_\a \gadot_\b=\left( \De \pr_r^\a \pr_r^\b +\frac{1}{\De}\GG^{\a\b}\right)\gadot_\a \gadot_\b=
\De\gadot_r \gadot_r+ \frac{1}{\De} \GG^{\a\b}\gadot_\a \gadot_\b
\eeq
with
\[
\GG^{\a\b}\gadot_\a \gadot_\b= -(r^2+a^2) ^2\gadot_t \gadot_t- 2a(r^2+a^2) \gadot_t \gadot_\vphi- a^2  \gadot_\vphi \gadot_\vphi  +\De O^{\a\b} \gadot_\a \gadot_\b.
\]

Since $\pr_t=T$ and $\pr_\vphi=Z$ are Killing vectorfields, we deduce that $\gadot_t=\g(\gadot, T)$ and $\gadot_\vphi= \g(\gadot, Z)$ are constants of the motion, i.e. constants along $\ga$, and respectively called the energy and the azimuthal angular momentum. We write,
\[
\e:=-\g(\gadot, T) , \qquad \lz :=-\g(\gadot, Z).
\]
We also define\footnote{Observe that $\k^2$ is a positive constant of motion.}
\[
\k^2:=K^{\a\b} \gadot_\a\gadot_\b
\]
for the Carter tensor $K$ in Kerr. Since $K$ is Killing, $\k^2$ is also a constant of motion. Indeed, we have
\[
\frac{d}{d\lambda} \k^2\big(\ga(\lambda) \big)=\D_\la K_{\a\b}\,\gadot^\la \gadot^\a\gadot^\b=0.
\]

Since $K= -(a^2\cos^2\th) \g +O$ (see section 3.7 in \cite{GKS}) and {since}
$\ga$ is null we deduce, with $\gadot_a=\g(\gadot, e_a)$
\[
\k^2= O^{\a\b} \gadot_\a \gadot_\b=|q|^2  \big( e_1^\a e_1^\b+ e_2^\a e_2^\b\big) \gadot_\a \gadot_\b =|q|^2 \big(|\gadot_1|^2+|\gadot_2|^2 \big).
\]

We summarize the result in the following.
\begin{proposition}
The quantities
\[
\e=-\g(\gadot, T) , \qquad \lz=-\g(\gadot, Z), \qquad \k^2=K^{\a\b} \gadot_\a\gadot_\b
\]
are constants along null geodesics. Moreover
\[
\k^2=|q|^2 \big(|\gadot_1|^2+|\gadot_2|^2 \big).
\]
\end{proposition}

With these constants we have, relative to the BL coordinates $(t, r, \th, \vphi)$,
\begin{align*}
\GG^{\a\b}\gadot_\a \gadot_\b&= -(r^2+a^2) ^2\gadot_t \gadot_t- 2a(r^2+a^2) \gadot_t \gadot_\vphi- a^2  \gadot_\vphi \gadot_\vphi  +\De O^{\a\b} \gadot_\a \gadot_\b\\
&= -(r^2+a^2) ^2 \e^2- 2a(r^2+a^2) \e \, \lz - a^2  \lz^2  +\De \k^2
\end{align*}
which is only a function of $r$ along any fixed null geodesic.
We introduce the notation
\[
G(r; a, m, \e,\lz, \k):=  -(r^2+a^2)^2 \e^2- 2a(r^2+a^2) \e \, \lz - a^2  \lz^2  +\De \k^2.
\]
Note that we can rewrite
\beq
\lab{identity:RR(r,a,m,e,lz,q}
-G(r; a, m, \e,\lz, \k)=\big(( r^2+a^2)\e + a \lz\big)^2-\De\k^2.
\eeq
In view of \eqref{eq:identity-null}, we infer that
\[
0=
\De\gadot_r \gadot_r+ \frac{1}{\De} \GG^{\a\b}\gadot_\a \gadot_\b =\De\gadot_r \gadot_r+ \frac{1}{\De}G(r; a, m, \e,\lz, \k).
\]
Differentiating $ r= r(\ga^\a(\la)), \th=\th(\ga^\a(\la))$ with respect to $\la$,
\begin{align*}
\frac{dr}{d\la} &=\gadot^r=\g^{rr}\gadot_r=\frac{\De}{|q|^2}\gadot_r\\
\frac{d\th}{d\la}&=\gadot^\th=\g^{\th\th}\gadot_\th=\frac{1}{|q|^2}\gadot_\th.
\end{align*}
Since, see \eqref{eq:canonicalHorizBasisKerr},
\[\
e_1=\frac{1}{|q|}\pr_\th,\qquad e_2=\frac{a\sin\th}{|q|}\pr_t+\frac{1}{|q|\sin\th}\pr_\phi.
\]
we also deduce
\[
\k^2=|q|^2 \big(\g(\gadot, e_1)^2 +\g(\gadot, e_2)^2 \big)= \gadot_\th^2+\frac{1}{\sin^2\th}(\lz+a\sin^2\th\e)^2.
\]
We finally obtain
\beq
\lab{eq:eqnfornullgeor}
\bsplit
|q|^4\Big(\frac{dr}{d\la} \Big)^2&=\De^2\gadot_r^2=-G(r; a, m, \e,\lz, \k)\\
|q|^4\Big(\frac{d\th}{d\la}\Big)^2&=\gadot_\th^2=\k^2-\frac{1}{\sin^2\th}(\lz+a\sin^2\th\e)^2.
\end{split}
\eeq
which are the equations for a null geodesic with constants of motion $\e$, $\lz$, $\k$.


\subsection{Trapped null geodesics}
\lab{section:trapped-nullg}


\begin{definition}
Null geodesics $\ga(\la)$ which are restricted to a bounded region $[r_1, r_2]$ of $r$ with $r_+<r_1<r_2<+\infty$ for all values of $\la$
 are called trapped. Trapped null geodesics for which $r$ remains constant are called orbital.
\end{definition}

It is known that all trapped null geodesics are in fact orbital, see for example Proposition 2 in \cite{CeJa}. Thus, from now on, we do not distinguish between trapped and orbital null geodesics.

If $r$ is constant we deduce from the first equation in \eqref{eq:eqnfornullgeor},
\[
-\partial_rG(r; a, m, \e,\lz, \k)=\partial_r(|q|^4)\Big(\frac{dr}{d\la} \Big)^2+2 |q|^4 \frac{dr}{d\la} \partial_r \Big(\frac{dr}{d\la} \Big)=0.
\]
The $r$ values for which such solutions are possible must then verify the equations
\[
G(r; a, m, \e,\lz, \k)=\pr_rG(r; a, m, \e,\lz, \k)=0.
\]
Thus, introducing
\beq
\lab{def;Pi-ell_z}
\Pi:=( r^2+a^2)\e + a \lz,
\eeq
we write from \eqref{identity:RR(r,a,m,e,lz,q}
\beq
\lab{eq:trappe-nullgeod}
\bsplit
-G(r; a, m, \e,\lz, \k)&=\Pi^2-\De \k^2=0\\
-\pr_r G(r; a, m, \e,\lz, \k)&=2\Pi (\pr_r \Pi) -(\pr_r \De)\k^2=0.
\end{split}
\eeq
From the second equation, we deduce
\beq
\lab{eq:orbittingnullgeod0}
\k^2=2\Pi \frac{\pr_r\Pi }{\pr_r \De}.
\eeq
Multiplying the first equation by $\pr_r \De$ and the second by $\De$ and subtracting we derive
\[
\Pi\big(\pr_r \De \Pi- 2 \De \pr_r \Pi\big)=0,
\]
or, assuming\footnote{If $\Pi=0$, the first equation in
\eqref{eq:trappe-nullgeod} and $\De>0$ give
$\k^2=\gadot_\th^2+\sin^{-2}\th(\lz+a\sin^2\th\e)^2=0$.
Thus $\gadot_\th=0$ and $\lz+a\sin^2\th\e=0$.  Combining the latter
identity with $\Pi=(r^2+a^2)\e+a\lz=0$ yields
$|q|^2\e=(r^2+a^2\cos^2\th)\e=0$, and hence $\e=\lz=0$.
Together with $\gadot_r=\gadot_\th=0$, this forces the tangent vector to
vanish, so it does not define a nontrivial null geodesic.} $\Pi\neq0$,
\beq
\lab{eq:orbittingnullgeod1}
\Pi\pr_r \De - 2 \De \pr_r \Pi=0.
\eeq

We make use of the following calculation.
\begin{lemma}
\lab{lemma:calculationPiDe}
We have the identity
\beq\label{-2T-Pi-De}
\Pi(\pr_r\De)-2 (\pr_r \Pi) \De = - 2 \TT_{\e, \lz}
\eeq
where
\[
\TT_{\e, \lz}:= \big( r^3-3mr^2 + r a^2+ma^2\big)\e-  (r-m) a\lz.
\]
\end{lemma}

\begin{proof}
We have
\begin{align*}
(\pr_r \De) \Pi- 2\De (\pr_r\Pi) &= 2(r-m) \big( (r^2+a^2) \e + a \lz\big)- 4 r  \big( r^2+ a^2- 2rm\big) \e\\
&=2\Big(  (r-m) \big(( r^2+a^2)\e+  a \lz\big) - 2 r  \big( r^2+ a^2- 2rm\big)\e\Big)\\
&=2\Big( \big(-r^3+3mr^2 - r a^2-ma^2\big) \e+  (r-m) a\lz\Big)\\
&= - 2\TT_{\e, \lz}
\end{align*}
as stated.
\end{proof}
As a consequence, we deduce that all nontrivial orbital null geodesics are given by the equation
\beq
\TT_{\e, \lz}= \big( r^3-3mr^2 + r a^2+ma^2\big)\e-  (r-m) a\lz=0.
\eeq

\begin{corollary}
\lab{Cor:Trapping}
The following hold true.
\begin{enumerate}
\item There are no trapped null geodesics perpendicular to $T=\pr_t$ (i.e. $\e=0$) in the exterior of a sub-extremal Kerr.

\item The values of $r$ for which trapped null geodesics exist depend on the ratio $\lz/ \e$. More precisely, along trapped null geodesics, we have
\[
\frac{r^3-3mr^2 + r a^2+ma^2}{r-m}=\frac{ a\lz}{\e}.
\]
In particular, for $\lz=0$, the trapped null geodesics are given by the equation
\beq\lab{definition-TT}
\TT:= r^3- 3m r^2+ a^2r+a^2m=0.
\eeq
\item Along a trapped null geodesic we have
\beq
\lab{eq:k^2-trapped}
\k^2 =\frac{\Pi^2}{\De}.
\eeq

\end{enumerate}
\end{corollary}
\begin{proof}
For a nontrivial orbital null geodesic, $\Pi\neq0$ by the discussion
above.  If $\e=0$, then $\Pi=a\lz$ and
\[
\TT_{0,\lz}=-(r-m)a\lz=-(r-m)\Pi.
\]
Since $r>r_+>m$ in the exterior of a subextremal Kerr spacetime, the
trapping equation $\TT_{0,\lz}=0$ would imply $\Pi=0$, a contradiction.
The other statements are immediate consequences of what was discussed above.
\end{proof}

\begin{remark}
\lab{remark:TT_lz-TT_a}
We will also make use of the notation
\beq
\lab{defin:TT_{lz}}
\TT_{\lz}:=\TT_{e=1,\lz} = \TT-  (r-m) a\lz=2r\De-(r^2+a^2+a\lz)(r-m).
\eeq
Note that, in the particular case when $\e=1$ and $\lz=-a$ the characteristic polynomial $\TT_{\e,\lz}$ takes the form
\beq
\lab{eq:defineTT_a}
\TT_{-a}:=\TT_{e=1,\lz=-a}=  \TT+  (r-m) a^2= r\big(r^2-  3mr+2a^2\big).
\eeq
\end{remark}

\subsubsection{Instability of trapped null geodesics}

For completeness we repeat below the well-known instability argument for the trapped null geodesics, i.e. that\footnote{Note that this instability is related to the control of the radial derivative in a Morawetz estimate. } $\pr_r^2 G(r; a, m, \e,\lz, \k) \leq 0$.
We have
\[
\Pi=( r^2+a^2) \e + a \lz, \quad
\pr_r \Pi =2r \e,\quad
\pr_r^2 \Pi=2 \e,
\]
and using \eqref{eq:orbittingnullgeod0} to write $\k^2=4r \frac{\Pi }{\pr_r \De} \e$, we have
\begin{align*}
-\pr^2_r G(r; a, m, \e,\lz, \k)&=2(\pr_r \Pi)^2+2\Pi (\pr^2_r \Pi) -2\k^2=8r^2 \e^2+4\Pi \e-8r \frac{\Pi }{\pr_r \De} \e\\
&=\frac{4}{\partial_r \De} \left( 2r^2 \pr_r\De \e^2+(\pr_r\De) \Pi \e-2r \Pi  \e\right)
=\frac{4\e}{\partial_r \De} \left( 4r^2 (r-m) \e-2m \Pi \right).
\end{align*}
Using \eqref{eq:orbittingnullgeod1} to write $\Pi=\frac{4r\De \e }{\pr_r\De}$
we deduce
\begin{align*}
-\pr^2_r G(r; a, m, \e,\lz, \k)&=\frac{4\e}{\partial_r \De} \left( 4r^2 (r-m) \e-2m\frac{4r\De   \e }{\pr_r\De} \right)=\frac{32r\e^2}{(\partial_r \De)^2} \left( r (r-m)^2 -m \De  \right)\\
&= \frac{8r}{(r-m)^2}\e^2\Big( r(r-m)^2 -m (r^2+a^2- 2mr)\Big)\\
&= \frac{8r}{(r-m)^2}\e^2\Big((r-m)^3 +m( m^2-a^2)\Big),
\end{align*}
which is positive since $r> m$ and $|a|< m$.


\subsection{The $r$-range of trapped null geodesics}
\lab{section-range.trapped.ngeod}

To specify the values\footnote{Following the analysis in \cite{Teo}.} of $r$ for which trapped null geodesics exist we analyze the second equation in \eqref{eq:eqnfornullgeor}, i.e.
\[
|q|^4\Big(\frac{d\th}{d\la}\Big)^2=\k^2-\frac{1}{\sin^2\th}(\lz+a\sin^2\th\e)^2
\]
By the previous analysis on the radial equation, we find that at the trapped null geodesics
\[
\frac{\lz}{\e}=\frac{\TT}{a(r-m)}=\frac{r^3-3mr^2 + r a^2+ma^2}{a(r-m)}
=\frac{2r\Delta-(r-m)(r^2+a^2)}{a(r-m)}.
\]
Then
\begin{align*}
\k^2&=\frac{\Pi^2}{\Delta}=\frac{\Big((r^2+a^2)\e+a\lz\Big)^2}{\Delta}=\frac{\e^2}{\Delta}\Big((r^2+a^2)+\frac{2r\Delta-(r^2+a^2)(r-m)}{r-m}\Big)^2\\
&=\e^2\frac{4r^2\Delta}{(r-m)^2}.
\end{align*}
Therefore, at the trapped null geodesics, we have
\begin{align*}
|q|^4\Big(\frac{d\th}{d\la}\Big)^2&=\k^2-\frac{1}{\sin^2\th}(\lz+a\sin^2\th\e)^2=\e^2\Big(\frac{\k^2}{\e^2}-\frac{1}{\sin^2\th}(\frac{\lz}{\e}+a\sin^2\th)^2\Big)\\
&=\e^2\Big(\frac{4r^2\Delta}{(r-m)^2}-\frac{1}{\sin^2\th}\big(\frac{\TT}{a(r-m)}+a\sin^2\th\big)^2\Big)\\
&=\frac{\e^2}{a^2(r-m)^2}\Big(4a^2r^2\Delta-\frac{1}{\sin^2\th}\big(\TT+a^2(r-m)\sin^2\th\big)^2\Big).
\end{align*}
We rewrite in the form,
\[
\frac{a^2(r-m)^2}{\e^2}|q|^4\Big(\frac{d\th}{d\la}\Big)^2\sin^2\th= 4a^2r^2\Delta\sin^2\th-\big(\TT+a^2(r-m)\sin^2\th\big)^2.
\]
Setting $u=\cos\th$, and then with $x=\sin^2 \th$ we have\footnote{ In fact
$\frac{a^2(r-m)^2}{\e^2}|q|^4\Big(\frac{du}{d\la}\Big)^2=Q_{r(\la)}(x\big(\la)\big)$.}
\beq
\lab{eq:Q_r(x)}
\bsplit
&\frac{a^2(r-m)^2}{\e^2}|q|^4\Big(\frac{du}{d\la}\Big)^2=Q_r(x), \qquad
Q_r(x):= 4a^2r^2\Delta x -\big(\TT+a^2(r-m) x \big)^2.
\end{split}
\eeq
Therefore, along the geodesic $r(\la)$, we must have $Q_{r(\la)}(x\big(\la)\big)\ge 0$. In particular for every $ r$ in the range of $r(\la)$, $Q_r(x)\ge 0$ for some $x\in[0, 1]$.
We show below, see Lemma \ref{lemma:Q_r-increases}, that for every $r>r_{+}$ the polynomial $Q_r(x)$ is increasing in the interval $x\in [0,1]$. Therefore for every $ r$ in the range of $r(\la)$ we must have $Q_r(1)\ge 0$.
Consider the polynomial
\beq
\lab{eq:PolynTheta}
\Theta(r):=-Q_r(1)=(\TT+a^2(r-m))^2-4a^2r^2\Delta.
\eeq

\begin{remark}
\lab{remark-Theta}
The sixth-degree polynomial $\Theta(r):=(\TT+a^2(r-m))^2-4a^2r^2\Delta$
factorizes as
\[
\Theta(r)=r^3\Ththree(r),
\qquad
\Ththree(r)=r^3-6mr^2+9m^2r-4ma^2.
\]
\end{remark}
We need to determine the $r$-interval, $r\ge r_+$, for which $\Th(r)\le 0 $.
\begin{proposition}
\lab{Prop:r-trapped.region}
Let $r_\pm$ be the roots of $\De=0$, with $r=r_+$ the event horizon, and $r_1<r_2 $ the non-vanishing roots of the polynomial
\[
\TT+a^2(r-m)=r\big( r^2 - 3mr +2a^2\big)= r(r-r_1)(r-r_2)=0.
\]
Then, for all $0<|a|<m$,
\begin{enumerate}
\item We have the sequence of inequalities
$-\infty< r_{-}< r_1<r_{+}< r_2< \infty$.
\item
The polynomial $\Tht(r)=r^{-2}\Th(r)=r\Ththree(r)$ verifies
$\Tht(\pm \infty)=\infty,\,\, \Tht(0)=0$, $(r^{-1} \Tht)(0)<0$, as well as
\begin{align*}
\Tht(r_-)&=\frac{(\TT+a^2(r-m))^2}{r^2}(r_-)= (r_{-}-r_1)^2(r_{-}-r_2)^2>0\\
\Tht(r_1)&=- 4a^2\Delta(r_1)=-4a^2 (r_1- r_{-}) (r_1- r_{+})>0,\\
\Tht(r_+)&=\frac{(\TT+a^2(r-m))^2}{r^2}(r_+)= (r_{+}-r_1)^2(r_{+}-r_2)^2>0,\\
\Tht(r_2)&=- 4a^2\Delta(r_2)=-4 a ^2(r_2- r_{-}) (r_2- r_{+}) <0.
\end{align*}
\item The polynomial $\Th(r)$ has precisely two roots in $(r_+,\infty)$,
equivalently the two exterior roots $\rhat_1<\rhat_2$ of $\Ththree(r)$, such that
\[
r_{+} <\rhat_1<r_2 <\rhat_2<\infty.
\]
Moreover $\Th(r)\le 0$ in the interval $[\rhat_1, \rhat_2]$.
\end{enumerate}
Therefore the range\footnote{In view of Lemma \ref{Lemma:rangeofrfortrappednullgeodesics}, $r=\rhat_1, \rhat_2$ are in fact the equatorial trapped null geodesics (i.e. the null geodesics on the equator $\frac{d\th}{d\la}=0,\th=\frac{\pi}{2}$.)} of values of $r$ for which null trapped geodesics exist\footnote{In the case $a=0$, excluded above, we have $\rhat_1=\rhat_2=3m$.} is included in the interval $[\rhat_1, \rhat_2]$, i.e.
$r_{trap}\in [ \rhat_1, \rhat_2]$.
\end{proposition}
\begin{proof}
To prove the first part of the proposition we check the sequence of inequalities
\[
r_{-}\, \le r_1\,<  r_{+}\,  \le 2m <\, r_2
\]
where
\[
r_{\pm}=m\pm \sqrt{m^2-a^2}, \qquad r_{1,2}=\frac{3m\pm \sqrt{9m^2-8a^2}}{2}.
\]
The first inequality $r_{-} \le r_1$ is equivalent to, with $ \hat{a}=\frac{a}{m}\in[0,1)$, $2\sqrt{1-\hat{a}^2} +1 \ge \sqrt{9- 8 \hat{a}^2},$
which, after squaring both sides, reduces to $\sqrt{1-\hat{a}^2} \ge 1-\hat{a}^2$.
The second inequality $r_1\le r_+ $ becomes, with $ \hat{a}=\frac{a}{m}$, $1- 2 \sqrt{1-\hat{a}^2} < \sqrt{9-8\hat{a}^2}
$
which after squaring both sides becomes $\hat{a}^2-1< \sqrt{1-\hat{a}^2}$. The other two inequalities are immediate.
The second part of the Lemma requires only an immediate verification.

The last part is an immediate consequence of the second part. Note that in fact $\Tht$ has four roots $0=\rhat_{-2}< \rhat_{-1} <\rhat_1<\rhat_2$
with $0=\rhat_{-2}< \rhat_{-1} < r_{-}$, of no interest to us,
and
\[
r_{+} <\rhat_1<r_2 <\rhat_2<\infty.
\]
\end{proof}

\begin{lemma}\lab{Lemma:rangeofrfortrappednullgeodesics}
In general one can show, see \cite{Teo},
\beq
\bsplit
\rhat_1 &:=2m\left(1+\cos\left(\frac{2}{3}\arccos\left(-\frac{|a|}{m}\right)\right)\right),\\
\rhat_2 &:=2m\left(1+\cos\left(\frac{2}{3}\arccos\left(\frac{|a|}{m}\right)\right)\right).
\end{split}
\eeq
\end{lemma}


\subsection{Monotonicity of $Q_r(x)$}


\begin{lemma}
\lab{lemma:Q_r-increases}
For every $r>r_{+}$ the polynomial\footnote{Recall that $Q_r(1)=-\Th(r)$.} $Q_r(x)$ is increasing in $x\in [0,1]$.
\end{lemma}
\begin{proof}
We rewrite
\begin{align*}
Q_r(x)&= 4a^2r^2\Delta x -\big(\TT+a^2(r-m) x \big)^2\\
&=-a^4(r-m)^2 x^2 +\big(4a^2r^2\Delta-2a^2(r-m)\TT\big) x -\TT^2\\
&=-a^4(r-m)^2 x^2+ 2a^2\big(2 r^2\Delta-(r-m)\TT\big) x -\TT^2.
\end{align*}
In view of \eqref{defin:TT_{lz}}, i.e. $\TT= 2 r \De-(r-m)(r^2+a^2)$,
\[
2 r^2\Delta-(r-m)\TT= 2 r^2\Delta-(r-m) \big( 2 r \De-(r-m)(r^2+a^2)\big)= 2mr \De+ (r-m)^2 (r^2+a^2).
\]
Therefore,
\[
Q_r(x)=-a^4(r-m)^2 x^2 +2a^2\big(2mr\Delta+(r-m)^2(r^2+a^2)\big) x -\TT^2
\]
and consequently,
\begin{align*}
Q_r'(x) &= -2 a^4(r-m)^2 x  +2a^2\big(2mr\Delta+(r-m)^2(r^2+a^2)\big)\\
&= 2a^4(r-m)^2\Big(-x+\frac{\big(2mr\Delta+(r-m)^2(r^2+a^2)\big)}{a^2(r-m)^2}\Big)
\end{align*}
Note that for $r>r_+$, i.e. $\De>0$,
\[
\frac{\big(2mr\Delta+(r-m)^2(r^2+a^2)\big)}{a^2(r-m)^2}>\frac{r^2+a^2}{a^2}>1,
\]
Thus $Q_r'(x)> 2a^4(r-m)^2(1-x) $
which implies, as stated, that $Q_r(x)$ is increasing on $x\in[0,1]$ for all $r>r_+$.

\end{proof}


\subsection{Separation  results  for  the trapped  set}
\lab{section:Separation}
For the sake of completeness we show below that i) the ergoregion and trapping region are strictly separated in physical space
if $\frac{|a|}{m} <\frac{\sqrt{2}}{2}$ and that ii) superradiant frequencies are not trapped
. Similar less precise statements appear first in Lemma 4.8 of \cite{FKSY}
  and in \cite{DRS}, where it played an essential role in the derivation of their Morawetz estimate.

\subsubsection{Separation of the trapped set from the ergoregion}

\begin{lemma}
\lab{Le:separation}
If $\frac{|a|}{m} <\frac{\sqrt{2}}{2}$ then $2m< \rhat_1$, i.e. the ergoregion and trapping set are separated.
\end{lemma}

\begin{proof}
Note first that the maximal value of $r$ in the ergoregion $ \frac{\left(\Delta-a^2\sin^2\theta\right)}{|q|^2}<0$ is given by $r=2m$.
It thus suffices to show that the $ \Th(2m)>0$ if $\frac{|a|}{m} <\frac{\sqrt{2}}{2}$.

Recall that $\TT+a^2(r-m)=r\big( r^2 - 3mr +2a^2\big)$ and hence
\[
\frac{\Th(r)}{r^2}=\frac{\big(\TT+a^2(r-m)\big)^2- 4 a^2r^2\Delta}{r^2}=\big(r^2-3mr+2a^2\big)^2- 4 a^2\Delta.
\]
To have $\rhat_1>2m$, it suffices to have $(r^{-2}\Th)(2m)>0$.
We thus calculate
\[
(r^{-2}\Th)(2m)=(2a^2-2m^2)^2-  4    a^2 a^2 =4m^2(m^2-2a^2)
\]
from which the desired statement follows.
\end{proof}

 \subsubsection{Superradiant frequencies  are  not trapped}

\begin{definition}
We define the flux quantity, with $\Tplus=\T+\frac{a}{r_+^2+a^2} \Z= \T+\frac{a}{2m r_+} \Z $ tangent to the generators of the horizon $\HH$
\beq
\FF[\psi](\tau_1, \tau_2)=\int_{\HH(\tau_1, \tau_2)}\Re\big( T\psi \ov{\Tplus\psi} \big)
\eeq
\end{definition}
\begin{definition}
We say that    a solution   $\psi$ of $\square \psi=0$ is a $ (\om, \ell) $ mode solution if  $T\psi= -i\omega\psi, \, Z\psi=  i\ell\psi$.
\end{definition}
Given such mode solution $\psi$ we have
\begin{align*}
\FF[\psi](\tau_1, \tau_2)&= \int_{\HH(\tau_1, \tau_2)} \Re\Big(-i\om\psi \c \ov{\big( -i \om+i\ell\frac{a}{2m r_+} \big)\psi}\Big)\\
&=\int _{\HH(\tau_1, \tau_2)}\om^2 \big(1 -\frac{\ell}{\om}\frac{a}{2mr_+} \big)|\psi|^2
\end{align*}
\begin{definition}
We say that the frequencies $(\om, \ell)$ are superradiant if $\frac{a\ell}{\om} > 2m r_+$. In that case, for any $\tau_1<\tau_2$, we have $ \FF[\psi](\tau_1, \tau_2)<0$.

\end{definition}
 \begin{proposition}
  Given a superradiant $(\om, \ell)$-frequency, the null geodesic with $\e=\om$ and $\lz=-\ell$ is not trapped.
 \end{proposition}
 \begin{proof}

 Recall that the values of $r$ for which trapped null geodesics exist depend on the ratio $\lz/ \e$. More precisely, along trapped null geodesics, we have
\beq\lab{eq:trappingfrequency}
\frac{\TT}{r-m}=\frac{r^3-3mr^2 + r a^2+ma^2}{r-m}=\frac{ a\lz}{\e}.
\eeq
Recall that the range of values of $r$ for which null trapped geodesics exist is included in the interval $[\rhat_1, \rhat_2]$ where $r_+<\rhat_1< \rhat_2$ are the two roots in $(r_+,\infty)$ of the cubic polynomial
\beq\Ththree(r)=r^3-6mr^2+9m^2r-4ma^2.
\eeq
Using \eqref{eq:trappingfrequency} and the information on $\rhat_1, \rhat_2$, we further determine the range of values of $\frac{a\lz}{\e}$ for which null trapped geodesics exist. Since for $r\in [r_+, 4m]\supset [\rhat_1, \rhat_2]$,
\begin{align*}
\frac{d}{dr}\Big(\frac{\TT}{r-m}\Big)&=\frac{d}{dr}\Big(\frac{r^3-3mr^2+ra^2+ma^2}{r-m}\Big)= \frac{2(r^3-3mr^2+3m^2r-ma^2)}{(r-m)^2}\\
&=2 \frac{(r-m)^3 + m(m^2-a^2)}{(r-m)^2}\ge 0,
\end{align*}
we infer that $\frac{\TT}{r-m}$ is increasing for $r\ge r_+$.
According to Proposition \ref{Prop:r-trapped.region}, $\rhat_1< r_2 <\rhat _2$
where $r_2>r_+$ is the larger root of the polynomial $ \TT+a^2(r-m)=r\big( r^2 - 3mr +2a^2\big)= r(r-r_1)(r-r_2)$. Thus $\frac{\TT(r_2)}{r_2-m}=- a^2$ and therefore,
\[
\frac{ \TT(\rhat_1)}{\rhat_1-m}< \frac{\TT(r_2)}{r_2-m}=-a^2<0
\]
On the other hand using Lemma \ref{Lemma:rangeofrfortrappednullgeodesics} we check that $\rhat_1< 3 m < \rhat_2$. Therefore
\[
\frac{ \TT(\rhat_2)}{\rhat_2-m}> \frac{\TT(3m)}{3m-m}=\frac{4ma^2}{2m}=2 a^2.
\]
Hence
\[
\frac{\TT(\rhat_1)}{(\rhat_1-m)} < 0< \frac{\TT(\rhat_2)}{(\rhat_2-m)}
\]
and therefore for any trapped null geodesic with energy $\e$ and angular momentum $\lz$ we have
\beq
\lab{eq:trappingfreq}
\frac{a\lz}{\e}  \in\Big(\frac{\TT(\rhat_1)}{(\rhat_1-m)}, \frac{\TT(\rhat_2)}{(\rhat_2-m)}\Big).
\eeq
We now make use of the following lemma.

\begin{lemma}\lab{lemma:trapping-superradiant}
    We have
    \beq
    -2mr_+\leq \frac{\TT(\rhat_1)}{(\rhat_1-m)}
    \eeq
    where the equality holds true if and only if $a=m$.
\end{lemma}
\begin{proof}
Observe that
\[
\frac{d}{da}\Big(\frac{\TT(\rhat_1)}{(\rhat_1-m)}\Big)=\left[\frac{d}{dr}\Big|_{r=\rhat_1}\Big(\frac{\TT(r)}{r-m}\Big)\right]\c\frac{d\rhat_1}{da}<0.
\]
Indeed, in view of Lemma \ref{Lemma:rangeofrfortrappednullgeodesics}, $\rhat_1$ is decreasing in $a$, i.e. $\frac{d\rhat_1}{da}< 0$
 and $\frac{d}{dr}\Big(\frac{\TT}{r-m}\Big)>0$. We deduce
\[
 -2mr_+\leq -2mr_+|_{a=m}=-2m=\frac{\TT(\rhat_1)}{(\rhat_1-m)}\Big|_{a=m}\leq \frac{\TT(\rhat_1)}{(\rhat_1-m)}.
\]
as stated.
\end{proof}
As a consequence of this Lemma  and \eqref{eq:trappingfreq} we infer that
any trapped null geodesic with energy $\e=\om$ and angular
momentum $\lz=-\ell$ is such that $- 2 m r_+ <- \frac{a\ell}{\om}$, i.e.
\[
 \frac{a\ell}{\om}< 2m r_+
\]
i.e. the frequency pair $(\om, \ell)$ is not superradiant.
This ends the proof of the proposition.
\end{proof}



\section{Proof of Theorems  \ref{Prop.1.6-Intro}  and \ref{Thm:Morawetz2}}
\lab{section:Proof of Thm-Morawetz2}


In this section we provide the proofs for  Theorem \ref{Prop.1.6-Intro} and the conditional Morawetz-energy estimate of
 Theorem \ref{Thm:Morawetz2}.


\subsection{Proof of Theorem \ref{Prop.1.6-Intro}}
\lab{subsection:Prop.1.6-intro}

Throughout this proof, $\tau_0$ is the initial time and $\tau>\tau_0$ is the final time. We prove the following more precise estimate
\beq
\lab{eq:Proof-Prop.1.6-Intro}
\bsplit
\EFdeg^s[\psi](\tau_0, \tau) &\les  \ep_0E^s[\psi](\tau_0,\tau) +C(\ep_0) \int_{\Si(\tau)\cap\{r\leq r_0\}}|\dk^{s} Z\psi|^2  \\
&\quad+ \BF^{s-1}[\T\psi] (\tau_0, \tau)+E^s[\psi](\tau_0)+ \NN^s[\psi,N](\tau_0, \tau).
\end{split}
\eeq
To carry fewer terms we prove below the result for the homogenous wave equation $\square_{a,m}\psi=0$, the
 general case requires no modifications.   Since   we allow $  \BF^{s-1}[\T\psi] $ on the right hand side  we   can  appeal to  elliptic type estimates. We make use of  the regular coordinates $(\tau, \rt=r, \tilde{\th}=\th, \tilde{\phi})$ introduced   in section \ref{section:adapted-taucoordinates}. We give the main ideas of the proof in the following.
  \begin{enumerate}
 \item In order to control $\EFdeg_p^s[\psi]$ in terms of $\BF^{s-1}[T\psi]$, we focus on the control of $\Fdeg^s[\psi]$ since the energy $\Edeg^s[\psi]$ is easier to handle.   We thus need an energy type estimate with  multiplier $\chi(r)T_+$, for an appropriate  cutoff $\chi$. This generates the  bulk  term     $\chi'\pr_r\dk^s\psi \c T_+\dk^s\psi$.
 \item  To control the bulk term above  we need  an  estimate,  whose horizon contribution depends only on $F^{s-1}[T\psi]$ (not $F^s[\psi]$), that provides   control of $\pr\dk^s\psi$ in the support of $\chi'$.  Since the spatial part of the wave operator is elliptic in the far region, with the time derivative terms treated as known, we turn to an elliptic type estimate.  This elliptic estimate has to be localized in the far region, which  generates lower order terms $\dk^s\psi$ in a slightly larger set of the support of $\chi'$.
 \item  Therefore, we need another bulk estimate,  whose horizon contribution again depends only on $F^{s-1}[T\psi]$ (not $F^s[\psi]$),   which allows us to control the lower order terms $\dk^s\psi$ (also supported in the far region). Since again we already control $\T\psi$,  we   have the flexibility to  derive a   Pokhozhaev type estimate, rather than Morawetz type.\footnote{Here it is crucial  that    we already control the term in $\T\psi$ 
  in the Lagrangian term. The Morawetz estimate we look for is more akin to  what is called a Pokhozhaev identity in elliptic theory.} 
    \end{enumerate}
  \begin{remark}
  We note that using only Pokhozhaev type estimate, which is roughly stated as $\int r^{-4}|\dk\dk^s\psi|^2\les \int r^{-4}|T\dk^s\psi|^2$, is not enough to control $\chi'\pr_r\dk^s\psi\c T_+\dk^s\psi$. Due to the trapping, $\int r^{-4}|T\dk^s\psi|^2$ is controlled by $ B^{s}[T\psi]$ (not $B^{s-1}[T\psi]$) and thus there is a loss of derivatives. This explains why we need to combine the elliptic estimate (applied to $\dk^s\psi$)  with Pokhozhaev estimate (applied to $\dk^{s-1}\psi$) to close the analysis. More specifically, we have the following chain of estimates (modulo boundary terms at $\Si_\tau$)
  \begin{align*}
  \int |\chi'\pr_r\dk^s\psi\c T_+\dk^s\psi|&\overset{\text{localized elliptic estimate}}{\les} \BF^{s-1}[T\psi]+\int r^{-4}|\pr\dk^{s-1}\psi|^2,\\
 \int r^{-4}|\pr\dk^{s-1}\psi|^2& \overset{\text{Pokhozhaev estimate}}{\les} \BF^{s-1}[T\psi]+\int r^{-4}|T\dk^{s-1}\psi|^2 \les   \BF^{s-1}[T\psi].   \end{align*}
    \end{remark}
The proof  below follows  the opposite order, i.e we first  prove the Pokhozhaev type identity   in Step 1  below, then the elliptic  type estimate in the far region  in Step 2 and then energy estimate in Step 4.

{\bf Step 1.}    Taking into account that   we control  $\T\psi$    we  first  derive    an adapted    Morawetz (in fact  Pokhozhaev)  type estimate. 
\begin{lemma} 
\lab{le:Pohozaev}
The following estimate holds true for some sufficiently large $r_1\gg 1$
\beq
\lab{eq:Pohozaev}
\bsplit
&\int_{\DD(\tau_0,\tau)}r^{-2}\Big(|\pr_\rt\psi|^2+|T\psi|^2\Big)+r^{-1}|\nab\psi|^2+r^{-4}|\psi|^2\\
&\quad\les \int_{\DD_{\leq r_1}(\tau_0,\tau)}|T\psi|^2+\EFdeg[\psi](\tau_0,\tau)+E[\psi](\tau_0).
\end{split}
\eeq
\end{lemma}
\begin{proof}
As in Proposition  \ref{proposition:Morawetz1}  we choose  $X=\FF(r)\pr_{\rt}$  and 
\beq
\lab{eq:Xandw}
\begin{aligned}
\FF(r)&=1-\frac{B}{r+A},\qquad w(r)=\frac{2}{r+A},\\
 A&=\frac{8a^2}{\sqrt{m^2-a^2}}+7r_+,\qquad B=\frac32(r_++A)\\
\end{aligned}
\eeq

where $\pr_{\rt}$ is the radial derivative in the regular coordinates $(\tau, \rt=r, \tilde{\th}=\th, \tilde{\phi})$ in section \ref{section:adapted-taucoordinates}. We note that $\pr_{\rt}=-e_3+\frac{m^2}{r^2}T$ near $r=r_+$ and $\pr_{\rt}=\pr_r$ for $r\gg 1$.

\begin{remark}The choice of of $A>0$ and $B>0$ are determined by $B-A>r_+$ (required by the positivity of $\AA$ below) and $A-\frac{B}{2}>m$ (required by the positivity of $\UU^{\tau\tau}$ in the far region and also the global positivity of $\UU^{\tilde{\th}\tilde{\th}}, \UU^{\tilde{\phi}\tilde{\phi}}$) and $\frac{B}{r_++A}>1$ (required by $\FF(r_+)<0$ such that the boundary term at the event horizon has a good sign). The two requirements $\frac{B}{r_++A}>1$ and $A-\frac{B}{2}>m$ implies that $1<\frac{B}{r_++A}<c$ with $1<c<2$. We choose $\frac{B}{r_++A}=\frac32$ and thus $A-\frac{B}{2}=\frac{A}{4}-\frac34r_+>m$ requires $A>3r_++4m$. Finally, in order to obtain the positivity of the quadratic terms in $\pr_\rt\psi, \pr_{\tilde{\phi}}\psi$, that is, $\AA\c \UU^{\tilde{\phi}\tilde{\phi}}>\frac{(\WW^{\rt\tilde{\phi}})^2}{4}$, we take $A=\frac{8a^2}{\sqrt{m^2-a^2}}+7r_+$.
\end{remark}
 Repeating the calculation in the proof of Proposition \ref{proposition:Morawetz1} in the adapted coordinates $ (\tau, \rt, \tilde{\th}, \phit) $ of section \ref{section:adapted-taucoordinates}, we obtain with $|q|^2\g^{\at\bt}=\De\pr_{\rt}^{\at}\pr_{\rt}^{\bt}+2|q|^2\g^{\rt\tau}\pr^{(\at}_{\tau}\pr^{\bt)}_{\rt}+2|q|^2\g^{\rt\tilde{\phi}}\pr^{(\at}_{\tilde{\phi}}\pr^{\bt)}_{\rt}+\GG^{\at\bt}$,
\bea
\lab{eq:EE.7.1}
|q|^2\EE[X, w, 0]=\AA|\pr_{\rt}\psi|^2+\UU^{\at\bt}\D_{\at}\psi\c\D_{\bt}\psi+\WW^{\rt\at}\pr_{\at}\psi\c\pr_{\rt}\psi+\VV|\psi|^2
\eea
where,    with  $ \bullet=\tau, \tilde{\phi}$,
\begin{align*}
\AA&=\frac12(\De\pr_{r}\FF-\FF\pr_r\De)+\frac12\De w,\qquad \WW^{\rt\rt}=\WW^{\rt\tilde{\th}}=0,\qquad \WW^{\rt\bullet}=w|q|^2\g^{\rt\bullet}-\FF\pr_{\rt}(|q|^2\g^{\rt\bullet}),\\
\UU^{\at\bt}&=-\frac12\GG^{\at\bt}\pr_r\FF-\frac12\FF\pr_r\big(\GG^{\at\bt}\big)+\frac12w\GG^{\at\bt},\qquad
\VV=-\frac14|q|^2\square_{\g}w.
\end{align*}
With the choice in \eqref{eq:Xandw}, we calculate
\begin{align*}
\AA&=\frac{(r+A+\frac{B}{2})(r-r_-)(r-r_+)}{(r+A)^2}-\frac{(r-(B-A))(r-m)}{r+A}\\\
&\geq \frac{(r-r_-)(r-r_+)}{r+A}-\frac{(r-(B-A))(r-m)}{r+A}=\frac{(B-A-m)r+a^2-(B-A)m}{r+A}\gtrsim 1,\\
\VV&=\frac{(r-m)(r+A)-(r-r_+)(r-r_-)}{(r+A)^3}\gtrsim \frac{1}{r^2}
\end{align*}
and using $\GG^{\tilde{\phi}\tilde{\phi}}=\frac{1}{\sin^2\tilde{\th}}+(\chi^2-1)\frac{a^2}{\De}$ where $\chi=1$   for $r\leq \rt_0$ and $\chi=0$ for $r\geq 2\rt_0$ we further compute
\begin{align*}
\UU^{\tilde{\th}\tilde{\th}}&=\frac{r+A-\frac{B}{2}}{(r+A)^2}\gtrsim \frac{1}{r},\qquad \UU^{\tilde{\phi}\tilde{\phi}}=\frac{1}{\sin^2\tilde{\th}}\frac{r+A-\frac{B}{2}}{(r+A)^2}+(\chi^2-1)O(r^{-3})+2\chi\chi'O(r^{-2})\\
 \UU^{\tau\tau}&\sim (A-\frac{B}{2}-m)\gtrsim 1,\qquad |\UU^{\tau\tilde{\phi}}|\les r^{-1}\quad \text{for}\quad r\gg1.
 \end{align*}
 Finally, using $|q|^2\g^{\rt\tilde{\phi}} =a\chi$ and $|q|^2\g^{\rt\tau}=(r^2+a^2-\frac{m^2\De}{r^2})\chi$ we have
 \[
 \WW^{\rt\tilde{\phi}}=aw\chi -a\FF\chi',\qquad \WW^{\rt\tau}=O(1)\chi+O(r^2)\chi'.
 \]
Then we have
\beq
\lab{eq:quadratic7.1}
\bsplit
\AA|\pr_{\rt}\psi|^2+\WW^{\rt\tilde{\phi}}\pr_\rt\psi\c\pr_{\tilde{\phi}}\psi+\UU^{\tilde{\phi}\tilde{\phi}}|\pr_{\tilde{\phi}}\psi|^2&\geq \AA|\pr_{\rt}\psi|^2+aw\chi\pr_\rt\psi\c\pr_{\tilde{\phi}}\psi+\frac{1}{\sin^2\tilde{\th}}\frac{r+A-\frac{B}{2}}{(r+A)^2}|\pr_{\tilde{\phi}}\psi|^2\\
&+a\chi'O(1)\pr_\rt\psi\c\pr_{\tilde{\phi}}\psi+\Big((\chi^2-1)O(r^{-3})+2\chi\chi'O(r^{-2})\Big)|\pr_{\tilde{\phi}}\psi|^2.
\end{split}
\eeq
 The mixed term $aw\chi\pr_\rt\psi\c\pr_{\tilde\phi}\psi$ can be absorbed 
by  two other diagonal terms in the first line. Indeed
\[
(r+A)^3\det \begin{pmatrix}
\AA & \frac12aw\chi\\
\frac12aw\chi & \displaystyle\frac{1}{\sin^2\tilde\th}
\frac{r+A-\frac B2}{(r+A)^2}
\end{pmatrix}
=(r+A)^3\Big(\AA\c  \frac{1}{\sin^2\tilde{\th}}\frac{r+A-\frac{B}{2}}{(r+A)^2}-(\frac{aw\chi}{2})^2\Big).
\]
Using the lower bound for $\AA$
above, $\sin^{-2}\tilde\th\geq1$, and $0\leq\chi\leq1$, we obtain
\begin{align*}
(r+A)^3\det&\geq  \big((B-A-m)r+a^2-(B-A)m\big)(r+A-\frac{B}{2})-a^2(r+A) \\
&\quad=(B-A-m)r^2+\big((B-A)(A-\frac{B}{2})-\frac{B}{2}m\big)r-a^2\frac{B}{2}-(B-A)(A-\frac{B}{2})m\\
&\quad=(\frac12A+\frac32 r_+-m)r^2+\big(\frac18A^2-\frac34mA-\frac98r_+^2-\frac34mr_+\big)r\\
&\qquad-\frac18mA^2-\frac34a^2A+\frac98mr_+^2-\frac34a^2r_+.
\end{align*}
The polynomial   on the last line is increasing for $r\geq r_+$.
It is therefore enough to evaluate the polynomial  at $r=r_+$ where, using again our choice for $A$ in \eqref{eq:Xandw},  we find that the evaluation of the aforementioned polynomial at $r=r_+$ is $8mr_+^2>0$.
This proves the required determinant bound and thus the positivity of quadratic form in the first line of the right-side of \eqref{eq:quadratic7.1}.
Choosing $\rt_0$ sufficiently
large  we then deduce
\[
\AA|\pr_{\rt}\psi|^2+\WW^{\rt\tilde{\phi}}\pr_\rt\psi\c\pr_{\tilde{\phi}}\psi
+\UU^{\tilde{\phi}\tilde{\phi}}|\pr_{\tilde{\phi}}\psi|^2
\gtrsim |\pr_{\rt}\psi|^2
+\frac{1}{r\sin^2\tilde\th}|\pr_{\tilde{\phi}}\psi|^2.
\]
Back to \eqref{eq:EE.7.1} we deduce, for appropriately large $r_1$,
\beq
\lab{eq:EE-7.1more}
\EE[X,w,0]+\mathbf{1}_{r_+\leq r\leq r_1}|T\psi|^2\gtrsim r^{-2}\big(|\pr_\rt\psi|^2+|T\psi|^2\big)
+r^{-1}|\nab\psi|^2+r^{-4}|\psi|^2.
\eeq

To derive \eqref{eq:Pohozaev}, we integrate \eqref{eq:EE-7.1more} over
$\DD(\tau_0,\tau)$. 
Using $\D^\mu\PP_\mu[X,w]=\EE[X,w,0]$ and Divergence theorem yields
\beq
\lab{eq:EE-7.1'}
\int_{\DD(\tau_0,\tau)}\EE[X,w,0]\,d\mu
=\int_{\Si(\tau_0)}\PP[X,w]\c N_\Si
-\int_{\Si(\tau)}\PP[X,w]\c N_\Si-\int_{\HH(\tau_0,\tau)}\PP[X,w]\c N_\HH.
\eeq

On the horizon, we have $N_\HH=\frac12e_4= \frac{r^2+a^2}{|q|^2} T_+$ and $X=\FF(r_+)(-e_3+\frac{m^2}{r^2}T)=\frac12 e_3-\frac{m^2}{2r^2}T$, and thus
\begin{align*}
\PP[X,w]\c N_\HH&
=\QQ(X,N_\HH)+\frac12w\psi\c N_\HH\psi-\frac14|\psi|^2 N_{\HH}w
=\QQ(X,N_\HH)+\frac12w\psi\c N_\HH\psi\\
&=\frac14|\nab\psi|^2
-\frac{m^2(r^2+a^2)}{2r^2|q|^2}T\psi\c T_+\psi+\frac{r^2+a^2}{2|q|^2}w\psi\c T_+\psi\\
&\geq\frac18|\nab\psi|^2-C|T_+\psi|^2 -\frac{1}{20|q|^2}|\psi|^2.
\end{align*}
where we use the fact that $T$ is a linear combination of $T_+, |q|\nab$ at the event horizon in the last equality. Integrating we deduce\footnote{The last term is controlled by using $\int_{\HH}|\psi|^2\les \int_{\HH}|Z\psi|^2$ for non-axisymmetric solutions.}
\[
-\int_{\HH(\tau_0,\tau)}\PP[X,w]\c N_\HH
\leq C \Fdeg[\psi](\tau_0,\tau).
\]
On  $\Si(\tau)$, since $X\sim \frac12 e_3-\frac{m^2}{2r^2}T$ near the event horizon, we have with $c_0>0$
\begin{align*}
\PP[X,w]\c N_\Si
&=\FF\pr_\rt\psi\c N_\Si\psi
+\frac12w\psi\c N_\Si\psi-\frac14|\psi|^2N_\Si w\\
&=\FF\pr_\rt\psi\c N_\Si\psi
+\frac12w\psi\c N_\Si\psi-\frac14|\psi|^2N_\Si w\\
&\geq c_0|\pr_\rt\psi|^2
-C\left(|e_4\psi|^2+|\nab\psi|^2+|\De|r^{-2}|e_3\psi|^2+r^{-2}|\psi|^2\right).
\end{align*}
Therefore
\[
-\int_{\Si(\tau)}\PP[X,w]\c N_\Si
\leq C\Edeg[\psi](\tau).
\]
Combining these with \eqref{eq:EE-7.1'} and \eqref{eq:EE-7.1more} finishes the proof of   the desired estimate \eqref{eq:Pohozaev}.
\end{proof}

{\bf Step 2.} We now prove an elliptic estimate localized in the far region. Let $\chi_1$ be a nonnegative cutoff such that $\chi_1=1$ for $2\rt_0<r_0/3\leq r\leq 2r_0/3$ and $\chi_{1}=0$ for $r\in(-\infty, r_0/6]\cup [r_0, \infty)$. So we have $\pr_r^k \chi_1 =O(r_0^{-k})$.     Then integrating 
\begin{align*}
\EE[0, \chi_1^2,0]&=|q|^{-2}\Big(\frac12\De\chi_1^2|\pr_r\psi|^2+\frac12 \frac{\chi_1^2}{\De}\GG^{\a\b}\D_\a\psi\c\D_\b\psi-\frac14|q|^2\square_{\g}\chi_1^2 |\psi|^2\Big)\\
&=|q|^{-2}\Big(\frac12\De\chi_1^2|\pr_r\psi|^2+\frac12 \frac{\chi_1^2}{\De}\GG^{\a\b}\D_\a\psi\c\D_\b\psi-\frac14 \pr_r \big(\De \pr_r(\chi_1^2) \big)|\psi|^2\Big)
 \\
&\geq \frac12\frac{\De}{|q|^2}\chi_1^2|\pr_r\psi|^2+\frac14 \chi_1^2 \big|\nab\psi\big|^2-C\chi_1^2|T\psi|^2+\chi_1^2|T\psi|^2-C\mathbf{1}_{r_0/6\leq r\leq r_0}r^{-1}|\psi|^2
\end{align*}
over $\DD(\tau_0,\tau)$ yields
\beq
\lab{eq:ellipticfarregion}
\bsplit
&\int_{\DD_{r_0/3\leq r\leq 2r_0/3}(\tau_0,\tau)}|\pr_r\psi|^2+|\nab\psi|^2+|T\psi|^2\\
&\quad\les\int_{\DD_{r_0/6\leq r\leq r_0}(\tau_0,\tau)}\Big(|T\psi|^2+r^{-2}|\psi|^2\Big)+\Edeg[\psi](\tau_0)+\Edeg[\psi](\tau).
\end{split}
\eeq

{\bf Step 3.} Commutating the equation with $(T,Z)$ and applying the elliptic estimate \eqref{eq:ellipticfarregion} to $(T,Z)\psi$ give
\begin{align*}
&\int_{\DD_{r_0/3\leq r\leq 2r_0/3}(\tau_0,\tau)}|\pr_r (T,Z)\psi|^2+|\nab (T,Z)\psi|^2+|T(T,Z)\psi|^2\\
&\quad\les\int_{\DD_{r_0/6\leq r\leq r_0}(\tau_0,\tau)}|T(T,Z)\psi|^2+r^{-2}|(T,Z)\psi|^2+\Edeg[(T,Z)\psi](\tau_0)+\Edeg[(T,Z)\psi](\tau)\\
&\quad\les B[T\psi](\tau_0,\tau)+\int_{\DD_{r_0/6\leq r\leq r_0}(\tau_0,\tau)}r^{-2}|Z\psi|^2+\Edeg[(T,Z)\psi](\tau_0)+\Edeg[(T,Z)\psi](\tau).
\end{align*}
Combining this with the Pokhozhaev type estimate \eqref{eq:Pohozaev} yields
\begin{align*}
&\int_{\DD_{r_0/3\leq r\leq 2r_0/3}(\tau_0,\tau)}|\pr_r (T,Z)^{\leq1}\psi|^2+|\nab (T,Z)^{\leq 1}\psi|^2+|T(T,Z)^{\leq 1}\psi|^2\\
&\quad\les B[T\psi](\tau_0,\tau)+\int_{\DD(\tau_0,\tau)}r^{-4}|T\psi|^2+\int_{\HH(\tau_0,\tau)}|T\psi|^2+E[(T,Z)^{\leq 1}\psi](\tau_0)+\Edeg[(T,Z)^{\leq 1}\psi](\tau)\\
&\quad \les \BF[T\psi](\tau_0,\tau)+E^1[\psi](\tau_0)+\Edeg^1[\psi](\tau).
\end{align*}
Commutating the equation with $\SS_\aund, \aund=1,2,3,4$ and applying the elliptic estimate \eqref{eq:ellipticfarregion} to $\SS_\aund\psi$ give
\begin{align*}
&\int_{\DD_{r_0/3\leq r\leq 2r_0/3}(\tau_0,\tau)}|\pr_r \SS_\aund\psi|^2+|\nab \SS_\aund\psi|^2+|T\SS_\aund\psi|^2\\
&\quad\les B^1[T\psi](\tau_0,\tau)+\int_{\DD_{r_0/6\leq r\leq r_0}(\tau_0,\tau)}r^{-2}|(ZZ,\OO)\psi|^2+\Edeg^2[\psi](\tau_0)+\Edeg^2[\psi](\tau)\\
&\quad\les B^1[T\psi](\tau_0,\tau)+\int_{\DD_{r_0/6\leq r\leq r_0}(\tau_0,\tau)}r^{-2}|ZZ\psi|^2+\int_{\DD(\tau_0,\tau)}r^{-2}|\pr_\rt\psi|^2+\Edeg^2[\psi](\tau_0)+\Edeg^2[\psi](\tau)
\end{align*}
where we take square of $\pr_r\De\pr_r\psi+\OO\psi$ and integrate by parts in a neighborhood of the region $r_0/6\leq r\leq r_0$ in the last step. Combining this with the Pokhozhaev type estimate \eqref{eq:Pohozaev} (applied to $Z^{\leq 1}\psi$) yields
\[
\int_{\DD_{r_0/3\leq r\leq 2r_0/3}(\tau_0,\tau)}|\pr_r \SS_\aund\psi|^2+|\nab \SS_\aund\psi|^2+|T\SS_\aund\psi|^2\les \BF^1[T\psi](\tau_0,\tau)+E^2[\psi](\tau_0)+\Edeg^2[\psi](\tau).
\]
Proceeding in the same manner we obtain for integers $k_1\geq 1, k_2\geq 0$
\beq
\lab{eq:step3summary}
\bsplit
&\int_{\DD_{r_0/3\leq r\leq 2r_0/3}(\tau_0,\tau)}|\pr_r (T,Z)^{\leq k_1}\OO^{\leq k_2}\psi|^2+|\nab(T,Z)^{\leq k_1}\OO^{\leq k_2}\psi|^2+|T(T,Z)^{\leq k_1}\OO^{\leq k_2}\psi|^2\\
&\quad \les \BF^{k_1+2k_2-1}[T\psi](\tau_0,\tau)+E^{k_1+2k_2}[\psi](\tau_0)+\Edeg^{k_1+2k_2}[\psi](\tau).
\end{split}
\eeq
{\bf Step 4.}  We are now ready to prove \eqref{eq:Proof-Prop.1.6-Intro}. Applying  the standard energy estimate to $\square_{a,m}\psi=0$ with the vectorfield
\beq
 \lab{def:Tring}
\Tring=\chi_2(r)\T_+  +\wt{C}T=\chi_2(r)(T+\frac{a}{r_+^2+a^2}Z)+\wt{C}T
\eeq
 where $\widetilde{C}\gg 1$ is a large constant and $0\leq \chi_2(r)\leq 1$ is a smooth nonnegative cutoff function satisfying $\chi_2=1$ for $r\leq r_0/3$ and $\chi_2=0$ for $r\geq 2r_0/3$. We deduce, with $\QQ=\QQ[\psi]$,
 \beq
 \lab{eq:EFE2-Tring}
\bsplit
\int_{\HH(\tau_0, \tau)}  \QQ(\Tring, N_{\HH} )+\int_{\Si(\tau)} \QQ(\Tring, N_\Si)=\int_{\Si(\tau_0)}  \QQ(\Tring, N_\Si)- \frac 12 \int_{\DD(\tau_0,\tau)} \QQ^{\a\b}\piring_{\a\b}
\end{split}
\eeq
where $\piring$ is the deformation tensor of $\Tring$.
Note that  $ \QQ[\psi](\Tring, N_{\HH} )=\frac{r_+^2+a^2}{|q|^2}\big(|T_+ \psi|^2+\wt{C}T\psi T_+\psi\big)$
thus 
\[
\int_{\HH(\tau_0, \tau)}  \QQ(\Tring, N_{\HH} )\ge \frac12\int_{\HH(\tau_0,\tau)}|T_+\psi|^2-\wt{C}^2\int_{\HH(\tau_0,\tau)}|T\psi|^2.\]
On the other hand, since $T_+=\frac12e_4$ at $r=r_+$, we have (see also \eqref{eq:EFestimates1}) 
\begin{align*}
\QQ(\chi_2\T_+, N_\Si)&\gtrsim -\Big( | e_4\psi|^2+\frac{|\De|}{r^2} |e_3 \psi|^2 + |\nab\psi|^2\Big) \\
\QQ(\T, N_\Si)&\ge c_0\Big( | e_4\psi|^2+\frac{|\De|}{r^2} |e_3 \psi|^2 + |\nab\psi|^2\Big) -C\big(\frac{a^2m^2 }{r^6 }  |\Z\psi|^2+\frac{am}{r^3}|Z\psi\c e_3\psi|\big)\end{align*}
and thus with sufficiently large $\wt{C}$
\[
\int_{\Si(\tau)} \QQ(\Tring, N_\Si)-\Edeg[\psi](\tau)\gtrsim - C(\ep_0)\int_{\Si(\tau)\cap\{r\leq r_0\}}|Z\psi|^2-\ep_0E[\psi](\tau)
\]
where $\ep_0$ is a sufficiently small constant. Therefore
  \begin{align*}
   \int_{\HH(\tau_0,\tau)}  |\T_+  \psi|^2 +\Edeg[\psi](\tau) &\les \ep_0E[\psi](\tau)+C(\ep_0)\int_{\Si(\tau)\cap\{r\leq 2r_0\}}|Z\psi|^2+\int_{\HH(\tau_0,\tau)}|T\psi|^2\\
   &\quad +|\int_{\DD(\tau_0,\tau)} \QQ^{\a\b}\piring_{\a\b} |+\Edeg[\psi](\tau_0).
  \end{align*}
  We next consider bulk term $\int_{\DD(\tau_0,\tau)} \ \QQ^{\a\b}\piring_{\a\b}$ where
\[
\piring_{\a\b}=\Lie_{\Tring } \g_{\a\b}= \widetilde{C}\Lie_\T\g_{\a\b}+\Lie_{ (\chi_2T_+)}\g_{\a\b}= \D_\a \chi_2 (\T_+)_\b+\D_\b \chi_2(\T_+)_\a
\]
 and thus $ \QQ\c \piring =2\chi_2'\frac{\De}{|q|^2} \pr_r \psi \c\T_+\psi$.   Therefore
  \[
  |\int_{\DD(\tau_0,\tau)} \QQ^{\a\b}\piring_{\a\b}| \leq  4 \int_{\DD_{r_0/3 \le r \le 2r_0/3}(\tau_0,\tau)}  |\chi_2'|\Big(|\pr_r\psi|^2+|T\psi|^2+|Z\psi|^2\Big).
  \]        
    and
     \begin{align*}
   \int_{\HH(\tau_0,\tau)}  |\T_+  \psi|^2 +\Edeg[\psi](\tau) &\les  \ep_0E[\psi](\tau)+C(\ep_0)\int_{\Si(\tau)\cap\{r\leq 2r_0\}}|Z\psi|^2+\int_{\HH(\tau_0,\tau)}|T\psi|^2\\
   &\quad + \int_{\DD_{r_0/3 \le r \le 2r_0/3}(\tau_0,\tau)}  |\chi_2'|\Big(|\pr_r\psi|^2+|T\psi|^2+|Z\psi|^2\Big)+\Edeg[\psi](\tau_0). 
  \end{align*}
Commutating the equation with $(T,Z)^{\leq k_1}\OO^{\leq k_2}$ and applying  the above estimate  to $(T,Z)^{\leq k_1}\OO^{\leq k_2}\psi$ yield
         \beq
      \lab{eq:cutoffenergy}
      \bsplit
   &\int_{\HH(\tau_0,\tau)}  |\T_+ (T,Z)^{\leq k_1}\OO^{\leq k_2} \psi|^2 +\Edeg[(T,Z)^{\leq k_1}\OO^{\leq k_2}\psi](\tau)\\
    &\quad\les \ep_0E^{k_1+2k_2}[\psi](\tau)+C(\ep_0)\int_{\Si(\tau)\cap\{r\leq 2r_0\}}|Z\dk^{k_1+2k_2}\psi|^2+F^{k_1+2k_2-1}[T\psi](\tau_0,\tau)+ \Edeg^{k_1+2k_2}[\psi](\tau_0)\\
   &\quad + \int_{\DD_{r_0/3 \le r \le 2r_0/3}(\tau_0,\tau)}  |\chi_2'|\Big(|\pr_r(T,Z)^{\leq k_1}\OO^{\leq k_2}\psi|^2+|T(T,Z)^{\leq k_1}\OO^{\leq k_2}\psi|^2+|Z(T,Z)^{\leq k_1}\OO^{\leq k_2}\psi|^2\Big). 
   \end{split}
       \eeq
       Combining \eqref{eq:cutoffenergy} with \eqref{eq:step3summary}, using Lemmas \ref{Lemma:calculuslemma} and \ref{lem:higherordercalculuslemma} and choosing $\widetilde{C}\gg C(r_0)$, we derive for $s\geq 2$
      \beq
      \bsplit
     \EFdeg^s[\psi](\tau_0,\tau) &\les \sum_{k_1+2k_2\leq s}\int_{\HH(\tau_0,\tau)}  |\T_+ (T,Z)^{\leq k_1}\OO^{\leq k_2} \psi|^2 +\Edeg[(T,Z)^{\leq k_1}\OO^{\leq k_2}\psi](\tau_0,\tau)\\
    &\les  \ep_0E^s[\psi](\tau)+C(\ep_0)\int_{\Si(\tau)\cap\{r\leq r_0\}}|Z\dk^{s}\psi|^2+\BF^{s-1}[T\psi](\tau_0,\tau)+E^{s}[\psi](\tau_0)    \end{split}
      \eeq
 This ends the proof of  \eqref{eq:Proof-Prop.1.6-Intro} and therefore the proof of Theorem \ref{Prop.1.6-Intro}.

\subsection{Proof of  Theorem \ref{Thm:Morawetz2}}
The goal of this section is to prove Theorem \ref{Thm:Morawetz2}.
\begin{proof}
We sketch the proof as follows.

{\bf Step 1.}
     Start with the first conditional Morawetz estimate \eqref{eq:Thm-Morawetz1}. For $s\geq s_0$
    \beq\lab{eq:oldMorawetz}
    \BPEF^s[\psi](\tau_0, \tau)\les \EFdeg[(e_3,e_4,r\nab)^{\leq s}\psi](\tau_0,\tau)+E^s[\psi](\tau_0)+\NN^s[\psi, N](\tau_0, \tau).
    \eeq
    {\bf Step 2.}
    Combining \eqref{eq:oldMorawetz} with the estimate \eqref{eq:Proof-Prop.1.6-Intro} in Theorem \ref{Prop.1.6-Intro} and taking $r_0$ sufficiently large, we derive for $s\geq s_0+1$
    \beq
    \lab{eq:reducetoT}
    \bsplit
    \BPEF^s[\psi](\tau_0, \tau)&\les   \BF^{s-1}[\T\psi] (\tau_0, \tau)+ \int_{\Si(\tau)\cap\{r\leq r_0\}}|\dk^{s} Z\psi|^2 \\
    &\quad+E^s[\psi](\tau_0)+\NN^s[\psi, N](\tau_0, \tau)\\
    &\les  \EFdeg[(e_3, e_4, r\nab)^{s-1}T\psi] (\tau_0, \tau)+ \int_{\Si(\tau)\cap\{r\leq r_0\}}|\dk^{s} Z\psi|^2 \\
    &\quad+E^s[\psi](\tau_0)+\NN^s[\psi, N](\tau_0, \tau).
          \end{split}
    \eeq
    Proceeding iteratively, we derive for $s\geq s_0+3$
     \beq
    \lab{eq:reducetoT^3}
    \bsplit
    \BPEF^s[\psi](\tau_0, \tau)    &\les  \EFdeg[(e_3, e_4, r\nab)^{s-3}T^3\psi] (\tau_0, \tau)+ \int_{\Si(\tau)\cap\{r\leq r_0\}}|\dk^{s} Z\psi|^2 \\
    &\quad+E^s[\psi](\tau_0)+\NN^s[\psi, N](\tau_0, \tau).
          \end{split}
    \eeq
          {\bf Step 3.}   Using the standard  $\T$ energy  identity in  \eqref{eq:Festimates}   
	 and the definition  of  the degenerate energy  quantity  $\Edeg[\psi]$   in \eqref{eq:Bdegnorm}
   and  the inhomogenuous quantity $\NN[\psi, N]$ in \eqref{eq:NN-psi-quantity} we derive
	\begin{align*}
	\int_{\Si(\tau)} \QQ[\psi](\T, N_\Si) &=\int_{\HH(\tau_0, \tau)} -\QQ(\T, N_\HH) +\int_{\Si(\tau_0)} \QQ[\psi](\T, N_\Si) -\int_{\DD(\tau_0, \tau)} \T\psi \c N\\
	&= -\int_{\HH(\tau_0, \tau)} \frac{r^2+a^2}{|q|^2}T\psi \c  T_+\psi + \int_{\Si(\tau_0)} \QQ[\psi](\T, N_\Si) +\int_{\DD(\tau_0, \tau)} \T\psi \c N\\
	&\les\int_{\HH(\tau_0,\tau)}|T\psi\c T_+\psi| +E[\psi](\tau_0) +\int_{\DD(\tau_0, \tau)} |\T\psi \c N|.
	\end{align*}
	On the other  hand, according to  \eqref{eq:EFestimates1} of Lemma   \ref{lemma:Energy1}, 
	we have
	\[
\QQ[\psi](\T, N_\Si)\ge c_0\Big( | e_4\psi|^2+\frac{|\De|}{r^2} |e_3 \psi|^2 + |\nab\psi|^2\Big) -C\big(\frac{a^2m^2 }{r^6 }  |\Z\psi|^2+\frac{am}{r^3}|Z\psi\c e_3\psi|\big).
\]
Therefore, taking $r_0$ sufficiently large
\beq\lab{eq:controlofE}
\bsplit
\Edeg[\psi](\tau)&\les \int_{\HH(\tau_0,\tau)}|T\psi\c T_+\psi| + \int_{\Si(\tau)} \big(\frac{a^2m^2 }{r^6 }  |\Z\psi|^2+\frac{am}{r^3}|Z\psi\c e_3\psi|\big)\\
&\quad +E[\psi](\tau_0) +\int_{\DD(\tau_0, \tau)} |\T\psi \c N|\\
&\les \ep \EF[\psi](\tau_0,\tau) +\ep^{-1}\Fdeg[\psi](\tau_0,\tau)+ \ep^{-1}\int_{\Si(\tau)\cap\{r\leq r_0\}}|\Z\psi|^2   \\
&\quad+E[\psi](\tau_0)+\int_{\DD(\tau_0, \tau)} |\T\psi \c N|
\end{split}
\eeq
where $\ep$ is a sufficiently small number.

{\bf Step 4.} To control the flux at the event horizon, we need to use the estimate
\beq
\lab{eq:Flux}
\bsplit
 \Fdeg[ T^3\psi](\tau_0, \tau) & \les
\int_{\tau}^{\tau+1} E^3_{\leq r_0}[\psi](s) ds +\ep_0 \BPEF^3[\psi](\tau_0, \tau) \\
 & \quad +E^3[\psi](\tau_0)+\NN^3[\psi, N](\tau_0, \tau).
 \end{split}
\eeq
This is a highly non trivial   estimate,   which we  present in \cite{He-K2},  based on   new physical space  adaptations of the  
transformation technique used by Whiting in the   proof of  his    mode stability result  \cite{W}.

	{\bf Step 5.} Combining   \eqref{eq:reducetoT} with $s=s_0+3$ applied to $T\psi$, \eqref{eq:controlofE} and \eqref{eq:Flux} after commutation with $\T, \Z, \OO$, and using  Lemmas \ref{Lemma:calculuslemma} and \ref{lem:higherordercalculuslemma}, we derive
\begin{align*}
\BPEF^{s_0+3}[\psi](\tau_0,\tau)&\les  \int_{\Si(\tau_0)\cap\{r\le 	 r_0\}}|\dk^{s_0+3}\Z\psi|^2+\int_{\tau}^{\tau+1}E^{s_0+3}_{\leq r_0}[\psi](s)\,ds\\
&\quad+ E^{s_0+3}[\psi](\tau_0) + \NN^{s_0+3}[\psi, N](\tau_0, \tau).
\end{align*}
	The estimates for $s\geq s_0+4$
	\begin{align*}
	\BPEF^s[\psi](\tau_0,\tau)&\les \int_{\Si(\tau_0)\cap\{r\le 	 r_0\}}|\dk^{s}\Z\psi|^2+\int_{\tau}^{\tau+1} E^{s}_{\leq r_0}[\psi](s)\,ds\\
&\quad+ E^{s}[\psi](\tau_0) + \NN^s[\psi, N](\tau_0, \tau)		
	\end{align*}
	can then be derived   by the standard procedure of commutation with $\T, \Z$ and  the Lemma \ref{lem:higherordercalculuslemma}.
	
	{\bf Step 6.}  Using the standard $T$-energy identity in step 3, we obtain
   \beq\lab{eq:Z}
   \bsplit
   \Edeg[\psi](\tau)+\int_{\HH(\tau_0, \tau)}|T_+\psi|^2&\les \ep E[\psi](\tau)+ \ep^{-1}\int_{\Si(\tau)\cap\{r\leq r_0\}}|\Z\psi|^2 +\int_{\HH(\tau_0, \tau)}|Z\psi|^2     \\
&\quad+E[\psi](\tau_0)+\int_{\DD(\tau_0, \tau)} |\T\psi \c N|.
\end{split}
\eeq
Combining Lemmas \ref{Lemma:calculuslemma} and \ref{lem:higherordercalculuslemma} with \eqref{eq:Z}, we derive for $s\geq s_0+3$
\begin{align*}
\int_{\tau}^{\tau+1}E^s_{\leq r_0}[\psi](s)\,ds&\les \sup_{s\in[\tau,\tau+1]}E^s_{\leq r_0}[\psi](s)\les \sup_{s\in[\tau,\tau+1]}E^s[\psi](s)\\
&\les F^{s-1}[Z\psi](\tau_0, \tau)   + \int_{\Si(\tau)\cap\{r\leq r_0\}}|\dk^s\Z\psi|^2+E^s[\psi](\tau_0) + \NN^s[\psi, N](\tau_0, \tau)
\end{align*}
and thus for $s\geq s_0+4$
\begin{align*}
	\BPEF_p^s[\psi](\tau_0,\tau)&\les \int_{\Si(\tau)\cap\{r\le 	 r_0\}}|\dk^s\Z\psi|^2+F^{s-1}[Z\psi](\tau_0,\tau)\\
&\quad+ E^s[\psi](\tau_0) + \NN^s[\psi, N](\tau_0, \tau)	\\
&\les \int_{\Si(\tau)\cap\{r\le 	 r_0\}}|\dk^s\Z\psi|^2+ \int_{\tau}^{\tau+1}\int_{\Si(s)\cap\{r\le 	 r_0\}}|\dk^s\Z\psi|^2\,ds\\
&\quad+ E^s[\psi](\tau_0) + \NN^s[\psi, N](\tau_0, \tau).	
	\end{align*}
This finishes the  proof of the  conditional Morawetz-energy  estimate \eqref{eq:Thm-Morawetz2}.
\end{proof}





\section{Proof of Theorem \ref{Thm:Morawetz3}}
\lab{section:Proof of Thm-Morawetz3}


The proof of Theorem \ref{Thm:Morawetz3} uses a
    continuity argument\footnote{A similar argument was used in \cite{DRS}, in the microlocalized setting of that paper.}, based on the expectation that the local energy quantity  on the right hand side of \eqref{eq:Thm-Morawetz2} converges to $0$ as $\tau\to \infty$. Since the continuity argument loses derivatives we need first to refine the estimate
     \eqref{eq:Thm-Morawetz2}. For simplicity of notation, we introduce the local (in time and space) energy quantity
     \beq
     \lab{eq:defofLE}
     \LE[\psi](\tau):=\int_{\Si(\tau)\cap\{r\le      r_0\}}|\psi|^2+\int_{\tau}^{\tau+1} \int_{\Si(s)\cap\{r\leq r_0\}}|\psi|^2 ds     \eeq.

\begin{proposition}
    \lab{Prop:Main-quantitative-estim} For  solutions of   $\square_{a,m}\psi=N$  with  $|a|/m <1$ and $s\ge s_0$, we have
    \beq
    \lab{eq:Morawetz-improved1}
    \bsplit
    \BPEF^{s}[\psi](\tau_0, \tau) &\les  \LE[\dk^4 \Z^{\leq s-3}\psi](\tau)   + E_p^{s}[\psi](\tau_0)+\NN^s[\psi, N](\tau_0,\tau).
\end{split}
\eeq
\end{proposition}
\begin{proof}
The proof is based on the estimate \eqref{eq:Thm-Morawetz2} of Theorem \ref{Thm:Morawetz2} and Lemmas \ref{Lemma:calculuslemma} and \ref{lem:higherordercalculuslemma}. Using Lemmas \ref{lem:higherordercalculuslemma}, we derive
\beq\lab{eq:BEFs-s+1}
    \BPEF^{s}[\psi](\tau_0,\tau)\les \BPEF^{s_0+4}_p[(T,Z)^{\leq s-s_0-4}\psi](\tau_0,\tau)+E^{s}[\psi](\tau_0)+\NN^{s}[\psi,N](\tau_0,\tau)
        \eeq
According to \eqref{eq:Thm-Morawetz2}
\[
 \BPEF^{s_0+4}[(T,Z)^{\leq s-s_0-4}\psi](\tau_0,\tau)\les  \LE[\dk^{\le s_0+4} (\T, \Z)^{\leq s-s_0-4}    Z\psi](\tau) + E^{s}[\psi](\tau_0)+\NN^{s}[\psi,N](\tau_0, \tau).
 \]
Using finite in time energy estimate, we note that
 \[
 \LE[\dk^{\le s_0+4} (\T, \Z)^{\leq s-s_0-4}    Z\psi](\tau)\les E^{s_0+4}[(T,Z)^{\leq s-s_0-5}Z\psi](\tau)\les \BPEF^{s_0+4}[(T,Z)^{\leq s-s_0-5}Z\psi].
   \]
   Therefore
   \[
    \BPEF^{s_0+4}[(T,Z)^{\leq s-s_0-4}\psi](\tau_0,\tau)\les \BPEF^{s_0+4}_p[(T,Z)^{\leq s-s_0-5}Z\psi]+ E^{s}[\psi](\tau_0)+\NN^{s}[\psi,N](\tau_0, \tau).
      \]
    Repeating the argument we deduce
\[
\BPEF^{s_0+4}[(\T, \Z)^{\leq s-s_0-4}\psi](\tau_0, \tau) \les  \BPEF^{s_0+4}_p [\Z^{\le s-s_0-4}\psi](\tau_0, \tau)+ E^{s}[\psi](\tau_0)+\NN^{s}[\psi,N](\tau_0, \tau).
\]
Thus, in view of \eqref{eq:Thm-Morawetz2},
\[
\BPEF^{s_0+4}_p[(\T, \Z)^{\le s-s_0-4}\psi](\tau_0, \tau) \les   \LE[\dk^{s_0+4}Z^{\le s-s_0-3}\psi](\tau) + E^{s}[\psi](\tau_0)+\NN^{s}[\psi,N](\tau_0, \tau).
\]
Finally, using \eqref{eq:BEFs-s+1} we conclude that
\[
\BPEF^s[\psi](\tau_0, \tau) \les    \LE[\dk^{s_0+4}Z^{s-s_0-3}\psi](\tau) + E^{s}[\psi](\tau_0)+\NN^{s}[\psi,N](\tau_0, \tau).
\]
as stated.
\end{proof}

\begin{definition}
We say that a complex solution of $ \square_{a,m}\psi=N$ is $\Z$-equivariant\footnote{Note that this implies that $N$ is also $Z$-equivariant, $ZN=-i \ell N$.} i.e. if $Z\psi=-i \ell \psi $.
\end{definition}
\begin{corollary}
Under the same assumptions as in Theorem \ref{Thm:Morawetz2} with $s\geq s_0+4$, for any $\Z$-equivariant solution,
\beq
\lab{eq:Main-quantitative-estim2-inhom}
\BPEF^{s}[\psi](\tau_0, \tau)\les  \ell^{2s-2s_0-6}\LE[\dk^{s_0+4}\psi](\tau)+E^{s}[\psi](\tau_0)+ \NN^{s} [\psi,  N](\tau_0, \tau).
\eeq
\end{corollary}
  We are now ready to prove the global Morawetz Theorem \ref{Thm:Morawetz3} which we rewrite below.
\begin{theorem}
    \lab{Thm:globalMorawetz}
    The following global Morawetz estimate\footnote{Recall that the inequality sign $\les$ is the same as $\le C$ with $C$ a universal constant independent of $\ell$.} holds true in the domain $\DD(\tau_0, \infty)$ for solutions of $\square_{a,m} \psi=N$, $|a|/m<1$,
    $s\ge s_0+8$, for which $E^{s_0+8}_p[\psi](\tau_0) + \NN_\de^{s_0+8}[N] (\tau_0, \infty) <\infty$ for some $0<\de\leq 1$,
    \[
    \BPF^s[\psi](\tau_0, \infty)\les E^s[\psi](\tau_0)+ \NN^{s} [\psi,  N](\tau_0, \infty).
    \]
\end{theorem}
\begin{proof}
    By a simple orthogonality argument it suffices to prove the result for $Z$-equivariant solutions. We thus assume in what follows that $Z\psi=-i \ell \psi$ which allows us to use the estimate \eqref{eq:Main-quantitative-estim2-inhom}. We then proceed by a continuity argument: we assume that the statement of the theorem holds for all $Z$-equivariant solutions of $\square_{a,m}\psi=N$ with $a\le a_0$, and show that the same holds for $a>a_0$ close to $a_0$. The key
    point is that we can write
    $\square_{a,m} \psi=N$, $a>a_0$, in the form, see Lemma \ref{Lemma;RHS},
    \[\
    \square_{a_0, m}\psi\approx N+N_{a_0,a},\qquad
    N_{a_0,a}
    \approx  (a-a_0)r^{-2}  (e_3,e_4,\nab) \dk^{\le 1}\psi,
    \]
    where the loss of derivatives on the right hand side can be handled using the gain of derivative estimates of \eqref{eq:Main-quantitative-estim2-inhom}.

    According to \eqref{eq:Main-quantitative-estim2-inhom}, we have, for $Z$ equivariant solution of $\square \psi=N$, with $s\ge s_0+4$, $\tau\ge \tau_0$, for the entire range $|a|/ m <1$,
    \beq
    \lab{eq:continuity1'}
    \bsplit
    \BPEF_{p}^{s}[\psi](\tau_0, \tau)&\les
    \ell^{2s-2s_0-6 } \LE[\dk^{s_0+4}\psi](\tau)   + E^{s}[\psi](\tau_0) + \NN^{s}[\psi, N](\tau_0, \tau)   .
\end{split}
\eeq
Based on \eqref{eq:continuity1'} we derive the following.
\begin{lemma}
    \lab{Lemma:*}
    Given a solution of $\square \psi=N$, with $Z\psi=-i\ell \psi$, which verifies the assumption
    \beq
    (*)  \qquad \qquad\qquad \qquad \qquad \qquad  \int_{\tau_0}^\infty  d\tau\int_{\Si_{\le   r_0}(\tau)}|\dk^{s_0+4}\psi|^2 <\infty \qquad \qquad \qquad \qquad\quad
    \eeq
    we have for $s\geq s_0+4$
    \beq
    \lab{eq:continuity2-F}
    \bsplit
    \BPF^{s} [\psi](\tau_0, \infty) \les  E^{s}[\psi](\tau_0)+
    \NN^{s}[ \psi, N](\tau_0,\infty).
\end{split}
\eeq
where $\NN^{s}[\psi, N](\tau_0,\infty)=\limsup_{\tau\to \infty} \NN^{s}[\psi,N](\tau_0,\tau)$.
\end{lemma}
\begin{proof}
In view of (*) there exists a sequence $\tau_i\to \infty$ such that $ \LE[ \dk^{s_0+4}\psi](\tau_i) \to 0$. Plugging this information on the right hand side of \eqref{eq:continuity1'} we deduce,
\[
\BPEF^s[\psi](\tau_0, \tau_i) \les \ell^{2s-2s_0-6 } \LE[ \dk^{s_0+4}\psi](\tau_i)+ E^{s}[\psi](\tau_0) +
\NN^{s}[ \psi, N](\tau_0,\tau_i).
\]
Hence,
passing to the limit, for all $s\ge s_0+4$
\[
\BPF^s[\psi](\tau_0, \infty ) \les  E^{s}[\psi](\tau_0)+
\NN^{s}[ \psi, N](\tau_0,\infty)
\]
as stated.
\end{proof}
To prove Theorem \ref{Thm:globalMorawetz} we show by a continuity argument that $(*)$ holds true for $\ell$-equivariant solutions of $\square_{a,m}\psi=N$ for the entire range $|a|/m < 1$. This implies, in view of Lemma \ref{Lemma:*}, that the estimate
$ B^s[\psi](\tau_0, \infty)\les E^s[\psi](\tau_0)
+\NN^s[\psi,N](\tau_0,\infty)$, for $s\ge s_0+8$ also holds true.

We proceed in steps as follows.

{\bf Step 1.} We first check that the estimate $(*)$ holds true for $Z$-equivariant solutions of $\square_{a, m} \psi=N$, for small values of $|a|/m$. In view of the remark above this is a consequence of the Morawetz-energy estimates derived in \cite{GKS}.

{\bf Step 2.} It is straightforward to check that the interval of $|a|/m$ for which $(*)$ holds true is closed.

{\bf Step 3.} We show that the interval of $|a|/m$ for which $(*)$ holds true is open.
More precisely, we assume that $(*)$ holds at $a=a_0$ and show that it also holds for $|a-a_0|$ sufficiently small. This is based on the following.
\begin{proposition}
\lab{prop:continuity-main}
Consider solutions $\psi $ of $\square_{a,m}\psi=N$ verifying $\Z^2\psi=-\ell^2 \psi$ for which $E^{s_0+8}[\psi](\tau_0) + \NN_\de^{s_0+8}[N] (\tau_0, \infty) <\infty$ for some $0<\de\leq 1$.
Assume that $(*)$ holds true for $a\le a_0$. Then $ (*) $ holds true for all $a> a_0$ sufficiently close to $a_0$.
\end{proposition}
\begin{proof}

We write $\square_{a,m} \psi=N$, $a>a_0$ in the form
\beq
\square_{a_0, m}\psi=\frac{|q_{a}|^2}{|q_{a_0}|^2}N+N_{a_0,a},\quad N_{a_0, a}:=|q_{a_0}|^{-2}\big(|q_{a_0}|^2\square_{a_0,m}-|q_{a}|^2\square_{a,m} \big)\psi,\quad |q_{a}|^2:=r^2+a^2\cos^2\th.
\eeq
Since $(*)$ is verified at $a=a_0$ we can apply
\eqref{eq:continuity2-F} to the equation
$\square_{a_0, m}\psi=N+N_{a_0, a}. $
We deduce\footnote{Note that the frame and derivatives are measured relative to the metric $g_{a_0, m}$.}, for all $s \ge s_0+4$,
\[
\BPF^s[\psi](\tau_0, \infty) \les  E^s[\psi](\tau_0)+ \NN^{s}[ \psi,  N_{a_0, a}](\tau_0,\infty)+  \NN^{s}[ \psi,  N](\tau_0,\infty)
\]
To finish the proof of Proposition \ref{prop:continuity-main} we need the estimates
\beq
\lab{eq:continuity-main}
\NN^{s}[ \psi, N_{a_0,a}](\tau_0,\infty)\les|a-a_0| B^{s+2 }[\psi](\tau_0, \infty).
\eeq
whose proof we delay to Lemma \ref{Lemma;RHS}.
Assuming \eqref{eq:continuity-main} we deduce
\beq
\lab{eq:continuity5}
\BPF^s[\psi](\tau_0, \infty) \les  E^s[\psi](\tau_0)+|a-a_0| B^{s+2}[\psi](\tau_0, \infty)+  \NN^{s}[ \psi,  N](\tau_0,\infty).
\eeq
On the other hand in view of the estimate
\eqref{eq:Main-quantitative-estim2-inhom},
\[
\BPEF^{s+2}[\psi](\tau_0, \tau)\les  \ell^{2s-2s_0-2}\LE[ \dk^{s_0+4}\psi](\tau)+E^{s+2}[\psi](\tau_0)+ \NN^{s+2} [\psi,  N](\tau_0, \tau).
\]
Integrating by parts in $\tau$
\[
\int_{\Si(\tau)\cap\{r\leq r_0\}}|\dk^{s_0+4}\psi|^2\les \int_{\Si(\tau_0)\cap\{r\leq r_0\}}|\dk^{s_0+4}\psi|^2  + B^{s_0+5}[\psi](\tau_0, \tau)
\]
Hence
\[
\BPEF^{s+2}[\psi](\tau_0, \tau)\les  \ell^{2s-2s_0-2} B^{s_0+5}[\psi](\tau_0,\tau)+E^{s+2}[\psi](\tau_0)+ \NN^{s+2} [\psi,  N](\tau_0, \tau).
\]
Recall from section \ref{section:NN-quantities} that
$\NN^{s+2}[\psi,N](\tau_0,\tau)$ contains the mixed contribution
 \[
 \sum_{k\leq s+2}\left|
 \int_{\DD(\tau_0,\tau)}(\T,\Rhat, r^{-2}\Z, r^{-1})\dk^k\psi\c\dk^kN
 \right|.
 \]
Applying Cauchy--Schwarz and   integrating by parts in $T,Z$ in the trapping region,  we easily derive the estimate
 \begin{align*}
  & \sum_{k\leq s+2}\left|
  \int_{\DD(\tau_0,\tau)}(\T,\Rhat, r^{-2}\Z, r^{-1})\dk^k\psi\c\dk^kN
  \right|\\
  &\quad\les \Big(B^{s+2}[\psi](\tau_0,\tau)+\int_{\DD_{\ge r_0}(\tau_0,\tau)}r^{-1-\de}|(e_3, e_4, \nab)\dk^{s+2}\psi|^2+r^{-3-\de}|\dk^{s+2}\psi|^2\Big)^{1/2}\Big(\NN_\de^{s+3}[N](\tau_0,\tau)\Big)^{1/2}\\
  &\quad\les \ep \BEF^{s+2} [\psi](\tau_0,\tau)
  +\ep^{-1} \NN_\de^{s+3}[N](\tau_0,\tau).
 \end{align*}
   where we use the remark right after Theorem \ref{Thm:MainMorawetz} in the second inequality. Thus
  \[
\BPEF^{s+2}[\psi](\tau_0, \tau)\les  \ell^{2s-2s_0-2}B^{s_0+5}[\psi](\tau_0, \tau)+E^{s+2}[\psi](\tau_0)+ \NN_\de^{s+3} [  N](\tau_0, \tau).
\]
Passing to the limit,
 \beq
  \lab{eq:continuity6}
\BPEF^{s+2}[\psi](\tau_0, \infty)\les  \ell^{2s-2s_0-2}B^{s_0+5}[\psi](\tau_0, \infty)+E^{s+2}[\psi](\tau_0)+ \NN_\de^{s+3} [  N](\tau_0, \infty).
\eeq
Therefore, back to \eqref{eq:continuity5},
\[
\BPF^s[\psi](\tau_0, \infty) \les  E^s[\psi](\tau_0)+|a-a_0|\Big( \ell^{2s-2s_0-2}B^{s_0+5}[\psi](\tau_0, \infty)+E^{s+2}[\psi](\tau_0)+ \NN_\de^{s+3} [ N](\tau_0, \infty)\Big)+\NN_\de^{s+1} [ N](\tau_0, \infty).
\]
For fixed $\ell$ and $|a-a_0|\ell^{2s-2}$ sufficiently small and $s\ge s_0+5 $ we deduce
\[
\BPF^s[\psi](\tau_0, \infty) \les  E^s[\psi](\tau_0) + |a-a_0|\Big( E^{s+2}[\psi](\tau_0)+ \NN_\de^{s+3} [ N](\tau_0, \infty)\Big)+\NN_\de^{s+1} [ N](\tau_0, \infty).
\]
Taking $s=s_0+5$, the assumption
$E^{s_0+7}[\psi](\tau_0)+ \NN_\de^{s_0+8} [ N](\tau_0, \infty)<\infty$
therefore gives
\beq
 \int_{\tau_0}^\infty  d\tau\int_{\Si_{\le   r_0}(\tau)}|\dk^{s_0+4}\psi|^2 \le B^{s_0+5}[\psi](\tau_0, \infty)<\infty.
\eeq
This proves Proposition \ref{prop:continuity-main}.
\end{proof}
Thus all three steps of the continuity argument have been verified, which
ends the proof of Theorem \ref{Thm:globalMorawetz}.
\end{proof}


\subsection{Proof of Estimate \eqref{eq:continuity-main}}

The proof of the estimate is based on the definition of the quantity $\NN^s_\de[ N]$ in section \ref{section:NN-quantities}, and the following lemma.
\begin{lemma}
\lab{Lemma;RHS}
The expression $N_{a_0, a}:=|q_{a_0}|^{-2}\big(|q_{a_0}|^2\square_{a_0,m}-|q_{a}|^2\square_{a,m} \big)\psi$ verifies the bound
\[
\big|N_{a_0,a} \big| \les    O(r^{-2})  |a-a_0|\,  |(e_3,e_4,\nab)\dk^{\le 1}\psi|.
\]
Consequently,
\[
\NN^s[\psi, N_{a_0,a}](\tau_1, \tau_2)\les  |a-a_0| B^{s+2}[\psi](\tau_1, \tau_2).
\]
\end{lemma}
\begin{proof}
The estimate is immediate in a compact region
$r\le r_0$ from the expression \eqref{eq:decompose-square}.
For $r\ge r_0$, with $r_0$ sufficiently large, since
\[
|q_{a}|^2\square_{a,m} \psi=-\frac{(r^2+a^2)^2}{\De}\That^2+\pr_r\de\pr_r+\OO,
\]
it follows that 
\begin{align*}
|q_{a_0}|^2\square_{a_0,m}-|q_{a}|^2\square_{a,m} &=O(|a_0-a|)TT+O(|a_0-a|)TZ+O(|a_0-a|r^{-2})ZZ+O(|a_0-a|)\pr_r^2.
\end{align*}
According to $\pr_r=\frac12(\frac{|q|^2}{\De}e_4-e_3)$
 and \eqref{eq:TZ-frame}, for $r \ge r_0$ sufficiently large,
\begin{align*}
\T &= \frac{1}{2}\left(e_4+\frac{\Delta}{|q|^2}e_3 -2a\Re(\Jk)^be_b\right) =  O(1) e_4+ O(1)  e_3 +O(r^{-1} )\nab, \\
\Z &= (r^2+a^2)\Re(\Jk)^be_b-\frac 1 2  a(\sin\th)^2 \big( e_4+\frac{\De}{|q|^2} e_3\big)= O(  r) \nab+  O(1) e_4+ O(1)  e_3,
\end{align*}
we deduce
\begin{align*}
N_{a_0, a}=|q_{a_0}|^{-2}\big(|q_{a_0}|^2\square_{a_0,m}-|q_{a}|^2\square_{a,m} \big)\psi=O(|a_0-a|)r^{-2}(e_3,e_4,\nab)\dk^{\le 1}\psi.
\end{align*}
Recalling the definition of $\NN_\de^s, B^s $ quantities we deduce,
\[
\NN^{s}[ N_{a_0,a}](\tau_1,\infty)\les |a-a_0|^2  \int_{\DD(\tau_1, \infty)} r^{-4}  |(e_3,e_4,\nab)\dk^{\leq s+1} \psi|^2 \les  |a-a_0|^2 B^{s+2}[\psi] (\tau_1,\infty).
\]
Also,
\begin{align*}
\Big|\int_{\DD(\tau_1, \infty)}(T,\Rhat, r^{-2}Z, r^{-1})\dk^{\le s}\psi \c\dk^{\le s}N_{a_0,a}\Big|&\les |a-a_0|  \int_{\DD(\tau_1, \infty)}
r^{-2} \big| (T,\Rhat, r^{-2}Z, r^{-1})\dk^{\le s}\psi \big| \big| (e_3,e_4,\nab) \dk^{\le s+1 }\psi\big|\\
 &\les  |a-a_0| B^{s+2}[\psi] (\tau_1,\infty)
\end{align*}
Thus,
\[
\NN^{s}[\psi, N_{a_0,a}](\tau_1,\infty) \les |a-a_0|  B^{s+2}[\psi] (\tau_1,\infty).
\]
as stated.
\end{proof}

\section{Energy estimates}
\lab{section:EnergyEstim}

The goal of this section is to prove the result stated in Theorem \ref{Thm:Morawetz4} which we restate as follows.
\begin{theorem}[Conditional Energy]
\lab{Thm:Morawetz4'}
Under the assumption $|a|/m <1$, $s\ge 0$, we have
\beq\lab{eq:Thm-Morawetz4'}
E^s[\psi](\tau_2)\les  E^s[\psi](\tau_1)+ \BP^s[\psi] (\tau_1, \tau_2) +\NN^s[N](\tau_1, \tau_2).
\eeq
\end{theorem}






\begin{proof}
 We choose a smooth vectorfield $\Tring $ as follows
 \beq
 \Tring=\begin{cases}
 \That, \qquad &r_+\le r \le \rhat_1-2\de_{trap}\\
 \frac{r^2+a^2}{\sqrt{\De}}\That, \qquad &\rhat_1-\de_{trap}\le r \le \rhat_2+\de_{trap}\\
 \T,\qquad   &\rhat_2+2\de_{trap} \le r
 \end{cases},
 \eeq
 which is everywhere timelike and Killing for $r\geq \rhat_2+2\de_{trap}$.
 We deduce
 \begin{align*}
&\int_{\Sigma_{\tau_2}}\QQ[\psi](\mathring{T}, N_\Sigma)\,+\int_{\HH(\tau_1, \tau_2)}\QQ[\psi](\Tplus, N_\HH)\\
&\quad\le \int_{\DD(\tau_1, \tau_2)}\Big(\frac12\big|\QQ_{\mu\nu}\ ^{(\mathring{T})}\pi^{\mu\nu}\big|+|\mathring{T}\psi\c N|\Big)+\int_{\Sigma_{\tau_1}}\QQ[\psi](\mathring{T}, N_\Sigma)
\end{align*}
which implies
\[
\EFdeg[\psi](\tau_1,\tau_2) \les  \int_{\DD(\tau_1, \tau_2)} |\QQ\c \,^{(\Tring)}\pi|+ \Edeg[\psi](\tau_1)+\NN_1[\psi,N](\tau_1,\tau_2).
\]
Since $\Tring$ is Killing  for $r\ge \rhat_2+2\de_{trap}$ and of the form $\Tring= f(r)T+g(r)Z$ for $r\in[r_+,\rhat_1-\de_{trap}]\cup[\rhat_2+\de_{trap}, \rhat_2+2\de_{trap}]$, we deduce in the nontrapping region $\DD_{\ntrap}$
 \[
\int_{\DD_{\ntrap}(\tau_1,\tau_2)}\big|  \QQ\c \,^{(\Tring)}\pi \big| \les  \int_{\DD_{\ntrap}(\tau_1,\tau_2)\cap\{r\leq \rhat_2+2\de_{trap}\}}  \big(|\Rhat \psi \c T\psi|+|\Rhat \psi \c Z\psi|\big)\les \Bdeg[\psi](\tau_1,\tau_2).
 \]
 In the trapping region $\DD_{trap}=[\rhat_1-\de_{trap}, \rhat_2+\de_{trap}]$, we write
 \[
\Tring=f(r)\That=fT+\frac{af}{r^2+a^2}Z,\quad f(r)=\frac{r^2+a^2}{\sqrt{\De}}.
\]
Then
\[
\,^{(\Tring)}\pi
=2\frac{r^2+a^2}{\De^{3/2}}\Big((dr)_{(\a}(\TT T_{\b)}-a(r-m)Z_{\b)})\Big).
\]
 Hence 
\[
\frac12\QQ^{\a\b}\,^{(\Tring)}\pi_{\a\b}
=\frac{r^2+a^2}{\De^{3/2}}\frac{\De}{|q|^2}\partial_r\psi\c
 \left(\TT T\psi-a(r-m)Z\psi\right)=\frac{r^2+a^2}{\De^{3/2}}\Rhat\psi\c\Tfrak[\psi]
 \]
 and
 \[
 \int_{\DD_{trap}(\tau_1,\tau_2)}\big|  \QQ\c \,^{(\Tring)}\pi \big| \les  P[\psi](\tau_1,\tau_2)+\Bdeg[\psi](\tau_1,\tau_2)
 \]
 Therefore,
 \[
 \EFdeg[\psi](\tau_1,\tau_2) \les  \Edeg[\psi](\tau_1) + P[\psi](\tau_1,\tau_2)+ \Bdeg[\psi](\tau_1, \tau_2)+\NN[\psi,N](\tau_1,\tau_2).
 \]
 Combining this estimate with the partial red shift estimate in Proposition \ref{prop:partialredshiftestimate}, we deduce
 \[
 E[\psi](\tau_2)\les  E[\psi](\tau_1)+ \BP[\psi] (\tau_1, \tau_2) +\NN[\psi,N](\tau_1, \tau_2).
 \] Also, commutating the wave equation with $T,Z,\OO$ in  the standard way gives
  \[
 E^s[\psi](\tau_1,\tau_2) \les  E^s[\psi](\tau_1) +  \BP^s[\psi](\tau_1, \tau_2)+\NN^s[N](\tau_1,\tau_2).
 \]
\end{proof}

\section{Proof of the conditional Morawetz estimate in the scalar case.}
\lab{sect:section5}

\subsection{Morawetz pointwise  identities}
\lab{sect:Morident}

In what follows  we   make use of the general identities of section \ref{sect:Basicscalarident}. We apply the general identity \eqref{eq:Gen-identityXwM} to the case of the Kerr metric in the BL coordinates
and a vectorfield of the form $X=\FF \pr_r$. The result is a slightly simplified version of 
Proposition 7.1.5 in \cite{GKS}.
\begin{proposition}
\lab{proposition:Morawetz1}
Let $\FF, w_{red}$ {be} given functions of $r$.
With the choice of vectorfield $X=\FF \pr_r$ and scalar function $w= |q|^2 \D_\a\big( |q|^{-2} X^\a\big)-w_{red}$, the generalized current $\EE[X, w, M]=\EE[\psi][X, w, M]$ defined in \eqref{definition-EE-gen1}
verifies
\beq
\lab{identity:prop.Morawetz1}
\bsplit
|q|^2\EE[X, w, M]  &=\AA |\pr_r\psi|^2 + \UU^{\a\b}\D_\a \psi \D_\b \psi +\VV |\psi|^2
+\frac 1 4 |q|^2  \D^\mu (|\psi|^2 M_\mu)
\end{split}
\eeq
where
\bea
\lab{eq:AAUUVV}
\begin{split}
\AA&= \De \pr_r \FF- \frac 1 2 \FF\pr_r \De-\frac 1 2 \De w_{red},\\
\UU^{\a\b}&=  -\frac 1 2  \FF\pr_r \left(\frac 1 \De\GG^{\a\b}\right)-\frac 1 2   w_{red}\frac 1 \De \GG^{\a\b},\\
\VV&= -\frac 14 |q|^2 \square_\g  w .
\end{split}
\eea
If in addition we choose, for fixed functions $z, f, h$ depending on $r$,
\beq
\lab{def-w-red-in-fun-FF-00-wave}
\FF=-z h f, \qquad               w_{red}=  \FF  z^{-1}\partial_r z = - (\partial_r z ) h  f , \qquad w =- z \pr_r \big( h  f  \big),
\eeq
then
\beq
\lab{eq:coeeficientsUUAAVV}
\bsplit
\AA&=-z^{1/2}\Delta^{3/2} \partial_r\left(h \frac{ z^{1/2}  f }{\Delta^{1/2}}  \right),   \\
\UU^{\a\b}&=   \frac{ 1}{2}  h f \pr_r\left( \frac z \De\GG^{\a\b}\right),\\
\VV&=   \frac 1 4\pr_r\Bigg(\De \pr_r \Big(
z \pr_r \big( h f \big)  \Big)  \Bigg)
\end{split}
\eeq
Moreover if $M = v(r,\th) \pr_r$, for some function $v=v(r,\th)$, we have
\beq\lab{expression-Div-M-I}
\frac 1 4 |q|^2 \Div(|\psi|^2 M)= \frac 1 4 |q|^2\left( 2 v(r,\th)\psi\c \nab_r \psi + \left(\pr_r v+ \frac{2r}{|q|^2} v\right) |\psi|^2 \right).
\eeq
\end{proposition}
\begin{proof}

According to Lemma 7.1.3 in \cite{GKS}\footnote{We repeat the proof of the first part of Proposition 7.1.5 for the convenience of the reader.},
\begin{align*}
|q|^2  (\QQ  \c\piX +w\LL[\psi] )&=  \big(2 \De \pr_r \FF- \FF\pr_r \De\big)|\pr_r\psi|^2
- \FF\pr_r\left(\frac 1 \De\GG^{\a\b}\right)  \D_\a \psi\D_\b \psi \\
&+\Big(X\big( |q|^2\big)-|q|^2\Div_\g X+|q|^2 w\Big)\LL[\psi] 
\end{align*}
Setting $ w_{red}= |q|^2 \D_\a\big( |q|^{-2} X^\a\big)- w= \Div_\g X-|q|^{-2} X(|q|^2) -w$,
\begin{align*}
|q|^2\EE[X, w, M]      &=  \left( \De \pr_r \FF- \frac 1 2 \FF\pr_r \De\right)|\pr_r\psi|^2
-\frac 1 2  \FF\pr_r\left(\frac 1 \De\GG^{\a\b}\right)  \D_\a \psi \D_\b \psi \\
&-\frac 1 2 |q|^2w_{red} \LL[\psi] -\frac 1 4 (|q|^2 \square   w )|\psi|^2+ \frac 1 4 |q|^2 \Div(|\psi|^2 M).
\end{align*}
Also, writing,
\begin{align*}
|q|^2  \LL[\psi]&=|q|^2 \g^{\a\b}\D_\a\psi\D_\b\psi=\left( \De \pr_r^\a \pr_r^\b +\frac{1}{\De}\GG^{\a\b}\right) \D_\a\psi\D_\b\psi\\
&=\De | \pr_r\psi|^2+\frac 1 \De  \GG^{\a\b}\D_\a\psi\D_\b\psi
\end{align*}
we derive
\begin{align*}
|q|^2\EE[X, w, M]      &=  \left( \De \pr_r \FF- \frac 1 2 \FF\pr_r \De-\frac 1 2 \De w_{red}\right)|\pr_r\psi|^2\\
&-\frac 1 2 \left( \FF \pr_r\left(\frac 1 \De \GG^{\a\b}\right) + w_{red} \frac{1}{\De} \GG^{\a\b} \right)  \D_\a \psi \D_\b \psi\\
&-\frac14(|q|^2 \square  w )|\psi|^2+ \frac 1 4 |q|^2 \Div(|\psi|^2 M).
\end{align*}
as stated.
Finally we refer the reader to Proposition 7.1.5 in \cite{GKS} for the proofs of \eqref{eq:coeeficientsUUAAVV}, \eqref{expression-Div-M-I}.
\end{proof}

\subsection{Choice of $z,f$ and $h$}
\label{section:choicezhf}
In this section, we present choices for the functions $z, h, f$. The ultimate goal is to choose them so that the generalized current $\EE[X,w,M]$ as given in Proposition \ref{proposition:Morawetz1} is positive definite. According to \eqref{identity:prop.Morawetz1}, we have
\[
|q|^2\EE[X,w,M]=\AA|\pr_r\psi|^2+\UU^{\a\b}\D_\a\psi\D_\b\psi+\VV|\psi|^2+\frac14|q|^2\D^\mu(|\psi|^2M_\mu).
\]
We start by looking at the \textit{principal term}, quadratic in derivatives of $\psi$,
\[
P=\UU^{\a\b}\D_\a\psi\D_\b\psi=\frac12 hf\RRtp^{\a\b}\D_\a\psi\D_\b\psi
\]
where, recalling \eqref{eq:RR-Sa}, \eqref{components-RR-aund},
\[
\RRtp^{\a\b}=\pr_r\left(\frac{z}{\Delta}\GG^{\a\b}\right)=\pr_r\left(\frac{z}{\Delta}\GG^{\aund}S_{\aund}^{\a\b}\right)=\pr_r\left(\frac{z}{\Delta}\GG^{\aund}\right)S_{\aund}^{\a\b}.
\]
We define
\beq\lab{eq:defofRRtp}
\RRtp^\aund[z]:=\pr_r\left(\frac{z}{\Delta}\GG^{\aund}\right).
\eeq
Then we write
\beq
\label{eq:principaltermP}
P:=\UU^{\a\b}\D_\a\psi\D_\b\psi=\frac12 hf\RRtp^{\aund}[z]S_{\aund}^{\a\b}\D_\a\psi\D_\b\psi.
\eeq
We make the crucial choice for $z$ (see Lemma \ref{lemma:calculationPiDe} for motivation)
\beq
\lab{eq:z_lz}
z:=\frac{\De}{\Pi^2}, \qquad
\Pi=( r^2+a^2)  + a \lz.
\eeq


\begin{lemma}
\lab{Lemma:compute-RRtp-z_lz}
The following hold true for $z$ defined in \eqref{eq:z_lz}.
\begin{enumerate}
\item We have, with $\TT=r^3-3mr^2+a^2r+ma^2$ and $\TT_{\lz}=\TT-a\lz(r-m)$
\beq
\lab{eq:compute-RRtp-z_lz}
\bsplit
\RRtp^{\underline{1}}[z]&=\frac{-4a r(r^2+a^2)\lz}{\Pi^3},\quad
\RRtp^2[z]=\frac{4ar(r^2+a^2)-4a^2r\lz}{\Pi^3},\quad
\RRtp^3[z]=\frac{4a^2r}{\Pi^3}\\
\RRtp^4[z]&=\frac{-2\TT_{\lz}}{\Pi^3}.
\end{split}
\eeq
\item Notice the identity
\bea
\lab{eq:identityRRtp}
\RRtp^1[z]+\lz\RRtp^2[z]+\lz^2\RRtp^3[z]=0.
\eea
\item Setting $Z_{\lz}:=Z-\lz T$,
\beq
\RRtp^{\cund}[z]S_{\cund}^{\a\b}
=\frac{4ar(r^2+a^2)}{\Pi^3}\That^{(\a}
Z_{\lz}^{\b)}-\frac{2\TT_{\lz}}{\Pi^3}O^{\a\b}.
\eeq
\item We have
\beq
\lab{eq:Pterm}
P=  \frac12hf\bigg(\frac{4ar(r^2+a^2)}{\Pi^3}\That\psi
\c Z_{\lz}\psi-\frac{2\TT_{\lz}}{\Pi^3}\OO^{\a\b}\D_\a\psi\D_\b\psi\bigg).
\eeq

\end{enumerate}

\end{lemma}

\begin{proof}
The first three relations in \eqref{eq:compute-RRtp-z_lz} are immediate and so is also the identity \eqref{eq:identityRRtp}.
To check the last we compute, using \eqref{components-RR-aund},
\begin{align*}
\RRtp^4[z]&=\pr_r(\frac{z}{\Delta}\GG^{\underline{4}})=\pr_r(\frac{\Delta}{\Pi^2})=\frac{\pr_r\Delta\Pi^2-4r\Pi\Delta}{\Pi^4}\\
&=\frac{2(r-m)\big((r^2+a^2)+a\lz\big)-4r(r^2-2mr+a^2)}{\Pi^3}\\
&=\frac{(-2r^3+6mr^2-2a^2r-2ma^2)+2a(r-m)\lz}{\Pi^3}\\
&=\frac{-2\big(\TT-a\lz(r-m)\big)}{\Pi^3}=\frac{-2\TT_{\lz}}{\Pi^3}.
\end{align*}
Using the identity $\RRtp^1[z]+\lz\RRtp^2[z]+\lz^2\RRtp^3[z]=0$, we further compute
\begin{align*}
\RRtp^{\cund}[z]S_{\cund}^{\a\b}
&=\RRtp^1[z]T^\a T^\b+\RRtp^2[z]T^{(\a}Z^{\b)}+\RRtp^3[z]Z^\a Z^\b+\RRtp^4[z]O^{\a\b}\\
&=\Big(\RRtp^1[z]+\lz\RRtp^2[z]+\lz^2\RRtp^3[z]\Big)T^\a T^\b+\RRtp^2[z](T^{(\a}Z^{\b)}-\lz T^\a T^\b)\\
&\quad+\RRtp^3[z](Z^\a Z^\b-\lz^2 T^\a T^\b)+\RRtp^4[z]O^{\a\b}\\
&=\RRtp^2[z]T^{(\a} Z_{\lz}^{\b)}+\RRtp^3[z](Z+\lz T)^{(\a} Z_{\lz}^{\b)}+\RRtp^4[z]O^{\a\b}\\
&=\RRtp^2[z]T^{(\a} Z_{\lz}^{\b)}+\RRtp^3[z](Z_{\lz}+2\lz T)^{(\a}Z_{\lz}^{\b)}+\RRtp^4[z]O^{\a\b}\\
&=(\RRtp^2[z]+2\lz\RRtp^3[z])T^{(\a} Z_{\lz}^{\b)}+\RRtp^3[z]Z_{\lz}^\a Z_{\lz}^\b+\RRtp^4[z]O^{\a\b}
\end{align*}
Making use of the definition of $\Pi=r^2+a^2 +a\lz$, $Z_{\lz} =Z-\lz T$,
$\That= T+\frac{a}{r^2+a^2} Z $, we continue as follows
\beq\label{eq:coefficientsRRtp23}
\bsplit
\RRtp^{\cund}[z]S_{\cund}^{\a\b}
&=\Big(\frac{\RRtp^2[z]+2\lz\RRtp^3[z]}{\Pi}\Big)\big(\Pi T+aZ_{\lz}\big)^{(\a} Z_{\lz}^{\b)}\\
&+\Big(\RRtp^3[z]-\frac{a}{\Pi}(\RRtp^2[z]+2\lz\RRtp^3[z])\Big)Z_{\lz}^\a Z_{\lz}^\b+\RRtp^4[z]O^{\a\b}\\
&=\Big(\RRtp^2[z]+2\lz\RRtp^3[z]\Big)\frac{r^2+a^2}{\Pi}\That^{(\a}Z_{\lz}^{\b)}\\
&+\Big(\RRtp^3[z]-\frac{a}{\Pi}(\RRtp^2[z]+2\lz\RRtp^3[z])\Big)Z_{\lz}^\a Z_{\lz}^\b+\RRtp^4[z]O^{\a\b}.
\end{split}
\eeq
According to the formulas for $\RRtp^1[z], \RRtp^2[z], \RRtp^3[z], \RRtp^4[z]$, we finally obtain
\[
\RRtp^{\cund}[z]S_{\cund}^{\a\b}
=\frac{4ar(r^2+a^2)}{\Pi^3}\That^{(\a}
Z_{\lz}^{\b)}-\frac{2\TT_{\lz}}{\Pi^3}O^{\a\b}.
\]
Therefore, back to \eqref{eq:Pterm},
\[
P=  \frac12hf\bigg(\frac{4ar(r^2+a^2)}{\Pi^3}\nab_{\That}\psi
\nab_{Z_{\lz}}\psi-\frac{2\TT_{\lz}}{\Pi^3}O^{\a\b}\D_\a\psi\D_\b\psi\bigg)
\]
as stated.
\end{proof}
In order to make, at least, the coefficient of the term $\OO^{\a\b}\D_\a\psi\D_\b\psi$ in \eqref{eq:Pterm} positive, we need to choose $hf$ such that it has the same sign as $-\TT_{\lz}$.
\subsubsection{The case $\lz=0$}
\lab{section:lz=-a}


In this section we set $\lz=0$ in which case
\[
\Pi=r^2+a^2,\qquad z=\frac{\Delta}{(r^2+a^2)^2},\qquad \TT=r^3-3mr^2+a^2r+ma^2.
\]
We define
\beq
u:=hf.
\eeq
  Let $r_{\TT}>(\sqrt{2}+1)m$ be the largest root of $\TT$ and $r_3=2m+\sqrt{4m^2-a^2}> r_{\TT}>r_+$ be the largest root\footnote{The largest zero of the polynomial $r^2-4mr+a^2$ is chosen to ensure
   the $C^1$ property of $w=-z\pr_ru$, see \eqref{eq:w-is-C^1}.} of $r^2-4mr+a^2$. Following Stogin's construction \cite{St}, we choose
\beq\label{eq:choiceofderifh}
\pr_ru=\begin{cases}
-\frac{r_3z(r_3)}{z(r)},\quad &r\leq r_3\\
-r,\quad &r> r_3
\end{cases}
\eeq
and
\beq\lab{eq:choiceoffh}
u=\int_{r_{\TT}}^r\pr_ru\,dr=\begin{cases}
\int_{r_{\TT}}^r-\frac{r_3z(r_3)}{z(r)}\,dr\quad &r\leq r_3\\
-\frac12r^2+\frac12r_3^2+u(r_3)\quad &r> r_3
\end{cases}.
\eeq
Therefore, $u\geq 0$ for $r\leq r_{\TT}$ and $u\leq 0$ for $r\geq r_{\TT}$. In particular, $u\sim -m^2\ln\frac{r-r_+}{m}$ near $r=r_+$.

We also have
    \beq
    \lab{eq:w-is-C^1}
    \pr_r(z\pr_ru)=\begin{cases}
        0\quad &r\leq r_3\\
        -\pr_r\big(rz\big)=\frac{(r^2-a^2)(r^2-4mr+a^2)}{(r^2+a^2)^3}\quad &r> r_3
    \end{cases}
    \eeq
    which implies that $w:=-z\pr_ru$ is $C^1$ and piecewise smooth on $[r_+,\infty)$.

    Then we compute
\beq\label{eq:expressionsfoAA-a}
\bsplit
\AA&=-z^{1/2}\Delta^{3/2}\pr_r\left(\frac{z^{1/2}}{\Delta^{1/2}}u\right)=-\frac{\De^2}{r^2+a^2}\pr_r\left(\frac{u}{r^2+a^2}\right)\\
&=\begin{cases}
\frac{\De^2}{(r^2+a^2)^2}\big(\frac{2ru}{r^2+a^2}+\frac{r_3z(r_3)}{z(r)}\big)\quad &r\leq r_3\\
\frac{r\De^2}{(r^2+a^2)^3}(a^2+r_3^2+2u(r_3))\quad &r> r_3
\end{cases}
\end{split}.
\eeq
Since $u\geq0$ for $r\leq r_{\TT}$, it is easy to check that $\AA>0$ for $r\in(r_+, r_{\TT}]$. Note also that $\AA\sim r^{-1}\De$ near $r=r_+$. Then it remains to check the positivity of $\AA$ for $r_{\TT}<r\leq r_3$ (as the positivity of $\AA$ for $r\geq r_3$ follows from its positivity at $r=r_3$). We write for $r_{\TT}<r\leq r_3$,
\begin{align*}
\frac{2ru}{r^2+a^2}\geq \frac{2u}{r}&= \frac{2}{r}\int_{r_{\TT}}^{r}-\frac{r_3z(r_3)}{z(s)}\,ds\geq -\frac{2r_3z(r_3)}{rz(r)}\int_{r_{\TT}}^{r}1\,ds=-\frac{r_3z(r_3)}{z(r)}(2-\frac{2r_{\TT}}{r}) \\
&\geq -\frac{r_3z(r_3)}{z(r)}\frac{2(r_3-r_{\TT})}{r_3}\geq -\frac{r_3z(r_3)}{z(r)}\end{align*}
where we use the facts that $z$ is decreasing on $[r_2,r_3]$ in the third inequality and $r_3\leq 2r_{\TT}$ in the last one. This proves that $\AA>0$ for $r>r_+$.

Finally, we compute
\beq\label{eq:expressionsfoVV-a}
\bsplit
\VV&= \frac 1 4\pr_r\Big(\De \pr_r \big(
z \pr_ru  \big)  \Big) =\begin{cases}
0\quad &r\leq r_3\\
-\frac 1 4\pr_r\Big(\De \pr_r \big(rz \big)  \Big)\quad &r> r_3\end{cases}\\
&=\begin{cases}
0 \qquad & r\leq r_3\\
\frac14\pr_r\Big(\frac{r^2-a^2}{r^2+a^2}\frac{r^2-2mr+a^2}{r^2+a^2}\frac{r^2-4mr+a^2}{r^2+a^2})\Big)\qquad &r> r_3
\end{cases}
\end{split}
\eeq
Since for $r> r_3=2m+\sqrt{4m^2-a^2}$,
\[
\pr_r^{\leq 1}(\frac{r^2-a^2}{r^2+a^2}),\quad  \pr^{\leq 1}_r(\frac{r^2-2mr+a^2}{r^2+a^2}),\quad \pr^{\leq 1}_r(\frac{r^2-4mr+a^2}{r^2+a^2})\ >0
\]
we conclude that $\VV>0$ for $r> r_3$ and $\VV=0$ for $r\leq r_3$.
\begin{remark}
We note that the choice made in both \cite{AB} and \cite{GKS}  are regular at $r=r_+$ while the choice of $u$ in this work, based on Stogin's method, has a logarithmic singularity\footnote{ To our knowledge the use of singular vectorfields to derive Morawetz estimates was first considered in \cite{MMTT}.}.
\end{remark}

We summarize the results above in the following.
\begin{lemma}
\lab{prop:Choice-zhf}
The coefficients of the current $ |q|^2\EE[X, w] =|q|^2\EE[X, w, M=0]$, see \eqref{identity:prop.Morawetz1} of Proposition \ref{proposition:Morawetz1},
\[
|q|^2\EE[X, w, 0]  =\AA |\pr_r\psi|^2 + \UU^{\a\b}\D_\a \psi \D_\b \psi +\VV |\psi|^2
\]
with the choices
\[
X=-zu\pr_r, \quad
w =- z \pr_ru, \quad  z=\frac{\De}{(r^2+a^2)^2},
\]
 and $u$ defined as in \eqref{eq:choiceofderifh} and \eqref{eq:choiceoffh} (with $u\sim -m^2\ln\frac{r-r_+}{m}$ near $r=r_+$), satisfies the following
\begin{enumerate}

\item The principal term $ P=\UU^{\a\b}\D_\a\psi \D_\b \psi$ is given by
\beq\lab{eq:principal-term}
P=\frac12u\left( - \frac{2\TT}{ (r^2+a^2)^3}   O^{\a\b}\D_\a\psi\D_\b \psi + \frac{4ar}{(r^2+a^2)^2} \That \psi\c Z\psi\right).
\eeq
where $\TT=r^3-3mr^2+a^2r+ma^2$.

\item The coefficient $ \AA $ in equation \eqref{eq:coeeficientsUUAAVV} is given in \eqref{eq:expressionsfoAA-a}. In particular $\AA>0$ for $r>r_+$ for $0\le \frac{|a|}{m} < 1$ and $\AA\sim r^{-1}\De$ near $r=r_+$.
\item The coefficient $\VV$ in equation \eqref{eq:coeeficientsUUAAVV} is given in \eqref{eq:expressionsfoVV-a}. Moreover, $\VV>0$ for $r> r_3$ and $\VV=0$ for $r\leq r_3$ where $r_3=2m+\sqrt{4m^2-a^2}$.
\end{enumerate}
\end{lemma}

\subsubsection{Main difficulties in the proof of Proposition \ref{Thm:Moraw2}}
\lab{section:maindifficulties}

As described in the introduction there are various problems with the choices made above
in Proposition \ref{prop:Choice-zhf}.
\begin{enumerate}
\item The vectorfield $X$ behaves like $\ln(r-r_+)\Rhat $ near the event horizon $r=r_+$. To deal with this singular behavior we modify
$X, w$ (as in \cite{MMTT} and \cite{St}) in section \ref{section:temperMorawetz}, by introducing the modified family
 $X_{\ep}, w_{\ep}$ with $\ep >0$ sufficiently small. This introduces
 a nonpositive error term of the form $\VV_{{error}}|\psi|^2$ to the current $|q|^2\EE$.
Note however that the positivity of $\AA$ and the sign of $P$ are not affected by this procedure.

\item The coefficient $\VV$ of $\psi^2$ vanishes for $r_+\leq r\leq r_3$. In fact, given the error term $\VV_{error}$ introduced by the modification of $X,w$ above, it is even slightly negative, proportional to the small parameter $\ep$. This issue is dealt with by using a local Hardy type estimate in section \ref{sec:controloflowerterm}.
\item The control of $|\That\psi|^2$ is missing from the form of $P$. This, as explained in the introduction, is easily fixed by adding a Lagrangian term in the Morawetz estimate (see section \ref{sec:Smalltrapmodified}).
\end{enumerate}

\subsection{The tempered pair $(X_{\ep}, w_\ep)$}
\lab{section:temperMorawetz}
In this section, we address the first issue discussed in section \ref{section:maindifficulties}.

We define $X_{\ep}$ and $w_{\ep}$ by changing $u$ so that it is bounded near the event horizon. Let $F: \mathbb{R} \to \mathbb{R}$ be a smooth function satisfying $F(x) = x$ for $x \leq 1$ and $F(x) = 2$ for $x \geq 3$. We use $F(x)$ to temper $u=hf$ by defining
\beq\lab{eq:defofhftemper}
u_{\ep} = \ep^{-1} F(\ep u),
\eeq
where $\ep> 0$ is a small constant to be chosen later. Then we define
\beq\lab{eq:defofXwtemper}
X_{\ep}= -zu_{\ep}\partial_r,\quad w_{\ep}=-z\pr_ru_{\ep}.
\eeq
We note that $X_{\ep}, w_{\ep}$ agree with $X, w$ in the region where $u<\ep^{-1}$. So $X_{\ep}, w_{\ep}$ only differ from $X, w$ in the region where $u>\ep^{-1}$, which is a small neighborhood of the event horizon.

Since $F(x) \le 2$, it follows that $u_{\ep}\leq 2\ep^{-1}$, which means that for all $\ep> 0$, the vectorfield $X_{\ep}$ is  regular up to the event horizon. Furthermore, since $u_{\ep}=2\ep^{-1}$ near the event horizon, the function $w_{\ep}$ is  zero in a neighborhood of the event horizon, which implies that $w_{\ep}$ has no contribution to the boundary term at the event horizon (when integrating \eqref{eq:EE_ep}\,).

Recall that
\beq
\lab{eq:EE_ep}
    |q|^2\EE[X_{\ep}, w_{\ep},0] =   \AA_{\ep} |\pr_r\psi|^2 + \UU^{\a\b}_{\ep}\D_\a \psi \D_\b \psi +\VV_{\ep} |\psi|^2
  \eeq
    where
   \begin{align*}
\AA_{\ep}&=-z^{1/2}\Delta^{3/2} \partial_r\left(\frac{ z^{1/2}  u_{\ep} }{\Delta^{1/2}}  \right),   \\
\UU^{\a\b}_{\ep}&=   \frac{ 1}{2}  u_{\ep} \pr_r\left( \frac z \De\GG^{\a\b}\right),\\
\VV_{\ep}&=   \frac 1 4\pr_r\Big(\De \pr_r \big(
z \pr_r u_{\ep}  \big)  \Big).
\end{align*}
First, $u_{\ep}$ also satisfies the property that $u_{\ep}\geq 0$ for $r_+\leq r\leq r_{\TT}$ and $u_{\ep}< 0$ for $r> r_{\TT}$.

Second,
\beq\lab{eq:AAepsilontemper}
\AA_{\ep}=\begin{cases}
\AA\quad &u< \ep^{-1}\\
\frac{\De^2}{(r^2+a^2)^2}\Big(\frac{2ru_{\ep}}{r^2+a^2}-\pr_ruF'(\ep u)\Big)\geq0\quad &u\geq \ep^{-1}
\end{cases}.
\eeq
This proves the positivity of $\AA_{\ep}$ for $r>r_+$. In particular, $\AA_{\ep}\sim \ep^{-1}r^{-5}\De^2$ near the event horizon $r=r_+$.

Finally, we have
\[
\VV_{\ep}=\begin{cases}
\VV\quad &u< \ep^{-1}\\
\frac 1 4\pr_r\Big(\De \pr_r \big(
z \pr_r u_{\ep} \big)  \Big)\quad &u\geq \ep^{-1}
\end{cases}.
\]
A straightforward calculation yields for $u\geq \ep^{-1}$
\begin{align*}
\frac 1 4\pr_r\Big(\De \pr_r \big(
z \pr_ru_{\ep}  \big)  \Big)
&=\frac 1 4\pr_r\Big(\De \pr_r \big(
F'(\ep u)z\pr_ru  \big)  \Big)\\
&=\frac14\pr_r\Big(\De \ep\pr_ru \c F''(\ep u)\c z\pr_ru\Big)\\
&=\frac14\epsilon^2z\De(\pr_ru)^3F'''+\frac14\ep\pr_r\Big(\De \pr_ru\c z\pr_ru\Big)F''
\end{align*}
which implies that in the region where $u\geq \epsilon^{-1}$
\[
|\VV_{\ep}|\les \ep^2 r^4(r-r_+)^{-1}\chi_{\ep}(r)+\ep r\chi_{\ep}(r)
\]
where $\chi_{\ep}$ is some bounded function supported where $u\in [\ep^{-1}, 3\ep^{-1}]$. Since $u \sim -m^2\ln \frac{r-r_+}{m}$, $\chi_{\ep}$ is supported in an interval of the form $(r-r_+)\in[me^{-\frac{c_2}{m^2\ep}}, me^{-\frac{c_1}{m^2\ep}}]$. Thus,
\[
   \int_{u\geq \epsilon^{-1}} |\VV_{\ep}|\,dr\les \epsilon(e^{-\frac{c_1}{m^2\epsilon}} + c_2 - c_1)\les \ep.
\]
Therefore
\beq\lab{eq:VVepsilontemper}
\VV_{\ep}=\begin{cases}
\VV\quad &u< \ep^{-1}\\
\VV_{error}\quad &u\geq \ep^{-1}
\end{cases}\quad \text{with}\quad \lVert\VV_{{error}}\rVert_{L^1(r)}\les \ep.
\eeq
We summarize the results above in the following.
\begin{lemma}
\lab{prop:Choice-zhftemper}
The coefficients of the current
\[
|q|^2\EE[X_{\ep}, w_{\ep}, 0]  =\AA_{\ep} |\pr_r\psi|^2 + \UU_{\ep}^{\a\b}\D_\a \psi \D_\b \psi +\VV_{\ep} |\psi|^2
\]
with the choices
\[
X_{\ep}=-zu_{\ep} \pr_r 
,  \quad
w_{\ep} =- z \pr_r  u_{\ep} 
\]
and $z=\frac{\De}{(r^2+a^2)^2}$ and $u_{\ep}$ defined as in \eqref{eq:defofhftemper}, satisfies the following
\begin{enumerate}

\item The principal term $ P=\UU_{\ep}^{\a\b}\D_\a\psi \D_\b \psi$ is given by
\beq\lab{eq:principal-termtemper-redshift}
P=\frac12u_{\ep}\left(  -\frac{2\TT_{-a}}{ r^6}   O^{\a\b}\D_\a\psi\D_\b \psi +\frac{4ar(r^2+a^2)}{r^6} \That \psi\c \Zhat \psi\right).
\eeq
where $\TT=r^3-3mr^2+a^2r+ma^2$ and $u_{\ep}\geq 0$ for $r_+\leq r\leq r_{\TT}$ and $u_{\ep}< 0$ for $r> r_{\TT}$.

\item The coefficient $ \AA_{\ep} $ is given in \eqref{eq:AAepsilontemper}. In particular $\AA_{\ep}>0$ for $r>r_+$ for $0\le \frac{|a|}{m} < 1$ and $\AA_{\ep}\sim \epsilon^{-1}r^{-5}\De^2$ near $r=r_+$.
\item The coefficient $\VV_{\ep}$ is given in \eqref{eq:VVepsilontemper}. Moreover, $\VV_{\ep}=\VV+\VV_{error}$ where $\VV_{{error}}$ is supported in a small neighborhood of the event horizon with $\lVert\VV_{{error}}\rVert_{L^1(r)}\les \ep$.\end{enumerate}
\end{lemma}

\subsection{Control of the lower order term}
\lab{sec:controloflowerterm}
In this section we will address the second issue discussed in section \ref{section:maindifficulties} concerning the control of the term $\psi^2$ in the region $r \in [r_+, r_3]$. We fix it by borrowing\footnote{With the help of Lemma \ref{lem:localHardy}.} from the $|\psi|^2$ term in the region $r \in [r_3, \infty)$ to control $|\psi|^2$ in $[r_+,r_3]$ at the additional cost of an additional term in $|\partial_r \psi|^2$. To achieve this, we need the control of $|e_3\psi|^2$ near the event horizon (since $\AA_{\ep}|\pr_r\psi|^2\sim r^{-3}\De^2|\pr_r\psi|^2$ only controls $|(\De e_3-e_4)\psi|^2$ near $r=r_+$). This can be achieved by a partial redshift estimate.

\subsubsection{Non-degenerate version of Lemma \ref{prop:Choice-zhftemper}}
\lab{sec:partialredshift}
We combine Lemma \ref{prop:Choice-zhftemper} with the partial red shift estimates of section \ref{section:PRS} to derive the following.

\begin{lemma}\lab{prop:partialredshift}
Let $Y=d(r)e_3$ with $d(r)$ defined as in \eqref{eq:choicedr}. Then there exist small constants $\delta_{red}>0, c_0>0$ such that
\begin{align*}
|q|^2\EE[X_{\ep}+c_0Y, w_{\ep},0]\geq \AA_{\ep}|\pr_r\psi|^2+\UU_{\ep}^{\a\b}\D_\a\psi\D_\b\psi+\VV_{\ep}|\psi|^2+\WW|e_3\psi|^2
\end{align*}
The coefficients $\AA_{\ep}, \UU^{\a\b}_{\ep},\VV_{\ep}, \WW$ satisfy the following
\begin{enumerate}

\item The principal term $ P=\UU_{\ep}^{\a\b}\D_\a\psi \D_\b \psi$ is given by
\beq\lab{eq:principal-termtemper-summary}
P=\frac12u_{\ep}\left(  -\frac{2\TT_{-a}}{ r^6}   O^{\a\b}\D_\a\psi\D_\b \psi + \frac{4ar(r^2+a^2)}{r^6} \That \psi\c \Zhat \psi\right).
\eeq
where $\TT=r^3-3mr^2+a^2r+ma^2$ and $u_{\ep}\geq 0$ for $r_+\leq r\leq r_{\TT}$ and $u_{\ep}< 0$ for $r> r_{\TT}$.

\item $\AA_{\ep}>0$ for $r>r_+$ for $0\le \frac{|a|}{m} < 1$ and $\AA_{\ep}\sim \epsilon^{-1}r^{-5}\De^2$ near $r=r_+$.
\item The coefficient $\WW=\frac{c_0}{8}(r-m)d(r)$ satisfies that $\WW\gtrsim m1_{r_+\leq r\leq r_+(1+\de_{red})}$.
\item The coefficient $\VV_{\ep}$ is given in \eqref{eq:VVepsilontemper}. Moreover, $\VV_{\ep}=\VV+\VV_{{error}}$ where $\VV_{{error}}$ is supported in a small neighborhood of the event horizon with $\lVert\VV_{{error}}\rVert_{L^1(r)}\les \ep$.\end{enumerate}
\end{lemma}

\subsubsection{Local Hardy estimate}
\lab{sec:localHardy}
 Since we finally have good control of $|\pr_r \psi|^2$, we may essentially apply the fundamental theorem of Calculus to ``borrow'' from the $|\psi|^2$ term in the region $r \in [r_3, \infty)$ to control $|\psi|^2$ in this region at the additional cost of some of the $|\partial_r \psi|^2$ term. This technique, which we refer to as the \textit{local Hardy estimate}, is made precise by the lemma below.

\begin{lemma}\lab{lem:localHardy}
\textit{Let $V_1$ be a non-negative smooth function of $r$ supported on the interval $[r_0, r_3]$ with $r_0\geq r_+$ and let $V_2$ be any non-negative smooth function supported on an interval $[r_3, R]$ (for any $R> r_3$) and satisfying $\lVert V_2\rVert_{L^1(r)} = 2\lVert V_1\rVert_{L^1(r)}$. Then there exists a function $A_{12}$ depending on $V_1$ and $V_2$ such that}
\[
    \int V_1 \psi^2 dr \leq \int A_{12}(\partial_r \psi)^2 + V_2 \psi^2 dr.
\]
Furthermore, $A_{12}$ is supported on the interval $[r_+, R]$ and satisfies
\[
    \|A_{12}\|_{L^\infty} \le 2(R - r_3) \|V_1\|_{L^1(r)}.
\]
\end{lemma}
\begin{proof}
See Lemma 4.2.18 in \cite{St}.
\end{proof}

\subsubsection{Summary of our results so far}
Combining Lemma \ref{prop:partialredshift} with Lemma \ref{lem:localHardy}, we obtain the following proposition.
\begin{lemma}\lab{prop:morawetzwithoutThat}
Let $\ep$ be a sufficiently small constant such that $\ep\ll \de_{red}, c_0$ where $\de_{red}, c_0$ are the constants chosen in Lemma \ref{prop:partialredshift}. With the choices
\[
X_{\ep}=-zu_{\ep} \pr_r,  \quad
w_{\ep} =- z \pr_r u_{\ep} ,\quad Y=d(r)e_3
\]
and $z=\frac{\De}{r^4}$ and $u_{\ep}$ defined as in \eqref{eq:defofhftemper} and $d(r)$ defined as in \eqref{eq:choicedr}, then we have
\begin{align*}
\int \EE[X_{\ep}+c_0Y, w_{\ep},0]
&\quad\geq \int |q|^{-2}\Big(\AA_{\ep}|\pr_r\psi|^2+\UU_{\ep}^{\a\b}\D_\a\psi\D_\b\psi+\VV_{\ep}|\psi|^2+\WW|e_3\psi|^2\Big).
\end{align*}
The coefficients $\AA_{\ep}, \UU^{\a\b}_{\ep},\VV_{\ep}, \WW$ satisfy the following
\begin{enumerate}

\item The principal term $ P=\UU_{\ep}^{\a\b}\D_\a\psi \D_\b \psi$ is given by
\beq\lab{eq:principal-termtemper}
P=\frac12u_{\ep}\left(  -\frac{2\TT_{-a}}{ r^6}   O^{\a\b}\D_\a\psi\D_\b \psi + \frac{4ar(r^2+a^2)}{r^6} \That \psi\c \Zhat \psi\right).
\eeq
where $\TT=r^3-3mr^2+a^2r+ma^2$ and $u_{\ep}\geq 0$ for $r_+\leq r\leq r_{\TT}$ and $u_{\ep}< 0$ for $r> r_{\TT}$.

\item $\AA_{\ep}>0$ for $r>r_+$ for $0\le \frac{|a|}{m} < 1$ and $\AA_{\ep}\sim \epsilon^{-1}r^{-5}\De^2$ near $r=r_+$.
\item The coefficient $\WW$ satisfies that $\WW\gtrsim m1_{r_+\leq r\leq r_+(1+\de_{red})}$.
\item The coefficient $\VV_{\ep}$ satisfies that $\VV_{\ep}>0$ for $r\geq r_+$ and $\VV_{\ep}\sim mr^{-2}$ when $r\to\infty$.
 \end{enumerate}
\end{lemma}

To finish the proof of Proposition \ref{Thm:Moraw2} it remains to control the $ \That\psi \Zhat\psi$ term in $P$.


\subsection{Proof of  Proposition  \ref{Thm:Moraw2}}
\lab{section:smallmodified}

In this section, we address the third issue discussed in section \ref{section:maindifficulties} concerning the control of $|\That\psi|^2$. This can be remedied with the help of a new
current of the form
\[
\PP^{\flat}_\mu=\frac 1 2  w^{\flat} \psi  \D_\mu \psi -\frac 1 4\psi^2   \pr_\mu w^{\flat}
\]
which corresponds to a current associated to a zero vector field $X=0$ and a scalar function $w^{\flat}$ to be chosen.
In view of Proposition \ref{proposition:Morawetz1}, for $X=0$, $w=w^{\flat}$, we
derive
\[
|q|^2 \EE[0, w^{\flat}, 0] =\frac 1 2 \De  \, w^{\flat}     |\pr_r\psi|^2+\frac 1 2   w^{\flat} \frac 1 \De \GG^{\a\b} \, \D_\a \psi \D_\b \psi-\frac 1 4 |q|^2 \square_\g  w^{\flat}|\psi|^2.
\]
with
\[
\GG^{\a\b} \, \D_\a \psi  \D_\b \psi  =  -(r^2+a^2) ^2 |\That\psi|^2 + \De O^{\a\b}\D_\a \psi \D_\b \psi.
\]
Thus, we have
\begin{align*}
|q|^2 \EE[0, w^{\flat}, 0] =\frac 1 2 \De  \, w^{\flat}     |\pr_r\psi|^2-\frac{w^{\flat}(r^2+a^2)^2}{ 2 \De}|\That \psi|^2 +\frac 1 2  w^{\flat} O^{\a\b}\D_\a\psi \D_\b \psi  -\frac 1 4|q|^2 \square_\g  w^{\flat} |\psi|^2.
\end{align*}

\subsubsection{Small  modified trapping term $P_\delta$}
\lab{sec:Smalltrapmodified}
For some sufficiently small constant $\delta>0$, we choose
\beq\lab{eq:definitionofwdelta}
w^{\flat}=w_\delta=-\delta\frac{2m\De\TT^2}{(r^2+a^2)^5}
\eeq
where $\TT=r^3-3mr^2+a^2r+ma^2$. Then adding $|q|^2\EE[0,w^{\flat},0]$ to the current $|q|^2\EE[X_{\ep}+c_0Y, w_{\ep},0]$ in Lemma \ref{prop:morawetzwithoutThat} yields
\begin{align*}
\int \Big( \EE[X_{\ep}+c_0Y, w_{\ep},0]+  \EE[0,w^{\flat},0] \Big)
&\geq \int|q|^{-2}\Big(\AA_\delta|\pr_r\psi|^2 +\PP_\delta+ \VV_\delta|\psi|^2 +\WW|e_3\psi|^2\Big)
\end{align*}
where
\beq
\lab{eq:PdeltaAAdeltaVVdelta}
\bsplit
P_\delta&=\delta m\frac{\TT^2}{(r^2+a^2)^3}|\That\psi|^2+\frac{\TT}{2(r^2+a^2)^3}\Big(-u_{\ep}-\delta\frac{2m\De\TT}{(r^2+a^2)^2}\Big)O^{\a\b}\D_\a\psi\D_\b\psi\\
&\quad+ \frac{2ar}{(r^2+a^2)^2}u_{\ep}  \That\psi \c Z\psi\\
\AA_\delta&=\AA_{\ep}+\frac 1 2\De w_\delta=\AA_{\ep}+O(\delta m\De^2r^{-4})\\
\VV_\delta&=\VV_{\ep} - \frac 1 4|q|^2 \square_\g w_\delta= \VV_{\ep}+O(\delta mr^{-2}).
\end{split}
\eeq
By choosing $\delta$ sufficiently small, it is easy to check that
\[
\AA_\delta\gtrsim m\De^2r^{-4}, \quad  \VV_{\de}\gtrsim mr^{-2}.
\]
By the Cauchy-Schwarz inequality we derive
\[
P_\delta\gtrsim_\delta \frac{\TT^2}{r^{7}}\Big(O^{\a\b}\D_\a\psi\D_\b\psi+mr|\That\psi|^2\Big)-\frac{a^2}{mr^2}|\Z\psi|^2.
\]

We summarize the result in the following
\begin{proposition}
\lab{proposition:smallmodifiedtrapping}
Consider the current $\EE_\delta=\EE+\EE^{\flat}$ where $\EE=\EE[X_{\ep}+c_0Y, w_{\ep},0]$ as in Proposition \ref{prop:morawetzwithoutThat} and $\EE^{\flat}=\EE[0,w_\delta, 0]$ with $w_\delta$ defined in \eqref{eq:definitionofwdelta}. Then,
\beq
\lab{eq:identity-forEEdelta}
\int \EE_\delta\geq \int |q|^{-2}\Big(\AA_\delta|\pr_r\psi|^2 +P_\delta+\VV_\delta|\psi|^2 + \WW|e_3\psi|^2\Big)
\eeq
with $P_\delta,\AA_\delta, \VV_\delta$ given by \eqref{eq:PdeltaAAdeltaVVdelta} and $\WW\gtrsim m1_{r_+\leq r\leq r_+(1+\de_{red})}$. Moreover, we have
\beq
\bsplit
\int \EE_\delta&\gtrsim_\delta \int \frac{m \De^2}{r^6} \big|\pr_r\psi|^2 +\frac{\TT^2}{r^9}\Big(O^{\a\b}\D_\a\psi\D_\b\psi+mr|\That\psi|^2\Big)+m1_{r_+\leq r\leq r_+(1+\de_{red})}|e_3\psi|^2\\
&+ \int \frac{m}{r^4}|\psi|^2-\frac{a^2}{mr^4}|\Z\psi|^2
\end{split}.
\eeq
\end{proposition}
To finish the proof of Proposition \ref{Thm:Moraw2} we integrate $\EE_\delta$ and apply the divergence Lemma in $\DD(\tau_1,\tau_2 )$. This will generate the boundary terms which we discuss in the following.

\subsubsection{Control of the boundary terms}
\lab{section:boundary}
Recall that $\EE_\delta=\EE[X_{\ep}+c_0Y, w_{\ep},0]+\EE[0,w_\delta, 0]$, with $\EE, \PP$ defined in \eqref{definition-EE-gen1} and \eqref{eq:Gen-current}. By applying the divergence Lemma and using the partial red shift estimates\footnote{Note that the red shift estimate in \ref{section:PRS} generates positive boundary terms on $\pr^+\DD(\tau_1, \tau_2)$.} of section \ref{section:PRS}, we conclude that $\int_{\DD(\tau_1,\tau_2)}\EE_\delta$ can be estimated in terms of the boundary terms at $\pr\DD(\tau_1,\tau_2)$ generated by $X_{\ep}, w_{\ep}, w_{\de}$ and that at $\Si_{\tau_1}$ generated by $c_0Y$. Since
\[
X_{\ep}=O(1)\Rhat,\quad  w_{\ep}, w_{\de}=O(\frac{\De}{r^3}),\quad Y=O(1)e_3,
\]
and $\Rhat=\That$ at $\HH_+$, see \eqref{eq:formulasThat-Rhat},
the boundary terms can be controlled by
\beq
\EFdeg[\psi](\tau_1,\tau_2)+E[\psi](\tau_1).
\eeq
 This ends the proof of Proposition \ref{Thm:Moraw2}.


\subsection{Proof of Proposition \ref{Thm:Moraw3} }


In this section, we will prove Proposition \ref{Thm:Moraw3}. In order to achieve this, we make use of the generalized current
\[
|q|^2(\EE[X=-zhf\pr_r, w=-z\pr_r(hf), 0]+\EE[0, w^{\flat}, 0])
\]
with appropriate choices of $z, h, f, w^{\flat}$. More specifically, we choose $z=\frac{\De}{(r^2+a^2+a\lz)^2}=\frac{\De}{r^4}$ with $\lz=-a$.

\begin{remark}\lab{rem:choice-a}
The main reason for the choice $\lz=-a$ is that the trapping polynomial
\beq
\lab{eq:TT_{a}}
\TT_{-a} :=\TT +a^2 (r-m)
\eeq
is closely related to the determination of the $r$-range of trapped null geodesics in section
\ref{section-range.trapped.ngeod}.

More specifically, consider the trapping term (see \eqref{eq:Pterm} in Lemma \ref{Lemma:compute-RRtp-z_lz}) in the generalized current $|q|^2\EE$ with choice $z=\frac{\De}{(r^2+a^2+a\lz)^2}, f=\pr_rz$
\[
h\frac{\TT_{\lz}}{\Pi^3}\Big( \frac{2\TT_{\lz}}{ \Pi^3}   O^{\a\b}\D_\a\psi\D_\b \psi - \frac{4ar(r^2+a^2)}{\Pi^3} \That \psi\c Z_{\lz} \psi\Big).
\]
We will need to modify this by adding a multiple of the Lagrangian $\g^{\mu\nu}\pr_\mu\psi\pr_\nu \psi$ so that we also get
a $| \That\psi|^2$ term. In fact, the multiple has to be chosen as $-h\frac{\TT^2_{\lz}}{\Pi^6}$ such that we obtain
\[
\frac{P[\lz]}{h}:=\frac{\TT_{\lz}}{\Pi^3}\Big(\frac{\TT_{\lz}}{\Pi^3}O^{\a\b}\D_\a\psi\D_\b\psi- \frac{4ar(r^2+a^2)}{\Pi^3}\That\psi\c Z_{\lz}\psi+\frac{\TT_{\lz}}{\Pi^3}\frac{(r^2+a^2)^2}{\Delta}|\That\psi|^2\Big).
\]
Note that for $\lz=-a$,
\[
\frac{P[-a]}{h}=\frac{\TT^2_{-a}}{r^{12}}\Big(|q|^2 |\nab_{e_1} \psi|^2+ |q|^2|\nab_{e_2} \psi|^2\Big)- \frac{4ar(r^2+a^2)\TT_{-a}}{r^{12}}\That\psi\c \Zhat \psi+\frac{\TT^2_{-a}}{r^{12}}\frac{(r^2+a^2)^2}{\Delta}|\That\psi|^2.
\]
When\footnote{Recall that the same choice was used in \eqref{eq:PolynTheta}.} $\sin\th=1$, we have $\Zhat=|q| e_2$, see \eqref{eq:identityZhat}, and therefore
\[
\frac{P[-a]}{h}=\frac{\TT^2_{-a}}{r^{12}}|q|^2|\nab_{e_1}\psi|^2+\begin{pmatrix}
\That\psi& |q|\nab_{e_2}\psi
\end{pmatrix}
\begin{pmatrix}
\frac{\TT^2_{-a}}{r^{12}}\frac{(r^2+a^2)^2}{\Delta}&-\frac{2ar(r^2+a^2)\TT_{-a}}{r^{12}}\\
-\frac{2ar(r^2+a^2)\TT_{-a}}{r^{12}} &\frac{\TT^2_{-a}}{r^{12}}
\end{pmatrix}
\begin{pmatrix}
\That\psi \\
|q|\nab_{e_2}\psi
\end{pmatrix}.
\]
Then the determinant of the above matrix is given by $\frac{\TT_{-a}^2(r^2+a^2)^2}{r^{24}\Delta}\big(\TT_{-a}^2-4a^2r^2\Delta\big)$ where $\TT_{-a}^2-4a^2r^2\Delta$ is precisely the polynomial $\Th(r)$ in \eqref{eq:PolynTheta}. Therefore in the nontrapping region, $P[-a]$ gives control of $\That\psi, |q|\nab\psi$, consistent with the result of Theorem \ref{Thm:Moraw3}.
\end{remark}


\subsubsection{Large modified trapping term $\Pt$}
\lab{section:Largemodified}

We choose $z=\frac{\Delta}{r^4}, f=\frac{-2\TT_{-a}}{r^6}, h=r^5$ in $\EE[-zhf\pr_r, -z\pr_r(hf), 0]$ and $w^{\flat}$ in $\EE[0, w^{\flat}, 0]$ to be a smooth function satisfying 
\beq\lab{eq:definitionofw'}
w^{\flat}=\begin{cases}
w^{\flat}_1=-\frac{4m^2r_+^2}{(r_+-m)^2}\frac{\De\TT_{-a}^2}{r^{11}}\quad &r\leq r_++\delta_1\\
w^{\flat}_2=- \frac{2\TT_{-a}^2}{r^7}\quad &r_++2\delta_1\leq r\leq R\\
w^{\flat}_3=-\frac{2m}{r^2}\quad &r\geq R+1
\end{cases}
\eeq
where $\delta_1$ is a sufficiently small constant depending on $a/m$ and $R$ is a sufficiently large constant to be chosen later. Then we have
\begin{align*}
|q|^2\Big( \EE[-zhf\pr_r, -z\pr_r(hf),0]+  \EE[0, w^{\flat},0] \Big)
&=\AAt|\pr_r\psi|^2 +\PPt+ \widetilde{\VV}|\psi|^2 
\end{align*}
where
\beq
\lab{eq:PTAAtVVt}
\bsplit
\Pt&=\begin{cases}
&-\frac{w^\flat_1 (r^2+a^2)^2}{ 2 \De}|\That\psi |^2 +\left(\frac{2\TT_{-a}^2}{r^7} +\frac 1 2 w^\flat_1\right)O^{\a\b} \D_\a\psi \D_\b\psi+ \frac{4ar(r^2+a^2)\TT_{-a}}{r^7}  \That\psi \c \Zhat\psi    \quad r\leq r_++\delta_1\\
&\frac{\TT_{-a}^2 (r^2+a^2)^2}{ \Delta r^7}|\That\psi |^2 +\frac{\TT_{-a}^2}{r^7} O^{\a\b} \D_\a\psi\D_\b\psi -\frac{4ar(r^2+a^2)\TT_{-a}}{r^7}  \That\psi\c \Zhat\psi\quad  r_++2\delta_1\leq r\leq R\\
&\frac{2m (r^2+a^2)^2}{ 2r^2 \De}|\That\psi |^2 +\left(\frac{2\TT_{-a}^2}{r^7} -\frac{m}{r^2}\right)O^{\a\b} \D_\a\psi \D_\b\psi+ \frac{4ar(r^2+a^2)\TT_{-a}}{r^7}  \That\psi \c \Zhat\psi\quad r\geq R+1
\end{cases}\\
\AAt&
=2mr^{-4}\De^2+O(m^2r^{-5}\Delta^2),\quad
\widetilde{\VV}
= 8mr^{-2}+O(m^2r^{-3}).
\end{split}
\eeq

\begin{remark}
Note that we do not need to derive positive lower bounds here for $\widetilde{\AA}, \widetilde{\VV}$ for all $r\geq r_+$.
The desired bounds will follow from the consideration in the next section in the context of the $\SS$-derivative estimates.
\end{remark}


We summarize the result in the following
\begin{lemma}
\lab{proposition:largemodifiedtrapping}
Consider the current $\widetilde{\EE}=\EE+\EE^{\flat}$ where $\EE=\EE[X, w, M]$ as in Proposition \ref{proposition:Morawetz1} (with $z=\frac{\Delta}{r^4}, f=\frac{-2\TT_{-a}}{r^6}, h=r^5, M_{\mu}=0$)
and $\EE^{\flat}=\EE[0,w^{\flat}, 0]$ with $w^{\flat} $ defined in \eqref{eq:definitionofw'}. Then,
\beq
\lab{eq:identity-forEEt}
|q|^2\widetilde{\EE}=\AAt|\pr_r\psi|^2 +\PPt+ \widetilde{\VV}|\psi|^2
\eeq
with $\Pt,\AAt, \widetilde{\VV}$ given by \eqref{eq:PTAAtVVt}.
\end{lemma}

\subsubsection{Coercivity of  $\Pt$ away from the trapping region}

\begin{lemma}\lab{proposition:coercivitynontrap}
The quadratic form $\Pt$ is positive in the non-trapping region $[r_+, \rhat_1)\cup(\rhat_2, \infty)$.
Moreover $\Pt$ controls the derivatives $|\That\psi|^2, |\nab \psi|^2$ outside a small neighborhood of the trapping region
$[\rhat_1, \rhat_2]$.
\end{lemma}
\begin{proof}
Before starting, we recall that the trapping region for the Kerr metric $\g_{a, m}$ has been identified in Proposition \ref{Prop:r-trapped.region} to be included in the interval $[\rhat_1, \rhat_2]$ where the two $r$-values are the exterior roots of the polynomial $\Th(r)$ introduced in \eqref{eq:PolynTheta}.

We analyze the new trapping term in \eqref{eq:PTAAtVVt}
\begin{align*}
\Pt&:=-\frac{w^{\flat} (r^2+a^2)^2}{ 2 \De}|\That\psi |^2 +\left(\frac{2\TT_{-a}^2}{r^7} +\frac 1 2 w^{\flat}\right)O^{\a\b} \D_\a\psi \D_\b\psi+ \frac{4ar(r^2+a^2)\TT_{-a}}{r^7}  \That\psi \c \Zhat\psi
\end{align*}
where $w^{\flat}$ is the smooth function introduced in \eqref{eq:definitionofw'}. Since according to \eqref{eq:identityZhat}
\[
\Zhat=Z+aT=\frac{(r^2+a^2)a\cos^2\th}{|q|^2}\That+\frac{r^2\sin\th}{|q|^2}|q|e_2,
\]
we rewrite
\[
\Pt=F_1|\That\psi |^2+2F_2\That\psi\c|q|e_2\psi+F_3\Big(|q|^2|e_2(\psi)|^2+|q|^2|e_1(\psi)|^2\Big)
\]
where
\begin{align*}
F_1&=-\frac{w^{\flat} (r^2+a^2)^2}{ 2 \De}-\frac{\TT_{-a} (r^2+a^2)^2}{r^7}\frac{4ra^2\cos^2\th}{|q|^2},\\
F_2&=-\frac{2a(r^2+a^2)\TT_{-a}\sin\th}{r^4|q|^2},\quad
F_3=\frac{2\TT_{-a}^2}{r^7} +\frac 1 2 w^{\flat}.
\end{align*}
Determining the region where the quadratic form $\Pt$ is positive definite is equivalent to identifying the region where
\beq\label{eq:F1anddeterminant}
F_1(\textrm{ or } F_3)>0\quad\textrm{and}\quad D=\det\begin{pmatrix}
F_1& F_2\\
F_2&F_3
\end{pmatrix}>0.
\eeq
According to the definition of $w^{\flat}$ in \eqref{eq:definitionofw'}, it suffices to prove the following statements
\begin{enumerate}
\item[(1)] When $w^{\flat}=w_3^{\flat}$, \eqref{eq:F1anddeterminant} holds true for $r\geq R'$ where $R'$ is a sufficiently large constant.
\item[(2)] When $w^{\flat}=w_1^{\flat}$, \eqref{eq:F1anddeterminant} holds true at $r=r_+$, and thus on $[r_+, r_++\delta']$ for some $\delta'>0$.
\item[(3)] When $w^{\flat}=w_2^{\flat}$, \eqref{eq:F1anddeterminant} holds true on $[r_+, \rhat_1)\cup (\rhat_2, \infty)$
\end{enumerate}
and then choose $\delta_1=\delta'/2, R=R'$.

For part (1), since $w_3^{\flat}=\frac{-2m}{r^2}$, we have for $r\gg1$
\[
F_1\gtrsim m,\quad F_2\sim ar^{-1},\quad F_3\gtrsim r^{-1}
\]
and thus $F_1>0$ and $D=F_1F_3-F_2^2\gtrsim mr^{-1}>0$.

For part (2), when $w^{\flat}=w^{\flat}_1=-\frac{4m^2r_+^2}{(r_+-m)^2}\frac{\Delta\TT_{-a}^2}{r^{11}}$, using the fact $\TT_{-a}|_{r=r_+}=(2r\De-r^2(r-m))|_{r=r_+}=-r_+^2(r_+-m)$ we compute
\begin{align*}
F_1|_{r=r_+}&\geq -\frac{w^{\flat} (r^2+a^2)^2}{ 2 \De}|_{r=r_+}=\frac{2m^2(r_+^2+a^2)^2}{r_+^5}>0\\
F_2|_{r=r_+}&=\frac{2a(r_+^2+a^2)(r_+-m)\sin\th}{r_+^2|q|^2},\quad F_3|_{r=r_+}=\frac{2(r_+-m)^2}{r_+^3}
\end{align*}
and thus
\begin{align*}
D|_{r=r_+}&=(F_1F_3-F_2^2)|_{r=r_+}=\frac{4(r_+^2+a^2)^2(r_+-m)^2}{r_+^4}\left(\frac{m^2}{r_+^4}-\frac{a^2\sin^2\th}{|q|^4}\right)\\
&\geq\frac{4(r_+^2+a^2)^2(r_+-m)^2}{r_+^4}\c  \frac{m^2-a^2}{r_+^4}>0.
\end{align*}
This proves part (2).

For part (3), when $w^{\flat}=w^{\flat}_2=\frac{-2\TT_{-a}}{r^7}$, we have
\[
F_1=\frac{\TT_{-a} (r^2+a^2)^2}{  r^7}\Big(\frac{\TT_{-a}}{\De}-\frac{4ra^2\cos^2\th}{|q|^2}\Big),\quad
F_2=-\frac{2a(r^2+a^2)\TT_{-a}\sin\th}{r^4|q|^2},\quad
F_3=\frac{\TT_{-a}^2}{r^7}
\]
Then the determinant is given by
\begin{align*}
D&=F_1F_3-F_2^2=\frac{\TT^3_{-a} (r^2+a^2)^2}{  r^{14}}\Big(\frac{\TT_{-a}}{\De}-\frac{4ra^2\cos^2\th}{|q|^2}\Big)-\frac{4a^2r^6(r^2+a^2)^2\TT_{-a}^2\sin^2\th}{r^{14}|q|^4}\\
&=\frac{\TT^2_{-a} (r^2+a^2)^2}{  \Delta r^{14}}\Big(\TT_{-a}^2-\frac{4a^2r\TT_{-a}\Delta\cos^2\th}{|q|^2}-\frac{4a^2r^6\Delta\sin^2\th}{|q|^4}\Big).
\end{align*}
As in Proposition \ref{Prop:r-trapped.region} let $r_2$ be the largest root of
\beaa
r^{-1}\TT_{-a}= r^{-1}\big( \TT +a^2 (r-m)\big)=\big( r^2 - 3mr +2a^2\big)= (r-r_1)(r-r_2)
\eeaa
so that \footnote{Because $r_1\le r_+$.} $\TT_{-a}(r)\le 0$ for $r\in [r_+, r_{2}]$ and $\TT_{-a}(r)\geq 0$ for $[r_2,\infty)$.

{\bf Case $r\in [r_+, r_2]$.} Since $\TT_{-a}(r)\leq 0$,
\begin{align*}
D&\geq \frac{\TT^2_{-a}(r^2+a^2)^2}{  \Delta r^{14}}\Big(\TT_{-a}^2-\frac{4a^2r^6\Delta\sin^2\th}{|q|^4}\Big)\geq \frac{\TT^2_{-a} (r^2+a^2)^2}{  \Delta r^{14}}\Big(\TT_{-a}^2-\frac{4a^2r^6\Delta}{r^4}\Big)\\
&=\frac{\TT^2_{-a} (r^2+a^2)^2}{  \Delta r^{14}}\Big(\TT_{-a}^2-4a^2r^2\Delta \Big)=\frac{\TT^2_{-a} (r^2+a^2)^2}{  \Delta r^{14}}\Theta(r)
\end{align*}
with $\Th(r)$ the polynomial defined in Remark \ref{remark-Theta}. According to Proposition \ref{Prop:r-trapped.region} we know that $\Theta(r)>0$ and $H_3(r)>0$ on $[r_+, \rhat_1)$ where $\rhat_1$ is the lower bound of the trapping region $[\rhat_1, \rhat_2]$.

{\bf Case $r\in [r_2, \infty)$.} Since $\TT_{-a}(r)\geq 0$, we have
\begin{align*}
D&=\frac{\TT^2_{-a} (r^2+a^2)^2}{  \Delta r^{14}}\Big(\TT_{-a}^2-\frac{4a^2r\TT_{-a}\Delta\cos^2\th}{|q|^2}-\frac{4a^2r^6\Delta\sin^2\th}{|q|^4}\Big)\\
&\geq\frac{\TT^2_{-a} (r^2+a^2)^2}{  \Delta r^{14}}\Big(\TT_{-a}^2-\frac{4a^2\TT_{-a}\Delta\cos^2\th}{r}-4a^2r^2\Delta\sin^2\th\Big)\\
&=\frac{\TT^2_{-a} (r^2+a^2)^2}{  \Delta r^{14}}\Big(\TT_{-a}^2-\frac{4a^2\TT_{-a}\Delta}{r}+\frac{4a^2\Delta\big(\TT_{-a}-r^3\big)}{r}\sin^2\th\Big).
\end{align*}
Since $\TT_{-a}-r^3=-3mr^2+2a^2r<0$ on $[r_+,\infty)$, we derive
\begin{align*}
D&\geq \frac{\TT^2_{-a} (r^2+a^2)^2}{  \Delta r^{14}}\Big(\TT_{-a}^2-\frac{4a^2\TT_{-a}\Delta}{r}+\frac{4a^2\Delta\big(\TT_{-a}-r^3\big)}{r}\sin^2\th\Big)\Big|_{\sin^2\th=1}\\
&=\frac{\TT^2_{-a} (r^2+a^2)^2}{  \Delta r^{14}}\Big(\TT_{-a}^2-4a^2r^2\Delta \Big)=\frac{\TT^2_{-a} (r^2+a^2)^2}{  \Delta r^{14}}\Theta(r).
\end{align*}
Appealing to Proposition \ref{Prop:r-trapped.region} again, we see that $\Theta(r)>0$ and $F_3(r)>0$ on $(\rhat_2, \infty)$.

Therefore, with the choice of $w^{\flat}$ in \eqref{eq:definitionofw'} we conclude that
\[
\widetilde{P}=F_1|\That\psi |^2+2F_2\That\psi\c|q|e_2\psi+F_3\big(|q|^2|e_1(\psi)|^2+|q|^2|e_2(\psi)|^2\big)
\]
is positive definite on $[r_+, \rhat_1)\cup(\rhat_2, \infty)$. Moreover, $\widetilde{P}$ controls the derivatives $|\That\psi|^2, |\nab\psi|^2$ outside the trapping region $[\rhat_1, \rhat_2]$.
\end{proof}

The proof of Proposition \ref{Thm:Moraw3} follows now by combining Lemmas \ref{proposition:largemodifiedtrapping} and \ref{proposition:coercivitynontrap}, integrating over $\DD(\tau_1,\tau_2)$, and controlling the boundary terms as in section \ref{section:boundary}.

\subsection{Axial frequency dependent  estimates}
In this section we will prove Proposition \ref{Thm:Moraw2-boundedL}, which we recall as follows.
    \begin{proposition}
  \lab{Thm:low.ax.frequency}
 Let  $\psi $ be  a solution of  $\square_{a,m} \psi=N$ supported on $Z$-modes  $1\leq |\ell|\leq \La$.  Then, for  any $\La\ge 1 $ there exist  $s_0(\La)$ (independent of $|a|,m$) such that for any given $0<\de\leq 1$
    \beq
  \Mor^{s_0}[\psi](\tau_1, \tau_2) \les_{\La} \Big(\EFdeg^{s_0}[\psi](\tau_1, \tau_2) +E^{s_0}[\psi](\tau_1)+\NN^{s_0}[\psi,N](\tau_1,\tau_2)\Big).
  \eeq
  where $\Mor^s[\psi](\tau_1,\tau_2):=\sum_{k\leq s}\Mor[\dk^k\psi](\tau_1,\tau_2)$ and
\[
  \Mor[\psi](\tau_1, \tau_2) =        \int_{\DD(\tau_1, \tau_2) }\frac{m}{r^2}| \Rhat  \psi|^2  +\frac{m}{r^4} |\psi|^2+
    \frac{\TT^2}{r^6} \Big(\frac{m}{r^2} |(e_3, e_4) \psi|^2 + \frac{1}{r}|\nab\psi|^2\Big).
    \]
      \end{proposition}

The proof proceeds in steps. For simplicity  we  neglect the inhomogeneous term  $N$. The reader can easily verify  its  contribution  to the right hand side of  our estimate.

{\bf Step 1.} We will prove the following lemma. 
\begin{lemma} 
\lab{le:conditionalonlowerorder}
Under the assumption of Proposition \ref{Thm:low.ax.frequency}, the following estimate holds true for $r_0$ sufficiently large
\beq
\lab{eq:conditionalonlowerorder}
\bsplit
&\sum_{k_1+2k_2\leq s}\Mor[(T,Z)^{k_1}\OO^{k_2}\psi](\tau_1,\tau_2)\\
&\quad\leq C(a,m, s,\La) \Big( \sum_{ k_1+2k_2\leq s}\EFdeg[(T,Z)^{ j_1}\OO^{ j_2}\psi](\tau_1,\tau_2)+\sum_{ k_1+2k_2\leq s}E[(T,Z)^{ j_1}\OO^{ j_2}\psi](\tau_1)\\
&\qquad+\int_{\DD_{\leq r_0}(\tau_1,\tau_2)} \frac{m}{r^4}|\psi|^2 \Big).
\end{split}
\eeq  
\end{lemma}
\begin{proof}

 According to $Z$-conditional Morawetz estimate in Proposition \ref{Thm:Moraw2}, we have
 \beq
   \lab{eq:Thm-Moraw2-finiteZ}
\Mor[\psi](\tau_1,\tau_2) 
            \les \EFdeg[\psi](\tau_1,\tau_2)+E[\psi](\tau_1)         +\La^2\int_{\DD_{\leq r_0}(\tau_1,\tau_2)} \frac{m}{r^4}|\psi|^2  
                                \eeq
            where $r_0$ is a sufficiently large constant. Applying \eqref{eq:Thm-Moraw2-finiteZ} to $Z\psi$ yields
   \beq
    \lab{eq:Thm-Moraw2-finiteZ-Z}
               \Mor[Z\psi](\tau_1,\tau_2) 
            \les \EFdeg[Z\psi](\tau_1,\tau_2)+E[Z\psi](\tau_1)         +\La^4\int_{\DD_{\leq r_0}(\tau_1,\tau_2)} \frac{m}{r^4}|\psi|^2.  
              \eeq
   Applying \eqref{eq:Thm-Moraw2-finiteZ} to $T\psi$ yields
   \beq
   \lab{eq:Thm-Moraw2-finiteZ-T}  
     \Mor[T\psi](\tau_1,\tau_2) \les \EFdeg[T\psi](\tau_1,\tau_2)+E[T\psi](\tau_1)         +\La^2\int_{\DD_{\leq r_0}(\tau_1,\tau_2)} \frac{m}{r^4}|T\psi|^2.
       \eeq    
Let $\chi$ be a nonnegative smooth function such that $\chi=1$ on $r\in[r_{\TT}-\frac{r_{\TT}-r_+}{3}, r_{\TT}+\frac{r_{\TT}-r_+}{3}]$ and $\chi=0$ for $r\in(-\infty, r_{\TT}-\frac{r_{\TT}-r_+}{2}]\cup [r_{\TT}+\frac{r_{\TT}-r_+}{2},\infty)$.  In particular $\chi'$ is supported away from the trapping $r=r_{\TT}$.
 We further  proceed by integrating by parts and   using definition of  the quantity  $\Mor[\psi]$ 
\begin{align*}
\int_{\DD(\tau_1,\tau_2)} \frac{m}{r^4}|T\psi|^2&\les \int_{\DD(\tau_1,\tau_2)} \chi(r)\frac{m}{r^4}|T\psi|^2+\int_{\DD(\tau_1,\tau_2)} (1-\chi(r))\frac{m}{r^4}|T\psi|^2\\
&\les \int_{\DD(\tau_1,\tau_2)} \chi(r)|T\psi|^2|q|^{-2}dv_{\g}+\Mor[\psi](\tau_1,\tau_2)\\
&\les  \int_{\DD(\tau_1,\tau_2)} \chi(r)\pr_{r}(r-r_{\TT})|T\psi|^2 |q|^{-2}dv_{\g}+\Mor[\psi](\tau_1,\tau_2)\\
&\les  \int_{\DD(\tau_1,\tau_2)} \chi(r)|r-r_{\TT}||\pr_rT\psi\c T\psi|| q|^{-2}dv_{\g}+\Mor[\psi](\tau_1,\tau_2)+\Edeg[\psi](\tau_1,\tau_2)\\
&\les \ep \Mor[T\psi](\tau_1,\tau_2)+\ep^{-1}\Mor[\psi](\tau_1,\tau_2)+\Edeg[\psi](\tau_1,\tau_2).
\end{align*}
Combining this with \eqref{eq:Thm-Moraw2-finiteZ-T} and \eqref{eq:Thm-Moraw2-finiteZ} and choosing $\ep$ sufficiently small such that $\ep  \La^2\ll1$, we derive
 \begin{align*}
  \Mor[T\psi](\tau_1,\tau_2)  &\les  \EFdeg[T\psi](\tau_1,\tau_2)+E[T\psi](\tau_1)        +\La^2\big(\La^2\Mor[\psi](\tau_1,\tau_2)+\Edeg[\psi](\tau_1,\tau_2)\big)\\
   &\les \La^4 \big(\EFdeg[T^{\leq 1}\psi](\tau_1,\tau_2)+ E[T^{\leq 1}\psi](\tau_1)  \big)       +\La^6  \int_{\DD_{\leq r_0}(\tau_1,\tau_2)} \frac{m}{r^4}|\psi|^2.
   \end{align*}
   Similarly, we have
   \beq
   \lab{eq:higherTZ}
   \bsplit
\Mor[(T,Z)^{k_1}\psi](\tau_1,\tau_2)&\leq  C_1(a,m, k_1,\La)\Big(\EFdeg[(T,Z)^{\leq k_1}\psi](\tau_1,\tau_2) +E[(T,Z)^{\leq k_1}\psi](\tau_1) \\
&\quad+\int_{\DD_{\leq r_0}(\tau_1,\tau_2)} \frac{m}{r^4}|\psi|^2\Big).
\end{split}
       \eeq
       Applying \eqref{eq:Thm-Moraw2-finiteZ} to $\OO\psi$ yields
   \beq
   \lab{eq:Opsi-sect10}
     \Mor[\OO\psi](\tau_1,\tau_2) \les  \EFdeg[\OO\psi](\tau_1,\tau_2) +E[\OO\psi](\tau_1)       +\La^2\int_{\DD_{\leq r_0}(\tau_1,\tau_2)} \frac{m}{r^4}|\OO\psi|^2.
    \eeq    
To estimate  $\int_{\DD_{\leq r_0}(\tau_1,\tau_2)} \frac{m}{r^4}|\OO\psi|^2$, by taking the $L^2 $ norm of the elliptic  operator  $\frac{1}{r|q|}(\pr_{\tilde{r}}\De\pr_{\tilde{r}}\psi+\OO\psi)$, integration by parts and using the wave equation (see \eqref{eq:ellipticIBP1} and \eqref{eq:ellipticIBP2} for detailed calculation  with $\OO$ replaced by $\lapSS$ there), we derive
\begin{align*}
\int_{\DD_{\leq r_0}(\tau_1,\tau_2)} \frac{m}{r^4}|\OO\psi|^2&\les \Mor[(T,Z)^{\leq 2}\psi] (\tau_1,\tau_2)+\ep\Mor[\OO\psi](\tau_1,\tau_2)+\ep^{-1}\Mor[(T,Z)^{\leq 1}\psi](\tau_1,\tau_2)\\
&\quad +\EFdeg[(T,Z,\OO)^{\leq 1}\psi](\tau_1,\tau_2).
\end{align*}
Combining this with \eqref{eq:Opsi-sect10} and \eqref{eq:higherTZ} and choosing $\ep \La^2 \ll 1$, we finally obtain
\begin{align*}
\Mor[\OO\psi](\tau_1,\tau_2)&\leq   C_1(a,m,\La)\Big( \EFdeg[(T,Z)^{\leq 2}\psi](\tau_1,\tau_2) +   \Edeg[\OO\psi](\tau_1,\tau_2) \\
&\quad+ E[(T,Z)^{\leq 2}\psi](\tau_1) +   E[\OO\psi](\tau_1)+ \int_{\DD_{\leq r_0}(\tau_1,\tau_2)} \frac{m}{r^4}|\psi|^2\Big). 
\end{align*}
Similarly, we have
   \beq
   \lab{eq:higherOO}
   \bsplit
\Mor[\OO^{k_2}\psi](\tau_1,\tau_2)&\leq  C_1(a,m, k_2,\La)\Big(\sum_{j_1+2j_2\leq 2k_2}\EFdeg[(T,Z)^{j_1}\OO^{j_2} \psi](\tau_1,\tau_2)  \\
&\quad+\sum_{j_1+2j_2\leq 2k_2}E[(T,Z)^{j_1}\OO^{j_2} \psi](\tau_1) +\int_{\DD_{\leq r_0}(\tau_1,\tau_2)} \frac{m}{r^4}|\psi|^2\Big).
\end{split}
       \eeq 
       Combining \eqref{eq:higherTZ} and \eqref{eq:higherOO} completes the proof of Lemma \ref{le:conditionalonlowerorder}.
       \end{proof}  

{\bf Step 2.} We combine Lemma \ref{le:conditionalonlowerorder} with Lemma \ref{le:Pohozaev}. More precisely, for some $r_1\gg1$, Lemma \ref{le:Pohozaev} gives
\begin{align*}
&\int_{\DD(\tau_1,\tau_2)}r^{-2}\Big(|\pr_\rt\psi|^2+|T\psi|^2\Big)+r^{-1}|\nab\psi|^2+r^{-4}|\psi|^2\\
&\quad\les \int_{\DD_{\leq r_1}(\tau_1,\tau_2)}|T\psi|^2+\EFdeg[\psi](\tau_1,\tau_2)+E[\psi](\tau_1).\end{align*}
  Applying this estimate iteratively to $T^{\leq k-1}\psi$ we derive
\begin{align*}
&\int_{\DD(\tau_1,\tau_2)}r^{-2}\Big(|\pr_\rt\psi|^2+|T\psi|^2\Big)+r^{-1}|\nab\psi|^2+r^{-4}|\psi|^2\\
&\quad\les_k \int_{\DD_{\leq r_1}(\tau_1,\tau_2)}|T^k\psi|^2+\EFdeg[T^{\leq k-1}\psi](\tau_1,\tau_2)+E[T^{\leq k-1}\psi](\tau_1).
\end{align*}
Combining this with Lemma \ref{le:conditionalonlowerorder}, we obtain for any $0\leq k\leq s$
\beq
\lab{eq:step2Tconditional}
\bsplit
&\sum_{k_1+2k_2\leq s}\Mor[(T,Z)^{k_1}\OO^{k_2}\psi](\tau_1,\tau_2)\leq C(a,m, s,k,\La) \Big(\int_{\DD_{\leq r_1}(\tau_1,\tau_2)} \frac{m}{r^4}|T^k\psi|^2\\
&\quad+ \sum_{ k_1+2k_2\leq s}\big(\EFdeg[(T,Z)^{ k_1}\OO^{ k_2}\psi](\tau_1,\tau_2)+E[(T,Z)^{ k_1}\OO^{ k_2}\psi](\tau_1) \big)\Big).
  \end{split}
\eeq
{\bf Step 3.} In order to control the term $\int_{\DD_{\leq r_1}(\tau_1,\tau_2)} \frac{m}{r^4}|T^{k}\psi|^2$, we turn to the Carleman estimate. 
We recall that
\begin{align*}
|q|^2\square_{a,m}\psi=-\frac{(r^2+a^2)^2}{\De}\That^2\psi+\pr_r(\De\pr_r\psi)+\OO\psi=|q|^2N.
\end{align*}
We then define the following conjugated operator
\beq
\lab{eq:Conjucation-C}
L_{\la}:=e^{\la f(r)}|q|^2\square_{a,m} e^{-\la f(r)}.
\eeq
and thus we have with $\psi_{\la}=e^{\la f(r)}\psi$
\beq
L_{\la}\psi_{\la}=e^{\la f(r)}|q|^2\square_{a,m}\psi=e^{\la f(r)}|q|^2N.
\eeq
A straightforward calculation implies
\beq
L_{\la}=|q|^2\square_{a,m}-2\la \De f'\pr_r+\Big(\la^2\De(f')^2-\la (\De f')'\Big).
\eeq
where $'$ denotes the derivative with respect to $r$. We further split $L_{\la}=S_{\la}+A_{\la}$ into the symmetric part $S_{\la}$ and anti-symmetric part $A_{\la}$ (with respect to $|q|^{-2}dv_{\g}=sin\th dt dr d\th d\phi$) where
\[
S_{\la}=|q|^2\square_{a,m}+\la^2\De(f')^2,\quad A_{\la}=-2\la\De f'\pr_r-\la(\De f')'.
\]
Then we have 
\beq
\lab{eq:takingsquare}
\int_{\DD(\tau_1,\tau_2)}|L_\la \psi_{\la}|^2|q|^{-2}dv_{\g}=\int_{\DD(\tau_1,\tau_2)}(|S_{\la}\psi_{\la}|^2+|A_{\la}\psi_{\la}|^2+2S_{\la}\psi_{\la}\c A_{\la}\psi_{\la})|q|^{-2}dv_{\g}.
\eeq
We write
\[
S_{\la}\psi_{\la}\c A_{\la}\psi_{\la}=\la |q|^2\square_{a,m}\psi_{\la} \c \big(-2\De f'\pr_r\psi_{\la}-(\De f')'\psi_{\la}\big)+\la^3\De(f')^2\psi_{\la} \big(-2\De f'\pr_r\psi_{\la}-(\De f')'\psi_{\la}\big).
\]
We first compute
\begin{align*}
\la^3\De(f')^2\psi_{\la} \big(-2\De f'\pr_r\psi_{\la}-(\De f')'\psi_{\la}\big)&=\la^3\Big(\big(\De^2(f')^3\big)'-\De(f')^2(\De f')'\Big)|\psi_{\la}|^2 -\pr_r\Big(\la^3\De^2(f')^3|\psi_{\la}|^2\Big)\\
&=\la^3\big(\De(f')^2\big)'\De f'|\psi_{\la}|^2- \pr_r\Big(\la^3\De^2(f')^3|\psi_{\la}|^2\Big)\\
&=\la^3\big(2\De f'f''+\De'(f')^2\big)\De f'|\psi_{\la}|^2-\pr_r\Big(\la^3\De^2(f')^3|\psi_{\la}|^2\Big)\\
&=2\la^3\De^{3/2}(f')^2\big(\De^{1/2}f'\big)'|\psi_{\la}|^2-\pr_r\Big(\la^3\De^2(f')^3|\psi_{\la}|^2\Big).
\end{align*}
  With $z=\frac{\De}{(r^2+a^2)^2}$, we write
  \begin{align*}
 &|q|^2\square_{a,m}\psi_{\la} \c \big(-2\la\De f'\pr_r\psi_{\la}-\la(\De f')'\psi_{\la}\big)\\
 &\quad=-z^{-1}\That^2\psi_{\la}\c \big(-2\la\De f'\pr_r\psi_{\la}-\la(\De f')'\psi_{\la}\big)+\OO\psi_{\la}\c \big(-2\la\De f'\pr_r\psi_{\la}-\la(\De f')'\psi_{\la}\big)\\
 &\qquad+\pr_r(\De\pr_r\psi_{\la})\c \big(-2\la\De f'\pr_r\psi_{\la}-\la(\De f')'\psi_{\la}\big).
 \end{align*}
 We further compute 
 \begin{align*}
 &-z^{-1}\That^2\psi_{\la}\c \big(-2\la\De f'\pr_r\psi_{\la}-\la(\De f')'\psi_{\la}\big)\\
&\quad=-\la (r^2+a^2)^2z^{-1} z' f'|\That\psi_{\la}|^2-4\la ar  f'\That\psi_{\la}\c Z\psi_{\la}\\
&\qquad+\That\Big(\la z^{-1}(\De f')' \That\psi_{\la}\c\psi_{\la}\Big)+\That\Big(2\la z^{-1}\De f' \That\psi_{\la}\c\pr_r\psi_{\la}\Big)-\pr_r\Big(\la z^{-1}\De f'|\That\psi_{\la}|^2\Big).
\end{align*}
For the second term       containing $\OO\psi_{\la}=|q|^2\D_\a\bigl(|q|^{-2}O^{\a\b}\D_\b\psi_{\la}\bigr)$,  we calculate
\begin{align*}
&\OO\psi_{\la}\c\bigl(-2\la\De f'\pr_r\psi_{\la}-\la(\De f')'\psi_{\la}\bigr)\\
&\quad=-|q|^2\D_\a\big(\la (\De f')'|q|^{-2}O^{\a\b}\D_\b\psi_{\la}\c\psi_{\la}\big)-|q|^2\D_\a\big(2\la \De f'|q|^{-2}O^{\a\b}\D_\b\psi_{\la}\c\pr_r\psi_{\la}\big)\\
&\qquad+\pr_r\big(\la \De f'O^{\a\b}\D_\a\psi_{\la}\c\D_\b\psi_{\la}\big).
\end{align*}
It remains to calculate
\begin{align*}
&\pr_r(\De\pr_r\psi_{\la})\c \big(-2\la\De f'\pr_r\psi_{\la}-\la(\De f')'\psi_{\la}\big)\\
&\quad=\la\big( f''\De^2+\De(\De f')'\big)|\pr_r\psi_{\la}|^2+\la (\De f')''\De\pr_r\psi_{\la}\c\psi_{\la}\\
&\qquad+\pr_r\Big(-\la f'|\De\pr_r\psi_{\la}|^2\Big)+\pr_r\Big(-\la  (\De f')'\De\pr_r\psi_{\la}\c\psi_{\la}\Big)\\
&\quad=2\la \De^{3/2}\big(\De^{1/2}f'\big)'|\pr_r\psi_{\la}|^2-\frac12\la\big(\De(\De f')''\big)'|\psi_{\la}|^2\\
&\qquad+\pr_r\Big(-\la  f'|\De\pr_r\psi_{\la}|^2\Big)+\pr_r\Big(-\la  (\De f')'\De\pr_r\psi_{\la}\c\psi_{\la}\Big)+\frac12\pr_r\Big(\la(\De f')''\De|\psi_{\la}|^2\Big).\end{align*}
Therefore, we conclude
\beq
\lab{eq:Carlemancrossterm}
\bsplit
2S_{\la}\psi_{\la}\c A_{\la}\psi_{\la}
&=4\la \De^{3/2}\big(\De^{1/2}f'\big)'|\pr_r\psi_{\la}|^2-2\la (r^2+a^2)^2z^{-1} z' f'|\That\psi_{\Red{\la}}|^2-8\la ar  f'\That\psi_{\la}\c Z\psi_{\la}\\
&\quad+\Big(4\la^3\De^{3/2}(f')^2\big(\De^{1/2}f'\big)'
-\la\big(\De(\De f')''\big)'\Big)|\psi_{\la}|^2+2\Div
\end{split}
\eeq
where
\beq
\lab{eq:CarlemanDiv}
\bsplit
\Div&=\That\Big(2\la z^{-1}\De f'\That\psi_{\la}\c\pr_r\psi_{\la}+\la z^{-1}(\De f')'\That\psi_{\la}\c\psi_{\la}\Big)\\
&\quad-|q|^2\D_\alpha\Big(2\la \De f'|q|^{-2}O^{\alpha\beta}\D_\beta\psi_{\la}\c\pr_r\psi_{\la}+\la (\De f')'|q|^{-2}O^{\alpha\beta}\D_\beta\psi_{\la}\c\psi_{\la}\Big)\\
&\quad+\pr_r\Big(-\la^3\De^2(f')^3|\psi_{\la}|^2-\la z^{-1}\De f'|\That\psi_{\la}|^2
+\la \De f'O^{\alpha\beta}\D_\alpha\psi_{\la}\c\D_\beta\psi_{\la}\\
&\qquad-\la  f'|\De\pr_r\psi_{\la}|^2
-\la \De(\De f')'\pr_r\psi_{\la}\c\psi_{\la}+\frac12\la\De(\De f')''|\psi_{\la}|^2
\Big).
\end{split}
\eeq
We summarize the above calculation in the following. 
\begin{lemma}
\lab{prop:carleman-integral-identity}
Let $f=f(r)$ be a $C^4$ radial function, and let $\la>0$. With $L_{\la}$, $S_{\la}$, $A_{\la}$, $z=\De/(r^2+a^2)^2$ and $\Div$ defined as above, we have
\beq
\lab{eq:carleman-integral-identity1}
\bsplit
&4\la\int_{\DD(\tau_1,\tau_2)}
\De^{3/2}\big(\De^{1/2}f'\big)'|\pr_r\psi_{\la}|^2|q|^{-2}dv_{\g}\\
&\quad+2\la\int_{\DD(\tau_1,\tau_2)} -(r^2+a^2)^2z^{-1}z' f'|\That\psi_{\la}|^2|q|^{-2}dv_{\g}-8\la \int_{\DD(\tau_1,\tau_2)}
ar f'\That\psi_{\la}\c Z\psi_{\la}\,|q|^{-2}dv_{\g}\\
&\quad+\int_{\DD(\tau_1,\tau_2)}
\Big(4\la^3\De^{3/2}(f')^2\big(\De^{1/2}f'\big)'
-\la\big(\De(\De f')''\big)'\Big)|\psi_{\la}|^2|q|^{-2}dv_{\g}\\
&\quad+\int_{\DD(\tau_1,\tau_2)}
\bigl(|S_{\la}\psi_{\la}|^2+|A_{\la}\psi_{\la}|^2\bigr)|q|^{-2}dv_{\g}+2\int_{\DD(\tau_1,\tau_2)}\Div\,|q|^{-2}dv_{\g}\\
&=\int_{\DD(\tau_1,\tau_2)}\big|L_{\la}\psi_{\la}\big|^2|q|^{-2}dv_{\g}.
\end{split}
\eeq
\end{lemma}
\begin{proof}
The proof of \eqref{eq:carleman-integral-identity1} follows from integrating \eqref{eq:takingsquare} and \eqref{eq:Carlemancrossterm} over $\DD(\tau_1,\tau_2)$.\end{proof}
Next, we make the following choice of $f$
\beq
\lab{eq:choice1off}
f'=\frac{r-r_{\TT}}{(r-m)\sqrt{\De}}
\eeq
where $r_{\TT}$ is the largest root of $\TT=r^3-3mr^2+a^2r+ma^2$. By writing $\TT=(r-r_{\TT})\TT_2(r)$, we compute (using $z'=\frac{-2\TT(r)}{(r^2+a^2)^3}= -\frac{2(r-r_{\TT})\TT_2(r)}{(r^2+a^2)^3}$)
\beq
\lab{eq:coeffofchoice1}
\bsplit
&-(r^2+a^2)^2z^{-1}z'f' =\frac{2(r^2+a^2)(r-r_{\TT})^2\TT_2(r)}{(r-m)\De^{3/2}},\quad rf'=
\frac{r(r-r_{\TT})}{(r-m)\sqrt{\De}},\quad (\De^{1/2}f')'=\frac{r_{\TT}-m}{(r-m)^2},\\
&\De^{3/2}(\De^{1/2}f')'=\frac{(r_{\TT}-m)\De^{3/2}}{(r-m)^2},\qquad    \De^{3/2}(f')^2(\De^{1/2}f')'=\frac{(r_{\TT}-m)\De^{1/2}(r-r_{\TT})^2}{(r-m)^4},\\
& \big(\De(\De f')''\big)'=\frac{m^2-a^2}{\De^{3/2}}\Big(r-m-\frac{(r_{\TT}-m)(m^2-a^2)}{(r-m)^2}\Big)-\frac{6(r_{\TT}-m)(m^2-a^2)\De^{1/2}}{(r-m)^4}.
 \end{split}
\eeq

Then we have the following.
\begin{lemma}
\lab{prop:Carleman1}
Suppose $\psi$ satisfies the assumption of Proposition \ref{Thm:low.ax.frequency} and has compact radial support in $(r_+,\infty)$. Let $f'$ be defined as in \eqref{eq:choice1off}. Then for each fixed $\La\geq 1$, there exists $\la=\la(\La)\gg 1$ (independent of $|a|,m$) such that the following holds true, modulo acceptable boundary terms on $\tau=\tau_1,\tau_2$ in the sense of Definition~\ref{Def:acceptable}.
\beq
\lab{eq:Carleman1}
\bsplit
&\int_{\DD(\tau_1,\tau_2)}\Big(\la\frac{m\De^{3/2}}{(r-m)^2}|\pr_r\psi_{\la}|^2+\la\frac{(r^2+a^2)(r-r_{\TT})^2\TT_2(r)}{(r-m)\De^{3/2}}|\That \psi_{\la}|^2\Big)|q|^{-2}dv_{\g}\\
&\quad+\int_{\DD(\tau_1,\tau_2)}
\Big(\la^3\frac{m\De^{1/2}(r-r_{\TT})^2}{(r-m)^4}+\la^2\frac{m^3\De^{1/2}}{(r-m)^4}+\la\Big(-\big(\De(\De f')''\big)'\Big)_+\Big)|\psi_{\la}|^2|q|^{-2}dv_{\g}\\
&\leq C\Big( \int_{\DD(\tau_1,\tau_2)}|L_{\la}\psi_{\la}|^2|q|^{-2}dv_{\g}+\big|\int_{\DD(\tau_1,\tau_2)}\Div\,|q|^{-2}dv_{\g}\big|\Big).
\end{split}
\eeq
where $x_+=\max\{x, 0\}$ denotes the positive part of $x$ and $C$ is some universal constant independent of $|a|,m,\la$.
\end{lemma}
\begin{proof}
Combining \eqref{eq:carleman-integral-identity1} and \eqref{eq:coeffofchoice1}  yields
\beq
\lab{eq:carleman11}
\bsplit
&\int_{\DD(\tau_1,\tau_2)}\Big(\la\frac{2(r_{\TT}-m)\De^{3/2}}{(r-m)^2}|\pr_r\psi_{\la}|^2+\la\frac{2(r^2+a^2)(r-r_{\TT})^2\TT_2(r)}{(r-m)\De^{3/2}}|\That \psi_{\la}|^2\Big)|q|^{-2}dv_{\g}\\
&\qquad+\int_{\DD(\tau_1,\tau_2)}
\Big(\la^3\frac{2(r_{\TT}-m)\De^{1/2}(r-r_{\TT})^2}{(r-m)^4}-\la\frac12\big(\De(\De f')''\big)'\Big)|\psi_{\la}|^2|q|^{-2}dv_{\g}\\
&\qquad-\int_{\DD(\tau_1,\tau_2)}
\la \Big|\frac{4ar(r-r_{\TT})}{(r-m)\sqrt{\De}}\That\psi_{\la}\c Z\psi_{\la}\Big| |q|^{-2}dv_{\g}\\
&\quad\leq \frac12 \int_{\DD(\tau_1,\tau_2)}|L_{\la}\psi_{\la}|^2|q|^{-2}dv_{\g}-\int_{\DD(\tau_1,\tau_2)}\Div\,|q|^{-2}dv_{\g}.\end{split}
\eeq
Writing $|\psi_{\la}|^2=\pr_r(r-r_{\TT})\c |\psi_{\la}|^2$ and integrating over a neighborhood of $r=r_{\TT}$, we obtain, modulo acceptable boundary terms in the sense of Definition \ref{Def:acceptable}
\[
\int_{\DD(\tau_1,\tau_2)}\la^2\frac{m^3\De^{1/2}}{(r-m)^4}|\psi_{\la}|^2|q|^{-2}dv_{\g}\leq C_1\int_{\DD(\tau_1,\tau_2)}\Big(\la\frac{m\De^{3/2}}{(r-m)^2}|\pr_r\psi_{\la}|^2+\la^3\frac{m\De^{1/2}(r-r_{\TT})^2}{(r-m)^4}|\psi_{\la}|^2
\Big)|q|^{-2}dv_{\g}.
\]
where $C_1$ is some universal constant. Since (see \eqref{eq:coeffofchoice1})
\[
\big(\De(\De f')''\big)'=\frac{m^2-a^2}{\De^{3/2}}\Big(r-m-\frac{(r_{\TT}-m)(m^2-a^2)}{(r-m)^2}\Big)-\frac{6(r_{\TT}-m)(m^2-a^2)\De^{1/2}}{(r-m)^4},
\]
it follows that $-\big(\De(\De f')''\big)'\geq 0$ for $0\leq r-r_+\leq \sqrt{m^2-a^2}/10$ and for $r-r_+\geq \sqrt{m^2-a^2}/10$
\[
-\big(\De(\De f')''\big)'\geq -\frac{100(m^2-a^2)(r-m)\sqrt{\De}}{(r-m)^4}\geq -\frac{100(m^2-a^2)\sqrt{\De}}{(r-m)^4}\Big(r_{\TT}-m+\frac{(r-r_{\TT})^2}{2m}+\frac{m}{2}\Big).
\]
This finish the control of $|\psi_{\la}|^2$ in \eqref{eq:Carleman1}. Finally, we estimate
\[
\la\big|4ar\frac{r-r_{\TT}}{(r-m)\sqrt{\De}}\That\psi_{\la}\c Z\psi_{\la}\big|\leq \la \frac{(r^2+a^2)(r-r_{\TT})^2\TT_2(r)}{(r-m)\De^{3/2}}|\That\psi_{\la}|^2+\la \frac{4a^2r^2\De^{1/2}}{(r^2+a^2)(r-m)\TT_2(r)}|Z\psi_{\la}|^2
\]
Since $\TT_2(r)\geq r(r-m)$, using  $\|Z\psi_\la\|^2_{L^2(\SSS^2)}\leq\La^2\|\psi_\la\|^2_{L^2(\SSS^2)}$ we estimate
\begin{align*}
&\int_{\DD(\tau_1,\tau_2)}\la \frac{4a^2r^2\De^{1/2}}{(r^2+a^2)(r-m)\TT_2(r)}|Z\psi_{\la}|^2\leq \int_{\DD(\tau_1,\tau_2)}\la \La^2\frac{4a^2r^2\De^{1/2}}{(r^2+a^2)(r-m)\TT_2(r)}|\psi_{\la}|^2\\
&\quad\leq C_2\int_{\DD(\tau_1,\tau_2)}\la \La^2\Big(\frac{1}{\la^2}\frac{\la^2m^3\De^{1/2}}{(r-m)^4}+\frac{1}{\la^3}\frac{\la^3m\De^{1/2}(r-r_{\TT})^2}{(r-m)^4}\Big)|\psi_{\la}|^2\end{align*}
where $C_2$ is some universal constant. Therefore, putting the above two estimates together and choosing $\la=\la(\La)\gg1$ (independent of $|a|,m$), we finish the control of the mixed term $\That\psi_{\la}\c Z\psi_{\la}$, and thus the proof.
\end{proof}
However, we note that the choice of $f'$ in  \eqref{eq:choice1off} blows up at $r=r_+$. To handle the singularity of $f'$ at $r=r_+$, we take $\chi_\si(r)=\chi((r-r_+)/(\si m))$ for a fixed smooth cutoff $0\leq\chi\leq1$, with $\chi_\si=1$ for $r\geq r_++2\si m$ and $\chi_\si=0$ for $r_+\leq r\leq r_++\si m$ where $0<\si<\frac{r_{\TT}-r_+}{2m}$ is a sufficiently small constant to be chosen in step 4. We set
\beq
\lab{eq:choiceoffde}
f'_{\si}(r)=\chi_\si(r) \frac{r-r_{\TT}}{(r-m)\sqrt{\De}}.
\eeq
We also fix the integration constant such that $f_\si(r_{\TT})=0$. Then for $r\geq r_{\TT}$, $f_\si$ is independent of $\si$ and $0\leq f_\si \leq\ln(r/r_{\TT})$ while for $r_+\leq r\leq r_{\TT}$, we have $0\leq f_\si\les_{|a|,m} 1$. We further calculate
\beq
\lab{eq:coeffofchoicefde}
\bsplit
&-(r^2+a^2)^2z^{-1}z'f'_\si =\frac{2(r^2+a^2)(r-r_{\TT})^2\TT_2(r)}{(r-m)\De^{3/2}}\chi_\si,\quad (\De^{1/2}f_\si')'=\frac{r_{\TT}-m}{(r-m)^2}\chi_\si+\frac{r-r_{\TT}}{r-m}\chi_\si',\\
&\De^{3/2}(\De^{1/2}f_\si')'=\frac{(r_{\TT}-m)\De^{3/2}}{(r-m)^2}\chi_\si+\frac{(r-r_{\TT})\De^{3/2}}{r-m}\chi_\si',\\
 &\De^{3/2}(f'_\si)^2(\De^{1/2}f_\si')'=\frac{(r_{\TT}-m)\De^{1/2}(r-r_{\TT})^2}{(r-m)^4}\chi^3_\si+\frac{(r-r_{\TT})^3\De^{1/2}}{(r-m)^3}\chi_\si^2\chi_\si',\\
& \Big|\big(\De(\De f_\si')''\big)'\Big|\les_{|a|,m} \si^{-3/2}\quad \text{for}\quad \si m\leq r-r_+\leq 2\si m.
 \end{split}
\eeq
Therefore we have the following lemma.
\begin{lemma}
\lab{prop:regCarleman}
Suppose $\psi$ satisfies the assumption of Proposition \ref{Thm:low.ax.frequency} and has compact radial support in $[r_+,\infty)$.  Let $f'_\si$ be defined as in \eqref{eq:choiceoffde}. Then for each fixed $\La\geq 1$, there exists $\la=\la(\La)\gg 1$ (independent of $|a|,m,\si$) such that the following holds true, modulo acceptable boundary terms on $\tau=\tau_1,\tau_2$ in the sense of Definition~\ref{Def:acceptable}.
\beq
\lab{eq:regularCarleman}
\bsplit
&\int_{\DD_{\geq r_+\!+2\si m}(\tau_1,\tau_2)}\!\!\Big(\frac{\la m\De^{3/2}}{(r-m)^2}|\pr_r\psi_{\la}|^2\!+\!\frac{\la r^2(r-r_{\TT})^2\TT_2(r)}{(r-m)\De^{3/2}}|\That \psi_{\la}|^2\Big)|q|^{-2}dv_{\g}\!+\!\int_{\DD_{\leq r_+\!+2\si m}(\tau_1,\tau_2)}|\psi|^2dv_{\g}\\
&\quad+\int_{\DD_{\geq r_++2\si m}(\tau_1,\tau_2)}
\Big(\la^3\frac{m\De^{1/2}(r-r_{\TT})^2}{(r-m)^4}+\la^2\frac{m^3\De^{1/2}}{(r-m)^4}+\la\Big(-\big(\De(\De f')''\big)'\Big)_+\Big)|\psi_{\la}|^2|q|^{-2}dv_{\g}\\
&\leq C_1 \Big( \int_{\DD(\tau_1,\tau_2)}|L_{\la}\psi_{\la}|^2|q|^{-2}dv_{\g}+\big|\int_{\DD(\tau_1,\tau_2)}\Div_{\si}\,|q|^{-2}dv_{\g}\big|\Big)\\
&\quad+C_2(|a|, m, \la)\si^{-1/2}\int_{\HH(\tau_1,\tau_2)}|\psi|^2+|T_+\psi|^2\\
&\quad+C_2(|a|, m, \la)\si^{1/2}\int_{\DD_{\leq r_++2\si m}(\tau_1,\tau_2)}|e_3\psi|^2+|\Z\psi|^2+|\pr_{\rt}\psi|^2+|\pr_{\rt}\That\psi|^2
\end{split}
\eeq
where $\Div_{\si}$ is defined as in \eqref{eq:CarlemanDiv} with $f' $replaced by $f_{\si}'$.
\end{lemma}
\begin{proof}
In the region $r\geq r_++2\si m$ where $\chi_\si=1$, the calculation is the same as that in the proof of Lemma \ref{prop:Carleman1}. In the region $r\leq r_++\si m$ where $\chi_\si=0$, all the coefficients vanish. It remains to estimate the error terms in the region $\si m\leq r-r_+\leq 2\si m$. Since $|\pr_r^j\chi_\si|\les(\si m)^{-j}$ for $1\leq j\leq3$, $\De\sim_{|a|,m}\si$ and $0\leq f_\si\les_{|a|,m}1$ in this region, \eqref{eq:coeffofchoicefde} gives 
\begin{align*}
\text{error terms}&\les_{|a|,m,\la}1_{\si m\leq r-r_+\leq 2\si m}\Big(\si^{1/2}\big(|\pr_r\psi_{\la}|^2+|Z\psi_{\la}|^2\big)+\si^{-3/2}\big(|\psi_{\la}|^2+|\That\psi_{\la}|^2\big)\Big)\\
& \les_{|a|,m,\la}1_{\si m\leq r-r_+\leq 2\si m}\Big(\si^{1/2}\big(|\pr_r\psi|^2+|Z\psi|^2\big)+\si^{-3/2}\big(|\psi|^2+|\That\psi|^2\big)\Big)\\
&\les_{|a|,m,\la} 1_{\si m\leq r-r_+\leq 2\si m}\Big(\si^{1/2}\big(|e_3\psi|^2+|\Z\psi|^2\big)+\si^{-3/2}\big(|\psi|^2+|\That\psi|^2\big)\Big).
\end{align*}
Then by fundamental theorem of calculus, we derive 
\[
1_{0\leq r-r_+\leq 2\si m}(|\psi|^2+|\That\psi|^2)\les |\psi(r_+)|^2+|(T_+\psi)(r_+)|^2+\si\int_{r_+}^{r_++2\si m}(|\pr_{\rt}\psi|^2+|\pr_{\rt}\That\psi|^2) d\rt
\] 
and thus
\[
\int_{\DD_{\leq r_++2\si m}(\tau_1,\tau_2)}|\psi|^2+|\That\psi|^2\les \si\int_{\HH(\tau_1,\tau_2)}\big(|\psi|^2+|T_+\psi|^2\big)+\si^2\int_{\DD_{\leq r_++ 2\si m}(\tau_1,\tau_2)}\big(|\pr_{\rt}\psi|^2+|\pr_{\rt}\That\psi|^2\big).\]
This finishes the proof.
\end{proof}

{\bf Step 4.} We note that  the right hand side of  \eqref{eq:regularCarleman} contains the horizon flux $\int_{\HH(\tau_1,\tau_2)}|\psi|^2$. In order to guarantee that  this horizon flux can be controlled by $\Fdeg^s[\psi](\tau_1,\tau_2)$, we  apply the above Carleman estimate \eqref{eq:regularCarleman} to $T_+\psi$. In order to  avoid the growth of $e^{\la f_{\si}}\sim r^\la$ near $r=\infty$, we in fact apply the Carleman estimate to a radial cutoff of $T^kT_+\psi$. We will estimate the cutoff errors as follows.

Let $\chi_{R}$ be a cutoff such that $\chi_{R}=1$ for $r\leq R$ and $\chi_{R}=0$ for $r\geq 2R$, with $|\pr_r^j\chi_R|\les R^{-j}$ for $j=1,2$. We note that $R$ will be chosen later so that $R/m$ is some sufficiently large number. Then 
\begin{align*}
L_{\la}(\chi_{R}T^kT_+\psi_{\la})&=e^{\la f_{\si}(r)}|q|^2\square_{a,m}(\chi_{R}T^kT_+\psi)\\
&=\chi_{R}L_{\la}T^kT_+\psi_{\la}+2e^{\la f_{\si}(r)}\De \chi_R'(r)\pr_rT^kT_+\psi+e^{\la f_{\si}(r)}(\De \chi'_R)'T^kT_+\psi.
\end{align*}
 Its contribution to the right hand side of \eqref{eq:regularCarleman} satisfies
\beq
\lab{eq:cutoffN}
\bsplit
&\int_{\DD(\tau_1,\tau_2)}\Big|L_{\la}(\chi_{R}T^kT_+\psi_{\la})\Big|^2|q|^{-2}dv_{\g}\les_{\la}\int_{\DD(\tau_1,\tau_2)}\big|\chi_{R}L_{\la}T^kT_+\psi_{\la}\big|^2|q|^{-2}dv_{\g}\\
&\qquad+\int_{\DD_{R\leq r\leq 2R}(\tau_1,\tau_2)}r^{2\la}\Big(r^2|\pr_rT^kT_+\psi|^2+|T^kT_+\psi|^2\Big)|q|^{-2}\,dv_{\g}.
\end{split}
\eeq
We now estimate the second term on the right hand side of \eqref{eq:cutoffN}. 

We introduce the following rescaled variables and parameters
\beq
\lab{eq:rescaledvariables}
\hat{t}=\frac{t}{R},\quad \hat{r}=\frac{r}{R},\quad \hat{m}=\frac{m}{R},\quad \hat{a}=\frac{a}{R}\quad \text{and thus}\quad T=\pr_{t}=\frac{1}{R}\pr_{\hat{t}}, \quad \pr_{r}=\frac{1}{R}\pr_{\hat{r}}.
\eeq
Then the wave equation $|q|^2\square_{a,m}\psi=|q|^2N$ can be rewritten as follows
\beq
|\hat{q}|^2\hat{\square}_{\hat{a},\hat{m}}\hat{\psi}:=\pr_{\hat{r}}(\hat{\De}\pr_{\hat{r}}\hat{\psi})-\frac{(\hat{r}^2+\hat{a}^2)^2}{\hat{\De}}(\pr_{\hat{t}}+\frac{\hat{a}}{\hat{r}^2+\hat{a}^2}Z)^2\hat{\psi}+\OO\hat{\psi}=R^2|\hat{q}|^2\hat{N}
\eeq
where
\beq
\bsplit
\hat{\psi}(\hat{t},\hat{r},\omega)&=\psi(R\hat{t}, R\hat{r}, \omega),\quad \hat{N}(\hat{t},\hat{r},\omega)=N(R\hat{t}, R\hat{r}, \omega),\quad |\hat{q}|^2=\hat{r}^2+\hat{a}\cos^2\th,\\
\OO&=\frac{1}{\sin\th}\pr_{\th}(\sin\th\pr_{\th})+\frac{1}{\sin^2\th}(Z+\hat{a}\sin^2\th\pr_{\hat{t}})^2.
\end{split}
\eeq
We further rewrite the wave equation $R^2\hat{\De}|\hat{q}|^2\hat{N}=\hat{\De}|\hat{q}|^2\square_{\hat{a},\hat{m}}\hat{\psi}=(\hat{\De}\pr_{\hat{r}})^2\psi-(\hat{r}^2+\hat{a}^2)^2(\pr_{\hat{t}}+\frac{\hat{a}}{\hat{r}^2+\hat{a}^2}Z)^2\hat{\psi}+\hat{\De}\OO\hat{\psi}$ in the following form
\begin{align*}
\frac{\hat{\De}|\hat{q}|^2}{(\hat{r}^2+\hat{a}^2)^2}\hat{N}&=\frac{\hat{\De}}{(\hat{r}^2+\hat{a}^2)^2}\pr_{\hat{r}}(\hat{\De}\pr_{\hat{r}}\hat{\psi})-(\pr_{\hat{t}}+\frac{\hat{a}}{\hat{r}^2+\hat{a}^2}Z)^2\hat{\psi}+\frac{\hat{\De}}{(\hat{r}^2+\hat{a}^2)^2}\OO\hat{\psi}\\
&=(\frac{\hat{\De}}{\hat{r}^2+\hat{a}^2}\pr_{\hat{r}})^2\hat{\psi}+\frac{2\hat{r}\hat{\De}}{(\hat{r}^2+\hat{a}^2)^2}\frac{\hat{\De}}{\hat{r}^2+\hat{a}^2}\pr_{\hat{r}}\hat{\psi}-(\pr_{\hat{t}}+\frac{\hat{a}}{\hat{r}^2+\hat{a}^2}Z)^2\hat{\psi}+\frac{\hat{\De}}{(\hat{r}^2+\hat{a}^2)^2}\OO\hat{\psi}\end{align*}
and thus introducing $\hat{y}=\int \frac{\hat{r}^2+\hat{a}^2}{\hat{\De}}\, d\hat{r}$, we have $\pr_{\hat{y}}=\frac{\hat{\De}}{\hat{r}^2+\hat{a}^2}\pr_{\hat{r}}$ and
\begin{align*}
\frac{\hat{\De}|\hat{q}|^2}{(\hat{r}^2+\hat{a}^2)^{3/2}}\hat{N}&=\pr_{\hat{y}}^2(\sqrt{\hat{r}^2+\hat{a}^2}\hat{\psi})-(\pr_{\hat{t}}+\frac{\hat{a}}{\hat{r}^2+\hat{a}^2}Z)^2(\sqrt{\hat{r}^2+\hat{a}^2}\hat{\psi})+\frac{\hat{\De}}{(\hat{r}^2+\hat{a}^2)^{3/2}}\OO\hat{\psi}\\
&\quad-\frac{\hat{\De}\big(2\hat{m}\hat{r}(\hat{r}^2-\hat{a}^2)+\hat{a}^2\hat{\De}\big)}{(\hat{r}^2+\hat{a}^2)^{7/2}}\hat{\psi}
\end{align*}
Therefore, in the region $\hat{r}\geq 1$, we write
\beq
\lab{eq:waveeqninthatyhat}
\pr_{\hat{y}}^2(\sqrt{\hat{r}^2+\hat{a}^2}\hat{\psi})-\pr_{\hat{t}}^2(\sqrt{\hat{r}^2+\hat{a}^2}\hat{\psi})=O(\hat{a}\hat{r}^{-1})\pr_{\hat{t}}Z\hat{\psi}+O(\hat{a}^2\hat{r}^{-3})ZZ\hat{\psi}+O(\hat{r}^{-1})\OO\hat{\psi}+O(\hat{m}\hat{r}^{-2})\hat{\psi}.
\eeq
Commuting \eqref{eq:waveeqninthatyhat} with $\pr_{\hat{t}}$ yields
\beq
\lab{eq:waveeqninthatyhatT}
\bsplit
&\pr_{\hat{y}}^2(\sqrt{\hat{r}^2+\hat{a}^2}\pr_{\hat{t}}\hat{\psi})-\pr_{\hat{t}}^2(\sqrt{\hat{r}^2+\hat{a}^2}\pr_{\hat{t}}\hat{\psi})\\
&\quad=O(\hat{a}\hat{r}^{-1})\pr^2_{\hat{t}}Z\hat{\psi}+O(\hat{a}^2\hat{r}^{-3})\pr_{\hat{t}}ZZ\hat{\psi}+O(\hat{r}^{-1})\pr_{\hat{t}}\OO\hat{\psi}+O(\hat{m}\hat{r}^{-2})\pr_{\hat{t}}\hat{\psi}.
\end{split}
\eeq
We then multiply the above equation by $2(1-\hat{r}^{-1})\pr_{\hat{y}}(\sqrt{\hat{r}^2+\hat{a}^2}\pr_{\hat{t}}\hat{\psi})$ and integrate over the region $\hat{\DD}_{\geq 1}(\hat{\tau}_1,\hat{\tau}_2):=\{(\hat{\tau}, \hat{r})\in [R^{-1}\tau_1, R^{-1}\tau_2]\times [1,\infty)\}$ with respect to $d\hat{\tau} d\hat{y}d\omega$. By integrations by parts in $\hat{\tau}, \hat{y}$, we infer
\begin{align*}
&\int_{\hat{\DD}_{\geq 1}(\hat{\tau}_1,\hat{\tau}_2)}\frac{\hat{r}^2+\hat{a}^2}{\hat{\De}}\frac{1}{\hat{r}^2}\Big|(\pr_{\hat{y}}, \pr_{\hat{t}})(\sqrt{\hat{r}^2+\hat{a}^2}\pr_{\hat{t}}\hat{\psi})\Big|^2d\hat{\tau} d\hat{y}d\omega\leq \int_{\hat{\DD}_{\geq 1}\cap\{\hat{\tau}=\hat{\tau}_1,\hat{\tau}_2\}}2\Big|\pr_{\hat{y}}(\sqrt{\hat{r}^2+\hat{a}^2}\pr_{\hat{t}}\hat{\psi})\c \pr_{\hat{t}}(\sqrt{\hat{r}^2+\hat{a}^2}\pr_{\hat{t}}\hat{\psi})\Big|d\hat{y}d\omega\\
&\quad+\int_{\hat{\DD}_{\geq 1}(\hat{\tau}_1,\hat{\tau}_2)}\Big|\text{RHS of \eqref{eq:waveeqninthatyhatT}
}\c 2\pr_{\hat{y}}(\sqrt{\hat{r}^2+\hat{a}^2}\pr_{\hat{t}}\hat{\psi})\Big|d\hat{\tau}d\hat{y}d\omega.
\end{align*}
By Cauchy--Schwarz and using \eqref{eq:rescaledvariables} $d\hat{y}d\omega=R^{-1}dy d\omega$ and $d\hat{\tau}d\hat{y} d\omega=R^{-2}d\tau dy d\omega$ to write everything back in terms of  the original variables and parameters $t, r, a,m$, we derive
\beq
\lab{eq:oneT}
\bsplit
&R^2\int_{\DD_{\geq R}(\tau_1,\tau_2)}|(T,\pr_y, r^{-1})T\psi|^2d\tau dr d\omega\\
&\quad\les R\Edeg[T\psi](\tau_1,\tau_2)+\int_{\DD_{\geq R}(\tau_1,\tau_2)}\Big|T(TZ,ZZ,\OO, mr^{-1})\psi\Big|^2d\tau dy d\omega.
\end{split}
\eeq
Proceeding iteratively, we obtain for $k\geq 1$
\begin{align*}
&R^{2k}\int_{\DD_{\geq R}(\tau_1,\tau_2)}|(T,\pr_y, r^{-1})T^k\psi|^2d\tau dr d\omega\\
&\quad \les R^{2k-1}\Edeg[T^k\psi](\tau_1,\tau_2)+R^{2(k-1)}\int_{\DD_{\geq R}(\tau_1,\tau_2)}\Big|T(TZ,ZZ,\OO, mr^{-1})T^{k-1}\psi\Big|^2d\tau dy d\omega\\
&\quad \les \sum_{j=0}^{k-1}R^{2k-1-2j}\sum_{k_1+2k_2\leq 2j}\Edeg[T^{k-j}(T,Z)^{k_1}\OO^{k_2}\psi](\tau_1,\tau_2)+\sum_{k_1+2k_2\leq 2k}\Mor[(T,Z)^{k_1}\OO^{k_2}\psi](\tau_1,\tau_2)
\end{align*}
where we use \eqref{eq:oneT} iterativley $k-1$ times in the second inequality.

Therefore, we derive for $k\geq 1$
\beq
\lab{eq:improvementofT^kR2R}
\bsplit
&\int_{\DD_{R\leq r\leq 2R}(\tau_1,\tau_2)}|(T,\pr_y, r^{-1})T^k \psi|^2dv_{\g}\\
&\quad \les R\sum_{k_1+2k_2\leq 2(k-1)}\Edeg[T(T,Z)^{k_1}\OO^{k_2}\psi](\tau_1,\tau_2)\\
&\qquad+R^{-2(k-1)}\sum_{k_1+2k_2\leq 2k}\Mor[(T,Z)^{k_1}\OO^{k_2}\psi](\tau_1,\tau_2)
\end{split}
\eeq
and
\begin{align*}
&\int_{\DD_{R\leq r\leq 2R}(\tau_1,\tau_2)}r^{2\la}\Big(r^2|\pr_rT^kT_+\psi|^2+|T^kT_+\psi|^2\Big)|q|^{-2}\,dv_{\g}\\
&\quad \les R^{1+2\la}\sum_{k_1+2k_2\leq 2(k-1)}\Edeg[T_+T(T,Z)^{k_1}\OO^{k_2}\psi](\tau_1,\tau_2)\\
&\qquad+R^{-2(k-1-\la)}\sum_{k_1+2k_2\leq 2k}\Mor[T_+(T,Z)^{k_1}\OO^{k_2}\psi](\tau_1,\tau_2).\end{align*}

Combining this with \eqref{eq:cutoffN}, Lemma \ref{prop:regCarleman} (applied to $\chi_RT_+T^k\psi$) in step 3 and \eqref{eq:step2Tconditional} (applied to $T_+\psi$ with $s= 2k$) in step 2, we obtain
\begin{align*}
&\sum_{k_1+2k_2\leq 2k}\Mor[(T,Z)^{k_1}\OO^{k_2}T_+\psi](\tau_1,\tau_2)\\
&\quad\leq C_1(|a|, m,k,\La,\la,\si,R)\sum_{ k_1+2k_2\leq 2k}\big(\EFdeg[(T,Z)^{ k_1}\OO^{ k_2}T_+\psi](\tau_1,\tau_2)+E[(T,Z)^{ k_1}\OO^{ k_2}T_+\psi](\tau_1)\big)\\
&\qquad+C_2(|a|,m,k,\La,\la)R^{-2(k-1-\la)}\sum_{k_1+2k_2\leq 2k}\Mor[T_+(T,Z)^{k_1}\OO^{k_2}\psi](\tau_1,\tau_2)\\
&\qquad+C_3(|a|,m,k,\La,\la)\Big(\si^{-1/2}\Fdeg[T^kT_+^{\leq 1}\psi](\tau_1,\tau_2)+\si^{1/2}\Mor[T^k(T,Z)^{\leq 1}T_+\psi](\tau_1,\tau_2)\Big).
&\end{align*}
We first choose $\la=\la(\La)$ such that Lemma \ref{prop:regCarleman} holds true, then $k=k(\la)$ sufficiently large such that $k>1+\la$, and next $R$ sufficiently large such that $C_2(|a|,m,k,\La,\la)R^{-2(k-1-\la)}\leq 1/4$, and finally $\si$ sufficiently small such that $C_3(|a|,m,k,\La,\la)\si^{1/2}\leq 1/4$. With these choices, we obtain
\beq
\lab{eq:controlofT_+psi}
\bsplit
&\sum_{k_1+2k_2\leq 2k}\Mor[(T,Z)^{k_1}\OO^{k_2}T_+\psi](\tau_1,\tau_2)\\
&\quad\leq C(|a|, m,k,\La)\sum_{ k_1+2k_2\leq 2k+1}\big(\EFdeg[(T,Z)^{ k_1}\OO^{ k_2}\psi](\tau_1,\tau_2)+E[(T,Z)^{ k_1}\OO^{ k_2}\psi](\tau_1)\big).
\end{split}
\eeq

{\bf Step 5.} In view of \eqref{eq:step2Tconditional}, it suffices to control
\[
\int_{\DD_{\leq r_1}(\tau_1,\tau_2)}\frac{m}{r^4}|T^3\psi|^2\,dv_{\g}.
\]
We recall that $T=T_+-\omega_+Z$, then we have
\[
T^3=-(\omega_+Z)^3+T_+^3-3T_+^2\omega_+Z+3T_+(\omega_+Z)^2.
\]
Since all terms containing $T_+$ are controlled by \eqref{eq:controlofT_+psi} of Step~4, it remains to estimate
\[
\int_{\DD_{\leq r_1}(\tau_1,\tau_2)}\frac{m}{r^4}|(\omega_+Z)^3\psi|^2\,dv_{\g}.
\]
 Using  $T=T_+-\omega_+Z$, we rewrite 
\begin{align*}
\pr_r&=\pr_{\rt}+(\frac{r^2+a^2}{\De}-\frac{m^2}{r^2})\chi T+\frac{a}{\De}\chi Z=\pr_{\rt}+\omega_+(\frac{m^2}{r^2}-\frac{r+r_+}{r-r_-})\chi Z+(\frac{r^2+a^2}{\De}-\frac{m^2}{r^2})\chi T_+\\
 \That&=T_+-\frac{\omega_+(r^2-r^2_+)}{r^2+a^2}Z
\end{align*}
 where $\pr_{\rt}$ is the radial derivative in the regular coordinates $(\tau, \rt=r, \tilde{\th}=\th, \tilde{\phi})$ in section \ref{section:adapted-taucoordinates}. Therefore, we write with $X=\pr_{\rt}+\omega_+(\frac{m^2}{r^2}-\frac{r+r_+}{r-r_-})\chi Z$
\[
|q|^2\square_{a,m}=X(\De X)-\omega_+^2\frac{(r+r_+)^2(r-r_+)}{(r-r_-)}Z^2+\OO+O(r^{-1})\pr_{\rt}T_++O(r^{-2})T_++O(r^2)T^2_++O(r^2)ZT_+.
\]
We now multiply $|q|^2\square_{a,m}\psi$ by $2f(r)X\psi+f'(r)\psi$. A straightforward calculation gives
\begin{align*}
&\Big(|q|^2\square_{a,m}\psi+O(r^{-1})\pr_{\rt}T_+\psi+O(r^{-2})T_+\psi+O(r^2)T^2_+\psi+O(r^2)ZT_+\psi\Big)\c\Big(2f(r)X\psi+f'(r)\psi\Big)\\
&\quad=(\De'f-2\De f')|X\psi|^2-\Big(\omega_+^2\frac{2(r+r_+)(r-r_+)}{(r-r_-)}+\omega_+^2\frac{2(r+r_+)^2\sqrt{m^2-a^2}}{(r-r_-)^2}\Big)f|Z\psi|^2+\frac12(\De f'')'|\psi|^2\\
&\qquad+Z\Big(-\omega_+^2\frac{(r+r_+)^2(r-r_+)}{(r-r_-)}Z\psi\c\big(2f X\psi+f'\psi\big)\Big)+|q|^2\D_{\a}\Big(|q|^{-2} O^{\a\b}\D_\b\psi\c\big(2f X\psi+f'\psi\big)\Big)\\
&\qquad+X\Big(\omega_+^2\frac{(r+r_+)^2(r-r_+)}{(r-r_-)}f|Z\psi|^2-fO^{\a\b}\D_\a\psi\c\D_\b\psi+\De f|X\psi|^2+\De f' X\psi\c\psi-\frac12\De f''|\psi|^2\Big).
\end{align*} 
We then integrate $|q|^2\square_{a,m}\psi\c(2f(r)X\psi+f'(r)\psi)$ over $\DD(\tau_1,\tau_2)$ with respect to $|q|^{-2}dv_{\g}$. In order to ensure that the boundary terms at $\HH$ and $\tau=\tau_1,\tau_2$ can be controlled by $\EFdeg[\psi](\tau_1,\tau_2)$, we must choose $f(r)=O(r-r_+)$ near $r=r_+$. In fact, we will choose
 \[
 f(r)=(r-r_+)\chi_R(r)\quad \text{and then}\quad \De'f-2\De f'=-2\sqrt{m^2-a^2}(r-r_+),\quad (\De f'')'=0\quad \text{for}\quad r\leq R.
 \]
Therefore, by applying the above calculation to $(\omega_+Z)^2\psi$ we derive
\begin{align*}
&\int_{\DD_{\leq R}(\tau_1,\tau_2)}(r-r_+)\Big|(X,\ \omega_+Z)(\omega_+Z)^2\psi\Big|^2|q|^{-2}dv_{\g}\\
&\quad\les  \Edeg[(\omega_+Z)^2\psi](\tau_1,\tau_2)+\int_{\DD_{R\leq r\leq 2R}(\tau_1,\tau_2)}\Big(
|\pr_r(\omega_+Z)^2\psi|^2+r^{-2}|(\omega_+Z)^2\psi|^2\Big)dv_{\g}\\
&\qquad+R^8\Mor[(T,Z)^{\leq 1}T_+(\omega_+Z)^2\psi](\tau_1,\tau_2)+R^{-1}\Mor[(T,Z)^{\leq 1}(\omega_+Z)^2\psi](\tau_1,\tau_2)\\
&\quad\les  \Edeg[(\omega_+Z)^2\psi](\tau_1,\tau_2)+\int_{\DD_{R\leq r\leq 2R}(\tau_1,\tau_2)}|(T,\pr_r, r^{-1})T^2\psi|^2 dv_{\g}\\
&\qquad+R^8\sum_{k_1+2k_2\leq 3}\Mor[(T,Z)^{k_1}\OO^{k_2}T_+\psi](\tau_1,\tau_2)+R^{-1}\sum_{k_1+2k_2\leq 3}\Mor[(T,Z)^{k_1}\OO^{k_2}\psi](\tau_1,\tau_2)\\
&\quad\les R\sum_{k_1+2k_2\leq 3}\Edeg[(T,Z)^{k_1}\OO^{k_2}\psi](\tau_1,\tau_2)+R^8\sum_{k_1+2k_2\leq 3}\Mor[(T,Z)^{k_1}\OO^{k_2}T_+\psi](\tau_1,\tau_2)\\
&\qquad+R^{-1}\sum_{k_1+2k_2\leq 4}\Mor[(T,Z)^{k_1}\OO^{k_2}\psi](\tau_1,\tau_2)
\end{align*}
where we use $\omega_+Z=T_+-T$ in the second inequality and \eqref{eq:improvementofT^kR2R}
in the third inequality.

 By writing $|\psi|^2=\pr_{\rt}(r-r_+)|\psi|^2$ and integration by parts, we obtain
\begin{align*}
\int_{\DD_{\leq r_++m}(\tau_1,\tau_2)}|\psi|^2&\les \int_{\DD_{\leq r_++2m}(\tau_1,\tau_2)}(r-r_+)^2|\pr_{\rt}\psi|^2+\int_{\DD_{r_++m\leq r\leq r_++2m}(\tau_1,\tau_2)}|\psi|^2\\
&\les \int_{\DD_{\leq r_++2m}(\tau_1,\tau_2)}(r-r_+)^2\Big(|X\psi|^2+|\omega_+Z\psi|^2\Big)+\int_{\DD_{r_++m\leq r\leq r_++2m}(\tau_1,\tau_2)}|Z\psi|^2.
\end{align*}
Putting the above two estimate (with the latter one applied to $\omega_+(\omega_+Z)^2\psi$) together yields
\begin{align*}
& \int_{\DD_{\leq R}(\tau_1,\tau_2)}r^{-1}|(\omega_+Z)^3\psi|^2\\
&\quad\les \int_{\DD_{\leq R}(\tau_1,\tau_2)}(r-r_+)r^{-2}|(\omega_+Z)^3\psi|^2+\La^2\int_{\DD_{\leq r_++m}(\tau_1,\tau_2)}\omega_+^2|(\omega_+Z)^2\psi|^2\\
&\quad\les \La^2\int_{\DD_{\leq \rho(R)}(\tau_1,\tau_2)}\frac{r-r_+}{r^2}|(X, \ \omega_+Z)(\omega_+Z)^2\psi|^2\\
&\quad\les \La^2R\sum_{k_1+2k_2\leq 3}\Edeg[(T,Z)^{k_1}\OO^{k_2}\psi](\tau_1,\tau_2)+\La^2R^8\sum_{k_1+2k_2\leq 3}\Mor[(T,Z)^{k_1}\OO^{k_2}T_+\psi](\tau_1,\tau_2)\\
&\qquad+\La^2R^{-1}\sum_{k_1+2k_2\leq 4}\Mor[(T,Z)^{k_1}\OO^{k_2}\psi](\tau_1,\tau_2)
\end{align*}
where we use  $\|Z\psi\|^2_{L^2(\SSS^2)}\leq\La^2\|\psi\|^2_{L^2(\SSS^2)}$ in the first inequality. Using $T=T_+-\omega_+Z$, we apply \eqref{eq:step2Tconditional} of step 2 with exponent $3$ and $s=2k+1$ and  \eqref{eq:controlofT_+psi} of step 4,  and finally choose $R>r_1$ so large  that $C\La^2/R\leq 1/2$ (so that the last term on the right hand side of the above estimate can be absorbed). Thus we prove
\beq
\lab{eq:controlofpsistep5}
\bsplit
&\sum_{k_1+2k_2\leq 2k+1}\Mor[(T,Z)^{k_1}\OO^{k_2}\psi](\tau_1,\tau_2)\\
&\quad\leq C(|a|, m,k,\La)\sum_{ k_1+2k_2\leq 2k+1}\big(\EFdeg[(T,Z)^{ k_1}\OO^{ k_2}\psi](\tau_1,\tau_2)+E[(T,Z)^{ k_1}\OO^{ k_2}\psi](\tau_1)\big).\end{split}
\eeq
{\bf Step 6.}    
Once \eqref{eq:controlofpsistep5} is established, the proof of  Proposition \ref{Thm:low.ax.frequency} follows by the norm equivalence lemmas  \ref{Lemma:calculuslemma}  and \ref{lem:higherordercalculuslemma} for $s_0(\La)=2k(\la)+1$ where $k>1+\la$ is chosen at the end of step 4.


\section{ $\SS$-derivative Morawetz estimates}\lab{section-proof-mor-2}


In this section we prove $\SS$-derivative Morawetz estimates stated in Proposition
            \ref{Thm:Moraw4}.



\subsection{Basic spacetime  $\SS$-valued  identity}
\lab{section:SS-valuedidentity}


Recall, see \eqref{def:SS_aund}, the definition of the second order symmetry operators
\[
\SS_1\psi= T  T \psi,  \qquad \SS_2 \psi=  T Z \psi, \qquad \SS_3 \psi= ZZ  \psi, \qquad \SS_4\psi= \OO \psi
\]
commuting with $|q|^2 \square$.
We obtain the current and modified divergence below by polarizing the scalar identity \eqref{eq:Gen-identityXwM} in pairs of commuted fields.

\begin{definition}[Generalized Current]
\lab{def:generalizedcurrent} Let $\X$ be a double-indexed collection of vector fields $\X=\{ X^{\underline{a} \underline{b}}\}$, $\bold{w}$ be a double-indexed collection of functions $\bold{w}=\{ w^{\underline{ab}} \}$, and $\M=\{M^{\aund\bund} \}$ a double-indexed collection of $1$-forms, all symmetric in the indices $\aund, \bund$.

Consider a solution $\psi$ of the equation $\square\psi=N$ and let $\psi_\aund=\SSa\psi$ verify $\square \psia=|q|^{-2}\SS_\aund\big(|q|^2N\big)$. The generalized current
$\PP_\mu = \PP_\mu^{(\bold{X}, \bold{w}, \M)} [\psi] $ associated to $\psia, \psib$ is given by
\beq
\lab{eq:generalizedcurrent}
\begin{split}
\PP_\mu&= \QQ[\psi]_{\underline{ab} \mu \nu} X^{\underline{ab} \nu}+\frac 1 4  {w^{\underline{ab}} \, \big( \D_\mu  \psia\c  \psib+\D_\mu  \psib\c  \psia  \big)}\\
&-\frac 1 4 (\partial_\mu w^{\underline{ab}})\psia\c\psib  +\frac 1 4 M^{\aund\bund}_\mu\psi_\aund\c \psi_\bund.
\end{split}
\eeq
where $\QQ[\psi]_{\underline{ab} \mu \nu} =\QQ_{\mu\nu}(\psi_\aund, \psi_\bund)$ and
\begin{align*}
\QQ_{\mu\nu}(\psi_\aund, \psi_\bund)
&=  {\frac 1 2 \big( \D_\mu  \psi_\aund \c \D_\nu \psi _\bund+\D_\mu  \psi_\bund \c \D_\nu \psi _\aund\big)}    -\frac 12 \g_{\mu\nu}  \LL[\psi_\aund, \psi_\bund], \\
\LL[\psi_\aund, \psi_\bund]&=\g^{\a\b} \D_\a \psi_\aund\c\D_\b  \psi _\bund
.
\end{align*}
\end{definition}

We also define, in analogy with \eqref{definition-EE-gen1}, the modified divergence
\beq\lab{definition-EE-gen-SSvalued}
\begin{split}
\EE[\X, \w, \M] &:= \D^\mu  \PP_\mu[\X, \w, \M]- \NN[\X, \w], \\
\NN[\X, \w]&:={\frac12\Big( X^{\aund\bund}\psia+\frac 1 2   w^{\aund\bund} \psia\Big)\c \square\psib }+{\frac12\Big(X^{\aund\bund}\psib+\frac 1 2   w^{\aund\bund} \psib\Big)\c \square\psia }.
\end{split}
\eeq

Using the above notation we derive the following analogue of Proposition \ref{proposition:Morawetz1}.
\begin{proposition}
\lab{proposition:Morawetz3}
Let $\FF^{\aund\bund}$ and $w_{\rm red}^{\aund\bund}$ be smooth functions of $r$ alone.
\begin{enumerate}
\item If we choose
\[
X^{\aund\bund} =\FF^{\aund\bund} \pr_r, \qquad w^{\aund\bund}=  |q|^2 \Div \big( |q|^{-2}  X ^{\aund\bund} \big)-w_{red}  ^{\aund\bund},
\]
then the modified divergence defined in \eqref{definition-EE-gen-SSvalued} verifies the identity
\beq\label{generalized-current-operator}
\begin{split}
|q|^2\EE[\bold{X}, \bold{w}, \bold{M}]   &=\AA^{\aund\bund}  \pr_r\psia\c \pr_r\psib + \UU^{\a\b\aund\bund} \, \D_\a \psia \c \D_\b \psib  +\VV^{\aund\bund} \psia\c\psib \\
& +\frac 1 4 |q|^2 \D^\mu\Big(M^{\aund\bund}_\mu\psi_\aund\c \psi_\bund \Big)
\end{split}
\eeq
where, recalling the definition of $\GG^{\a\b} $ in \eqref{eq:expressionRR-O} (see also
 \eqref{eq:RR-Sa}, \eqref{components-RR-aund}),
\beq
\lab{eq:AAUUVV-again}
\bsplit
\AA^{\aund\bund}&= \De \pr_r \FF^{\aund\bund}- \frac 1 2 \FF^{\aund\bund}\pr_r \De-\frac 1 2 \De w^{\aund\bund}_{red},\\
\UU^{\a\b\aund\bund}&=  -\frac 1 2  \FF^{\aund\bund}\pr_r \left(\frac 1 \De\GG^{\a\b}\right)-\frac 1 2   w^{\aund\bund}_{red}\frac 1 \De \GG^{\a\b},\\
\VV^{\aund\bund}&= -\frac 1 4|q|^2 \square_\g  w^{\aund\bund}.
\end{split}
\eeq

\item Let $z$, $h$ and $f^{\aund\bund}$ be smooth functions of $r$ alone. If in addition we choose
\beq\lab{choice-FF-w-operator}
\FF^{\aund\bund}=- z h f^{\aund\bund}, \qquad   w^{\aund\bund} =- z \pr_r \big( h  f^{\aund\bund}  \big), \qquad            w^{\aund\bund} _{red}=  \FF^{\aund\bund}  z^{-1}\partial_r z,
\eeq
then, recalling \eqref{eq:RR-Sa}, 

\beq
\lab{eq:AAUUVV-SS-special}
\bsplit
\UU^{\a\b\aund\bund}&=   \frac{ 1}{2}  h f^{\aund\bund} \pr_r\left( \frac z \De\GG^{\a\b}\right),\\
\AA^{\aund\bund}&=-z^{1/2}\Delta^{3/2} \partial_r\left(h \frac{ z^{1/2}  f^{\aund\bund} }{\Delta^{1/2}}  \right),
\\
\VV^{\aund\bund}&=\frac 1 4 \pr_r \left(\De \pr_r \Big( z \pr_r \big( h  f^{\aund\bund} \big) \Big)\right).
\end{split}
\eeq

\item If $M^{\aund\bund} = v^{\aund\bund}(r,\th) \pr_r$, for a double-indexed function $v=v^{\aund\bund}(r,\th)$, we have
\beq\label{expression-Div-M}
\bsplit
&\quad\frac 1 4 |q|^2 \Div\big( (\psia\c\psib)M^{\aund\bund} \big)\\
&= \frac 1 4 |q|^2\left( 2 v^{\aund\bund}(r,\th)\psia\c \pr_r \psib + \left(\pr_r v^{\aund\bund}+ \frac{2r}{|q|^2} v^{\aund\bund}\right) \psia\c\psib \right).
\end{split}
\eeq
\end{enumerate}
\end{proposition}

\begin{proof}
The proof follows by polarization of the scalar identities of Proposition~\ref{proposition:Morawetz1}, applied to each pair $(\psia,\psib)$ with the corresponding multipliers $(X^{\aund\bund},w^{\aund\bund},M^{\aund\bund})$.
\end{proof}

\subsection{Coefficients of $\EE$}
\lab{sect:X,w.}
Following \eqref{choice-FF-w-operator}
\beq
\lab{Choice-X,w}
\bold{X}^{\aund\bund}=\FF^{\aund\bund}\pr_r,\quad\FF^{\aund\bund}=-zhf^{\aund\bund},\quad w^{\aund\bund}=-z\pr_r(hf^{\aund\bund}), \quad  w^{\aund\bund} _{red}=  \FF^{\aund\bund} z^{-1}\partial_r z.
\eeq
Then we have\footnote{Recall also the decomposition \eqref{eq:RR-Sa} and the definition of $ \RRtp^\cund[z]=\pr_r\Big( \frac{z}{\De} \GG^\cund\Big)$. }
\beq\lab{eq:EEboldXw}
|q|^2\EE[\bold{X}, \bold{w},0]=\frac12hf^{\aund\bund}\RRtp^{\cund}[z]S_{\cund}^{\a\b}\D_\a\psia\c\D_\b\psib+\AA^{\aund\bund}\pr_r\psia\c\pr_r\psib+\VV^{\aund\bund}\psia\c\psib
\eeq
where
\begin{align*}
\AA^{\aund\bund}&=-z^{1/2}\Delta^{3/2} \partial_r\left(h \frac{ z^{1/2}  f^{\aund\bund} }{\Delta^{1/2}}  \right),
\\
\VV^{\aund\bund}&=\frac 1 4 \pr_r \left(\De \pr_r \Big( z \pr_r \big( h  f^{\aund\bund} \big) \Big)\right).
\end{align*}
In what follows, we choose the double-indexed function $f^{\aund\bund}$ so that, for a suitable choice of $\LL^{\aund}$, the principal term in \eqref{eq:EEboldXw} is nonnegative modulo a divergence (see Proposition \ref{Prop:positivityP}). We set
\beq\lab{choice-f-operator}
f^{\underline{a}\underline{b}}= \RRtp^{(\underline{a}}[z] \LL^{\underline{b})}= \frac 1 2 \big(\RRtp^{\aund}[z]\LL^{\bund}+\RRtp^{\bund}[z]\LL^{\aund} \big)
\eeq
where $\LL^{\aund} $ are constant coefficients (to be chosen later) of a given 2-tensor of the form
\beq
\lab{eq:operato-LL2}
L^{\a\b} = \LL^{\underline{a}} S^{\a\b}_{\underline{a}}.
\eeq

 We first make the  choice for the function $z$. The  natural  choice would be $z=\frac{\De}{(r^2+a^2+a\lz)^2}$ (as in \eqref{eq:z_lz}). Next we choose 
\beq
\lab{eq:defofhSS}
h=\frac{(r^2+a^2+a\lz)^3}{r}
\eeq
 so that the coefficient of $\pr_rTZ_{\lz}\psi$ in  $\AA^{\aund}[z]\pr_r\psia$ vanishes. Indeed, writing $\Pi=r^2+a^2+a\lz$ and using $Z_{\lz}=Z-\lz T$ in place of $Z$, we obtain
\[
\RRtp^2[z]=\frac{4ar}{\Pi^2},\qquad
\frac{h}{\Pi}\RRtp^2[z]=4a,\qquad
\AA^2[z]=-\frac{\De^2}{\Pi}\pr_r\Big(\frac{h}{\Pi}\RRtp^2[z]\Big)=0.
\]
Then the coefficient $\AA^4[z]$ of $\pr_r\psi_4=\pr_r\OO\psi$ is given by
\[
\AA^4[z]=\frac{2\De^2}{(r^2+a^2+a\lz)^2}\frac{3mr^4+4a\lz r^3-6m(a^2+a\lz)r^2-m(a^2+a\lz)^2}{r^2(r^2+a^2+a\lz)}.
\]
At $r=|a|=m$ the polynomial in the numerator is $-m(2m^2+a\lz)^2$. This suggests choosing $a^2+a\lz=-m^2$, which gives
\[
 \AA^4[z]=\frac{\De^2}{(r^2-m^2)^2}\frac{2\big(m(r-m)^3(3r+m)+4(m^2-a^2)r^3\big)}{r^2(r^2-m^2)}\geq0\qquad\text{for }r\geq r_+
\]
with the choice 
\beq
\lab{eq:Pi-a}
z=\frac{\De}{(r^2-m^2)^2}.
\eeq
Motivated by the choice of $z=\frac{\De}{(r^2+a^2+a\lz)^2}=\frac{\De}{(r^2-m^2)^2}$ with $\lz=-\frac{m^2+a^2}{a}$, we introduce another set of symmetric Killing $2$-tensors
\beq
\lab{eq:newStensor}
S_1^{\a\b}=T^\a T^\b,\quad S_2^{\a\b}=aT^{(\a}\wt{Z}^{\b)},\quad S_3^{\a\b}=a^2\wt{Z}^\a\wt{Z}^\b,\quad S_4^{\a\b}=O^{\a\b},\quad a\wt{Z}=aZ+(m^2+a^2)T
\eeq
and second order symmetry operators 
\beq
\lab{eq:newSS}
\SS_1\psi=TT\psi,\quad \SS_2\psi=aT\wt{Z}\psi,\quad\SS_3\psi=a^2\wt{Z}\wt{Z}\psi,\quad \SS_4\psi=\OO\psi
\eeq
commuting with $|q|^2\square$.

By abuse of notation, from now on $S_{\aund}^{\a\b}$ and $\SS_\aund$ will denote the above symmetric tensors and second order symmetry operators respectively. Then we rewrite
\beq
\lab{eq:rewriteGG}
\GG^{\a\b} =\GG^\aund  \Sa^{\a\b},
\eeq
with $\GG^\aund$, $\aund=1,2,3,4$, given by
\beq\lab{components-RR-aund_new}
\GG^1=-(r^2-m^2)^2, \quad \GG^2 = -2(r^2-m^2), \quad \GG^3 =-1, \quad \GG^4=\De.
\eeq

\subsubsection{Main coefficients for the choice $z=\frac{\De}{(r^2-m^2)^2}$}


\begin{lemma}\label{lemma:coeff-z}
With the choice $z=\frac{\De}{(r^2-m^2)^2} $, $f^{\aund\bund}=\RRtp^{(\aund}[z]\LL^{\bund)}$ and $h=\frac{(r^2-m^2)^3}{r}$, we have the following.
\begin{enumerate}
\item The coefficients $\RRtp^\aund[z]= \pr_r\Big( \frac{z}{\De} \RRa\Big)=\pr_r\Big(\frac{1}{(r^2-m^2)^2}\GG^{\aund}\Big)$ are given by
\beq
\lab{eq:valuesforRRtpz}
\bsplit
\RRtp^1[z]&=0, \quad \RRtp^2[z]=  \frac{4r}{(r^2-m^2)^2} , \quad
\RRtp^3[z]=\frac{4r}{(r^2-m^2)^3},\\
\RRtp^4[z]&= \frac{-2\TT_{-(m^2+a^2)/a}}{(r^2-m^2)^3}=\frac{2\big(2(m^2-a^2)r-(r-m)^3\big)}{(r^2-m^2)^3}.
\end{split}
\eeq
In particular, we write with $a\wt{Z}=Z+(m^2+a^2)T$ (see \eqref{eq:newStensor})
\beq
\lab{eq:GG-identity}
\RRtp^\aund[z]\SS_\aund\psi=\frac{4r(r^2+a^2)}{(r^2-m^2)^3}a\That \wt{Z}\psi+\frac{2\big(2(m^2-a^2)r-(r-m)^3\big)}{(r^2-m^2)^3}\OO\psi.
\eeq

\item We write $\AA^{\aund\bund}=\AA^{(\aund}[z]\LL^{\bund)}$ where
\beq \label{eq:coeff-A-radial}
 \AA^\aund[z]=-z^{1/2}\De^{3/2}\pr_r \Big(  \frac{ h  z^{1/2}  \RRtp^{\aund}[z]  }{\De^{1/2} } \Big)
 =-\frac{\De^2}{r^2-m^2}\pr_r \Big(  \frac{ (r^2-m^2)^2 \RRtp^{\aund}[z]  }{r} \Big).
 \eeq
 Therefore, we have
\beq
\label{eq:valuesforRRtppz}
\bsplit
\AA^1[z]&=\AA^2[z]=0,\quad \AA^3[z]=\frac{\De^2}{(r^2-m^2)^2}\frac{8r}{r^2-m^2},\\
 \AA^4[z]&=\frac{\De^2}{(r^2-m^2)^2}\frac{2\big(m(r-m)^3(3r+m)+4(m^2-a^2)r^3\big)}{r^2(r^2-m^2)}.
 \end{split}
\eeq
In particular, we write
\beq
\lab{eq:AA-identity}
\bsplit
\AA^\aund[z]\SS_\aund\psi=\frac{\De^2}{(r^2-m^2)^2}\frac{8r}{r^2-m^2}a^2\wt{Z}\wt{Z}\psi+\AA^4[z]\OO\psi.
\end{split}
\eeq

\item We write $\VV^{\aund\bund}=\VV^{(\aund}[z]\LL^{\bund)}$ where the coefficients
\beq
\VV^{\aund}[z]=\frac14\pr_r\Big(\De\pr_r\big(z\pr_r(\frac{(r^2-m^2)^3}{r}\RRtp^{\aund}[z])\big)\Big).
\eeq
Therefore, we have $\VV^1[z]=\VV^3[z]=0$  and uniformly for $\sqrt{m^2-a^2}\leq r-m\ll m$
\beq
\lab{eq:Vaundeventhorizon}
\bsplit
\VV^2[z]&=\frac{1}{m}\Big(\frac{3(m^2-a^2)^2}{(r-m)^4}-\frac{m^2-a^2}{(r-m)^2}+\frac{m^2-a^2}{4m^2}-\frac{3(r-m)^2}{4m^2}\Big)+O(\frac{(r-m)^3}{m^4}),\\
\VV^4[z]&=\Big(\frac{3(m^2-a^2)}{4m^3}-\frac{9(r-m)^2}{4m^3}-\frac{7(m^2-a^2)(r-m)}{m^4}+\frac{21(r-m)^3}{2m^4}\Big)+O\Big(\frac{(r-m)^4}{m^5}\Big),\\
\end{split}
\eeq
and for $r/m\gg 1$
\beq
\lab{eq:Vaundinfinity}
\VV^2[z]=-\frac{12m}{r^2}+O(\frac{m^2}{r^3}),\quad \VV^4[z]=\frac{9m}{r^2}+O(\frac{m^2}{r^3})\quad \text{for}\quad r/m\gg1.
\eeq
\end{enumerate}
\end{lemma}

\begin{proof}
 Differentiating $\GG^\aund/(r^2-m^2)^2$ gives \eqref{eq:valuesforRRtpz}. The identity \eqref{eq:GG-identity} follows by using $(r^2+a^2)\That=(r^2-m^2)T+a\wt{Z}$.
Plugging \eqref{eq:valuesforRRtpz} into \eqref{eq:coeff-A-radial} gives \eqref{eq:valuesforRRtppz}--\eqref{eq:AA-identity}. Using $\De=(r-m)^2-(m^2-a^2)$ and expanding $\VV^\aund[z]$ in $(r-m)/m$ gives \eqref{eq:Vaundeventhorizon} uniformly for $\sqrt{m^2-a^2}\leq r-m\ll m$.  Expanding $\VV^\aund[z]$ in $m/r$ gives \eqref{eq:Vaundinfinity}.
\end{proof}

To summariz, equations \eqref{eq:EEboldXw} (including a double indexed $1$-form $\bold{M}^{\aund\bund}$) can be written in the form 
\beq\lab{eq:separation-EE-I-J-K}
\begin{split}
&    |q|^2\EE[\bold{X}, \bold{w}, \bold{M}]   =\Pt+\It+\Jt+\Kt, \\
&\Pt:= \frac 12 h \RRtp^\cund[z]S^{\a\b}_\cund ( \RRtp^\aund[z]  \D_\a \psia)  \c  (\LL^\bund \D_\b  \psib),\\
&\It:=\AA^\aund[z] \pr_r\psia\c \LL^\bund\pr_r\psib, \\
&\Jt:=\VV^{\aund}[z] \psia\c\LL^\bund\psib,\\
&\Kt:=\frac 1 4 |q|^2  \D^\mu ((\psia\c\psib) M^{\aund\bund}_\mu).
\end{split}
\eeq

\subsection{Principal term $\Pt$}


We now consider the principal  term $\Pt= \frac 12 h \RRtp^\cund[z]S^{\a\b}_\cund ( \RRtp^\aund[z]  \D_\a \psia)  \c  (\LL^\bund \D_\b  \psib)$.

\begin{lemma}[Main Lemma 1]
\lab{lemma:IntegrationbypartsP}
Consider expressions of the form
\[
\CC^\cund  S^{\mu\nu}_\cund (\AA^\aund\pr_\mu \psia) (\BB^\bund\pr_\nu \psib)
\]
where $(\AA^\aund, \BB^\aund, \CC^\aund)_{\aund=1,\ldots,4}$ are $4$-tuples depending only on $r$.
We set, for $\YY\in\{\AA,\BB,\CC\} $
\[
\psi_\YY=\YY^\aund\psi_\aund, \qquad S^{\mu\nu}_\YY=\YY^\cund  S^{\mu\nu}_\cund
\]
With these notations we have
\beq
\CC^\cund  S^{\mu\nu}_\cund (\AA^\aund\pr_\mu \psia) (\BB^\bund\pr_\nu \psib)=   S^{\mu\nu}_\CC \pr_\mu  \psi_\AA  \pr_\nu \psi _\BB
\eeq
and
\beq
\bsplit
S^{\mu\nu}_\CC \pr_\mu  \psi_\AA  \pr_\nu \psi _\BB &=  S^{\mu\nu}_\BB  \pr_\nu \psi_\CC\pr_\mu   \psi_\AA+|q|^2\Div\big[\psi;\AA,\BB,\CC\big]\\
\Div\big[\psi;\AA,\BB,\CC\big]
&=\D_\mu \Big[  |q|^{-2} \psi_\AA  \Big( S_{\CC}^{\mu\nu}    \D_\nu \psi _\BB-  S_{\BB}^{\mu\nu}  \D_\nu \psi_\CC\Big)\Big]
\end{split}
\eeq

\end{lemma}
\begin{proof}
Recall that $\psia:=\SS_\aund\psi=|q|^2\D_\mu(|q|^{-2} S^{\mu\nu}_\aund\D_\nu \psi)$ with the tensors $S_{\aund}^{\mu\nu}$ introduced in Definition
\ref{definition:tensors-S}. Since $S^{r\mu}_\cund=0$ we have, for any function $f$ which depends only on $r$,
\[
\SS_\aund( f(r)\psi)= f(r) \SS_\aund \psi.
\]
Since $\AA^{\aund}$ and $\BB^{\bund}$ depend only on $r$, we can write
\[
S^{\mu\nu}_\cund
 (\AA^\aund\pr_\mu\psia)(\BB^\bund\pr_\nu\psib)
=S^{\mu\nu}_\cund\pr_\mu\psi_\AA\pr_\nu\psi_\BB.
\]
Consequently,
\[
\CC^\cund S^{\mu\nu}_\cund
 (\AA^\aund\pr_\mu\psia)(\BB^\bund\pr_\nu\psib)
=S_\CC^{\mu\nu}\pr_\mu\psi_\AA\pr_\nu\psi_\BB,
\]
which is the first identity.

Since the $\SS$ operators commute we easily check that
\[
\SS_\CC \psi_\BB=\CC^\cund \SS_\cund (\SS_\BB\psi)=
\CC^\cund \SS_\cund \big(\BB^\dund \SS_\dund \psi\big)=  \CC^\cund \BB^\dund  \SS_\cund\SS_\dund\psi=  \CC^\cund \BB^\dund  \SS_\dund\SS_\cund\psi=\SS_\BB \psi_\CC.
\]
Using these remarks we write
\begin{align*}
|q|^{-2} S_{\CC}^{\mu\nu} \pr_\mu  \psi_\AA  \pr_\nu \psi _\BB
&=-
\psi_\AA \D_\mu\Big(  |q|^{-2} S_{\CC}^{\mu\nu}   \D_\nu \psi _\BB\Big)+ \D_\mu \Big( |q|^{-2} S_{\CC}^{\mu\nu}   \psi_\AA  \D_\nu \psi _\BB\Big)\\
&=- |q|^{-2}\psi_\AA \SS_\CC\psi_\BB+  \D_\mu \Big( |q|^{-2} S_{\CC}^{\mu\nu}   \psi_\AA  \pr_\nu \psi _\BB\Big)\\
&=- |q|^{-2}\psi_\AA \SS_\BB\psi_\CC+  \D_\mu \Big( |q|^{-2} S_{\CC}^{\mu\nu}   \psi_\AA  \pr_\nu \psi _\BB\Big)
\end{align*}
Similarly,
\[
|q|^{-2}\psi_\AA\SS_\BB \psi_\CC=\psi_\AA  \D_\mu\Big(  |q|^{-2} S_{\BB}^{\mu\nu}   \D_\nu \psi_\CC \Big)=- |q|^{-2} S_{\BB}^{\mu\nu}   \pr_\nu \psi_\CC\pr_\mu   \psi_\AA+\D_\mu \Big(|q|^{-2} \psi_\AA S_{\BB}^{\mu\nu}   \pr_\nu \psi_\CC\Big).
\]
Therefore,
\[
|q|^{-2} S_{\CC}^{\mu\nu} \pr_\mu  \psi_\AA  \pr_\nu \psi _\BB= |q|^{-2} S_{\BB}^{\mu\nu}   \pr_\nu \psi_\CC\pr_\mu   \psi_\AA+\Div[\psi;\AA,\BB,\CC]
\]
where
\begin{align*}
\Div[\psi;\AA,\BB,\CC]&=  \D_\mu \Big( |q|^{-2} S_{\CC}^{\mu\nu}   \psi_\AA  \pr_\nu \psi _\BB\Big)- \D_\mu \Big(|q|^{-2} \psi_\AA S_{\BB}^{\mu\nu}   \pr_\nu \psi_\CC\Big)\\
&=\D_\mu \Big[  |q|^{-2}   \psi_\AA\Big( S_{\CC}^{\mu\nu}   \pr_\nu \psi _\BB-  S_{\BB}^{\mu\nu}   \pr_\nu \psi_\CC\Big)\Big]
\end{align*}
as stated.
\end{proof}

As a corollary of the above lemma we deduce that our principal trapping term
\[
\Pt= \frac 12 h \RRtp^\cund[z]S^{\a\b}_\cund ( \RRtp^\aund[z]  \D_\a \psia)  \c  (\LL^\bund \D_\b  \psib)
\]
can be  written in the form $ \Pt=\Phat+|q|^2 \Div\, \Bk_P$ where $\Phat$ is nonnegative definite for the choice of $\LL$ in \eqref{eq:remark:choiceofLL-weak}.
\begin{definition}
\lab{Def:acceptable}
A quadratic expression $\BB^\mu $ in $\pr^{\le 1} \psi_\aund$ and $\pr^{\le 1} (T,Z)^{\leq 1}\psi$ is called an acceptable boundary term if $\g(\BB,N_\HH)=0$ and
\[
\big|\g(\BB,N_\Si)\big|
\les\left(
 |e_4(T,Z,\SS_\aund)^{\leq 1}\psi|^2+\frac{\De}{r^2}|e_3(T,Z,\SS_\aund)^{\leq 1}\psi|^2
 +|\nab(T,Z,\SS_\aund)^{\leq 1}\psi|^2+\frac{1}{r^2}|(T,Z,\SS_\aund)^{\leq 1}\psi|^2
\right)\quad \text{at}\quad \Si(\tau)
\] 
 By abuse of language
we will also say that the spacetime divergence $\Div \BB$ is acceptable.
\end{definition}

\begin{proposition}
\lab{Prop:positivityP}
The principal trapping term can be written in the form
\beq
\lab{eq:expression1-P}
\Pt=\frac 1 2h \LL^\cund S_\cund^{\a\b}\pr_\a  \Psi\pr_\b\Psi +|q|^2 \Div \Bk_{P},\quad h=\frac{(r^2-m^2)^3}{r}
\eeq
where
\begin{enumerate}
\item By \eqref{eq:valuesforRRtpz}, the scalar $\Psi$ is given by
\beq
\lab{eq:DefPsi-P}
\Psi:=\Psi^\aund\psia=\RRtp^\aund[z]\SS_\aund\psi=\frac{4r}{(r^2-m^2)^2}aT \wt{Z}\psi+\frac{4r}{(r^2-m^2)^3}a^2\wt{Z} \wt{Z}\psi+\frac{2\big(2(m^2-a^2)r-(r-m)^3\big)}{(r^2-m^2)^3}\OO\psi.
\eeq
\item The boundary term $\Bk_P$ is acceptable in the sense of Definition \ref{Def:acceptable}.
\item $\RRtp^\aund[z]S_{\aund}^{\mu\nu}$ is positive definite  on $T^*\HH$, at $r=r_+$. In particular, 
\beq
\lab{eq:PosPsi}
\frac{(r^2-m^2)^2}{4r}\RRtp^\aund[z]S_{\aund}^{\mu\nu} \geq \frac{1}{16m^2}a^2\wt{Z}^\mu\wt{Z}^\nu+\frac{m^2-a^2}{8m^2}O^{\mu\nu}\quad \text{at}\quad r=r_+.
\eeq
\item Choosing $\LL^\aund$ such that
\beq
\lab{eq:remark:choiceofLL-weak}
\LL^\aund\SS_{\aund}=m^2TT+ZZ+\OO
\eeq
we  rewrite \eqref{eq:expression1-P} in the form  $\Pt=\Phat+|q|^2  \Div \,\Bk_P$ where
\beq
\lab{eq:expression2-PS}
\Phat=\frac 1 2  \frac{(r^2-m^2)^3}{r} \Big( \big|  m T  \Psi \big|^2 +|\Z\Psi|^2+\big||q|\nab\Psi\big|^2\Big).
\eeq
\end{enumerate}
\end{proposition}

\begin{proof}
Recall that
\[
\Pt=\frac 12 h \RRtp^\cund[z]S^{\a\b}_\cund ( \RRtp^\aund [z]  \D_\a \psia)  \c  (\LL^\bund \D_\b  \psib),\quad h=\frac{(r^2-m^2)^3}{r}
\]
Then applying Lemma \ref{lemma:IntegrationbypartsP} to $\AA^\aund=\RRtp^\aund[z], \CC^\aund=\RRtp^\aund[z], \BB^\aund=\frac12h\LL^\aund$, we obtain
\[
\Pt=\frac12h\LL^\cund S_{\cund}^{\a\b}\D_\a\psi_{\RRtp[z]}\D_\b\psi_{\RRtp[z]}+|q|^2\Div\Bk_P
\]
where $\Bk_P$ is acceptable in the sense of Definition \ref{Def:acceptable}.\footnote{Since $S_{\aund}^{r\nu}=0$, $\Bk_P^r=0$ and $\g(\Bk, N_{\HH})=0$. }
This proves \eqref{eq:expression1-P} and \eqref{eq:DefPsi-P}.

Recall that 
\[
\RRtp^\aund[z]S_{\aund}^{\mu\nu}=\frac{4ar}{(r^2-m^2)^2}T^{(\mu}\wt{Z}^{\nu)}+\frac{4a^2r}{(r^2-m^2)^3}\wt{Z}^\mu\wt{Z}^\nu+\frac{2\big(2(m^2-a^2)r-(r-m)^3\big)}{(r^2-m^2)^3}O^{\mu\nu}.
\]
Using $T=\frac{a\wt{Z}}{m^2+a^2\cos^2\th}-\frac{a\sin\th |q|e_2}{m^2+a^2\cos^2\th}$, we rewrite
\begin{align*}
\frac{(r^2-m^2)^2}{4r}\RRtp^\aund[z]S_{\aund}^{\mu\nu}&=-\frac{a^2\sin\th}{(m^2+a^2\cos^2\th)}(|q|e_2)^{(\mu}\wt{Z}^{\nu)}+\frac{a^2(r^2+a^2\cos^2\th)}{(r^2-m^2)(m^2+a^2\cos^2\th)}\wt{Z}^\mu\wt{Z}^\nu\\
&\quad+\frac{\big(2(m^2-a^2)r-(r-m)^3\big)}{2r(r^2-m^2)}\big((|q|e_1)^\mu(|q|e_1)^{\nu}+(|q|e_2)^\mu(|q|e_2)^{\nu}\big)\\
&=\frac{a^2(r^2+a^2\cos^2\th)}{(r^2-m^2)(m^2+a^2\cos^2\th)}(\wt{Z}-\frac{(r^2-m^2)\sin\th|q|e_2}{2(r^2+a^2\cos^2\th)})^\mu(\wt{Z}-\frac{(r^2-m^2)\sin\th|q|e_2}{2(r^2+a^2\cos^2\th)})^\nu\\
&\quad +\frac{\big(2(m^2-a^2)r-(r-m)^3\big)}{2r(r^2-m^2)}(|q|e_1)^\mu(|q|e_1)^{\nu}\\
&\quad+\Big(\frac{\big(2(m^2-a^2)r-(r-m)^3\big)}{2r(r^2-m^2)}-\frac{a^2(r^2-m^2)\sin^2\th}{4(r^2+a^2\cos^2\th)(m^2+a^2\cos^2\th)}\Big)(|q|e_2)^\mu(|q|e_2)^{\nu}.
\end{align*}
Since at $r=r_+$
\begin{align*}
&\frac{\big(2(m^2-a^2)r-(r-m)^3\big)}{2r(r^2-m^2)}-\frac{a^2(r^2-m^2)\sin^2\th}{4(r^2+a^2\cos^2\th)(m^2+a^2\cos^2\th)}\\
&\quad\geq \frac{(m^2-a^2)(r^2+m^2)^2-m^2(r-m)^2(3r^2+m^2)}{4m^2r^2(r^2-m^2)}\geq \frac{m^2-a^2}{4m^2}>0,
\end{align*}
 the positivity of $\RRtp^\aund[z]S_{\aund}^{\mu\nu}$ at $r=r_+$ follows. In particular, 
\[
\frac{a^2}{16m^2}\wt{Z}^\mu\wt{Z}^\nu \leq\frac{a^2}{8m^2}(\wt{Z}-\frac{(r^2-m^2)\sin\th|q|e_2}{2(r^2+a^2\cos^2\th)})^\mu(\wt{Z}-\frac{(r^2-m^2)\sin\th|q|e_2}{2(r^2+a^2\cos^2\th)})^\nu+\frac{m^2-a^2}{8m^2}(|q|e_2)^\mu(|q|e_2)^\nu.
\]
This proves \eqref{eq:PosPsi}.\end{proof}

\subsection{Comparison with the integral trapping norm}
\lab{subsec:comparison-integral-P}

\begin{remark}
\lab{remark-Psi-andP}
Let $\Phat$ denote the quantity defined in \eqref{eq:expression2-PS} of Proposition
\ref{Prop:positivityP}, with the choice $\LL^\aund\SS_\aund=m^2TT+ZZ+\OO$. Therefore, in $\DD_{trap}$ 
\[
\Phat\sim |(T, Z, \nab)\Psi|^2
\]
 Recall that the
integral trapping norm introduced in section \ref{section:BEFquantities} is
\[
P[\psi](\tau_1,\tau_2)
=\int_{\DD_{trap}(\tau_1,\tau_2)}
\left|\Tfrak[\psi]\right|^2,\quad \Tfrak[\psi]=\TT T\psi-a(r-m)Z\psi.
\]
We now analyze the connection between $\Phat$ and $P$.  Indeed, eliminating $\OO\psi$ from \eqref{eq:DefPsi-P} using the decomposition \eqref{eq:decompose-square}--\eqref{eq:RR-OO} of the wave operator gives the following rewriting
\beq 
\label{eq:Psi2-Tfrak-modification}
\Psi=-\frac{2(r^2+a^2)}{(r^2-m^2)^2\De}
\That\Tfrak[\psi]
 -\frac{2\TT_{-(m^2+a^2)/a}}{(r^2-m^2)^3}|q|^2\square_\g\psi
 +\frac{2\TT_{-(m^2+a^2)/a}}{(r^2-m^2)^3}\partial_r(\De\partial_r\psi)
   \eeq 
Applying
$T, Z,\nab$ to
\eqref{eq:Psi2-Tfrak-modification}, we have the following
\[
\int_{\DD_{trap}(\tau_1,\tau_2)}|(\That,\nab)\That\Tfrak[\psi]|^2\les \int_{\DD_{trap}(\tau_1,\tau_2)}\frac{1}{|q|^2}\Phat+B^2[\psi](\tau_1,\tau_2)+\NN^1[N].
\]
Since
\[
\frac{1}{\sin\th}\pr_\th(\sin\th\pr_\th\Tfrak[\psi])+\frac{1}{\sin^2\th}\frac{|q|^2}{r^2+a^2}Z^2\Tfrak[\psi]=\OO\Tfrak[\psi]-\frac{2a|q|^2}{r^2+a^2}\That Z\Tfrak[\psi]-a^2\sin^2\th\That^2\Tfrak[\psi]\]
and by the wave equation \eqref{eq:decompose-square}--\eqref{eq:RR-OO}
\[
\OO\Tfrak[\psi]=\frac{(r^2+a^2)^2}{\De}\That\That\Tfrak[\psi]-\pr_r(\De\pr_r\Tfrak[\psi])+|q|^2\square_{\g}\Tfrak[\psi]
\]
 the ellipticity of $\frac{1}{\sin\th}\pr_\th(\sin\th\pr_\th)+\frac{1}{\sin^2\th}\frac{|q|^2}{r^2+a^2}Z^2$ gives
\[
\int_{\DD_{trap}(\tau_1,\tau_2)}|\nab\nab\Tfrak[\psi]|^2\les \int_{\DD_{trap}(\tau_1,\tau_2)}|(\That,\nab)\That\Tfrak[\psi]|^2+ \int_{\DD_{trap}(\tau_1,\tau_2)}\frac{1}{|q|^2}\Phat+B^2[\psi](\tau_1,\tau_2)+\NN^1[N].
\]
and thus
\beq
\lab{eq:integral-P-controlled-by-density}
P^2[\psi](\tau_1,\tau_2)= \int_{\DD_{trap}(\tau_1,\tau_2)}\Big|\Tfrak[\dk^{\leq 2}\psi]\Big|^2\les
\int_{\DD_{trap}(\tau_1,\tau_2)}\frac{1}{|q|^2}\Phat
+B^2[\psi](\tau_1,\tau_2)+\NN^1[N](\tau_1,\tau_2).
\eeq
\end{remark}



\subsection{The quadratic form $\It$}
Recall that the term $\It$ in the decomposition \eqref{eq:separation-EE-I-J-K} has the form
\[
\It= \AA^{\aund\bund}  \pr_r\psia\c \pr_r\psib=\big(\AA^\aund[z]\pr_r \psia\big)\c \big( \LL^{\aund}\pr_r \psia\big) .
\]

\begin{lemma}[Main Lemma 2]
\lab{lemma:IntegrationbypartsI}
Consider an expression of the form
\[
\AA^\bund\psib\c\BB^\aund\psia
\]
where $(\AA^\aund, \BB^\aund)_{\aund=1,\ldots,4}$ are $4$-tuples depending only on $r$ and $\BB^4=0$. With the notations as in Lemma \ref{lemma:IntegrationbypartsP}, we have
\beq
\bsplit
\AA^\bund\psib\c\BB^\aund\psia&= S_\BB^{\a\b} S_\AA^{\mu\nu}\pr_\mu\pr_\a\psi\c \pr_\nu\pr_\b\psi+|q|^2\Div[\psi;\AA,\BB]\\
\Div[\psi;\AA,\BB]&=\D_\mu\left[|q|^{-2}\Big(\psi_\BB S_{\AA}^{\mu\nu}\pr_\nu\psi-\frac12S_{\BB}^{\mu\nu}\D_{\nu}\big(S_{\AA}^{\a\b}\pr_\a\psi\pr_\b\psi\big)\Big)\right].
\end{split}
\eeq
\end{lemma}
\begin{proof}
With the same notations as in Lemma \ref{lemma:IntegrationbypartsP}, we derive
\beq
\bsplit
\lab{eq:simpleIBP}
|q|^{-2}    \AA^\bund\psib\c\BB^\aund\psia&=|q|^{-2}\psi_{\BB}\AA^\aund\psia=|q|^{-2}\psi_{\BB}\AA^\aund\SS_\aund\psi=\psi_{\BB}\AA^\aund\D_\mu(|q|^{-2} S^{\mu\nu}_\aund\D_\nu \psi)\\
&=\D_\mu(\psi_{\BB}|q|^{-2} S^{\mu\nu}_{\AA}\D_\nu \psi)-|q|^{-2}S_\aund^{\mu\nu}\pr_\mu(\psi_\BB\AA^\aund)\pr_{\nu}\psi\\
&=\D_\mu(\psi_{\BB}|q|^{-2} S^{\mu\nu}_{\AA}\pr_\nu \psi)-|q|^{-2}S_\AA^{\mu\nu}\pr_\mu\psi_\BB\pr_{\nu}\psi\
\end{split}
\eeq
where we use $S_\aund^{\mu\nu}\pr_\mu(f(r))=0$ in the last step. Since $\BB^4=0$, we have
\[
\psi_\BB=\BB^\aund\psia=\BB^{\aund}|q|^2\D_\mu(|q|^{-2}S_{\aund}^{\mu\nu}\D_\nu\psi)=\BB^\aund S_\aund^{\mu\nu}\pr_\mu\pr_\nu\psi=S^{\mu\nu}_{\BB}\pr_\mu\pr_\nu\psi
\]
and thus (using the fact that $S_\BB^{\a\b}$ only depend on $r$)
\[
S_{\AA}^{\mu\nu}\pr_\mu\psi_{\BB}=S_{\AA}^{\mu\nu}\pr_\mu(S_{\BB}^{\a\b}\pr_\a\pr_\b\psi)=S_{\AA}^{\mu\nu}S_{\BB}^{\a\b}\pr_\a\pr_\b\pr_\mu\psi.
\]
Similarly, using the facts that $S_\BB^{\th\b}=S_{\BB}^{r\b}=0$ and $S_{\AA}^{\a\b}, S_{\BB}^{\a\b}$ depend only on $r,\th$, we deduce
\begin{align*}
&    |q|^{-2}S_{\AA}^{\mu\nu}\pr_\mu\psi_{\BB}\pr_\nu\psi=|q|^{-2}S_{\AA}^{\mu\nu}S^{\a\b}_{\BB}\pr_\a\pr_\b\pr_\mu\psi\c\pr_\nu\psi\\
&=\pr_\a\Big((S_{\BB}^{\a\b}\pr_\b\pr_\mu\psi)|q|^{-2}S_{\AA}^{\mu\nu}\pr_\nu\psi\Big)-|q|^{-2}S_{\AA}^{\mu\nu}S_{\BB}^{\a\b}\pr_\mu\pr_\b\psi\c\pr_\nu\pr_\a\psi\\
&=\pr_\a\Big(\frac12|q|^{-2}S_{\BB}^{\a\b}\pr_\b\big(S_{\AA}^{\mu\nu}\pr_\nu\psi\pr_\mu\psi\big)\Big)-|q|^{-2}S_{\AA}^{\mu\nu}S_{\BB}^{\a\b}\pr_\mu\pr_\b\psi\c\pr_\nu\pr_\a\psi\\
&=\D_\a\Big(\frac12|q|^{-2}S_{\BB}^{\a\b}\D_\be\big(S_{\AA}^{\mu\nu}\pr_\nu\psi\pr_\mu\psi\big)\Big)-|q|^{-2}S_{\AA}^{\mu\nu}S_{\BB}^{\a\b}\pr_\mu\pr_\b\psi\c\pr_\nu\pr_\a\psi.
\end{align*}
Therefore
\[
|q|^{-2}\AA^\aund\psia\c\BB^\bund\psib=  |q|^{-2}S_\AA^{\mu\nu}S_\BB^{\a\b}\pr_\mu\pr_\a\psi\c \pr_\nu\pr_\b\psi+\Div[\psi;\AA,\BB]
\]
where
\[
\Div[\psi;\AA,\BB]=\D_\mu\left[|q|^{-2}\Big(\phi_\BB S_{\AA}^{\mu\nu}\pr_\nu\psi-S_{\BB}^{\mu\nu}S_{\AA}^{\a\b}\pr_{\nu}\pr_\a\psi\pr_\b\psi\Big)\right]
\]
as stated.
\end{proof}

Using Lemma \ref{lemma:IntegrationbypartsI}, we find (modulo spacetime divergences) a lower bound of the quadratic term $\It$. In order to obtain a sum of squares in the proof, we appeal to the following general Lemma.
\begin{lemma}\lab{Lem:sumofsquares}
Let $(\AA^\aund)_{\aund=1,\ldots,4}$ be a $4$-tuple depending only on $r$. Choosing $\LL^{\aund}\SS_{\aund}=m^2TT+ZZ+\OO$ and setting $\mathfrak{X}=\{mT,\Z, |q|e_1, |q|e_2
\}$, we have
\beq
S_{\AA}^{\mu\nu}  S^{\a\b} _\LL\pr_\mu \pr_\a  \psi  \pr_\nu \pr_\b  \psi
=
\sum_{X\in \mathfrak{X}} S_{\AA}^{\mu\nu}(X^\a\pr_\mu\pr_\a\psi)\c(X^\b\pr_\nu\pr_\b\psi).
\eeq
In particular, replacing $S_{\LL}$ by $S_{\LL}-O$, the sum reduces to $X\in\{mT,Z\}$, in which case we can freely commute $X$ with the coordinate derivatives.
Moreover, if $S_{\AA}^{\mu\nu}=\AA^{\aund} S_{\aund}^{\mu\nu}$ is nonnegative, so is the above expression.
\end{lemma}
\begin{proof}
The proof follows immediately from the fact that $S_{\LL}^{\mu\nu}=m^2T^\mu T^\nu+\Z^\mu\Z^\nu+O^{\mu\nu}$.
\end{proof}

\begin{proposition}\lab{Prop:positivityI}
Choosing $\LL^{\aund}\SS_\aund=m^2TT+ZZ+\OO$, we have
\beq\lab{eq:lowerboundofIts}
\It= I+|q|^2 \Div\, \Bk_{I}
\eeq
where
\beq\label{eq:expressionofIS}
I=\AA^4[z]|\pr_r\OO\psi|^2+\AA^3[z]\big||q|\nab(a\wt{Z})\pr_r\psi\big|^2+\sum_{X\in \{mT, Z\}} S_{\AA[z]}^{\mu\nu}\pr_\mu X\pr_r\psi\c\pr_\nu X\pr_r\psi\geq 0\eeq
and  the boundary term $\Bk_{I}$ is acceptable in the sense of Definition \ref{Def:acceptable}.\end{proposition}

\begin{proof}
A straightforward calculation gives
\begin{align*}
\It&=\AA^\aund[z]\pr_r\psia\c\OO\pr_r\psi+\AA^{\aund}[z]\pr_r\psia\c (m^2TT+ZZ)\pr_r\psi\\
&=\AA^4[z]|\pr_r\OO\psi|^2+\AA^3[z]a^2\wt{Z}\wt{Z}\pr_r\psi\c\OO\pr_r\psi+\AA^{\aund}\pr_r\psia\c (m^2TT+ZZ)\pr_r\psi.
\end{align*}
By applying Lemma \ref{lemma:IntegrationbypartsI} to $ \AA^\aund=(0,0, 0,1), \BB^\aund=(0,0,\AA^3[z],0),\pr_r\psi$ and $ \AA^\aund=\AA^\aund[z], \BB^\aund=\LL^\aund-(0,0,0,1),\pr_r\psi$, we obtain
\[
\It=\AA^4[z]|\pr_r\OO\psi|^2+\AA^3[z]\big||q|\nab(a\wt{Z})\pr_r\psi\big|^2+\AA^\aund[z] S_\aund^{\a\b}S_{\LL-\OO}^{\mu\nu}\pr_\al\pr_\mu\pr_r\psi\c\pr_\b\pr_{\nu}\pr_r\psi+|q|^2 \Div\, \Bk_{I}
\]
where the boundary term $\Bk_{I}$ is acceptable in the sense of Definition \ref{Def:acceptable}. According to Lemma \ref{Lem:sumofsquares}, we have
 \[
 \AA^\aund[z] S_\aund^{\a\b}S_{\LL-\OO}^{\mu\nu}\pr_\al\pr_\mu\pr_r\psi\c\pr_\b\pr_{\nu}\pr_r\psi=\sum_{X\in \{mT, Z\}} S_{\AA[z]}^{\mu\nu}\pr_\mu X\pr_r\psi\c\pr_\nu X\pr_r\psi\geq0
  \]
  where the nonnegativity comes from that of $S_{\AA[z]}^{\mu\nu}=\AA^3[z]\wt{Z}^\mu\wt{Z}^\nu+\AA^4[z]O^{\mu\nu}$.
 \end{proof}

\subsection{Proof of Propostion \ref{Thm:Moraw4}}
\lab{sec:proofofSSMor}
It remains to control the term $\Jt+\Kt$. We summarize what we need to do in the following result.
\begin{proposition}
\lab{prop:I+Kt-short}
There exists $\La$ a sufficiently large universal constant (independent of $|a|, m$) such that if $\psi$ is supported on $Z$-modes $|\ell|\geq\La$, then under the assumption $|a|/m<1$,  for an appropriate, smooth and compactly supported, choice of $\Kt=\frac 1 4 |q|^2 \Div ((\psia\c\psib) M^{\aund\bund})$,    
    modulo acceptable boundary terms, 
    we have
        \beq
        \lab{eq:prop-I+Kt-short}
        \int_{\DD(\tau_1, \tau_2)}\EE\gtrsim_{a,m} \sum_{\aund=1}^4\int_{\DD(\tau_1, \tau_2) }|q|^{-2}\Phat+ r^{-3}  | \Rhat  \psia|^2  +r^{-5}|\psia|^2.
        \eeq
\end{proposition}
To finish the proof of Proposition \ref{Thm:Moraw4}, we first integrate $\EE$ and apply the divergence lemma in $\DD(\tau_1,\tau_2 )$. We then combine Proposition \ref{prop:I+Kt-short} with Propositions \ref{Thm:Moraw3} and \ref{prop:partialredshiftestimate} (applied to $\psia$).

{\bf Notations.} The $Z$-modes support hypothesis of Proposition~\ref{Thm:Moraw4} is understood throughout the proof. For the remainder of this section, we say that a constant is universal if it is independent of $|a|, m$. $ A\les B$ and $A\sim B$ means $A\leq CB$  and $C^{-1}B\leq A\leq CB$ where $C$ is a universal constant independent of $|a|, m$. Also, $A\ll B$ means $A\leq cB$ where $c$ is a sufficiently small constant independent of $|a|,m$.

\subsubsection{Strategy of the proof of Proposition \ref{prop:I+Kt-short}}
\lab{section:Proof-{prop:I+Kt-short}}

The main steps in the proof of Proposition \ref{prop:I+Kt-short} are as follows.

{\bf Step 1.} Near the event horizon ($0\leq r-r_+\les m$), we will control the lower order term $\Jt$ by making use of a Hardy inequality, which amounts to finding an appropriate, smooth and compactly supported, choice of $\Kt=\frac 1 4 |q|^2 \Div ((\psia\c\psib) M^{\aund\bund})$ such that $\Phat+\It+\Jt+\Kt\geq 0$. The details are given in section \ref{sec:I+Kt}.

{\bf Step 2.} In the bounded region away from the event horizon ($(r-r_+)\sim m$), we integrate by parts in $r$ and then make use of  Poincar\'e inequality (on $Z$-derivative) for $\psi$ supported on $Z$-modes $|\ell|\geq\La$ to control $\Jt$ in terms of $\frac{1}{\La}(\Phat+I)$. More specifically, for $\psi$ supported in $(r-r_+)\sim m$,  modulo acceptable boundary terms,
\begin{align*}
\int |\Jt|\,d\mu_0
&\les\int Q\Big[\frac{1}{m^3},\frac1m;\psi\Big]\,d\mu_0
\les -\int \pr_r\big(\frac{(r^2-m^2)^2}{r} \RRtp^\aund[z]\big)\psia\c\psi_{\LL}\,d\mu_0\\
&=-2\int \frac{(r^2-m^2)^2}{r} S_{\LL}^{\mu\nu}\pr_\mu\Psi\c\pr_\nu\pr_r\psi\,d\mu_0
\les\frac1\La\int(\Phat+I)\,d\mu_0.
\end{align*}
The equality follows by integration by parts in $r$ and Lemma \ref{lemma:IntegrationbypartsI}, as in \eqref{eq:nonHardy3final}. The last bound follows from Cauchy--Schwarz and the  Poincar\'e inequality applied to $X\pr_r\psi$ for $X\in\{mT,Z,|q|e_1,|q|e_2\}$.

{\bf Step 3.} We note the analysis in step 2 does not work when $r$ is large because the constants in the estimate depend on $r/m$. Near infinity $r/m\gg1$, using (see \eqref{eq:DefPsi-P}) 
\[
\Psi=\RRtp^\aund\psia=\frac{4r}{(r^2-m^2)^2}aT \wt{Z}\psi+\frac{4r}{(r^2-m^2)^3}a^2\wt{Z} \wt{Z}\psi+\GGtp^4[z]\OO\psi
\]
we rewrite
\[
\VV^\aund[z]\psi_a\c\psi_{\LL} +3mr\Psi\c\psi_{\LL}\gtrsim  \big(\frac{2}{r^3}a^2\wt{Z}\wt{Z}\psi+\frac{2m}{r^2}\OO\psi\big)\c\psi_{\LL}.
\]
That is, modulo the term $\Psi$, $\Jt$ is positive definite. Finally, $\Psi$ can be controlled by $\frac{1}{\La}\Phat$.

\begin{remark}
We note that the case where $|a|/m\leq c<1$ is easier to handle (in fact, we only need \eqref{eq:firstHardy} in the Hardy procedure in step 1 and the proof of \eqref{eq:firstHardy} in this case is reduced the analysis at the event horizon $r=r_+$). So from now on we focus on the case where $|a|$ is sufficiently close to $m$, that is, $\sqrt{m^2-a^2}/m\ll1$.
\end{remark}

\begin{remark}
We note that the Hardy procedure near the event horizon (more specifically in the regions $0\leq r-r_+\les \sqrt{m^2-a^2}$ and $(\frac{m^2-a^2}{m^2})^{1/3}\les \frac{r-r_+}{m}\leq \de_2 $) is necessary because the analysis in step 2 is not strong enough to control $\Jt$ uniformly (in $|a|/m$). Roughly speaking, using \eqref{eq:valuesforRRtppz} and \eqref{eq:Vaundeventhorizon} we have
\[
\frac{m}{r-m}|\Jt|\sim  \pr_r\Big(-\frac{(r^2-m^2)^2}{r}\RRtp^\aund[z]\Big)\psia\c\psi_{\LL}\les\frac{1}{\La}\big(\frac{m}{r-m}\Phat+\frac{m(r-m)^3}{\De^2\big(\frac{m^2-a^2}{(r-m)^2}+\frac{r-m}{m}\big)}I\big)\]
Therefore, the argument in step 2 only works if $\frac{(r-m)^4}{\De^2\big(\frac{m^2-a^2}{(r-m)^2}+\frac{r-m}{m}\big)}$ is uniformly bounded. However, $\frac{(r-m)^4}{\De^2\big(\frac{m^2-a^2}{(r-m)^2}+\frac{r-m}{m}\big)}$ could be very large when $r\to r_+$ or $ \frac{r-r_+}{m}\sim (\frac{m^2-a^2}{m^2})^{1/3} \ll 1$.\footnote{In the second region, the issue is due to the fact that $\AA^4[z]\sim (r-m)^4/m^3$ which is not strong enough.}
\end{remark}
Before starting the proof for steps 1--3, we introduce the following notation
\beq
\lab{eq:posquadraticform}
\bsplit
Q[f_3(r), \ f_4(r);\ \psi]&:=f_3(r)\Big(\big||q|\nab(a\wt{Z})\psi\big|^2+\sum_{X\in \{mT, Z\}} |(a\wt{Z})X\psi|^2\Big)\\
&\quad+f_4(r)\Big(|\OO\psi|^2+\sum_{X\in \{mT, Z\}} O^{\mu\nu}\pr_\mu X\psi\c\pr_\nu X\psi\Big).
\end{split}
\eeq
We note that most of the positive definite terms in our subsequent analysis take this form. In particular, with this notation, we can write $I=Q[\AA^3[z],\  \AA^4[z];\ \pr_r\psi]$.
\subsubsection{Step 1. Near the event horizon}
 \lab{sec:I+Kt}
\begin{lemma}\lab{prop:I+Kt}
 Let $M^{\aund\bund}= v^{\aund\bund}\pr_r=v^{(\aund}\LL^{\bund)}\pr_r$ with
  \[
\LL^{\aund}\SS_\aund=m^2TT+ZZ+\OO \quad \text{and}\quad |q|^2v^\aund=|q|^2(0, 0, v^3, v^4)
  \]
depending only on $r$. Then we have, with $Q$ as defined in \eqref{eq:posquadraticform},
\beq\label{eq:K-Jt14}
\It+\Jt+\Kt-|q|^2\Div\Bk_{\widetilde{K}} \geq \HH^\aund\psia\c\psi_{\LL}+Q[\AA^3[z],\ 0; \ \pr_r\psi+\frac{|q|^2v^3}{4\AA^3[z]}\psi]+Q[0,\ \AA^4[z]; \ \pr_r\psi+\frac{|q|^2v^4}{4\AA^4[z]}\psi]
\eeq
where $\Bk_{\widetilde{K}}$ are acceptable boundary terms in the sense of Definition \ref{Def:acceptable} and  with the choices of $v^\aund$ below
\beq
\HH^1=0,\quad \HH^2=\VV^2[z],\quad \HH^\aund=\frac14\pr_r\big(|q|^2v^\aund\big)-\frac{1}{16}\frac{(|q|^2v^\aund)^2}{\AA^\aund[z]}+\VV^\aund[z],\quad \aund=3,4.
\eeq
\end{lemma}

\begin{proof}
Since $M^{\aund\bund}= v^{(\aund}\LL^{\bund)}\pr_r$ with $\LL^\bund$ being constants, using $[\pr_r,\SS_\aund]=0$ we compute
\begin{equation}\lab{eq:divofM11}
\bsplit
\Kt&=\frac 1 4 |q|^2  \Div ((\psia\c\psib) M^{\aund\bund})\\
&=\frac14|q|^2\Div\left[\Big(\big(v^\aund\psia\big)\c\big(\LL^\bund\psib\big)\Big)\pr_r\right]=\frac14\pr_r\Big(\big(|q|^2v^\aund\psia\big)\c\big(\LL^\bund\psib\big)\Big)\\
&=\frac14|q|^2\Big(\big(v^\aund\SS_\aund\pr_r\psi\big)\c\big(\LL^\bund\psib\big)+\big(v^\aund\psia\big)\c\big(\LL^\bund\SS_\bund\pr_r\psi\big)\Big)+\frac14\psi_{\LL}\pr_r(|q|^2v^\aund)\psia.
\end{split}
\end{equation}
Choosing $v^\aund=(0,0,v^3,v^4)$, we write
\beq
\lab{eq:ISplusDivM11}
\It+\Kt=\AA^\aund[z]\SS_\aund\pr_r\psi\c\LL^\bund\SS_\bund\pr_r\psi    +\frac 1 4 |q|^2  \Div ((\psia\c\psib) M^{\aund\bund}):=\Ik+\Kk
\eeq
where
\beq\lab{eq:BkIK}
\bsplit
\Ik&:=\sum_{\aund=3,4}\AA^\aund[z]\Big(\SS_\aund\pr_r\psi+\frac14\frac{|q|^2v^\aund}{\AA^\aund[z]}\SS_\aund\psi\Big)\c\Big((\pr_r\psi)_{\LL}+\frac14\frac{|q|^2v^\aund}{\AA^\aund[z]}\psi_{\LL}\Big),\\
\Kk&:=\sum_{\aund=3,4}\Big(\frac14\pr_r(|q|^2v^\aund)-\frac{(|q|^2v^\aund)^2}{16\AA^\aund[z]}\Big)\SS_\aund\psi\c\psi_\LL.
\end{split}
\eeq
Proceeding as in the proof of Proposition \ref{Prop:positivityI}, we can prove that 
\[
\Ik-|q|^2\Div\Bk_{\widetilde{K}}\geq Q[\AA^3[z],\ 0; \ \pr_r\psi+\frac{|q|^2v^3}{4\AA^3[z]}\psi]+Q[0,\ \AA^4[z]; \ \pr_r\psi+\frac{|q|^2v^4}{4\AA^4[z]}\psi]
\]
 where $\Bk_{\widetilde{K}}$ is an acceptable boundary term. This finishes the proof of \eqref{eq:K-Jt14}.
\end{proof}
We now choose $v^3, v^4$ such that $\HH^\aund\psia\c\psi_{\LL}$ is positive (modulo acceptable divergence terms). Since
\begin{align*}
\VV^\aund[z](r_+)&=\frac{(r-m)^2}{(r^2-m^2)^2}\pr_r(h\RRtp^\aund[z])\mid_{r=r_+},\\
\frac{(r-m)^2}{\De^2}\AA^{\aund}[z]&=-\frac{(r-m)^2}{(r^2-m^2)^2}\pr_r(h\RRtp^\aund[z])+2(r-m)^2\RRtp^\aund[z],
\end{align*}
it follows that
\beq
\lab{eq:Hardyateventhorizon}
\VV^\aund[z](r_+)+\frac{(r-m)^2}{\De^2}\AA^\aund[z]\mid_{r=r_+}=2(r_+-m)^2\RRtp^\aund[z](r_+).
\eeq
 Recall (see \eqref{eq:PosPsi}) that $\RRtp^\aund[z]S_{\aund}^{\mu\nu}$ is positive definite at $r=r_+$, so this suggests the choice $|q|^2v^\aund=4\frac{r-m}{\De}\AA^\aund[z]$ for which we obtain
 \[
 \HH^\aund(r_+)=2(r_+-m)^2\RRtp^\aund[z](r_+).
  \]
  However,  we rewrite for $r>r_+$
  \begin{align*}
  \HH^\aund(r)&=\frac{\VV^2[z](r)}{\VV^2[z](r_+)}\HH^\aund(r_+)+\Big(\HH^\aund(r)-\frac{\VV^2[z](r)}{\VV^2[z](r_+)}\HH^\aund(r_+)\Big)\\
  &=\frac{\VV^2[z](r)}{\VV^2[z](r_+)}2(r_+-m)^2\RRtp^\aund[z](r_+)+\Big(0,0, \HH^3(r)-\frac{\VV^2[z](r)}{\VV^2[z](r_+)}\HH^3(r_+), \HH^4(r)-\frac{\VV^2[z](r)}{\VV^2[z](r_+)}\HH^4(r_+)\Big).
    \end{align*}
 Recall that $\HH^\aund=\pr_r(\frac{r-m}{\De}\AA^\aund[z])-\frac{(r-m)^2}{\De^2}\AA^\aund[z]+\VV^\aund[z]$, then a straightforward calculation gives
  \beq
  \lab{eq:unmodifiedHardymaincal}
  \bsplit
\HH^3(r)-\HH^3(r_+)&=\frac{-5}{m^2}\frac{r-r_+}{m^2-a^2}+O(\frac{(r-r_+)^2}{m^2(m^2-a^2)^{3/2}}+\frac{(r-r_+)}{\sqrt{m^2-a^2}m^3}),\\
 \HH^4(r)-\HH^4(r_+)&=\frac{-5}{m^2}(r-r_+)+O(\frac{(r-r_+)^2}{m^2\sqrt{m^2-a^2}}+\frac{\sqrt{m^2-a^2}(r-r_+)}{m^3}),\\
 \VV^2[z](r)-\VV^2[z](r_+)&=\frac{-10a}{m}\frac{r-r_+}{\sqrt{m^2-a^2}}+O(\frac{a(r-r_+)^2}{m(m^2-a^2)}+\frac{a(r-r_+)}{m^2}).
 \end{split}
  \eeq
 Therefore 
\beq
\lab{eq:unmodifiedHardy}
\bsplit
  \HH^\aund(r)&=\frac{\VV^2[z](r)}{\VV^2[z](r_+)}2(r_+-m)^2\RRtp^\aund[z](r_+)\\
  &\quad+\Big(0,0, O(\frac{(r-r_+)^2}{m^2(m^2-a^2)^{3/2}}+\frac{(r-r_+)}{\sqrt{m^2-a^2}m^3}), O(\frac{(r-r_+)^2}{m^2\sqrt{m^2-a^2}}+\frac{\sqrt{m^2-a^2}(r-r_+)}{m^3})\Big).
    \end{split}
    \eeq
 Now we see that near $r=r_+$ (say $0\leq r-r_+\les \sqrt{m^2-a^2}$), the error term (with indefinite sign) in \eqref{eq:unmodifiedHardy} is comparable to the positive definite part  $\frac{\VV^2[z](r)}{\VV^2[z](r_+)}2(r_+-m)^2\RRtp^\aund[z](r_+)$. Therefore, we need to modify our choice of $|q|^2v^\aund$ to achieve the positivity of $H=\HH^\aund\psia\c\psi_{\LL}$ near  $r=r_+$. In fact, we establish the following lemma.
\begin{lemma}
\lab{lem:step1}
\begin{enumerate}
\item Let
\beq
\lab{eq:Hardychoice1}
\frac{1}{4}|q|^2v^\aund=(\frac{r-m}{\De}+\frac{1}{2(r-m)})\AA^\aund[z].
\eeq
Then for $0\leq r-r_+\leq  \de_1\sqrt{m^2-a^2}$ where $\de_1$ is a sufficiently small universal constant, we have (modulo acceptable divergence terms)
\beq
\lab{eq:firstHardy}
\bsplit
&\HH^\aund\psia\c\psi_{\LL}+Q\Big[\AA^3[z],\AA^4[z];\,\pr_r\psi+
\Big(\frac{r-m}{\De}+\frac{1}{2(r-m)}\Big)\psi\Big]\\
&\quad\gtrsim_{\de_1} Q[\frac{1}{m^3}+\frac{(r-r_+)}{m^2(m^2-a^2)}, \frac{m^2-a^2}{m^3}+\frac{(r-r_+)}{m^2};\psi]+(\frac{\sqrt{m^2-a^2}}{m}+\frac{r-r_+}{r-m})I.
\end{split}
\eeq
\item Let\footnote{$\wt{\AA}^4$ is one positive portion of $\AA^4[z]$ and we have $\wt{\AA}^4[z]\leq \AA^4[z]$. In \eqref{eq:secondHardy}, we complete the square only using $\wt{\AA}^4[z]$, which therefore replaces $\AA^4[z]$ in the denominator defining $\HH^4$.}
\beq
\lab{eq:Hardychoice2}
\frac{1}{4}|q|^2v^3=0,\quad \frac{1}{4}|q|^2v^4=\frac{3}{2(r-m)}\wt{\AA}^4[z],\quad \wt{\AA}^4=\frac{\De^2}{(r^2-m^2)^2}\frac{2m(r-m)^3(3r+m)}{r^2(r^2-m^2)}.
\eeq
Then for $\sqrt{m^2-a^2}\leq  r-r_+ \leq \de_2 m$ where $\de_2$ is a sufficiently small universal constant, there exists $\La=\La(\de_2)$ a sufficiently large universal constant (independent of $|a|, m$) such that if $\psi$ is supported on $Z$-modes $|\ell|\geq\La$, we have (modulo acceptable boundary terms)
\beq
\lab{eq:secondHardy}
\bsplit
&\int_{\DD_{\mathrm{II}}}\frac{1}{|q|^2}\Big(\frac14\Phat+\HH^\aund\psia\c\psi_{\LL}+Q\Big[0,\wt{\AA}^4[z];\,\pr_r\psi+\frac{3}{2(r-m)}\psi\Big]+Q\big[\AA^3[z],\AA^4[z]-\wt{\AA}^4[z];\,\pr_r\psi\big]\Big)\\
&\quad\gtrsim_{\de_2} \int_{\DD_{\mathrm{II}}}\frac{1}{|q|^2}\Big(Q[\frac{1}{m^2}\big(\frac{m^2-a^2}{(r-m)^3}\!+\!\frac{r-m}{m^2}\big),\ \big(\frac{(r-m)^3}{m^4}\!+\!\frac{(m^2-a^2)^2}{m^2(r-m)^3}\big);\  \psi]+\frac{r-m}{m}I\Big).
\end{split}
\eeq
Here and in the proof of part~2, $\DD_{\mathrm{II}}:=\DD(\tau_1,\tau_2)\cap\{\sqrt{m^2-a^2}\leq r-r_+\leq\de_2m\}$.

\item  Let $\psi$ be supported in the region $\de_1\sqrt{m^2-a^2}/2\leq r-r_+\leq 2\sqrt{m^2-a^2}$. Then  if $\psi$ is supported on $Z$-modes $|\ell|\geq\La$, we have (modulo acceptable boundary terms)
\beq
\lab{eq:thirdnotHardy}
\int_{\DD(\tau_1,\tau_2)}\frac{|\Jt|}{|q|^2}\les_{\de_1} \int_{\DD(\tau_1,\tau_2)}\frac{1}{|q|^2}Q[\frac{1}{m^2\sqrt{m^2-a^2}},\  \frac{\sqrt{m^2-a^2}}{m^2};\  \psi]\les_{\de_1} \int_{\DD(\tau_1,\tau_2)}\frac{\Phat+I}{|q|^2\La}.
\eeq
\end{enumerate}
Finally, there exists $\La=\La(\de_1,\de_2)$ a sufficiently large universal constant (independent of $|a|, m$) such that if $\psi$ is supported on $Z$-modes $|\ell|\geq\La$,  then  for an appropriate, smooth and compactly supported, choice of $\Kt=\frac 1 4 |q|^2 \Div ((\psia\c\psib) M^{\aund\bund})$,    
we obtain (modulo acceptable boundary terms)
\beq
\lab{eq:finalneareventhorizon}
\bsplit
&\int_{\DD_{0\leq r-r_+\leq \sqrt{m^2-a^2}}(\tau_1,\tau_2)}\frac{\text{ RHS of \eqref{eq:firstHardy}}
}{|q|^2}+\text{ RHS of \eqref{eq:secondHardy}  in }\sqrt{m^2-a^2}\leq r-r_+\leq 2\de_2m\\
&\quad\les_{\de_1,\de_2} \int_{\DD_{0\leq r-r_+\leq 2\de_2m}(\tau_1,\tau_2)} \frac{1}{|q|^2}(\frac13\Phat+\It+\Jt+\Kt)+\int_{\DD_{2\de_2m\leq r-r_+\leq 3\de_2m}(\tau_1,\tau_2)}\frac{1}{|q|^2\La}(\Phat+I+Q[\frac{1}{m^3},\ \frac{1}{m};\ \psi]).
\end{split}
\eeq
\end{lemma}

\begin{proof}
{\bf Proof of part 1.} Since $\frac{1}{4}|q|^2v^\aund=(\frac{r-m}{\De}+\frac{1}{2(r-m)})\AA^\aund[z]$,  we see that $\HH^\aund(r_+)$ and $\HH^2(r)=\VV^2[z](r)$ are unchanged and it remains to compute $\HH^3(r), \HH^4(r)$ for the choice \eqref{eq:Hardychoice1}. Using \eqref{eq:unmodifiedHardymaincal} (for the choice $\frac{1}{4}|q|^2v^\aund=\frac{r-m}{\De}\AA^\aund[z]$), we further compute for the choice \eqref{eq:Hardychoice1}
\begin{align*}
\HH^3(r)-\HH^3(r_+)&=\frac{-3}{m^2}\frac{r-r_+}{m^2-a^2}+O(\frac{(r-r_+)^2}{m^2(m^2-a^2)^{3/2}}+\frac{(r-r_+)}{\sqrt{m^2-a^2}m^3}),\\
 \HH^4(r)-\HH^4(r_+)&=\frac{-3}{m^2}(r-r_+)+O(\frac{(r-r_+)^2}{m^2\sqrt{m^2-a^2}}+\frac{\sqrt{m^2-a^2}(r-r_+)}{m^3})
 \end{align*}
 and thus
 \begin{align*}
 \HH^\aund(r)&=\frac{\VV^2[z](r)}{\VV^2[z](r_+)}2(r_+-m)^2\RRtp^\aund[z](r_+)+\Big(0,0, \frac{2(r-r_+)}{m^2(m^2-a^2)},\frac{2(r-r_+)}{m^2}\Big)\\
  &\quad+\Big(0,0, O(\frac{(r-r_+)^2}{m^2(m^2-a^2)^{3/2}}+\frac{(r-r_+)}{\sqrt{m^2-a^2}m^3}), O(\frac{(r-r_+)^2}{m^2\sqrt{m^2-a^2}}+\frac{\sqrt{m^2-a^2}(r-r_+)}{m^3})\Big).
   \end{align*}
   Then in the region $0\leq r-r_+\leq \de_1\sqrt{m^2-a^2}$ where $\de_1$ is a sufficiently small constant independent of $|a|, m$, the first two terms are positive definite and the error term is dominated by the second term and thus (using \eqref{eq:PosPsi})
      \[
   \HH^\aund S_{\aund}^{\mu\nu}\gtrsim \big(\frac{1}{m^3}+\frac{(r-r_+)}{m^2(m^2-a^2)}\big)a^2\wt{Z}^\mu\wt{Z}^\nu+\big(\frac{m^2-a^2}{m^3}+\frac{(r-r_+)}{m^2} \big)O^{\mu\nu}.
     \]
    Therefore, the control of the term $Q$  in \eqref{eq:firstHardy} follows from Lemmas \ref{lemma:IntegrationbypartsI} and \ref{Lem:sumofsquares} (as in the proof of Proposition \ref{Prop:positivityI}).

    Since for $\aund=3,4$
    \[
 \begin{aligned}
\AA^\aund[z]| \pr_r\psi|^2&\les \AA^\aund[z]\big|\pr_r\psi+\frac{|q|^2v^\aund}{4\AA^\aund[z]}\psi\big|^2+\frac{(|q|^2v^\aund)^2}{16\AA^\aund[z]}|\psi|^2\\
 &\les  \AA^\aund[z]\big|\pr_r\psi+\frac{|q|^2v^\aund}{4\AA^\aund[z]}\psi\big|^2+\begin{cases}
\frac{1}{m^2(r-m)}|\psi|^2,\quad \aund=3\\
 (\frac{(m^2-a^2)}{m^2(r-m)}+\frac{(r-m)^2}{m^3})|\psi|^2,\quad \aund=4 
 \end{cases},
 \end{aligned}
 \]
 it follows that 
 \begin{align*}
 (\frac{\sqrt{m^2-a^2}}{m}+\frac{r-r_+}{r-m})I&= (\frac{\sqrt{m^2-a^2}}{m}+\frac{r-r_+}{r-m})Q[\AA^3[z],\ \AA^4[z];\ \pr_r\psi]\\
 &\les Q[\AA^3[z],\ 0; \ \pr_r\psi+\frac{|q|^2v^3}{4\AA^3[z]}\psi]+Q[0,\ \AA^4[z]; \ \pr_r\psi+\frac{|q|^2v^4}{4\AA^4[z]}\psi]\\
 &\quad+Q[\frac{1}{m^3}+\frac{(r-r_+)}{m^2(m^2-a^2)}, \frac{m^2-a^2}{m^3}+\frac{(r-r_+)}{m^2};\psi].
  \end{align*} 
  Combining this with  the already controlled $Q$ on the right hand side of  \eqref{eq:firstHardy} finishes the control of the term $I$ in  \eqref{eq:firstHardy}.
       
     {\bf Proof of part 2.}  For the choice \eqref{eq:Hardychoice2}, we have
     \[
     \HH^1=\HH^3=0,\quad \HH^2=\VV^2[z],\quad \HH^4=\pr_r\big(\frac{3}{2(r-m)}\wt{\AA}^4[z]\big)-\frac{9}{4(r-m)^2}\wt{\AA}^4[z]+\VV^4[z]     
     \]
Recall (see \eqref{eq:DefPsi-P}) that $\Psi=\Psi^\aund\psia=\RRtp^\aund[z]\psia$, then we rewrite $\VV^2[z]\psi_2=\frac{\VV^2[z]}{\RRtp^2[z]}\big(\Psi-\RRtp^3[z]\psi_3-\RRtp^4[z]\psi_4\big)$ and thus
\[
\HH^\aund\psia=\frac{\VV^2[z]}{\RRtp^2[z]}\Psi-\frac{\VV^2[z]}{\RRtp^2[z]}\RRtp^3[z]\wt{Z}\wt{Z}\psi+(\HH^4-\frac{\VV^2[z]}{\RRtp^2[z]}\RRtp^4[z])\OO\psi.
\]
According to \eqref{eq:valuesforRRtpz} and \eqref{eq:Vaundeventhorizon}, we see that in the region $\sqrt{m^2-a^2}\leq  r-r_+ \leq \de_2 m$ where $\de_2$ is a sufficiently small constant independent of $|a|,m$
\begin{align*}
\frac{\VV^2[z]}{\RRtp^2[z]}\sim -\big(m^2-a^2+\frac{(r-m)^4}{m^2}\big)<0\quad \text{and thus}\quad -\frac{\VV^2[z]}{\RRtp^2[z]}\RRtp^3[z]\sim \frac{1}{m^2}\big(\frac{m^2-a^2}{(r-m)^3}+\frac{r-m}{m^2}\big)>0.
\end{align*}
We then compute (using \eqref{eq:valuesforRRtpz}, \eqref{eq:valuesforRRtppz} and \eqref{eq:Vaundeventhorizon}
\[
\HH^4-\frac{\VV^2[z]}{\RRtp^2[z]}\RRtp^4[z]\sim \frac{m^2-a^2}{m^3}+\frac{(r-m)^3}{m^4}+\frac{(m^2-a^2)^2}{m^2(r-m)^3}>0.
\]
Therefore, we conclude
\[
(\HH^\aund-\frac{\VV^2[z]}{\RRtp^2[z]}\Psi^\aund)S_{\aund}^{\mu\nu}\gtrsim \frac{1}{m^2}\big(\frac{m^2-a^2}{(r-m)^3}+\frac{r-m}{m^2}\big)a^2\wt{Z}^{\mu}\wt{Z}^\nu+\big(\frac{(r-m)^3}{m^4}+\frac{(m^2-a^2)^2}{m^2(r-m)^3}\big)O^{\mu\nu}.
\]
Again, using Lemmas \ref{lemma:IntegrationbypartsI} and \ref{Lem:sumofsquares} (as in the proof of Proposition \ref{Prop:positivityI}), we derive (modulo acceptable divergence terms)
\beq
\lab{eq:HPsi}
\bsplit
\HH^\aund\psia\c\psi_{\LL}-\frac{\VV^2[z]}{\RRtp^2[z]}\Psi\c\psi_{\LL}&\gtrsim Q[\frac{1}{m^2}\big(\frac{m^2-a^2}{(r-m)^3}\!+\!\frac{r-m}{m^2}\big),\ \big(\frac{(r-m)^3}{m^4}\!+\!\frac{(m^2-a^2)^2}{m^2(r-m)^3}\big);\  \psi]\end{split}
\eeq
Then it remain to control $\frac{\VV^2[z]}{\RRtp^2[z]}\Psi\c\psi_{\LL}$. Using \eqref{eq:simpleIBP}, we have (modulo acceptable boundary terms)
\begin{align*}
&\int_{\DD_{\mathrm{II}}}-\frac{\VV^2[z]}{|q|^2\RRtp^2[z]}\Psi\c\psi_{\LL}=\int_{\DD_{\mathrm{II}}}\frac{\VV^2[z]}{|q|^2\RRtp^2[z]}S_{\LL}^{\mu\nu}\pr_\mu\Psi\c\pr_{\nu}\psi\\
&\quad\les \int_{\DD_{\mathrm{II}}}\frac{1}{|q|^2\La}\Phat+\frac{\La}{|q|^2m^2(r-m)^3}\big(\frac{\VV^2[z]}{\RRtp^2[z]}\big)^2\sum_{X\in\{mT, Z ,|q|\nab\}}|X\psi|^2\\
&\quad\les\int_{\DD_{\mathrm{II}}} \frac{1}{|q|^2\La}\Phat+\frac{1}{|q|^2\La}\big(\frac{(m^2-a^2)^2}{m^2(r-m)^3}+\frac{(r-m)^5}{m^6}\big)\sum_{X\in\{mT, Z ,|q|\nab\}}|ZX\psi|^2\\
&\quad\les \int_{\DD_{\mathrm{II}}}\frac{1}{|q|^2\La}\Phat+\frac{1}{|q|^2\La}\big(\frac{(m^2-a^2)^2}{m^2(r-m)^3}+\frac{(r-m)^5}{m^6}\big)\Big(||q|\nab Z\psi|^2+\sum_{X\in\{mT, Z \}}\big(|\frac{a}{m}\wt{Z}X\psi|^2+||q|\nab X\psi|^2\big)\Big)
\end{align*}
where we use $Z=\frac{(m^2+a^2)\sin\th}{m^2+a^2\cos^2\th}|q|e_2-\frac{a^2\sin^2\th}{m^2+a^2\cos^2\th}\wt{Z}$ in the last inequality. Combining this with \eqref{eq:HPsi} and choosing $\La$ sufficiently large (independent of $|a|, m$) yield the control of the term $Q$ in \eqref{eq:secondHardy}. The control of the term $I$ in \eqref{eq:secondHardy} can be obtained as in the proof of step 1.

{\bf Proof of part 3.} Using \eqref{eq:Vaundeventhorizon}, we estimate (modulo acceptable divergence terms)
\beq
\lab{eq:nonHardy3J} 
\bsplit
|\Jt|&\les \frac{m^2-a^2}{m^3}\Big(|\OO\psi|^2+\sum_{X\in\{mT, Z\}}O^{\mu\nu}\pr_\mu X\psi\c\pr_\nu X\psi\Big)+\frac{1}{m}\sum_{X\in\{mT, Z, |q|\nab\}}|TX\psi|\c|a\wt{Z}X\psi|\\
&\les Q[\frac{1}{m^2\sqrt{m^2-a^2}},\ \frac{\sqrt{m^2-a^2}}{m^2};\ \psi]\end{split}
\eeq
where we use $T=\frac{1}{m^2+a^2\cos^2\th}a\wt{Z}-\frac{a\sin\th}{m^2+a^2\cos^2\th}|q|e_2$ and Cauchy-Schwarz inequality in the last step. This proves the first inequality in \eqref{eq:thirdnotHardy}. 

As for the second inequality in \eqref{eq:thirdnotHardy}, since $\psi$ is supported in the region $r-r_+\sim\sqrt{m^2-a^2}$, it follows that (see \eqref{eq:AA-identity})
\beq
\lab{eq:sizeofAA}
\AA^\aund[z]S_\aund^{\mu\nu}\sim \frac{(m^2-a^2)^{3/2}}{m}\pr_r\Big(-\frac{(r^2-m^2)^2}{r}\RRtp^\aund[z]\Big)S_{\aund}^{\mu\nu}\sim \frac{\sqrt{m^2-a^2}}{m^2}a^2\wt{Z}^\mu\wt{Z}^\nu+\frac{(m^2-a^2)^{3/2}}{m^2}O^{\mu\nu}.
\eeq
Using Lemmas \ref{lemma:IntegrationbypartsI} and \ref{Lem:sumofsquares} (as in the proof of Proposition \ref{Prop:positivityI}), we obtain (modulo acceptable divergence terms)
\beq
\lab{eq:nonHardy3AA}
\pr_r\Big(-\frac{(r^2-m^2)^2}{r}\RRtp^\aund[z]\Big)\psia\c\psi_{\LL}\sim Q[\frac{1}{m(m^2-a^2)},\ \frac{1}{m};\ \psi].
\eeq
We further compute, modulo acceptable boundary terms
\beq
\lab{eq:nonHardy3final}
\bsplit
&\quad\int_{\DD(\tau_1,\tau_2)} |q|^{-2}\pr_r\Big(-\frac{(r^2-m^2)^2}{r}\RRtp^\aund[z]\Big)\psia\c\psi_{\LL}\\
&\quad=\int_{\DD(\tau_1,\tau_2)} |q|^{-2}\frac{(r^2-m^2)^2}{r}\RRtp^\aund[z]\Big(\psia\c\pr_r\psi_{\LL}+\pr_r\psia\c\psi_{\LL}\Big)\\
&\quad=\int_{\DD(\tau_1,\tau_2)}\frac{-2(r^2-m^2)^2}{|q|^2r}S^{\mu\nu}_{\LL}\pr_\mu(\RRtp^\aund[z]\psia)\c \pr_{\nu}\pr_r\psi=\int_{\DD(\tau_1,\tau_2)}\frac{-2(r^2-m^2)^2}{|q|^2r}S^{\mu\nu}_{\LL}\pr_\mu\Psi\c \pr_{\nu}\pr_r\psi\\
&\quad\les \int_{\DD(\tau_1,\tau_2)}\frac{m}{|q|^2\sqrt{m^2-a^2}\La}\Phat+\sum_{X\in\{mT, Z, |q|\nab\}}\frac{m^2-a^2}{m|q|^2\La}|ZX\pr_r\psi|^2\\
&\quad\les \int_{\DD(\tau_1,\tau_2)}\frac{m}{|q|^2\sqrt{m^2-a^2}\La}\Phat+\frac{m}{|q|^2\sqrt{m^2-a^2})\La}I\end{split}
\eeq
where we integrate in $r$ in the first step, use \eqref{eq:simpleIBP} in the second step and use $Z=\frac{(m^2+a^2)\sin\th}{m^2+a^2\cos^2\th}|q|e_2-\frac{a\sin^2\th}{m^2+a^2\cos^2\th}a\wt{Z}$, \eqref{eq:sizeofAA} and \eqref{eq:nonHardy3AA} (with $\psi$ replaced by $\pr_r\psi$) in the last step. Then the proof of the second inequality in \eqref{eq:thirdnotHardy} follows from combining the above estimate (multiplied by $\frac{\sqrt{m^2-a^2}}{m}$) with \eqref{eq:nonHardy3AA}.

Finally, we choose smooth and compactly supported $|q|^2v^\aund$ as follows
\[
\frac{1}{4}|q|^2v^\aund=\chi_1
\c \text{\eqref{eq:Hardychoice1}}+(1-\chi_1)\chi_2
\c \text{\eqref{eq:Hardychoice2}}
\] 
where $\chi_1, 
\chi_2$ are smooth cutoffs satisfying that $\chi_1=1$ for $0\leq r-r_+\leq \de_1\sqrt{m^2-a^2}$ and $\chi_1=0$ for $r-r_+\geq \sqrt{m^2-a^2}$ while $\chi_2=1$ for $r-r_+\leq \de_2m$ and $\chi_2=0$ for $r-r_+\geq 2\de_2m$. Then $\frac{1}{4}|q|^2v^\aund$ is \eqref{eq:Hardychoice1} for $0\leq r-r_+\leq \de_1\sqrt{m^2-a^2}$ and $\frac{1}{4}|q|^2v^\aund$ is \eqref{eq:Hardychoice2} for $\sqrt{m^2-a^2}\leq r-r_+\leq \de_2 m$. So it remains to analyze the transition regions $\de_1\sqrt{m^2-a^2}\leq r-r_+\leq \sqrt{m^2-a^2}$ and $\de_2m\leq r-r_+\leq 2\de_2m$. In the transition regions, using Proposition \ref{prop:I+Kt} we derive (modulo acceptable divergence terms)
\[
\frac12\It+\Jt+\Kt\geq H:=\HH^\aund\psia\c\psi_{\LL}
\]
where
\[
\HH^1=0,\quad \HH^2=\VV^2[z],\quad \HH^\aund=\frac14\pr_r\big(|q|^2v^\aund\big)-\frac{1}{16}\frac{2(|q|^2v^\aund)^2}{\AA^\aund[z]}+\VV^\aund[z],\quad \aund=3,4.
\]
A straightforward calculation and Lemmas \ref{lemma:IntegrationbypartsI} and \ref{Lem:sumofsquares} imply (modulo acceptable divergence terms)
\[
|\HH^\aund\psia\c\psi_{\LL}|\les 
\begin{cases}
Q[\frac{1}{m^2\sqrt{m^2-a^2}},\ \frac{\sqrt{m^2-a^2}}{m^2};\ \psi],\quad &\de_1\sqrt{m^2-a^2}\leq r-r_+\leq \sqrt{m^2-a^2}\\
Q[\frac{1}{m^3},\ \frac{1}{m};\ \psi],\quad &\de_2m\leq r-r_+\leq 2\de_2 m
\end{cases}.
\]
Combining this with \eqref{eq:firstHardy} and \eqref{eq:secondHardy}, we derive (modulo acceptable boundary terms)
\begin{align*}
&\int_{\DD_{0\leq r-r_+\leq \sqrt{m^2-a^2}}(\tau_1,\tau_2)}\frac{\text{ RHS of \eqref{eq:firstHardy}}
}{|q|^2}+\text{ RHS of \eqref{eq:secondHardy} integrated over }\DD_{\sqrt{m^2-a^2}\leq r-r_+\leq 2\de_2m}(\tau_1,\tau_2)\\
&\quad\les \int_{\DD_{\de_1\sqrt{m^2-a^2}\leq r-r_+\leq \sqrt{m^2-a^2}}(\tau_1,\tau_2)}\frac{1}{|q|^2}Q[\frac{1}{m^2\sqrt{m^2-a^2}},\ \frac{\sqrt{m^2-a^2}}{m^2};\ \psi]\\
&\qquad+\int_{\DD_{\de_2m\leq r-r_+\leq 2\de_2m}(\tau_1,\tau_2)}\frac{1}{|q|^2}Q[\frac{1}{m^3},\ \frac{1}{m};\ \psi]+\int_{\DD_{0\leq r-r_+\leq 2\de_2m}(\tau_1,\tau_2)} \frac{1}{|q|^2}(\frac14\Phat+\It+\Jt+\Kt).
\end{align*}
Applying estimate \eqref{eq:thirdnotHardy} to $\chi_3\psi$ where $\chi_3=1$ for $\de_1\sqrt{m^2-a^2}\leq r-r_+\leq \sqrt{m^2-a^2}$ and $\chi_3=0$ for $r-r_+\geq 2\sqrt{m^2-a^2}$ and $r-r_+\leq \de_1\sqrt{m^2-a^2}/2$, we derive
\begin{align*}
 &\int_{\DD_{\de_1\sqrt{m^2-a^2}\leq r-r_+\leq \sqrt{m^2-a^2}}(\tau_1,\tau_2)}\frac{1}{|q|^2}Q[\frac{1}{m^2\sqrt{m^2-a^2}},\ \frac{\sqrt{m^2-a^2}}{m^2};\ \psi]\\
 &\quad\les \int_{\DD_{\de_1\sqrt{m^2-a^2}/2\leq r-r_+\leq 2\sqrt{m^2-a^2}}(\tau_1,\tau_2)}\frac{1}{|q|^2\La}(\Phat+I+Q[\frac{1}{m^2\sqrt{m^2-a^2}},\ \frac{\sqrt{m^2-a^2}}{m^2};\ \psi]).
  \end{align*}
  Similarly, applying Lemma \ref{lem:step2} to $\chi_4\psi$ where $\chi_4=1$ for $\de_2m\leq r-r_+\leq 2\de_2m$ and $\chi_4=0$ for $r-r_+\geq 3\de_2m$ and $r-r_+\leq\de_2m/2$, we derive
  \begin{align*}
 &\int_{\DD_{\de_2m\leq r-r_+\leq 2\de_2m}(\tau_1,\tau_2)}\frac{1}{|q|^2}Q[\frac{1}{m^3},\ \frac{1}{m};\ \psi]\les \int_{\DD_{\de_2m/2\leq r-r_+\leq 3\de_2m}(\tau_1,\tau_2)}\frac{1}{|q|^2\La}(\Phat+I+Q[\frac{1}{m^3},\ \frac{1}{m};\ \psi]).
  \end{align*}
  Putting all together and choosing $\La=\La(\de_1,\de_2)$ a sufficiently large universal constant finish the proof of \eqref{eq:finalneareventhorizon}.
\end{proof}


\subsubsection{Step 2. Bounded region}
\lab{section:Riccati}
In the region $(r-r_+)\sim m$, we make use of the following lemma.
\begin{lemma}
\lab{lem:step2}
Let $\psi$ be supported in the region $cm\leq r-r_+\leq Cm$ with $0<c<C$. Then  if $\psi$ is supported on $Z$-modes $|\ell|\geq\La$, we have (modulo acceptable boundary terms)
\beq
\lab{eq:step2}
\int_{\DD(\tau_1,\tau_2)}\frac{1}{|q|^2}|\Jt|\les_{c,C} \int_{\DD(\tau_1,\tau_2)}\frac{1}{|q|^2}Q[\frac{1}{m^3},\  \frac{1}{m};\  \psi]\les_{c,C} \int_{\DD(\tau_1,\tau_2)}\frac{1}{|q|^2\La}(\Phat+I).
\eeq
\end{lemma}
\begin{proof}
The proof is similar to that of \eqref{eq:thirdnotHardy}. In fact, it is easier in this case because we do not need to track how the coefficients depend on $m^2-a^2$.
\end{proof}

\subsubsection{Step 3. Near infinity}
In the region $r\gg m$, we have the following lemma.
\begin{lemma} There exist sufficiently large universal constants $R_0, \La$ such that if $\psi$ is supported on $Z$-modes $|\ell|\geq\La$, then (modulo acceptable boundary terms)
\beq
\lab{eq:step3}
\int_{\DD_{\geq R_0m}(\tau_1,\tau_2)}\frac{1}{|q|^2}Q[\frac{1}{r^3},\ \frac{m}{r^2};\ \psi]\leq \int_{\DD_{\geq R_0m}(\tau_1,\tau_2)}\frac{1}{|q|^2}(\frac{1}{\La}\Phat+\Jt).
\eeq
\lab{lem:step3}
\end{lemma}
\begin{proof}
Recall (see \eqref{eq:DefPsi-P}) that $\Psi=\RRtp^\aund[z]\psia$, then we rewrite $\VV^2[z]\psi_2=\frac{\VV^2[z]}{\RRtp^2[z]}\big(\Psi-\RRtp^3[z]\psi_3-\RRtp^4[z]\psi_4\big)$ and thus
\[
\VV^\aund[z]\psi_a=\VV^2[z]\psi_2+\VV^4[z]\psi_4=\frac{\VV^2[z]}{\RRtp^2[z]}\Psi-\frac{\RRtp^3[z]}{\RRtp^2[z]}\VV^2[z]\wt{Z}\wt{Z}\psi+(\VV^4[z]-\frac{\RRtp^4[z]}{\RRtp^2[z]}\VV^2[z])\OO\psi.
\]
Using \eqref{eq:valuesforRRtpz} and \eqref{eq:Vaundinfinity}, we  write
\[
\VV^\aund[z]\psia=\big(-3mr+O(m^2)\big)\Psi+\big(\frac{12m}{r^4}+O(\frac{m^2}{r^5})\big)a^2\wt{Z}\wt{Z}\psi+\big(\frac{3m}{r^2}+O(\frac{m^2}{r^3})\big)\OO\psi.
\]
Using $T=\frac{a\wt{Z}}{m^2+a^2\cos^2\th}-\frac{a\sin\th |q|e_2}{m^2+a^2\cos^2\th}$, we have
\begin{align*}
\Psi&=\RRtp^\aund\psia=\frac{4r}{(r^2-m^2)^2}aT \wt{Z}\psi+\frac{4r}{(r^2-m^2)^3}a^2\wt{Z} \wt{Z}\psi+\GGtp^4[z]\OO\psi\\
&=-\frac{4ar\sin\th}{(r^2-m^2)^2(m^2+a^2\cos^2\th)}(|q|e_2)(a\wt{Z})\psi+\frac{4r(r^2+a^2\cos^2\th)}{(r^2-m^2)^3(m^2+a^2\cos^2\th)}a^2\wt{Z}\wt{Z}\psi+\GGtp^4[z]\OO\psi
\end{align*}
 and thus we further rewrite
\[
\VV^\aund\psia=\big(-3mr+O(m^2)\big)\Psi+O(\frac{a}{r^3})(|q|e_2)(a\wt{Z})\psi+\big(\frac{4}{r^3}-\frac{4a^2\cos^2\th}{r^3(m^2+a^2\cos^2\th)}+O(\frac{m}{r^4})\big)a^2\wt{Z}\wt{Z}\psi+\big(\frac{3m}{r^2}+O(\frac{m^2}{r^3})\big)\OO\psi
\]
Using Lemmas \ref{lemma:IntegrationbypartsI} and \ref{Lem:sumofsquares},\footnote{We note that for the terms $O(\frac{a^2}{r^3})(|q|e_2)\wt{Z}\psi\c\OO\psi$ and $\big(-\frac{4a^4\cos^2\th}{r^3(m^2+a^2\cos^2\th)}+O(\frac{a^2m}{r^4})\big)\wt{Z}\wt{Z}\psi\c\OO\psi$, we do not use Lemmas \ref{lemma:IntegrationbypartsI} and \ref{Lem:sumofsquares}; instead, we control them by Cauchy--Schwarz inequality.} we obtain (modulo acceptable divergence terms) for $r\gg m$
\[
\Jt+\big(3mr+O(m^2)\big)\Psi\c\psi_{\LL}\geq  Q[\frac{2}{r^3},\ \frac{2m}{r^2};\ \psi]
\]
The control of $\big(3mr+O(m^2)\big)\Psi\c\psi_{\LL}$ is similar to that in the proof of part 2 in Lemma \ref{lem:step1}. Finally, by choosing $\La$ a sufficiently large universal constant, we finishes the proof of \eqref{eq:step3}.
\end{proof}

Now we are ready to prove Proposition \ref{prop:I+Kt-short}. Applying Lemma \ref{lem:step2} to $\chi_5\psi$ where $\chi_5=1$ for $2\de_2m\leq r-r_+\leq R_0m-r_+$ and $\chi_5=0$ for $r\geq 2R_0m$ and $r-r_+\leq\de_2m$, we derive
  \begin{align*}
 &\int_{\DD_{2\de_2m\leq r-r_+\leq R_0m-r_+}(\tau_1,\tau_2)}\frac{1}{|q|^2}(Q[\frac{1}{m^3},\ \frac{1}{m};\ \psi]-\Jt)\les_{\de_2,R_0} \int_{\DD_{\de_2m\leq r-r_+\leq 2R_0m-r_+}(\tau_1,\tau_2)}\frac{1}{|q|^2\La}(\Phat+I+Q[\frac{1}{m^3},\ \frac{1}{m};\ \psi]).
  \end{align*}
Combining this with Lemma \ref{lem:step3} and estimate \eqref{eq:finalneareventhorizon} in Lemma \ref{lem:step1}, choosing $\La=\La(\de_1,\de_2,R_0)\gg1 $ (and thus independent of $|a|,m$) and using Proposition \ref{Prop:positivityI}, we prove Proposition \ref{prop:I+Kt-short}.


\appendix

\section{Proof of results from section \ref{section:preliminaries}}

\subsection{Proof of  Proposition \ref{prop:decompose-square}}

\lab{appendix:decompose-square}
In view of \eqref{eq:inversemetric-Kerr}
\begin{align*}
\square \psi &=\frac{1}{\sqrt{ |\g|}  } \pr_\b\Big(\sqrt{|\g|} \g^{\a\b} \pr_\a \psi\Big)=\pr_t \Big( \g^{tt}  \pr_t \psi +\g^{t\phi}\pr_\phi\psi \Big)+ \pr_\phi \Big( \g^{\phi\phi}  \pr_\phi  \psi +\g^{t\phi}\pr_t \psi \Big)\\
&\quad+ \frac{1}{|q|^2 \sin \th} \pr_r \big(  |q|^2 \sin \th \g^{rr} \pr_r \psi\big) + \frac{1}{|q|^2 \sin \th} \pr_\th \big(  |q|^2 \sin \th \g^{\th\th} \pr_\th \psi\big)\\
&=\Big( \g^{tt}  \pr^2_t   + 2 \g^{t\phi}\pr_t\pr_\phi  +\g^{\phi\phi}    \pr^2_\phi    \Big)  \psi +  \frac{1}{|q|^2 } \Big(\pr_r\big(\De \pr_r \psi\big)+ \frac{1}{\sin \th} \pr_\th \big(\sin\th \pr_\th \psi\big)\Big).
\end{align*}
Hence
\begin{align*}
|q|^2 \square \psi &=\Big(-\frac{(r^2+a^2)^2- a^2 \sin^2\th \De}{\De} \pr_t^2  -\frac{4 a mr }{\De}\pr_t\pr_ \phi +\frac{\De- a^2 \sin^2\th}{ \De \sin^2 \th}\pr_\phi^2\Big)\psi\\
&\quad+ \Big(\pr_r\big(\De \pr_r \psi\big) +\frac{1}{\sin\th} \pr_\th \big(\sin\th \pr_\th \psi\big)\Big)\\
&= \Big(-\frac{(r^2+a^2)^2}{\De} \pr_t^2  +\frac{2a(\De- r^2 - a^2) }{\De}\pr_t\pr_ \phi -\frac{a^2}{\De} \pr_\phi^2 \Big)\psi+\Big(a^2 \sin^2 \th \pr_t^2+\frac{1}{\sin^2\th} \pr_\phi^2\Big)\psi\\
&\quad+ \Big(\pr_r\big(\De \pr_r \psi\big) + \frac{1}{\sin\th}  \pr_\th \big(\sin\th \pr_\th \psi\big)\Big)\\
&= \Big(-\frac{(r^2+a^2)^2}{\De} \pr_t^2  - \frac{2a(r^2+a^2) }{\De}\pr_t\pr_ \phi -\frac{a^2}{\De} \pr_\phi^2 \Big)\psi+ \Big(a^2 \sin^2 \th \pr_t^2+ 2 a \pr_t\pr_\phi+\frac{1}{\sin^2\th} \pr_\phi^2\Big)\psi\\
&\quad+ \Big(\pr_r\big(\De \pr_r \psi\big) + \frac{1}{\sin\th}  \pr_\th \big(\sin\th \pr_\th \psi\big)\Big).
\end{align*}
We rewrite in the form
\begin{align*}
|q|^2 \square \psi &= \pr_r\big(\De \pr_r \psi\big) +  \Big(a^2 \sin^2 \th \pr_t^2+ 2 a \pr_t \pr_\phi+\frac{1}{\sin^2\th} \pr_\phi^2\Big)\psi + \frac{1}{\sin\th}  \pr_\th \big(\sin\th \pr_\th \psi\big)\\
&+\frac{1}{\De}\Big(-(r^2+a^2)^2 \pr_t^2 - 2  a(r^2+a^2)  \pr_t\pr_\phi- a^2 \pr_\phi^2\Big)\psi
\end{align*}
or, introducing the operators
\begin{align*}
\OO&=  a^2 \sin^2 \th \pr_t^2+ 2 a \pr_t\pr _\phi +\frac{1}{\sin^2\th} \pr_\phi^2 + \frac{1}{\sin\th}  \pr_\th \big(\sin\th \pr_\th \big),\\
\RR&=
\pr_r\big(\De \pr_r \big) - \frac{1}{\De}\Big((r^2+a^2)^2 \pr_t^2 +2  a(r^2+a^2)  \pr_t\pr_\phi+a^2 \pr_\phi^2\Big)\\
&= \pr_r\big(\De \pr_r \big) -\frac{(r^2+a^2)^2}{\De} \That \That ,
\end{align*}
we deduce $|q|^2\square= \RR +\OO$
as stated.

To check \eqref{eq:OO-tensorial} it is convenient to re-express $|q|^2 \square\psi$ as follows:
\begin{align*}
|q|^2 \square \psi &=|q|^2\D_\a\big(\g^{\a\b} \D_\b\psi\big)=\D_\a\big(|q|^2\g^{\a\b} \D_\b\psi\big)- \D_\a(|q|^2)  \g^{\a\b} \D_\b\psi\\
&= \D_\a\big(|q|^2\g^{\a\b} \D_\b\psi\big)- \D_\a(|q|^2)  \g^{\a\b} \D_\b\psi\\
&=  \D_\a\big(|q|^2\g^{\a\b} \D_\b\psi\big)-\frac{\De}{|q|^2} \pr_r(|q|^2)\pr_r \psi-\frac{1}{|q|^2}  \pr_\th (|q|^2)\pr_\th .
\end{align*}
In view of \eqref{inverse-metric-vfs}
\[
\D_\a\big(|q|^2\g^{\a\b} \D_\b\psi\big) = \D_\a\big(O^{\a\b}\D_\b \psi\big)+ \D_\a \Big(  \frac{(r^2+a^2)^2}{\De} \big( -\That^\a\That^\b +      \Rhat^\a \Rhat^\b\big)\D_\b \psi\Big)
\]
Hence
\begin{align*}
|q|^2 \square \psi &= \D_\a\big(O^{\a\b}\D_\b \psi\big) -\frac{1}{|q|^2}  \pr_\th (|q|^2)\pr_\th \psi+\RR\psi\\
\RR\psi&=\D_\a \Big(  \frac{(r^2+a^2)^2}{\De} \big( -\That^\a\That^\b +      \Rhat^\a \Rhat^\b\big) \D_\b\psi\Big)- \frac{\De}{|q|^2} \pr_r(|q|^2)\pr_r \psi
\end{align*}
Thus
\[
\OO\psi=\D_\a\big(O^{\a\b}\D_\b \psi\big) -\frac{1}{|q|^2}  \pr_\th (|q|^2)\pr_\th \psi=|q|^2 \D_\a\big(|q|^{-2} O^{\a\b}\D_\b \psi\big)
\]
as stated.


\subsection{Proof of Lemma \ref{lemma:N_Si}}
\lab{Appendix:Lemma:N_Si}

\begin{proof}
The first statement follows immediately from the above definitions.
To check the second we write
\begin{align*}
\g(\gradtau, \gradtau)&= -\frac{\Si^2}{|q|^2 \De}+\frac{\De}{|q|^2} f'(r) f'(r)\\
&=-\frac{1}{|q|^2}\Big(\frac{(r^2+a^2)^2}{\Delta}-a^2\sin^2\th- \De  \big(\frac{r^2+a^2}{\Delta}-\frac{m^2}{r^2}\big)^2\chi^2(r)\Big)\\
&= -\frac{1}{|q|^2}\Bigg( \frac{(r^2+a^2)^2}{\Delta}-a^2\sin^2\th- \De\chi^2 \big( \frac{(r^2+a^2)^2}{\Delta^2}- 2\frac{r^2+a^2}{\Delta} \frac{m^2}{r^2}+
\frac{m^4}{r^4}\big)\Bigg)\\
&= -\frac{1}{|q|^2}\Bigg(  \frac{(r^2+a^2)^2}{\Delta}(1-\chi^2)- a^2\sin^2\th+ \Big(2(r^2+a^2) \frac{m^2}{r^2}  -\De \frac{m^4}{r^4}\Big) \chi^2\Bigg).
\end{align*}
Note that in the region where $\chi=1$, for all values of $r$,
\begin{align*}
-|q|^2 \g(\gradtau, \gradtau)&= - a^2 \sin^2\th + 2(r^2+a^2) \frac{m^2}{r^2}  -\De \frac{m^4}{r^4}\\
&=  - a^2 \sin^2\th+ (r^2+a^2) \frac{m^2}{r^2} +\frac{m^2}{r^4} \big(r^2+a^2)r^2 -\De m^2\big)\\
&=   \frac{   m^2(r^2+a^2) - a^2 r^2 \sin^2\th} {r^2}    +  \frac{m^2}{r^4} \big( (r^2-m^2)(r^2+a^2) + 2m^3 r\big)\\
&> 0.
\end{align*}
In the region where $\chi=0$ we have
\begin{align*}
-|q|^2 \g(\gradtau,\gradtau) &= \frac{(r^2+a^2)^2}{\Delta} - a^2 \sin^2\th = \frac{ (r^2+a^2)^2- a^2 \sin^2\th\De}{\De}\\
&=\frac{(r^2+a^2) |q|^2 + 2 a^2 mr}{\De}>0
\end{align*}
which proves \eqref{eq:g(N_Si,N_Si)}.

Finally, relative to the null frame $\gradtau=-\frac 12 ( e_4(\tau) e_3 + e_3(\tau) e_4)+ e_2(\tau) e_2$.
We calculate
\begin{align*}
e_2(\tau)&=\frac{a\sin\th}{|q|} \chi \\
e_3(\tau)&=\frac{r^2+a^2}{\De}- f'(r) =\frac{r^2+a^2}{\De}-\big(\frac{r^2+a^2}{\Delta}-\frac{m^2}{r^2} \big) \chi\\
&=\big(1-\chi\big)\frac{r^2+a^2}{\De}+\chi\frac{m^2}{r^2}\\
e_4(\tau)&=\frac{r^2+a^2}{|q|^2} +\frac{\De}{|q|^2}f'(r)= \frac{r^2+a^2}{|q|^2}+\frac{\De}{|q|^2} \big(\frac{r^2+a^2}{\Delta}-\frac{m^2}{r^2} \big) \chi\\
&= \frac{r^2+a^2}{|q|^2}(1+\chi)-\frac{\De m^2}{r^2|q|^2} \chi=O_+(1)
\end{align*}
In the region $r\le \rt_0$, for which $\chi=1$,
we have
\[
e_3(\tau)=\frac{m^2}{r^2}, \qquad
e_4(\tau)=\frac{(2r^2-m^2)(r^2+a^2) + 2m^3 r}{r^2|q|^2}\ges  1.
\]
Thus, for $r\le \rt_0 $,
\[
\gradtau=-\frac 12\big( \frac{m^2}{r^2}  e_4+ O_+(1)  e_3\big)+  \frac{a\sin\th}{|q|} e_2
\]
while for $r \ge 2\rt_0$,
\[
\gradtau=\gradt = - \frac 12\big(  e_3(t) e_4+ e_4(t) e_3 \big)+ e_a(t) e_a=- O_+(1)  \big(e_3+e_4\big) + O(ar^{-1}) e_2.
\]
\end{proof}

\subsection{Proof of the partial red shift  Lemma  \ref{lemma:PRS}}

\lab{appendix:Lemma-PRS}
For convenience we repeat the content of the Lemma below.
\begin{lemma}
\lab{lemma:PRS'}
 Let $Y=d(r)e_3=d(r)(-\pr_r+\frac{r^2+a^2}{\De}T+\frac{a}{\De}Z)$ with $d(r)=\chi(\frac{r-r_+}{r_+\de_{red}})\Big(1+\frac{r-r_+}{r_+}\Big)$ and $\chi(s)=1$ for $s\leq 1$ and $\chi(s)=0$ for $s\geq 2$.
Then if $\de_{red}$ is sufficiently small, we have
\beq
|q|^2\EE[Y,0,0]\geq\frac18(r-m)d(r)|e_3\psi|^2-\big(|\chi'|\frac{1}{r_+\de_{red}}+d(r)\frac{2a^2}{r^2(r-m)}\big)\big||q|\nab\psi\big|^2-\frac{64\De^2}{r^2(r-m)}d(r)|\pr_r\psi|^2.
\eeq
Also
\beq
\begin{split}
\QQ(Y, N_{\Si})&\gtrsim d(r)(|e_3\psi|^2+|\nab\psi|^2 )  \\
\QQ(Y, N_{\HH})&=\QQ(e_3, \frac12e_4)=\frac12|\nab\psi|^2.\end{split}
\eeq
where $\QQ$ is the energy momentum tensor of $\square_{a,m}$ and, with the notation of
 section \eqref{sect:Basicscalarident}, $\EE[Y,0,0]=\Div\big(\QQ \c Y)- Y(\psi) \square \psi$.
\end{lemma}
\begin{proof}
A straightforward calculation yields, see \eqref{eq:Gen-identityXwM} and \eqref{definition-EE-gen1}
\[
|q|^2\EE[Y,0,0]=\frac12|q|^2\QQ\c\piY=\frac{1}{2}|q|^2d(r)\QQ\c\pithree+\De d'(r)\QQ_{\a\b}\pr_r^{(\a}e_3^{\b)}.
\]
Using
 \[
\De \pr_r=\frac12(|q|^2e_4-\De e_3)
\]
and (see Lemma 9.2.18 in \cite{GKS})
\begin{align*}
\pithree_{33}&=\pithree_{3a}=\pithree_{34}=0,\quad a=1,2\\
\pithree_{44}&=4\pr_r(\frac{\De}{|q|^2}),\quad \pithree_{4a}=-\frac{2ar\sin\th}{|q|^3}\de_{a2},\quad \pithree_{ab}=-\frac{2r}{|q|^2}\de_{ab},\quad a,b=1,2,
\end{align*}
we further compute
\beq
\lab{eq:redshiftdeformationtensor}
\bsplit
|q|^2\EE[Y, 0, 0]&=\frac12\Big(|q|^2d(r)\pr_r(\frac{\De}{|q|^2})-\De d'(r)\Big)|e_3\psi|^2+\frac12|q|^2d'(r)|\nab\psi|^2\\
&-2rd(r)e_3\psi\c e_4\psi+\frac{ar\sin\th}{|q|}d(r)e_3\psi\c e_2\psi.
\end{split}
\eeq
 Recall that
 \[
d(r)=\chi(\frac{r-r_+}{r_+\de_{red}})\Big(1+\frac{r-r_+}{r_+}\Big).
\]
Then by choosing $\de_{red}$ sufficiently small we have
\begin{align*}
\frac12\big(|q|^2d(r)\pr_r(\frac{\De}{|q|^2})-\De d'(r)\big)&=d(r)\big((r-m)-\frac{r\De}{|q|^2}\big)-\frac{\De}{2r_+}\chi-\frac12\frac{\De}{r_+\de_{red}}(1+\frac{r-r_+}{r_+})\chi'\\
&\geq d(r)\big((r-m)-\frac{r\De}{|q|^2}\big)-\frac{\De}{2r_+}\frac{d(r)}{1+\frac{r-r_+}{r_+}}\geq \frac12 d(r)(r-m).
\end{align*}
 Therefore, for $|q|^2\EE[Y]=|q|^2\EE[Y,0,0]$ we derive
\beq\lab{eq:partialredshift}\bsplit
|q|^2\EE[Y]&\geq \frac12(r-m)d(r)|e_3\psi|^2+\frac{1}{2r_+}\chi(\frac{r-r_+}{r_+\de_{red}})\big||q|\nab\psi\big|^2+\chi'(\frac{r-r_+}{r_+\de_{red}})\frac{1}{r_+\de_{red}}\big||q|\nab\psi\big|^2\\
&-2rd(r)e_3\psi\c e_4\psi+\frac{ar\sin\th}{|q|}d(r)e_3\psi\c e_2\psi\\
&\geq \frac12(r-m)d(r)|e_3\psi|^2+\frac{1}{2r_+}\chi(\frac{r-r_+}{r_+\de_{red}})\big||q|\nab\psi\big|^2+\chi'(\frac{r-r_+}{r_+\de_{red}})\frac{1}{r_+\de_{red}}\big||q|\nab\psi\big|^2\\
&-d(r)\big(\frac18(r-m)|e_3\psi|^2+\frac{8r^2}{r-m}|e_4\psi|^2\big)-d(r)\big(\frac18(r-m)|e_3\psi|^2+\frac{2a^2}{r^2(r-m)}||q|e_2\psi|^2\big)\\
&\geq \frac14(r-m)d(r)|e_3\psi|^2+\big(\chi'\frac{1}{r_+\de_{red}}-d(r)\frac{2a^2}{r^2(r-m)}\big)\big||q|\nab\psi\big|^2-\frac{8r^2}{r-m}d(r)|e_4\psi|^2\\
&\geq\frac18(r-m)d(r)|e_3\psi|^2+\big(\chi'\frac{1}{r_+\de_{red}}-d(r)\frac{2a^2}{r^2(r-m)}\big)\big||q|\nab\psi\big|^2-\frac{64\De^2}{r^2(r-m)}d(r)|\pr_r\psi|^2
\end{split}
\eeq
where we use $2\De\pr_r=|q|^2e_4-\De e_3$ in the last step.
\end{proof}

\subsection{Proof  of Lemma \ref{Lemma:calculuslemmadeg}}

\lab{appendix:Lemma-calculuslemmadeg}
\begin{proof}
We recall (see \eqref{eq:square-taucoords} in Lemma \ref{lemma:square-taucoords}), that, by writing $\lapSS\psi=\frac{1}{ \sin \th} \pr_\th \big( \sin \th \pr_\th \psi\big)
+\frac{1}{\sin^2\th} \pr_{\phi}^2\psi $
\beq\lab{eq:square-N}
\bsplit
&\frac{1}{|q|^2} \Big(\pr_{\tilde r}\big(\De \pr_{\tilde r}  \psi\big)+2(r^2+a^2)\That\pr_{\tilde r}\psi+\lapSS\psi \Big) \\
&\quad=O(1)\big| (T, r^{-2}\De\pr_{\tilde r}, r^{-2}Z)(\T, r^{-2} \Z)   \psi \big|
+O( r^{-1})\big| (\T, r^{-2} \Z)\psi \big|+N.
\end{split}
\eeq

{\bf Step 1.} We derive the control of the degenerate energy $\Edeg$ of at most two degenerate derivatives of $\psi$ and denoting $\nabSS$ the covariant derivative on the standard sphere $\mathbb{S}^2$ in the direction of $\eSS_1=\pr_\th, \eSS_2=\frac{1}{\sin\th}\pr_{\phit}$, we derive
\beq
\lab{eq:lapSSsquaredeg}
\bsplit
\int_{\Sigma(\tau)}\frac{f(r)}{|q|^2}|\lapSS\psi|^2&=\int_{r_+
}^\infty\int_{\mathbb{S}^2}f(r)|\lapSS\psi|^2\,d\gamma_{\mathbb{S}^2}d\tilde r\\
&=\int_{r_+
}^\infty\int_{\mathbb{S}^2}f(r)\Big(|\nabSS\nabSS\psi|^2+|\nabSS\psi|^2\Big)\,d\gamma_{\mathbb{S}^2}d\tilde r\\
&= \int_{\Sigma(\tau)}\frac{f(r)}{|q|^2}\Big(|\nabSS\nabSS\psi|^2+|\nabSS\psi|^2\Big).
\end{split}
\eeq
Using the definition of $\OO$ and the calculation in \eqref{eq:lapSSsquaredeg}, we deduce
\begin{align*}
&\Edeg[\nabSS\nabSS\psi](\tau)+\Edeg[\nabSS\psi](\tau)\\
&\quad\quad\les \Edeg[\lapSS\psi](\tau)
\les \Edeg[\OO\psi](\tau)+\Edeg[(T,Z)^{\leq 2}\psi](\tau).
\end{align*}
Therefore
\beq
\lab{eq:secondorderenergynabdeg}
\bsplit
\Edeg[(r\nab)^{\leq 2}\psi](\tau)\les \Edeg[\OO\psi](\tau)+\Edeg[(T,Z)^{\leq 2}\psi](\tau).
\end{split}
\eeq
Using \eqref{eq:square-N} and \eqref{eq:secondorderenergynabdeg}, we infer
\begin{align*}
\int_{\Sigma(\tau)}r^{-2}|\De||\pr_{\tilde r}(r^{-2}\De\pr_{\tilde r})\psi|^2&\les \Edeg[(T, \nab)^{\leq 1}\psi](\tau)+\int_{\Sigma(\tau)}r^{-2}|\De||N|^2\\
&\les \Edeg[\OO \psi](\tau)+\Edeg[(T,Z)^{\leq 2}\psi](\tau)+\int_{\Sigma(\tau)}r^{-2}|\De||N|^2
\end{align*}
and thus
\beq \lab{eq:firstorderenergydeg}
\bsplit
&\Edeg[(e_4, r^{-2}\De e_3, r\nab)^{\leq 1}\psi](\tau)\\
&\quad\quad\les \Edeg[\OO\psi](\tau)+\Edeg[(T,Z)^{\leq 2}\psi](\tau)+\int_{\Sigma(\tau)}r^{-2}|\De||N|^2.
\end{split}
\eeq
Using \eqref{eq:square-N} (with $\psi$ replaced by $T\psi,Z\psi$), we derive
\beq\lab{eq:secondorderenergyrrtaudeg}
\bsplit
&\int_{\Sigma(\tau)}r^{-2}|\De||\pr_{\tilde r}(r^{-2}\De\pr_{\tilde r})(T,Z)\psi|^2\\
&\quad\les \Edeg[\OO\psi](\tau)+\Edeg[(T, Z)^{\leq 2}](\tau)+\int_{\Sigma(\tau)}r^{-2}|\De||(T,Z)N|^2.
\end{split}
\eeq
Using \eqref{eq:square-N}, \eqref{eq:firstorderenergydeg} and \eqref{eq:secondorderenergyrrtaudeg}, we deduce
\beq\lab{eq:secondorderenergyrrrdeg}
\bsplit
&\int_{\Sigma(\tau)}r^{-2}|\De||\pr_{\tilde r}(r^{-2}\De\pr_{\tilde r})^2\psi|^2\\
&\quad\les \Edeg[\OO\psi](\tau)+\Edeg[(T,Z)^{\leq 2}\psi](\tau)+\Edeg[r^{-2}\De\pr_{\tilde r}\psi](\tau)\\
&\quad+\int_{\Sigma(\tau)}r^{-2}|\De||\pr_{\tilde r}(r^{-2}\De\pr_{\tilde r})(T,Z)\psi|^2+\int_{\Sigma(\tau)}r^{-2}|\De||(r^{-2}\De\pr_{\tilde r})^{\leq 1}N|^2\\
&\quad\les \Edeg[\OO\psi](\tau)+\Edeg[(T,Z)^{\leq 2}\psi](\tau)+\int_{\Sigma(\tau)}r^{-2}|\De||(T, r^{-2}\De\pr_{\tilde r},Z)^{\leq 1}N|^2.
\end{split}
\eeq
Applying integration by parts to $\int_{\Sigma(\tau)
}|\eSS_i(r^{-2}\De\pr_{\tilde r})T\psi|^2$ and $\int_{\Sigma(\tau)
}r^{-2}\De|\eSS_i\pr_{\tilde r}(r^{-2}\De\pr_{\tilde r})\psi|^2$, and using \eqref{eq:secondorderenergyrrtaudeg}, \eqref{eq:secondorderenergyrrrdeg} and \eqref{eq:firstorderenergydeg}, we infer
\begin{align*}
\int_{\Sigma(\tau)
}|(r\nab)(r^{-2}\De\pr_{\tilde r})T\psi|^2&\les \Edeg[TT\psi](\tau)+\int_{\Sigma_\tau}|\lapSS T\psi|^2+|(r^{-2}\De\pr_{\tilde r})^{ 2}T\psi|^2\\
&\les \Edeg[\OO\psi](\tau)+\Edeg[(T, Z)^{\leq 2}\psi](\tau)+\int_{\Sigma(\tau)}r^{-2}|\De||TN|^2\\
\int_{\Sigma(\tau)}r^{-2}|\De||(r\nab)\pr_{\tilde r}(r^{-2}\De\pr_{\tilde r})\psi|^2&\les\int_{\Sigma(\tau)}r^{-2}|\De|\Big(|\pr_{\tilde r}(r^{-2}\De\pr_{\tilde r})T\psi|^2+\pr_{\tilde r}(r^{-2}\De\pr_{\tilde r})^2\psi|^2+|\pr_{\tilde r}\lapSS \psi|^2\Big)\\
&\les \Edeg[\OO\psi](\tau)+\Edeg[(T, Z)^{\leq 2}\psi](\tau)\\
&+\int_{\Sigma(\tau)}r^{-2}|\De||(T, r^{-2}\De\pr_{\tilde r},Z)^{\leq 1}N|^2
\end{align*}
and thus
\begin{align*}
\int_{\Sigma(\tau)
}|(r\nab)TT\psi|^2
&\les \Edeg[TT\psi](\tau)+\int_{\Sigma(\tau)\cap\{r\geq 10m\}}|(r\nab)TT\psi|^2\\
&\les \Edeg[TT\psi](\tau)+\int_{\Sigma(\tau)\cap\{r\geq 10m\}}|(r\nab)\pr^2_{\tilde r}\psi|^2+|(r\nab)(\pr_\tau, \nab)^{\leq 1}\nab\psi|^2\\
&+\int_{\Sigma(\tau)\cap\{r\geq 10m\}}|r^{-1}(r\nab) \pr_{\tilde r}\psi|^2+\int_{\Sigma(\tau)\cap\{r\geq 10m\}}|r\nab N|^2\\
&\les \Edeg[\OO\psi](\tau)+\Edeg[(T, Z)^{\leq 2}\psi](\tau)+\int_{\Sigma(\tau)}r^{-2}|\De||(T, r^{-2}\De\pr_{\tilde r}, r\nab)^{\leq 1}N|^2.
\end{align*}
Putting \eqref{eq:secondorderenergynabdeg}, \eqref{eq:firstorderenergydeg}, \eqref{eq:secondorderenergyrrtaudeg}, \eqref{eq:secondorderenergyrrrdeg} and the above estimates together yields
\beq\lab{eq:secondorderenergydeg}
\bsplit
&\Edeg[(r^{-2}\De e_3, e_4, r\nab)^{\leq 2}\psi](\tau)\sim\Edeg[(\pr_\tau, r^{-2}\De\pr_{\tilde r}, r\nab)^{\leq 2}\psi](\tau)\\
&\quad\quad\les
\Edeg[(r\nab)^{\leq 2}\psi](\tau)+\Edeg[TT\psi](\tau)+\int_{\Sigma(\tau)
}\Big(|r\nab TT\psi|^2+r^{-2}|\De||\pr_{\tilde r}(r\nab) \T\psi|^2\Big)\\
&\quad\quad+\int_{\Si(\tau)}r^{-2}|\De||\pr_{\tilde r}(T, r\nab)(r^{-2}\De\pr_{\tilde r})\psi|^2 +\Edeg[(r^{-2}\De\pr_{\tilde r})^2\psi](\tau)\\
&\quad\quad+\Edeg[(\pr_\tau, r^{-2}\De\pr_{\tilde r}, r\nab)^{\leq 1}\psi](\tau)\\
&\quad\quad\les \Edeg[\OO\psi](\tau)+\Edeg[(T, Z)^{\leq 2}\psi](\tau)+\int_{\Sigma(\tau)}r^{-2}|\De||( r^{-2}\De e_3, e_4, r\nab)^{\leq 1}N|^2.
\end{split}
\eeq
To control the inhomogeneous term $N$, we integrate by parts in $\tau$ and thus finish the proof of the energy part, with $re_4$ replaced by $e_4$.

{\bf Step 2.} We derive the control of the degenerate bulk term $\Bdeg$ of at most two degenerate derivatives of $\psi$. Proceeding as in the proof of estimate \eqref{eq:secondorderenergynabdeg} in step 1, we deduce
\[
\Bdeg[(\eSS_1, \eSS_2)^{\leq 2}\psi](\tau_1, \tau_2)\leq \Bdeg[\OO\psi](\tau_1,\tau_2)+\Bdeg[(T,Z)^{\leq 2}\psi](\tau_1,\tau_2).
\]
Applying integration by parts to $\int_{\DD(\tau_1,\tau_2)\cap I}r^2|q|^{-2}h(r)\pr_\tau^2f\c\lapSS f$ (where $f=(\pr_\tau, \Rhat, \eSS_i)^{\leq 1}\psi$) yields
\[
\Bdeg[(\eSS_1, \eSS_2)\pr_\tau\psi]\les \BEdeg[\OO\psi](\tau_1,\tau_2)+\BEdeg[(T,Z)^{\leq 2}\psi](\tau_1,\tau_2).
\]
Therefore
\beq\lab{eq:secondorderbulktaunabdeg}
\Bdeg[(\pr_\tau, r\nab)^{\leq 2}\psi]\les \BEdeg[\OO\psi](\tau_1,\tau_2)+\BEdeg[(T,Z)^{\leq 2}\psi](\tau_1,\tau_2).
\eeq
Using \eqref{eq:square-taucoords2} and \eqref{eq:secondorderbulktaunabdeg} (as in the proof of estimate \eqref{eq:firstorderenergydeg} in step 1), we infer
\begin{align*}
\int_{\DD(\tau_1,\tau_2)}r^{-2}|\Rhat^2\psi|^2&\les \Bdeg[(\pr_\tau, r\nab)^{\leq 2}\psi](\tau_1,\tau_2)+\int_{\DD(\tau_1,\tau_2)}r^{-6}\De^2|N|^2\\
&\les\BEdeg[\OO\psi](\tau_1,\tau_2)+\BEdeg[(T,Z)^{\leq 2}\psi](\tau_1,\tau_2)+\int_{\DD(\tau_1,\tau_2)}r^{-6}\De^2|N|^2
\end{align*}
and thus
\beq \lab{eq:firstorderbulkdeg}
\bsplit
&\Bdeg[(\pr_\tau, \Rhat, r\nab)^{\leq 1}\psi](\tau_1, \tau_2)\\
&\quad\quad\les\BEdeg[\OO\psi](\tau_1,\tau_2)+\BEdeg[(T,Z)^{\leq 2}\psi](\tau_1,\tau_2)+\int_{\DD(\tau_1,\tau_2)}r^{-6}\De^2|N|^2.
\end{split}
\eeq
Using \eqref{eq:square-taucoords2}, \eqref{eq:secondorderbulktaunabdeg} and \eqref{eq:firstorderbulkdeg} (as in the proof of estimate \eqref{eq:secondorderenergyrrrdeg} in step 1), we derive
\beq\lab{eq:secondorderbulkrrrdeg}
\bsplit
&\int_{\DD(\tau_1,\tau_2)}r^{-2}|\Rhat^3\psi|^2\\
&\quad\les \Bdeg[(\pr_\tau, r\nab)^{\leq 2}\psi](\tau_1,\tau_2)+\Bdeg[\Rhat\psi](\tau_1,\tau_2)+\int_{\DD(\tau_1,\tau_2)}r^{-6}\De^2|\Rhat^{\leq 1}N|^2\\
&\quad\les\BEdeg[\OO\psi](\tau_1,\tau_2)+\BEdeg[(T,Z)^{\leq 2}\psi](\tau_1,\tau_2)+\int_{\DD(\tau_1,\tau_2)}r^{-6}\De^2|\Rhat^{\leq 1}N|^2.
\end{split}
\eeq
Applying integration by parts to $\int_{\DD(\tau_1, \tau_2)
}|q|^{-2}|(\pr_\tau, \eSS_i)\Rhat^2\psi|^2$, and using \eqref{eq:secondorderbulktaunabdeg} and \eqref{eq:secondorderbulkrrrdeg}, we obtain
\beq\lab{eq:secondorderbulkrmixeddeg}
\bsplit
&\int_{\DD(\tau_1, \tau_2)
}r^{-2}|(\pr_\tau, r\nab)\Rhat^2\psi|^2\\
&\quad\les \Bdeg[(\pr_\tau, r\nab)^{\leq 2}\psi](\tau_1,\tau_2)+\int_{\DD(\tau_1, \tau_2)}r^{-2}|\Rhat^{3}\psi|^2\\
&\quad+\Edeg[(r^{-2}\De e_3,e_4,r\nab)^{\leq 2}\psi](\tau_1, \tau_2)\\
&\quad\les \Bdeg[\OO\psi](\tau_1,\tau_2)+\Bdeg[(T,Z)^{\leq 2}\psi](\tau_1,\tau_2)\\
&\quad+\Edeg[(r^{-2}\De e_3,e_4,r\nab)^{\leq 2}\psi](\tau_1, \tau_2)+\int_{\DD(\tau_1,\tau_2)}r^{-6}\De^2|\Rhat^{\leq 1}N|^2.
\end{split}
\eeq
Putting \eqref{eq:secondorderbulktaunabdeg}, \eqref{eq:firstorderbulkdeg}, \eqref{eq:secondorderbulkrrrdeg} and \eqref{eq:secondorderbulkrmixeddeg} together yields
\beq\lab{eq:secondorderbulkdeg}
\bsplit
&\Bdeg[(r^{-2}\De e_3, e_4, r\nab)^{\leq 2}\psi](\tau_1,\tau_2)\sim\Bdeg[(T, \Rhat, r\nab)^{\leq 2}\psi](\tau_1,\tau_2)\\
&\quad\quad\les
\Bdeg[(\pr_\tau, r\nab)^{\leq 2}\psi](\tau_1,\tau_2)+\int_{\DD(\tau_1,\tau_2)}r^{-2}|(\pr_\tau, \Rhat, r\nab)\Rhat^2\psi|\\
&\quad\quad+\Bdeg[(\pr_\tau, \Rhat, r\nab)^{\leq 1}\psi](\tau_1,\tau_2)\\
&\quad\quad\les \Bdeg[\OO\psi](\tau_1,\tau_2)+\Bdeg[(T, Z)^{\leq 2}\psi](\tau_1,\tau_2)\\
&\quad\quad+\Edeg[(r^{-2}\De e_3,e_4,r\nab)^{\leq 2}\psi](\tau_1, \tau_2)+\int_{\DD(\tau_1,\tau_2)}r^{-6}\De^2|\Rhat^{\leq 1}N|^2.
\end{split}
\eeq
This finishes the proof of the bulk part, with $re_4$ replaced by $e_4$.

{\bf Step 3.} In order to obtain the control of $\BEdeg[(e_3, re_4, r\nab)^{\leq 2}\psi]$, we commute $\square_{a,m}\psi=N$ with rotation vectorfield and $re_4$ (here we define $e_4=T+\pr_r$) in the far region. 

Let $\Omega_i$ be a rotation vectorfield. Then we have
\[
|q|^2\square_{a,m}\Omega_i\psi=\Omega_{i}(|q|^2N)+O(1)TT\psi+O(r^{-1})T(r\nab)\psi+O(r^{-2})(r\nab)^2\psi+O(r^{-2})(T, r\nab)\psi.
\]
 Applying $Z$-conditional Morawetz estimate \eqref{eq:Thm-Moraw2} and $T$-energy estimate to $\Omega_i\psi$ in the far region and summing over $i$, we infer 
 \beq
 \lab{eq:rotation}
 \bsplit
 \BEdeg[r\nab \psi](\tau_1, \tau_2)&\les \sum_{i} \BEdeg[\Omega_i \psi](\tau_1, \tau_2)\\
 &\les \BEdeg[(e_3, e_4, \nab)^{\leq 1}\psi](\tau_1,\tau_2)+\Edeg[\Omega_i\psi](\tau_1)+\NN^1[\psi, N]. 
\end{split}
\eeq
We now derive the equation for $u=re_4\psi$ as follows
\begin{align*}
|q|^2\square_{a,m}u&=e_4(ru)+\big(re_4+O(1)\big)(|q|^2N)+O(1)(|e_4u|+r^{-1}|u|)\\
&\quad+O(1)\big(|\OO\psi|+|TT\psi|+|TZ\psi|+|T\psi|\big)+O(\frac{1}{r^2})|ZZ\psi|.
\end{align*}
Then we multiply $\square_{a,m}u$ by $\chi_{R_0}(r)(e_4+r^{-1})u$ (where $\chi_{R_0}$ is supported in the region $r\geq R_0$ and $\chi_{R_0}=1$ for $r\geq 2R_0$ for some sufficiently large $R_0$) and integrate over the region $\DD(\tau_1,\tau_2)$. By integration by parts and using the wave equation (to obtain the control of $e_3u$), we derive
\begin{align*}
\Bdeg[re_4\psi](\tau_1,\tau_2)&\les \BEdeg[(e_3, e_4, r\nab)^{\leq 1}\psi](\tau_1,\tau_2)+E_{\geq R_0}[re_4\psi](\tau_2)\\
&\quad+\Edeg[re_4\psi](\tau_1)+\NN[(re_4)^{\leq 1}\psi, (re_4)^{\leq 1}N].
\end{align*}
Next we multiply $\square_{a,m}u$ by $\chi_{R_0}(r)Tu$  and integrate over the region $\DD(\tau_1,\tau_2)$. By integration by parts, we derive the control of $\Edeg[(e_3, re_4, r\nab)^{\leq 1}\psi](\tau_2)$ and thus 
\beq
\lab{eq:re_4}
\BEdeg[re_4\psi](\tau_1,\tau_2)\les \BEdeg[(e_3, e_4, r\nab)^{\leq 1}\psi](\tau_1,\tau_2)+\Edeg[re_4\psi](\tau_1)+\NN^1[\psi, N].
\eeq
We refer the reader to section 10.3.3 in \cite{GKS} for a more detailed treatment. Applying \eqref{eq:re_4} to $T\psi, Z\psi$ and then $\Omega_i\psi$ yields
\[
\BEdeg[(T,Z, r\nab)re_4\psi](\tau_1,\tau_2)\les \BEdeg[(e_3, e_4, r\nab)^{\leq 2}\psi](\tau_1,\tau_2)+\Edeg^2[\psi](\tau_1)+\NN^2[\psi, N].
\]
We finally derive the equation for $u_1=(re_4+1)u=(re_4+1)(re_4\psi)$ and proceed as in the analysis of $u$ to obtain
\beq
\lab{eq:re_4^2psi}
\bsplit
\BEdeg[u^1](\tau_1,\tau_2)&\les \BEdeg[(T,Z, r\nab)re_4\psi](\tau_1,\tau_2)+ \BEdeg[(e_3, e_4, r\nab)^{\leq 2}\psi](\tau_1,\tau_2)\\
&\quad+\Edeg^2[\psi](\tau_1)+\NN^2[\psi, N].
\end{split}
\eeq
This finishes the proof of Lemma \ref{Lemma:calculuslemmadeg}.
\end{proof}


\subsection{Proof of Lemma  \ref{Lemma:calculuslemma}}
\lab{appendix:Lemma-calculuslemma}

\begin{proof} 
{\bf Step 1.} We derive the control of the bulk term $B$ of at most two derivatives of $\psi$. Proceeding as in the proof of estimate \eqref{eq:secondorderbulktaunabdeg}, we deduce
\beq\lab{eq:secondorderbulktaunab}
B[(\pr_\tau, r\nab)^{\leq 2}\psi](\tau_1,\tau_2)\les \BE[\OO\psi](\tau_1,\tau_2)+\BE[(T,Z)^{\leq 2}\psi](\tau_1,\tau_2).
\eeq
We apply partial
red shift estimate to $e_3\psi$ to obtain
\beq\lab{eq:redshift1}
\bsplit
&\int_{\DD_{< r_+(1+\de_{red})}(\tau_1, \tau_2)} |e_3 ^2\psi|^2+\sup_{\tau\in[\tau_1,\tau_2]}\int_{\Si (\tau){< r_+(1+\de_{red})} }|(e_3,\nab)e_3\psi|^2+\int_{\HH(\tau_1,\tau_2)}|\nab e_3\psi|^2\\
&\quad\leq B[(\pr_\tau,r\nab)^{\leq1}\psi](\tau_1, \tau_2)+E_{< r_+(1+2\de_{red})}^1[\psi](\tau_1)+\int_{\DD_{< r_+(1+2\de_{red})}(\tau_1, \tau_2)}|\dk^{\leq1} N|^2.
\end{split}
\eeq
Therefore
\beq\lab{eq:firstorderbulk}
\bsplit
&B[(e_3, e_4, r\nab)^{\leq 1}\psi](\tau_1,\tau_2)\\
&\quad\les B[(\pr_\tau,r\nab)^{\leq1}\psi](\tau_1, \tau_2)+\Bdeg[(r^{-2}\De e_3, e_4,r\nab)^{\leq1}\psi](\tau_1,\tau_2)\\
&\quad+\int_{\DD_{< r_+(1+\de_{red})}(\tau_1, \tau_2)} |e_3 ^2\psi|^2\\
&\quad \les \BE[\OO\psi](\tau_1,\tau_2)+\BE[(T,Z)^{\leq 2}\psi](\tau_1,\tau_2)+\Bdeg[(r^{-2}\De e_3, e_4,r\nab)^{\leq1}\psi](\tau_1,\tau_2)\\
&\quad+E_{< r_+(1+2\de_{red})}^1(\tau_1)+\int_{\DD_{< r_+(1+2\de_{red})}(\tau_1, \tau_2)}|\dk^{\leq1} N|^2.
\end{split}
\eeq
Apply partial
red shift estimate to $e_3(T,Z)\psi, e_3\nab\psi, e_3e_3\psi$ gives
\beq\lab{eq:redshift2}
\bsplit
&\int_{\DD_{< r_+(1+\de_{red})}(\tau_1, \tau_2)} |e_3 ^2(T,\nab,e_3)\psi|^2+\sup_{\tau\in[\tau_1,\tau_2]}\int_{\Si (\tau){< r_+(1+\de_{red})} }|(e_3,\nab)e_3(T,\nab,e_3)\psi|^2\\
&\quad+\int_{\HH(\tau_1,\tau_2)}|\nab e_3(T,\nab,e_3)\psi|^2\\
&\quad\leq B[(\pr_\tau,r\nab)^{\leq2}\psi](\tau_1, \tau_2)+E_{< r_+(1+2\de_{red})}^2(\tau_1)+\int_{\DD_{< r_+(1+2\de_{red})}(\tau_1, \tau_2)}|\dk^{\leq2} N|^2.
\end{split}
\eeq
Combining \eqref{eq:secondorderbulktaunab}, \eqref{eq:firstorderbulk} and \eqref{eq:redshift2}, we infer
\beq\lab{eq:secondorderbulk}
\bsplit
&B[(e_3, e_4, r\nab)^{\leq 2}\psi](\tau_1,\tau_2) \\
&\quad\les B[(e_3,e_4, r\nab)^{\leq1}\psi](\tau_1,\tau_2)+B[(\pr_\tau, r\nab)^{\leq 2}\psi](\tau)\\
&\quad+\int_{\DD_{< r_+(1+\de_{red})}(\tau_1, \tau_2)} |e_3 ^2(T,\nab,e_3)\psi|^2+\Bdeg[(r^{-2}\De e_3, e_4,r\nab)^{\leq2}\psi](\tau_1,\tau_2)\\
&\quad\les B[\OO\psi](\tau_1,\tau_2)+B[(T,Z)^{\leq 2}\psi](\tau_1,\tau_2)+\Bdeg[(r^{-2}\De e_3, e_4,r\nab)^{\leq1}\psi](\tau_1,\tau_2)\\
&\quad+E_{< r_+(1+2\de_{red})}^2(\tau_1)+\int_{\DD_{< r_+(1+2\de_{red})}(\tau_1, \tau_2)}|\dk^{\leq2} N|^2.
\end{split}
\eeq
Combining \eqref{eq:secondorderbulk} with Lemma \ref{Lemma:calculuslemmadeg}, we finish the proof of the bulk part in the statement.  We note that the analysis in this step also applies to the norm $Mor$.

{\bf Step 2.}
 Proceeding as in the proof of \eqref{eq:secondorderenergynabdeg}, 
we derive
\beq
\lab{eq:secondorderenergynab}
\bsplit
E[(r\nab)^{\leq 2}\psi](\tau)\les E[\OO\psi](\tau)+E[(T,Z)^{\leq 2}\psi](\tau).
\end{split}
\eeq
Combining \eqref{eq:secondorderenergynab} with partial redshift estimate \eqref{eq:redshift1}, we derive
\beq\lab{eq:firstorderenergy}
\bsplit
&E[(e_3, e_4, r\nab)^{\leq 1}\psi](\tau)\\
&\quad\les E[(\pr_\tau,r\nab)^{\leq1}\psi](\tau)+\Edeg[(r^{-2}\De e_3, e_4, r\nab)^{\leq 1}\psi](\tau)+ \int_{\Si (\tau){< r_+(1+\de_{red})} }|e_3^2\psi|^2\\
&\quad \les E[\OO\psi](\tau_1,\tau_2)+E[(T,Z)^{\leq 2}\psi](\tau_1,\tau_2)+\Edeg[(r^{-2}\De e_3, e_4, r\nab)^{\leq 1}\psi](\tau)\\
&\quad +B[(\pr_\tau,r\nab)^{\leq1}\psi](\tau_1, \tau_2)+E_{< r_+(1+2\de_{red})}^1(\tau_1)+\int_{\DD_{< r_+(1+2\de_{red})}(\tau_1, \tau_2)}|\dk^{\leq1} N|^2.
\end{split}
\eeq
Combining \eqref{eq:secondorderenergynab}, \eqref{eq:firstorderenergy} and \eqref{eq:redshift2}, we infer
\beq\lab{eq:secondorderenergy}
\bsplit
&E[(e_3, e_4, r\nab)^{\leq 2}\psi](\tau) \\
&\quad\les E[(e_3, e_4, r\nab)^{\leq1}\psi](\tau)+E[(r\nab)^{\leq 2}\psi](\tau)+E[TT\psi](\tau)\\
&\quad+\int_{\Si (\tau){< r_+(1+\de_{red})} }|(e_3,\nab)e_3(T,\nab,e_3)\psi|^2+\Edeg[(r^{-2}\De e_3, e_4, r\nab)^{\leq 2}\psi](\tau)\\
&\quad \les E[\OO\psi](\tau)+E[(T, Z)^{\leq 2}\psi](\tau)+\Edeg[(r^{-2}\De e_3, e_4, r\nab)^{\leq 1}\psi](\tau_1,\tau_2)\\
&\quad+B[(\pr_\tau,r\nab)^{\leq2}\psi](\tau_1, \tau_2)+E_{< r_+(1+2\de_{red})}^2[\psi](\tau_1)+\int_{\DD_{< r_+(1+2\de_{red})}(\tau_1, \tau_2)}|\dk^{\leq2} N|^2\end{split}
\eeq
Combining \eqref{eq:secondorderenergy}, Lemma \ref{Lemma:calculuslemmadeg} and the estimate for the bulk term in step 1, we finish the proof of the energy part in the statement.

{\bf Step 3.} Finally, we derive the control of the flux $F$ of at most two derivatives of $\psi$. We proceed as in the proof of \eqref{eq:secondorderenergynabdeg} and obtain
\beq
F[(r\nab)^{\leq 2}\psi](\tau_1,\tau_2)\les F[\OO\psi](\tau_1,\tau_2)+F[(T,Z)^{\leq2}](\tau_1, \tau_2).
\eeq
and thus
\beq\lab{eq:secondorderfluxnabT}
F[(r\nab, T)^{\leq 2}\psi](\tau_1,\tau_2)\les F[\OO\psi](\tau_1,\tau_2)+F[(T,Z)^{\leq2}](\tau_1, \tau_2).
\eeq
Using \eqref{eq:square-N}, we derive 
\beq\lab{eq:firstorderfluxe3}
\bsplit
\int_{\HH(\tau_1,\tau_2)}|e_4e_3\psi|^2&\les F[\OO\psi](\tau_1,\tau_2)+F[(T,Z)^{\leq2}](\tau_1, \tau_2)+\int_{\HH(\tau_1,\tau_2)}|e_3\psi|^2\\
&\les F[\OO\psi](\tau_1,\tau_2)+F[(T,Z)^{\leq2}](\tau_1, \tau_2)+B[(e_3,e_4,r\nab)^{\leq1}](\tau_1,\tau_2).
\end{split}
\eeq
and
\beq\lab{eq:firstorderfluxe3e3}
\bsplit
&\int_{\HH(\tau_1,\tau_2)}|e_4e_3(e_3,T,Z)\psi|^2\\
&\quad\les F[\OO\psi](\tau_1,\tau_2)+F[(T,Z)^{\leq2}](\tau_1, \tau_2)+\int_{\HH(\tau_1,\tau_2)}|\dk^2\psi|^2\\
&\quad\les F[\OO\psi](\tau_1,\tau_2)+F[(T,Z)^{\leq2}](\tau_1, \tau_2)+B[(e_3,e_4,r\nab)^{\leq2}](\tau_1,\tau_2).
\end{split}
\eeq
Applying partial red shift estimates \eqref{eq:redshift1} and \eqref{eq:redshift2}, we obtain
\beq
\lab{eq:redshiftforflux}
\bsplit
    &\int_{\HH(\tau_1,\tau_2)}|\nab e_3(T,\nab,e_3)^{\leq1}\psi|^2\\
        &\quad\les B[(\pr_\tau,r\nab)^{\leq2}\psi](\tau_1, \tau_2)+E_{< r_+(1+2\de_{red})}^2[\psi](\tau_1)+\int_{\DD_{< r_+(1+2\de_{red})}(\tau_1, \tau_2)}|\dk^{\leq2} N|^2.
    \end{split}
\eeq
By combining \eqref{eq:secondorderfluxnabT}, \eqref{eq:firstorderfluxe3}, \eqref{eq:firstorderfluxe3e3} and \eqref{eq:redshiftforflux}
we derive
\beq\lab{eq:flux2order}
\bsplit
&F[(e_3,e_4,r\nab)^{\leq 2}\psi](\tau_1,\tau_2)\\
&\quad\les F[(r\nab,T)^{\leq 2}\psi](\tau_1,\tau_2)+\int_{\HH(\tau_1,\tau_2)}|e_4e_3(e_3,T,Z)^{\leq1}\psi|^2+\int_{\HH(\tau_1,\tau_2)}|\nab e_3(T,\nab,e_3)^{\leq1}\psi|^2\\
&\quad\les F[\OO\psi](\tau_1,\tau_2)+F[(T,Z)^{\le 2}\psi](\tau_1,\tau_2)+B[(e_3,e_4,r\nab)^{\leq2}\psi](\tau_1,\tau_2)\\
&\quad+E_{< r_+(1+2\de_{red})}^2[\psi](\tau_1)+\int_{\DD_{< r_+(1+2\de_{red})}(\tau_1, \tau_2)}|\dk^{\leq2} N|^2.
\end{split}
\eeq
Combining \eqref{eq:flux2order} with the estimate for the bulk part in step 1 finishes the proof of the flux part in the statement.
\end{proof}

\subsection{Proof of Lemma \ref{lem:higherordercalculuslemma}}
\lab{appendix:higherordercalculuslemma}
\begin{proof}
We prove below the case $s=1$ and note that the cases $s>1$ can be handled in a completely analogous manner. We first prove 
\beq
\lab{eq:prwithoutr}
\bsplit
\BPEF[(e_3,e_4,\nab)^{\leq s+1}\psi](\tau_1,\tau_2)&\les  \BPEF[(e_3,e_4, \nab)^{\leq s}(T,Z)^{\leq1}\psi]+E[(e_3, e_4,\nab)^{\leq s+1}\psi](\tau_1)\\
&\quad+\NN[(e_3, e_4, \nab)^{\leq s+1}N](\tau_1,\tau_2).
\end{split}
\eeq
in steps 1--3. 

{\bf Step 1.} We derive the control of the bulk term $B$. By integration by parts, we compute
\beq
\lab{eq:ellipticIBP1}
\bsplit
&\int_{\DD(\tau_1,\tau_2)}\frac{f(r)}{|q|^2}\Big|\pr_{\tilde r}\big(\De \pr_{\tilde r}  \psi\big)+\lapSS\psi\Big|^2\,dv_{\g}\\
&\quad=\int_{\Sigma_{\tau}}f(r)\Big(|\pr_{\tilde r}(\De \pr_{\tilde r}  \psi)|^2+|\lapSS\psi|^2+2\pr_{\tilde r}(\De \pr_{\tilde r}  \psi)\c \lapSS\psi\Big)\,|q|^{-2}dv_{\g}\\
&\quad=\int_{\DD(\tau_1,\tau_2)}\Big(f(r)\big(|\pr_{\tilde r}(\De \pr_{\tilde r}  \psi)|^2+|\lapSS\psi|^2-2\De \pr_{\tilde r}  \psi\c \pr_{\rt}\lapSS\psi\big)-2\De f'(r)\pr_{\rt}\psi\c\lapSS\psi\Big)|q|^{-2}dv_{\g}\\
&\quad=\int_{\DD(\tau_1,\tau_2)}\Big(f(r)\big(|\pr_{\tilde r}(\De \pr_{\tilde r}  \psi)|^2+|\lapSS\psi|^2+2\De \big||q|\nab\pr_{\rt}\psi\big|^2\big)-2\De f'(r)\pr_{\rt}\psi\c\lapSS\psi\Big)|q|^{-2}dv_{\g}
\end{split}
\eeq
and thus for $f$ satisfying $|f|\les 1$
\beq
\lab{eq:ellipticIBP2}
\bsplit
&\int_{\DD(\tau_1,\tau_2)}\frac{f(r)}{|q|^2}\big(|\pr_{\tilde r}(\De \pr_{\tilde r}  \psi)|^2+|\lapSS\psi|^2+2\De \big|\nabSS\pr_{\rt}\psi\big|^2\big)dv_{\g}\\
&\quad\les \int_{\DD(\tau_1,\tau_2)}\Big(\frac{f(r)}{|q|^2}\big|\pr_{\tilde r}\big(\De \pr_{\tilde r}  \psi\big)+\lapSS\psi\big|^2+\frac{\De |f'|}{|q|^2}|\pr_{\rt}\psi\c \lapSS\psi|\Big)\,dv_{\g}\\
&\quad  \les\int_{\DD(\tau_1,\tau_2)}\Big(f(r)r^2\big|(T, r^{-2}Z, \pr_{\rt}, r^{-1})(T, r^{-2}Z)\psi\big|^2+f(r)r^2|N|^2+\frac{\De |f'|}{|q|^2}|\pr_{\rt}\psi\c \OO\psi|\Big)dv_{\g}.
\end{split}
\eeq
where we use the wave equation (written in the form \eqref{eq:square-N}) in the second inequality.

Combining these with \eqref{eq:lapSSsquaredeg} (applied to $\psi,  \Rhat\psi, \pr_{\rt}\psi, \nabSS\psi$ with appropriate choices of $f$), we infer
\beq\lab{eq:rrnabnab}
\bsplit
&\int_{\DD(\tau_1,\tau_2)}r^{-4}|(r^{-2}\De e_3,\nab)^{\leq2}\psi|^2+r^{-2}|\Rhat(r^{-2}\De e_3,\nab)^{\leq2}\psi|^2+\mathbf{1}_{r\leq r_+(1+\de_{red})}|\pr_{\rt}(r^{-2}\De e_3,\nab)^{\leq2}\psi|^2\\
&\quad+\int_{\DD_{\geq 10m}(\tau_1,\tau_2)}r^{-1}|\nab(r^{-2}\De e_3,\nab)^{\leq2}\psi|^2+r^{-2}|T(r^{-2}\De e_3,\nab)^{\leq2}\psi|^2\\
&\quad\les B[(e_3,e_4, \nab)^{\leq1}(T,Z)^{\leq1}\psi]+\NN[(e_3, e_4, \nab)^{\leq1}N](\tau_1,\tau_2)\\
\end{split}
\eeq
and 
\beq
\bsplit
&\int_{\DD_{\ntrap}(\tau_1,\tau_2)\cap\{r\leq 10m\}}|\nab\nab^{\leq2}\psi|^2\\
&\quad\les  B[(e_3,e_4, \nab)^{\leq1}(T,Z)^{\leq1}\psi]+\NN[(e_3, e_4, \nab)^{\leq1}N](\tau_1,\tau_2).
\end{split}
\eeq
Therefore
\beq\lab{eq:degbulkstos+1}
B[(r^{-2}\De e_3,e_4, \nab)^{\leq2}\psi]\les  B[(e_3,e_4, \nab)^{\leq1}(T,Z)^{\leq1}\psi]+\NN[(e_3, e_4, \nab)^{\leq1}N](\tau_1,\tau_2).
\eeq
Combining \eqref{eq:degbulkstos+1} with \eqref{eq:redshift2}, we obtain
\beq
\bsplit
&B[(e_3,e_4,\nab)^{\leq 2}\psi](\tau_1,\tau_2)\\
&\quad\les B[(r^{-2}\De e_3,e_4, \nab)^{\leq2}\psi]+\int_{\DD_{< r_+(1+\de_{red})}(\tau_1, \tau_2)} |e_3 ^2(T,\nab,e_3)\psi|^2\\
&\quad\les B[(e_3,e_4, \nab)^{\leq1}(T,Z)^{\leq1}\psi]+E[(e_3, e_4,\nab)^{\leq2}\psi](\tau_1)+\NN[(e_3, e_4, \nab)^{\leq2}N](\tau_1,\tau_2)
.
\end{split}
\eeq
Finally, we can also prove
\[
P[(e_3,e_4,\nab)^{\leq 2}\psi](\tau_1,\tau_2)\les \BP[(e_3, e_4, \nab)^{\leq 1}(T,Z)^{\leq 1}\psi](\tau_1,\tau_2)+\NN[(e_3, e_4, \nab)^{\leq1}N](\tau_1,\tau_2).
\]
This finishes the proof of the $\BP$ part in \eqref{eq:prwithoutr}.

{\bf Step 2.} Proceeding as in the proof of \eqref{eq:rrnabnab}, we derive
\beq\lab{eq:degenergystos+1}
\bsplit
&E[(r^{-2}\De e_3,e_4, \nab)^{\leq2}\psi](\tau)\\
&\quad\les E[(e_3,e_4, \nab)^{\leq1}(T,Z)^{\leq1}\psi](\tau)+\int_{\Si(\tau)}|(e_3, e_4, \nab)^{\leq1}N|^2\\
&\quad\les E[(e_3,e_4, \nab)^{\leq1}(T,Z)^{\leq1}\psi](\tau)+\NN[(e_3,e_4,\nab)^{\leq2}N](\tau_1,\tau_2).
\end{split}
\eeq
Combining \eqref{eq:degenergystos+1}, \eqref{eq:redshift2} with \eqref{eq:degbulkstos+1}, we obtain
\beq
\bsplit
&E[(e_3,e_4,\nab)^{\leq 2}\psi](\tau_1,\tau_2)\\
&\quad\les E[(r^{-2}\De e_3,e_4, \nab)^{\leq2}\psi]+\sup_{\tau\in[\tau_1,\tau_2]}\int_{\Si (\tau){< r_+(1+\de_{red})} }|(e_3,\nab)e_3(T,\nab,e_3)\psi|^2\\
&\quad\les \BE[(e_3,e_4, \nab)^{\leq1}(T,Z)^{\leq1}\psi]+E[(e_3,e_4,\nab)^{\leq2}\psi](\tau_1)+\NN[(e_3,e_4,\nab)^{\leq2}N](\tau_1,\tau_2).
\end{split}
\eeq
This finishes the proof of the energy part in \eqref{eq:prwithoutr}.

{\bf Step 3.} Using \eqref{eq:firstorderfluxe3e3}, we obtain
\beq\lab{eq:degfluxstos+1}
\bsplit
\int_{\HH(\tau_1,\tau_2)}|e_4e_3e_3\psi|^2&\les \int_{\HH(\tau_1,\tau_2)}|e_3\nab^2\psi|^2+F[(e_3, e_4,\nab)^{\leq 1}(T,Z)^{\leq1}\psi](\tau_1,\tau_2)\\
&+B[(e_3,e_4,\nab)^{\leq 2}\psi](\tau_1,\tau_2).
\end{split}
\eeq
Combining \eqref{eq:degfluxstos+1}, \eqref{eq:redshift2} and the control of the bulk term in step 1, we conclude
\beq
\bsplit
&F[(e_3,e_4,\nab)^{\leq 2}\psi](\tau_1,\tau_2)\\
&\quad\les \int_{\HH(\tau_1,\tau_2)}|e_4e_3e_3\psi|^2+\int_{\HH(\tau_1,\tau_2)}|\nab e_3(T,\nab,e_3)\psi|^2\\
&\quad+F[(e_3, e_4,\nab)^{\leq 1}(T,Z)^{\leq1}\psi](\tau_1,\tau_2)\\
&\quad\les \BEF[(e_3,e_4, \nab)^{\leq1}(T,Z)^{\leq1}\psi]+E[(e_3,e_4,\nab)^{\leq2}\psi](\tau_1)+\NN[(e_3,e_4,\nab)^{\leq2}N](\tau_1,\tau_2).
\end{split}
\eeq
This finishes the proof of the flux part in \eqref{eq:prwithoutr}.

{\bf Step 4.} We now proceed as in step 3 in the proof of Lemma \ref{Lemma:calculuslemmadeg}.  Commutating the wave equation with rotation vectorfields $\Omega_i$ twice and applying $Z$-conditional Morawetz estimate \eqref{eq:Thm-Moraw2} and $T$-energy estimate to $\Omega_i\Omega_j\psi$ in the far region and summing over $i,j $, we infer 
 \[
 \BE[(r\nab)^{2} \psi](\tau_1, \tau_2)\les \BE^1[(T,Z)^{\leq 1}](\tau_1,\tau_2)+\Edeg^2[\psi](\tau_1)+\NN^2[\psi, N]. 
\]
We then  apply \eqref{eq:re_4} to $\psi, T\psi, Z\psi$ and then $\Omega_i\psi$ yields
\[
\BE[(T,Z, r\nab)re_4\psi](\tau_1,\tau_2)\les \BE^1[(T,Z)^{\leq 1}](\tau_1,\tau_2)+\Edeg^2[\psi](\tau_1)+\NN^2[\psi, N].
\]
 Finally using \eqref{eq:re_4^2psi}
 we have
\[
\BE[(re_4)^2\psi](\tau_1,\tau_2)\les \BE^1[(T,Z)^{\leq 1}](\tau_1,\tau_2)+\Edeg^2[\psi](\tau_1)+\NN^2[\psi, N].
\]
This finishes the proof of Lemma \ref{lem:higherordercalculuslemma} for $s=1$.
\end{proof}
\subsection{Proof of Lemma   \ref{lemma:Energy1}}
\lab{appendix:identities-QQ}
We write a more complete version of Lemma \ref{lemma:Energy1}
\begin{lemma}
    \lab{lemma:Energy1-App}
    The following statements hold true.
    \begin{itemize}
        \item Along the horizon $r=r_{+}$, the normal $N_{\HH}=-\Rt=\frac 1 2 e_4= \frac{r^2+a^2}{|q|^2}T_+$ and
        \beq
        \lab{eq:Festimates-App}
        \bsplit
        \QQ(T, N_\HH)&=   \frac{r^2+a^2}{|q|^2}T\psi \c  T_+\psi.
        \\
        \QQ(T_+, N_\HH)&=  \frac{r^2+a^2}{|q|^2}|T_+\psi|^2.
    \end{split}
    \eeq

    \item Along $\Si(\tau)$, for $r\ge r_+$ where $N_\Si=c_{\Si} \Nt$ (with $\Nt=- \gradtau $),
    we have, for some small $ c_0>0 $ and a large $C>0$, relative to the standard frame.
    \beq
    \lab{eq:EFestimates0-App}
\QQ(\Tt,  N_\Si)\ge  c_0\big(  | e_4  \psi|^2 +\frac{|\De|}{r^2}|e_3\psi|^2 +|\nab\psi|^2 \big).
\eeq
and
\beq
\lab{eq:EFestimates1-App}
\QQ(\T, N_\Si)\ge c_0\Big( | e_4\psi|^2+\frac{|\De|}{r^2} |e_3 \psi|^2 + |\nab\psi|^2\Big) - C\big(\frac{a^2m^2 }{r^6 }  |\Z\psi|^2+\frac{am}{r^3}|Z\psi\c e_3\psi|\big)\eeq

\end{itemize}
\end{lemma}
\begin{proof}
The identities in \eqref{eq:Festimates-App} are straightforward. To check \eqref{eq:EFestimates0-App},
recall, see \eqref{eq:gtadt-gradr},
\begin{align*}
\Rt&=- \g^{\mu\nu}\pr_\mu  r  \pr_\nu  =\frac 12  e_3(r ) e_4 +\frac 12 e_4(r)  e_3=-\frac 1 2 \big( e_4 - \frac{\De}{|q|^2} e_ 3 \big),\\
\Tt&=-\frac{|q|^2\De}{\Si^2}\gradt= T+\frac{2amr}{\Si^2} Z.
\end{align*}

\textit{$1^{st}$ lower bound in
\eqref{eq:EFestimates0-App}.}
In view of Lemma \eqref{lemma:TtRtandZ}, using also the identity\footnote{ Indeed $
\g(\Tt, \widetilde{N}) =\g\big(\Tt, \frac{\Si^2}{|q|^2 \De}\Tt+ f'(r)\Rt\big)=\frac{\Si^2}{|q|^2 \De}\g(\Tt, \Tt)= -\frac{\Si^2}{|q|^2 \De} \frac{\Delta|q|^2}{\Sigma^2}=-1$.} $\g(\Tt, \widetilde{N})=-1$ we deduce
\begin{align*}
\QQ[\psi](\Tt, \widetilde{N})&= \Tt \psi \widetilde{N}(\psi)- \frac 12 \g(\Tt, \widetilde{N}) \g^{\mu\nu} \pr_\mu \psi\pr_\nu \psi=  \Tt \psi \widetilde{N}(\psi)+ \frac 12 \g^{\mu\nu} \pr_\mu \psi\pr_\nu \psi\\
&= \Tt \psi \big(\frac{\Si^2}{|q|^2 \De}\Tt\psi+f'(r)\Rt\psi)\\
&\quad +\frac 12 \Big(-\frac{\Sigma^2}{\Delta |q|^2}|\widetilde{\T}\psi|^2+\frac{|q|^2}{\Delta}|\widetilde{R}\psi|^2+|e_1\psi|^2+\frac{|q|^2}{\Sigma^2\sin^2\th}|Z\psi|^2\Big)\\
&= \frac 12 \frac{\Si^2}{|q|^2 \De} I + \frac 12 \big(|e_1\psi|^2+\frac{|q|^2}{\Sigma^2\sin^2\th}|Z\psi|^2\big)
\end{align*}
where
\[
I  = |\Tt\psi|^2 + \frac{|q|^4}{\Si^2 } |\Rt\psi|^2 +2 \frac{|q|^2 \De}{\Si^2}  f'(r) \Tt \psi \Rt \psi.
\]
We rewrite $I$ in the form
\begin{align*}
I&=\big|\widetilde{T}\psi+ f'(r) \frac{|q|^2\De}{\Si^2}  \widetilde{R}\psi\big|^2+| \widetilde{R}\psi|^2\big(  - f'(r)^2  \frac{|q|^4\De^2}{\Si^4} + \frac{|q|^4}{\Si^2 } \big)\\
&=\big|\widetilde{T}\psi+f'(r) \frac{|q|^2\De}{\Si^2}  \widetilde{R}\psi\big|^2+| \widetilde{R}\psi|^2\frac{|q|^4}{\Si^4} \big(\Si^2- f'(r)^2 \De^2\big)\\
&=\big|\frac{\De |q|^2}{\Si^2}(\gradtau)\psi\big|^2+| \widetilde{R}\psi|^2\frac{|q|^4}{\Si^4} \big(\Si^2- f'(r)^2 \De^2\big)
\end{align*}
where we use \ref{eq:N_Si} in the last step. On the other hand, see \eqref{eq:g(N_Si,N_Si)},
\[
-1\sim  \g(\widetilde{N}, \widetilde{N})=-\frac{\Si^2}{|q|^2 \De}+\frac{\De}{|q|^2} f'(r) f'(r)= \frac{1}{|q|^2 \De}\big(-\Si^2+ f'(r)^2 \De^2\big)
\]
Hence, for some $c_0>0$
\begin{align*}
I&=\big|\frac{\De |q|^2}{\Si^2}(\gradtau)\psi\big|^2-\frac{\De|q|^2}{\Si^2}\g(\widetilde{N}, \widetilde{N})|\Rt\psi|^2 \ge  c_0
\frac{\De|q|^2}{\Si^2}\big(\frac{\De|q|^2}{\Si^2}\big|(\gradtau)\psi\big|^2+|\Rt \psi|^2 \big)
\end{align*}
Therefore, with some other $c_0>0$, $r\ge r_+$,
\[
\QQ(\Tt, \widetilde{N})\ge c_0\Big(\frac{|\De||q|^2}{\Si^2}\big|(\gradtau)\psi\big|^2 +|\Rt\psi|^2 +|e_1\psi|^2 +\frac{1}{r^2\sin^2 \th} |\Z\psi|^2\Big).
\]
The desired estimate follows in view of the fact that $N_\Si\sim \Nt$. In view of Lemma \ref{lemma:equivalence} below we
can write, for a somewhat smaller $c_0>0$,
\[
\QQ(\Tt,  N_\Si)\ge  c_0\big(  | e_4  \psi|^2 +\frac{|\De|}{r^2}|e_3\psi|^2 +|\nab\psi|^2 \big).
\]

\noindent \textit{$2^{nd}$ lower bound in
\eqref{eq:EFestimates0-App}.}

We use the relation $ \T=\Tt-\frac{2a mr }{\Si^2} \Z$.
Since $\g(\Z, N_\Si)=0$
\beaa
\QQ(\T, N_\Si)= \QQ(\Tt, N_\Si)- \frac{2a mr }{\Si^2} \QQ(\Z, N_\Si)=  \QQ(\Tt, N_\Si) -\frac{2a mr }{\Si^2} \Z\psi \c N_\Si \psi.
\eeaa
and, using \eqref{eq:TZ-frame},
\beaa
\frac{2a mr }{\Si^2}  \Z\psi \c N_\Si \psi&\les&  \de    \big(  | e_4  \psi|^2 +\frac{|\De|}{ r^2}  |e_3\psi|^2 +|\nab\psi|^2 \big) + O(\de^{-1})\frac{a^2 m^2}{r^6} |Z\psi|^2+\frac{am}{r^3}|\Z\psi\c e_3\psi|
\eeaa
Therefore, for $r\ge r_+$, with a slightly smaller $c_0$ and a large $C=C(\de)>0$,
\[
\QQ(\T, N_\Si)\ge  c_0\Big( | e_4  \psi|^2 +\frac{|\De|}{r^2}|e_3\psi|^2 +|\nab\psi|^2\Big)- C\big(\frac{a^2m^2 }{r^6 }  |\Z\psi|^2+\frac{am}{r^3}|Z\psi\c e_3\psi|\big).
\]
\end{proof}

\begin{lemma}
\lab{lemma:equivalence}
We have the following inequality:
\beq
| e_4  \psi|^2 +\frac{|\De|}{r^2}|e_3\psi|^2 +|\nab\psi|^2 \les \frac{|\De|}{r^2}|(\gradtau)\psi|^2+  |\Rt \psi|^2 +|e_1\psi|^2  +\frac{1}{r^2\sin^2\th}|Z\psi|^2 .
\eeq
\end{lemma}

\begin{proof}
Observe that $\frac{f'(r)\De}{r^2+a^2}-1=-m^2r^{-2}\De$ near $r=r_+$ and
\begin{align*}
e_4  \psi&=-\frac{\De}{(r^2+a^2)} (\gradtau) \psi  -(\frac{f'(r)\De}{r^2+a^2}+1)\Rt \psi + \frac{a\sin\th \De}{(r^2+a^2)|q|}  e_2\psi,\\
e_3 \psi &=-\frac{|q|^2}{(r^2+a^2)} (\gradtau) \psi  -\frac{|q|^2}{\De}(\frac{f'(r)\De}{r^2+a^2}-1)\Rt \psi + \frac{a\sin\th |q|}{(r^2+a^2)}  e_2\psi,\\
e_2 \psi&= \frac{a\sin\th}{|q|}\T\psi +\frac{1}{|q| \sin\th } \Z\psi =\frac{a\sin\th}{|q|} \big(\Tt -\frac{2amr}{\Si^2} \Z\big)\psi  +\frac{1}{|q| \sin\th } \Z\psi\\
&=-\frac{a\sin\th |q|\De}{\Si^2}(\gradtau) \psi -\frac{a\sin\th |q|\De f'(r)}{\Si^2}(\gradtau) \psi +\big(\frac{1}{|q| \sin\th } - \frac{2a^2mr\sin\th }{|q|\Si^2} \big)\Z\psi.
\end{align*}
Therefore,
\begin{align*}
|e_2\psi|^2&\les \frac{a^2\De^2}{r^6}|(\gradtau) \psi|^2 +\frac{1}{r^2\sin^2\th} |\Z\psi|^2, \\
| e_4  \psi|^2&\les\frac{\De^2}{r^4}|(\gradtau) \psi|^2 +|\Rt\psi|^2 +  a^2 \frac{\De^2}{r^3} |e_2\psi|^2,\\
|e_3\psi|^2 &\les |(\gradtau)\psi|^2 +|\Rt\psi|^2 +  a^2 \frac{\De^2}{r^3} |e_2\psi|^2.
\end{align*}
Hence
\[
| e_4  \psi|^2 +\frac{|\De|}{r^2}|e_3\psi|^2 +|\nab\psi|^2 \les \frac{|\De|}{r^2}|(\gradtau)\psi|^2+  |\Rt \psi|^2 +|e_1\psi|^2   +\frac{1}{r^2\sin^2\th}|Z\psi|^2
\]
as stated.
\end{proof}

\end{document}